%% file: main.tex
\documentclass{arxivpaper}
\input{preamble}

\title{TRACE: Behavior-Guided Design and\texorpdfstring{\\}{ }Cross-Problem Reuse of MILP Solver Strategies}
\papershorttitle{TRACE: Behavior-Guided Design and Cross-Problem Reuse of MILP Solver Strategies}
\paperheader{Preprint}
\paperdate{\today}
\author{Baoyun Zhao\texorpdfstring{\textsuperscript{1,2}}{},
  Jinbiao Nie\texorpdfstring{\textsuperscript{3,2}}{},
  Xinyuan Li\texorpdfstring{\textsuperscript{1}}{},
  Jianguo Yao\texorpdfstring{\textsuperscript{1}}{},
  Xiaoyuan Zhang\texorpdfstring{\textsuperscript{2,*}}{},
  Xijun Li\texorpdfstring{\textsuperscript{1,*}}{}}
\affiliation{\textsuperscript{1}Shanghai Jiao Tong University, Shanghai, China\\
  \textsuperscript{2}Beijing Zhongguancun Academy, Beijing, China\\
  \textsuperscript{3}Beijing University of Posts and Telecommunications, Beijing, China}
\authornote{* Corresponding authors.}
\paperemail{%
  \papercontact{Xijun Li}{lixijun@sjtu.edu.cn}\qquad
  \papercontact{Xiaoyuan Zhang}{zhangxiaoyuan@bza.edu.cn}}
\hypersetup{pdfkeywords={Mixed-Integer Linear Programming, Large Language Models, Algorithm Configuration, Combinatorial Optimization}}

\begin{document}
\maketitle

\addtocontents{toc}{\protect\setcounter{tocdepth}{-1}}
\input{sections/00_abstract}
\input{sections/01_intro}
\input{sections/02_related}
\input{sections/03_method}
\input{sections/04_experiments}
\input{sections/05_conclusion}

\bibliographystyle{abbrvnat}
\bibliography{references}

\clearpage
\appendix
\addtocontents{toc}{\protect\setcounter{tocdepth}{2}}
\input{sections/appendix}

\end{document}

%% file: preamble.tex
\usepackage{float}
\usepackage{colortbl}
\usepackage{nicefrac}
\usepackage{multirow}
\usepackage{bm}

\usepackage{algorithm,algorithmic}

\usepackage{longtable}
\usepackage{listings}
\tcbuselibrary{listings}
\tcbset{listing engine=listings}
\usepackage[capitalize,noabbrev]{cleveref}

\newtcolorbox{keyfinding}[1]{
  enhanced,
  breakable,
  colback=PaperTable,
  colframe=PaperPrimary,
  boxrule=0.9pt,
  arc=4mm,
  left=12pt,right=12pt,top=10pt,bottom=9pt,
  before skip=16pt,after skip=10pt,
  attach boxed title to top left={xshift=8pt,yshift=-\tcboxedtitleheight/2},
  boxed title style={
    colback=PaperPrimary,
    colframe=PaperPrimary,
    boxrule=0pt,
    arc=1mm,
    left=6pt,right=6pt,top=2pt,bottom=2pt,
  },
  fonttitle=\normalfont\bfseries,
  colbacktitle=PaperPrimary,
  coltitle=white,
  title={#1},
}

\newtcolorbox{promptbox}[1]{
  enhanced,
  breakable,
  colback=PaperPanel,
  colframe=PaperRule,
  colbacktitle=PaperPrimary,
  coltitle=white,
  title={#1},
  fonttitle=\normalfont\bfseries\small,
  boxrule=0.9pt,
  arc=2mm,
  left=10pt,right=10pt,top=8pt,bottom=9pt,
  titlerule=0pt,
}

\definecolor{appIndigoHdr}{HTML}{312E81}
\definecolor{appIndigoBg}{HTML}{F8FAFF}
\definecolor{appTealHdr}{HTML}{0F766E}
\definecolor{appTealBg}{HTML}{F6FBF9}
\definecolor{appSlateHdr}{HTML}{1E293B}
\definecolor{appSlateBg}{HTML}{F8FAFC}
\definecolor{appPurpleHdr}{HTML}{4C1D95}
\definecolor{appPurpleBg}{HTML}{FAF8FF}
\definecolor{codeComment}{HTML}{0F766E}
\definecolor{codeKey}{HTML}{312E81}
\definecolor{codeString}{HTML}{9A3412}

\lstdefinestyle{appBaseStyle}{
  basicstyle=\ttfamily\fontsize{8}{9.15}\selectfont,
  breaklines=true,
  breakatwhitespace=false,
  columns=fullflexible,
  keepspaces=true,
  showstringspaces=false,
  linewidth=\linewidth,
  aboveskip=0pt,
  belowskip=0pt
}
\lstdefinestyle{appSchemaStyle}{
  style=appBaseStyle,
  commentstyle=\color{codeComment}\itshape,
  morecomment=[l]{\#},
  morecomment=[l]{//},
  stringstyle=\color{codeString},
  morestring=[b]"
}

\lstdefinestyle{appPromptStyle}{
  style=appBaseStyle,
  commentstyle=\color{appIndigoHdr}\bfseries,
  morecomment=[l]{\#}
}

\lstdefinestyle{appPyStyle}{
  style=appBaseStyle,
  language=Python,
  keywordstyle=\color{appPurpleHdr}\bfseries,
  commentstyle=\color{codeComment}\itshape,
  stringstyle=\color{codeString}
}

\newtcblisting{schemaBox}[1]{
  enhanced, breakable, listing only,
  colback=appTealBg, colframe=appTealHdr!75, colbacktitle=appTealHdr,
  coltitle=white, fonttitle=\footnotesize\bfseries,
  title={#1},
  boxrule=0.65pt, arc=3pt, left=4pt, right=4pt, top=3pt, bottom=3pt,
  toptitle=2pt, bottomtitle=2pt,
  listing options={style=appSchemaStyle}
}

\newtcblisting{sysPromptBox}[1]{
  enhanced, breakable, listing only,
  colback=appIndigoBg, colframe=appIndigoHdr!75, colbacktitle=appIndigoHdr,
  coltitle=white, fonttitle=\footnotesize\bfseries,
  title={#1},
  boxrule=0.65pt, arc=3pt, left=4pt, right=4pt, top=3pt, bottom=3pt,
  toptitle=2pt, bottomtitle=2pt,
  listing options={style=appPromptStyle}
}

\newtcblisting{userCtxBox}[1]{
  enhanced, breakable, listing only,
  colback=appSlateBg, colframe=appSlateHdr!70, colbacktitle=appSlateHdr,
  coltitle=white, fonttitle=\footnotesize\bfseries,
  title={#1},
  boxrule=0.65pt, arc=3pt, left=4pt, right=4pt, top=3pt, bottom=3pt,
  toptitle=2pt, bottomtitle=2pt,
  listing options={style=appSchemaStyle}
}

\newtcblisting{pyCodeBox}[1]{
  enhanced, breakable, listing only,
  colback=appPurpleBg, colframe=appPurpleHdr!75, colbacktitle=appPurpleHdr,
  coltitle=white, fonttitle=\footnotesize\bfseries,
  title={#1},
  boxrule=0.65pt, arc=3pt, left=4pt, right=4pt, top=3pt, bottom=3pt,
  toptitle=2pt, bottomtitle=2pt,
  listing options={style=appPyStyle}
}

\theoremstyle{plain}

\theoremstyle{definition}

\theoremstyle{remark}

\AtBeginEnvironment{algorithmic}{\small}

\newcommand{\tablepair}[1]{%
  \raisebox{\dimexpr .32em-.5\height\relax}{\shortstack{#1}}%
}

%% file: sections/00_abstract.tex
\begin{abstract}
Customizing mixed-integer linear programming (MILP) solvers can cut the cost of repeated solves but often requires domain expertise.
Large language models (LLMs) can design solver components, yet deciding which to improve together and how to transfer them across problems remains challenging.
We introduce \textbf{TRACE}, built on the insight that solver behavior reveals both how to improve a strategy and where to reuse it.
Within a class, TRACE compares execution traces across strategies to \emph{diagnose} bottlenecks and guide an LLM in jointly refining solver settings and decision rules.
Across classes, TRACE combines formulation structure with default solver traces to \emph{match} problems and \emph{reuse} rules with their companion settings.
On five benchmarks, TRACE reduces the primal--dual integral by $39.5\%$ on average, nearly twice the strongest baseline's $20.9\%$ reduction.
Without further search or LLM calls, TRACE cuts solve time by $17.5\%$ on average across $36$ stratified unseen problem classes, versus $5.8\%$ for structure-only matching.
\end{abstract}

%% file: sections/01_intro.tex
\section{Introduction}
\label{sec:intro}

A power grid operator may solve the same unit commitment model every day with new demand forecasts \citep{knueven2020mixed}.
Similar decisions recur in production scheduling and logistics \citep{floudas2005mixed,melo2009facility}, where each new set of orders gives rise to another instance of a familiar mixed-integer linear programming (MILP) problem.
General-purpose solvers such as SCIP \citep{hojny2025scip}, Gurobi \citep{gurobi}, and COPT \citep{ge2022cardinal} use default settings that balance performance across diverse problems.
For users who repeatedly solve instances of one class, even modest savings per solve can justify the cost of tailoring a strategy to that class.

Experts draw on both \emph{problem structure} and \emph{solver behavior} to decide what to customize.
In facility location, for example, opening a site affects the assignments of many customers.
An expert might therefore test a rule that branches first on site-opening variables, especially if branch-and-bound \citep{land1960automatic,bixby2012brief} explores many inexpensive nodes.
If a few expensive linear programming (LP) relaxations account for most of the solve time, the expert might first examine which cutting planes enter those relaxations.
Large language models (LLMs) can already tune parameters from solver logs \citep{you2026ldst} and generate branching and cut selection rules \citep{hou2025llm4branch,yazdani2025evocut}.
Can an LLM also use evidence from solver runs to decide which intervention to try?

The first challenge is deciding \emph{which components to revise together}.
A performance score can rank two strategies while revealing little about why one works better.
For example, the dual bound may improve slowly because the solver generates too few useful cuts or because it admits so many that each node LP becomes expensive.
Generating more cuts may help when useful cuts are scarce, but it can slow the solver further when LP work dominates.
In that case, an expert might cap the number of cuts and revise how the solver ranks them.
The two edits interact because a learned cut selector \citep{paulus2022learning,wang2023learning} has little influence when nearly all candidates enter the LP.
Recent LLM methods can evolve several decision rules together \citep{nie2026milpevo,guo2026jolly,chen2026evobnb}, yet keeping the upstream settings fixed can limit what those rules achieve.

A second challenge arises once a strategy works well for one class. \emph{Can we reuse it on another?}
Searching from scratch for each class is costly, but a branching rule that speeds up one class can slow down another \citep{hou2025llm4branch}.
Portfolio methods already use formulation features and short solver runs to select among existing configurations \citep{xu2011hydramip,lindauer2015autofolio}.
To reuse a custom rule, we need to establish both where the same bottleneck arises and which settings to transfer with the rule.
Formulation similarity alone can be misleading.
Two assignment models with nearly identical constraint matrices may differ sharply in how much branching they require.
Conversely, in our case study, presolving exposes a common set-packing structure in microchip scheduling and combinatorial auctions (\cref{app:case_transfer}).
Even with a shared bottleneck, a transferred cut selector may have little effect without the separation schedule and cut limit that made it useful.

Our key insight is that \emph{the solver behavior that motivates an edit can also indicate where to reuse it}.
An execution trace records how much work each module performs, what it produces, and when its rules act.
On fixed instances, comparing traces across strategies can reveal whether admitting fewer cuts reduces LP work per node while preserving progress on the dual bound.
The same measurements can help find other classes with similarly costly node LPs and large batches of cuts.
Since a successful edit can mask the bottleneck it addressed, we compare classes before tuning, under the same default configuration.

We build on this insight to develop \textbf{TRACE} (\underline{T}rajectory-guided \underline{R}eusable \underline{A}lgorithmic \underline{C}omponent \underline{E}volution), illustrated in \cref{fig:method_overview}.
Within each source class, TRACE compares strategies on the same instances to \emph{diagnose} bottlenecks and guide an LLM in revising the relevant components.
It stores the resulting strategy and its edit history alongside a profile of the source class under the default solver.
For a new class, TRACE uses formulation features and short runs of the default solver to \emph{match} the target to a source.
It can then \emph{reuse} the source strategy directly or draw on the source's edit history to adapt it to the target.

Our contributions are threefold.
\begin{enumerate}[leftmargin=*,topsep=3pt,partopsep=1pt,itemsep=1.5pt,parsep=1.5pt]
  \item \textbf{Behavior-guided coupled component design.}
  TRACE uses traces from ten modules to guide joint edits to native parameters, phase rules, and callbacks. The LLM predicts how an edit will affect solver behavior and checks its prediction against the next trace.
  On $320$ unseen instances across five benchmarks \citep{gasse2019exact,prouvost2020ecole}, TRACE reduces the primal--dual integral (PDI) \citep{berthold2013measuring} by $39.5\%$ on average relative to default SCIP, compared with $20.9\%$ for the strongest external baseline.
  \item \textbf{Joint static--dynamic problem matching.}
  Across $843$ \texttt{MILP-Evolve} classes \citep{li2025towards}, structural and behavioral distances correlate weakly (Spearman $\rho=0.19$).
  We combine the two views in a single profile. On $667$ eligible queries, this raises top-$1$ same-type retrieval accuracy from $43.0\%$ with structure alone to $48.7\%$.
  \item \textbf{Cross-problem reuse and adaptation.}
  TRACE transfers decision rules with their companion settings.
  Across $36$ stratified target classes, direct reuse reduces solve time by $17.5\%$ on average relative to default SCIP without target search or LLM calls.
  With $16$ warm-started trials per target, the average reduction reaches $38.8\%$.
\end{enumerate}

%% file: sections/02_related.tex
\section{Related Work and Problem Formulation}
\label{sec:related_formulation}

\subsection{Related Work}
\label{sec:related}

\textbf{Solver configuration and neural policies.}
ParamILS \citep{hutter2009paramils}, SMAC \citep{hutter2011sequential,lindauer2022smac3}, and Bayesian optimization \citep{snoek2012practical} search predefined parameter spaces using scalar run scores.
Neural policies read solver states to guide single decisions in branching \citep{khalil2016learning,gasse2019exact}, node selection \citep{he2014learning}, cut selection \citep{tang2020reinforcement,paulus2022learning}, or large neighborhood search \citep{sonnerat2021learning,wu2021learning}, but require demonstrations or costly rollouts and can degrade under scale or distribution shifts \citep{nair2020solving}.
Because solver parameters shape the states a policy encounters, tuning settings and rules separately leaves cross-module couplings uncoordinated.

\textbf{LLM-driven MILP component design.}
Recent LLM methods differ in editable scope and runtime feedback.
LDST \citep{you2026ldst} edits static parameters from solver logs, while single-subsystem methods synthesize code or configurations for branching \citep{hou2025llm4branch}, cuts \citep{yazdani2025evocut}, LNS \citep{ye2025llmlns}, or separator selection and cut filtering \citep{zheng2026cutting}.
Multi-hook evolution targets two or three fixed plugins—branching and cut selection in MILP-Evo \citep{nie2026milpevo}, presolve, root cuts, and depth-split branching in Jolly-MILP \citep{guo2026jolly}, or branching and node selection with phenotypic probe signatures in Evo-B\&B \citep{chen2026evobnb}—without adjusting upstream schedules or tracking whether rules fire.
CoMILP \citep{comilp2026} guides MCTS with run-level summaries over parameters, $1$--$64$-node overrides, and three-term linear cut or branching residuals (capped at depth $\le 8$ and $32$ calls).
TRACE instead records ten-module effort, yield, and trigger counts to coordinate parameters, phase rules, and stateful callbacks with LOO pruning.

\textbf{MILP representation and cross-problem reuse.}
Bipartite graphs encode MILP formulations and solver states for branching \citep{gasse2019exact,chen2023representing}, and \citet{li2025towards} generate diverse MILP classes via MILP-Evolve to study cross-class generalization.
Portfolio selectors such as SATzilla \citep{xu2008satzilla}, Hydra-MIP \citep{xu2011hydramip}, and AutoFolio \citep{lindauer2015autofolio} pair static features with short probing runs to select fixed parameter vectors, while MILPTune \citep{hosny2024automatic} matches formulations statically and CoMILP \citep{comilp2026} trains a within-family GNN selector.
Rather than selecting fixed parameter vectors, TRACE pairs ten-module default SCIP traces with formulation structure to transfer callbacks alongside their upstream settings across distinct problem classes and warm-start low-budget search (\cref{app:extended_related}).

\subsection{Preliminaries and Problem Formulation}
\label{sec:preliminaries}

\textbf{MILP solving and module execution traces.}
A MILP instance $I = (A, b, c, \mathcal{J})$ takes the form
\begin{equation}
  \min_{x \in \mathbb{R}^N}\; c^\top x \quad \text{s.t.}\quad A x \le b,\;\; x_j \in \mathbb{Z}\;\;(\forall j \in \mathcal{J}),
  \label{eq:milp}
\end{equation}
where $A \in \mathbb{R}^{M \times N}$, $b \in \mathbb{R}^M$, $c \in \mathbb{R}^N$, and $\mathcal{J} \subseteq \{1,\dots,N\}$ indexes integer variables.
We run a branch-and-bound solver on $I$ under a strategy $\sigma\in\Sigma$, with default strategy $\sigma_0$ and time limit $T_{\max}$.
We measure capped solve time $T(I;\sigma)\le T_{\max}$ and the primal--dual integral $\mathrm{PDI}(I;\sigma)$ \citep{berthold2013measuring}.
The latter integrates the relative primal--dual gap over $[0,T_{\max}]$, so two runs that time out can differ in how quickly they narrow the gap.
Each run also yields a \emph{module execution trace} $\tau(I;\sigma)=\{\tau_m(I;\sigma)\}_{m\in\mathcal M}$.
It records each module's cost and output across $\mathcal M$, bound evolution, and rule/callback execution counts (\cref{app:solver}).

\textbf{Problem formulation.}
Let $\mathcal{D} = \{\mathcal{D}(s)\}$ denote a MILP problem class indexed by instance scale $s$, with training scale $s_0$.
Each strategy $\sigma \in \Sigma$ modifies a subset of modules in $\mathcal{M}$ from $\sigma_0$. We study two settings:
\begin{enumerate}[leftmargin=*,topsep=3pt,partopsep=1pt,itemsep=2pt,parsep=1.5pt]
  \item \textbf{Intra-problem component design.} Given training instances $\mathcal{I}_{\text{train}}\sim\mathcal D(s_0)$ and a budget of $B$ evaluations, find a strategy $\sigma^\star_{\mathcal D}$ reducing expected solve time and PDI on unseen instances at $s_0$ and larger scales $s>s_0$.
  \item \textbf{Cross-problem reuse and adaptation.} Given a library $\mathcal L$ of strategies for $K$ source classes $\{\mathcal D_k\}_{k=1}^K$ and a new class $\mathcal D_{\mathrm{new}}$ specified by \texttt{.mps} instances, profile the target with a short run of $\sigma_0$.
  In \emph{zero-shot reuse}, deploy a retrieved strategy without target-side search or LLM calls.
  In \emph{warm-start adaptation}, use the library to initialize a search with $B_{\mathrm{low}}\ll B$ trials.
\end{enumerate}

%% file: sections/03_method.tex
\section{TRACE}
\label{sec:method}

\begin{figure}[!htbp]
    \centering
    \includegraphics[width=0.96\textwidth]{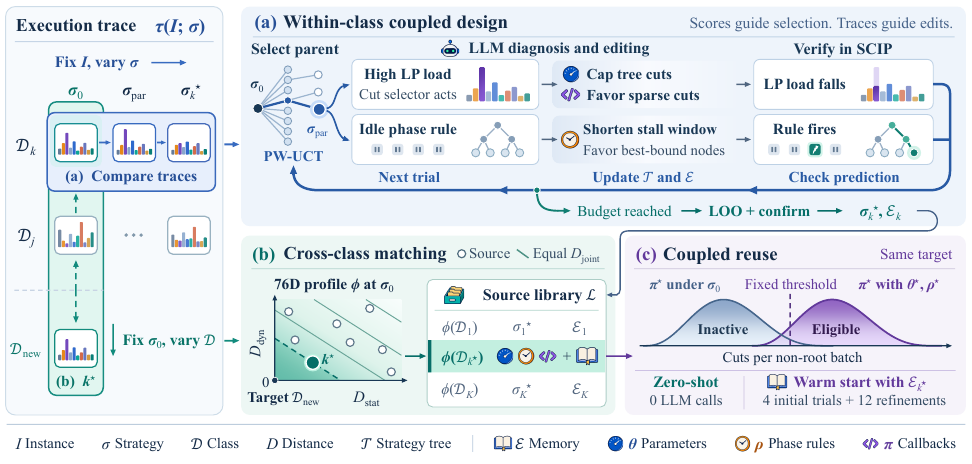}
    \caption{\textbf{One trace, two comparisons.} Bars show effort across ten modules.
    \textbf{(a)} TRACE compares parent and default traces on fixed instances, edits $1$--$3$ modules, and checks the predicted shift. The examples show a drop in LP load (pale bar marks the parent) and an idle rule firing.
    \textbf{(b)} $D_{\mathrm{stat}}$ ($19$ structural features) and $D_{\mathrm{dyn}}$ ($57$ default-run features) retrieve the closest source $k^\star$ from $\mathcal L$.
    \textbf{(c)} Companion settings can make a callback eligible. TRACE deploys the bundle zero-shot or adapts it with $\mathcal E_{k^\star}$. Examples are schematic.}
    \label{fig:method_overview}
\end{figure}

A component's effect depends on the solver states it encounters.
TRACE uses the same execution trace $\tau(I;\sigma)$ to make two comparisons (\cref{fig:method_overview}).
Within a problem class, we vary $\sigma$ on the same training instances $I\in\mathcal I_{\mathrm{train}}$ to identify which components to change together (\cref{sec:method_intra}).
Across classes, we fix $\sigma=\sigma_0$ to retrieve problems with similar default runtime behavior (\cref{sec:method_profile}).
We transfer selected rules with the settings shaping their inputs and, given a search budget, refine them via target traces (\cref{sec:method_transfer}).

\subsection{Behavior-Guided Intra-Problem Component Design}
\label{sec:method_intra}

\textbf{Coupled component design.}
Separators generate candidate cuts, and a cut selector decides which enter the LP.
Admitting fewer cuts can make node LPs cheaper to solve, yet slow progress on the dual bound.
The separation schedule controls when SCIP looks for cuts, and the current LP affects which cuts it finds.
TRACE therefore designs decision rules together with the settings that shape their inputs.
For the modules $\mathcal M_\sigma\subseteq\mathcal M$ modified from default SCIP $\sigma_0$, we write the strategy as
\begin{equation}
  \sigma=\{\sigma_m\}_{m\in\mathcal M_\sigma}\in\Sigma,\qquad
  \sigma_m=(\theta_m,\rho_m,\pi_m).
  \label{eq:strategy_space}
\end{equation}
Native parameters $\theta_m$ set static controls, while event-driven phase rules $\rho_m$ adjust settings at solver milestones or stagnation windows.
A Python callback $\pi_m$ instantiates a structured scoring hook or node-level \texttt{PySCIPOpt} plugin grounded in SCIP module interfaces \citep{maher2016pyscipopt}, restricting exported callbacks to exactness-preserving non-pruning plugin interfaces (\texttt{Branchrule}, \texttt{Cutsel}, \texttt{Nodesel}, \texttt{Heur}; \cref{app:strategy_spec}).

\textbf{Feedback from solver runs.}
TRACE uses a training score $R(\sigma)$ to rank strategies and a behavior summary $\bar{\tau}(\sigma)$ to guide the next edit.
On the five standard PDI benchmarks, TRACE and all baselines score strategies by average relative PDI reduction,
\begin{equation}
  R_{\mathrm{PDI}}(\sigma)=\frac{1}{|\mathcal I_{\mathrm{train}}|}\!
  \sum_{I\in\mathcal I_{\mathrm{train}}}\!
  \frac{\mathrm{PDI}(I;\sigma_0)-\mathrm{PDI}(I;\sigma)}{\mathrm{PDI}(I;\sigma_0)},
  \label{eq:reward}
\end{equation}
with bounded per-instance scaling; when runs can finish within $T_{\mathrm{train}}$ (\texttt{MIPLIB 2017} and $16$-trial adaptation), all methods optimize a shared composite objective combining solve-time and PDI reductions (\cref{app:search_details,eq:app_time_pdi}).
We summarize training traces $\tau(I;\sigma)$ across $\mathcal{I}_{\mathrm{train}}$ into $\bar{\tau}(\sigma)$ (\cref{app:behavior_template}) to diagnose why an edit helped or stalled.
Consider a cut selector that leaves PDI nearly unchanged.
If the callback always defers to SCIP, its ranking remains untested and the LLM can revisit its activation threshold.
If it acts without reducing simplex iterations per node, the LLM can try another ranking.
If iterations fall while the dual bound slows, the LLM can test whether weighting cut efficacy higher restores bound progress.

\textbf{Stage 1. Probing solver sensitivity.}
In our $100$-trial search, Stage~1 includes six fixed probes, each targeting a single subsystem.
For example, one disables separation and another caps the number of cuts.
The LLM proposes two further configurations that combine changes suggested by the default trace summary $\bar{\tau}(\sigma_0)$ (\cref{app:prompt_stage1}).
TRACE evaluates all eight on $\mathcal I_{\mathrm{train}}$ and keeps each as a branch at $\sigma_0$, so a capped-cut branch remains open for cut-selector refinement even if disabling separation scores higher initially.

\textbf{Stage 2. Refining interacting modules.}
Each tree node stores $(\sigma,R(\sigma),\bar{\tau}(\sigma))$ and is selected for expansion via progressive-widening UCT \citep{couetoux2011continuous}.
Rather than exposing the entire solver catalog at once—which dilutes bottleneck signals with unrelated parameters—the LLM first contrasts $\bar{\tau}(\sigma_{\mathrm{par}})$ against $\bar{\tau}(\sigma_0)$ alongside shared trial memory $\mathcal E$ to select one to three interacting bottleneck modules.
TRACE then loads only those modules' sub-solver statistics, verified SCIP parameters and events, and standard \texttt{PySCIPOpt} callback interfaces and scoring primitives (\cref{app:prompt_proposer}), prioritizing parameters and phase rules before synthesizing callbacks once progress stalls on a persistent node-level bottleneck.
To verify whether a proposed edit acts through its intended mechanism, the LLM predicts the expected behavioral shift before execution, checks its prediction against the measured trace delta afterward, and records supported or contradicted lessons in $\mathcal E$ for reuse across branches (\cref{app:prompts}), while periodic crossover merges disjoint module edits from promising branches at zero LLM cost (\cref{app:search_details}).

On \texttt{binkar10\_1}, for example, node LPs accounted for $43.4\%$ of solve time and separators still generated large batches of cuts.
The LLM predicted that selecting sparser, less redundant cuts would reduce LP reoptimization work.
It kept the parent settings fixed and added a selector that favored these cuts in non-root batches of at least $128$ candidates.
The selector acted on hundreds of calls.
Simplex iterations per node fell from $36.57$ to $34.03$, and mean training PDI fell from $37.28$ to $35.58$ (\cref{app:case_intra}).

\textbf{Pruning and confirmation.}
Later edits can make an earlier change redundant.
To test its contribution to the current strategy $\hat{\sigma}$, we restore each modified module $m$ in turn to its default settings, yielding $\hat{\sigma}_{\setminus m}$.
These leave-one-out (LOO) tests flag modules whose individual removal costs at most $\varepsilon$ in score and define a candidate that removes them together.
\begin{equation}
  \begin{aligned}
    \mathcal M_{\mathrm{drop}} &= \{m\in\mathcal M_{\hat{\sigma}}\mid
      R(\hat{\sigma}_{\setminus m})\ge R(\hat{\sigma})-\varepsilon\},\\
    \tilde{\sigma} &= \hat{\sigma}\setminus
      \{\hat{\sigma}_m\}_{m\in\mathcal M_{\mathrm{drop}}}.
  \end{aligned}
  \label{eq:loo_ablation}
\end{equation}
We keep $\hat{\sigma}$ if all or no modules are flagged; otherwise we test $\tilde{\sigma}$, since two edits may compensate for each other.
During search, the pruned candidate can seed further refinements.
At termination, final LOO tests and paired evaluations against $\sigma_0$ on fresh solver seeds determine the strategy $\sigma_k^\star$ stored alongside $\mathcal E_k$ for problem class $\mathcal D_k$.
TRACE falls back to $\sigma_0$ before exporting $\sigma_k^\star$ if the confirmed gain lies within the estimated noise margin (\cref{app:search_details}).

\subsection{Joint Static--Dynamic Problem Profiling}
\label{sec:method_profile}

Which other problems might benefit from the strategy found in \cref{sec:method_intra}?
A tuned strategy can mask the very bottleneck that made it useful.
Probing both source and target classes under the same default solver $\sigma_0$ ($60$ or $120$\,s on three instances, $<0.08$ core-hours vs.\ $>13$ core-hours for cold search) lets default profiles index each customized strategy by the pre-tuning bottleneck it resolved.

\textbf{Complementary views.}
Presolving can remove auxiliary variables that make two formulations look different.
Conversely, two problems can have nearly identical matrices but different capacity limits.
SCIP may solve one at the root and branch extensively on the other (\cref{app:case_transfer}).
The $57$ features in $\phi_{\mathrm{dyn}}$ summarize default runs, including runtime shares and yields across ten modules, cut geometry, pseudocosts, and stalls in bound progress.
A short probe, however, may finish at the root before SCIP explores the tree.
In that case, variable types, matrix sparsity, row-degree ratios, and constraint structure still distinguish problems with similar root behavior.
Collecting $19$ static features in $\phi_{\mathrm{stat}}$, we form the joint profile of $\mathcal D$ (\cref{app:profile_tables}):
\begin{equation}
  \phi(\mathcal D) =
  [\,\phi_{\mathrm{stat}}(\mathcal D),\,\phi_{\mathrm{dyn}}(\mathcal D)\,]
  \in \mathbb R^{19+57}.
  \label{eq:profile_76d}
\end{equation}

\textbf{Comparing profiles.}
For each feature $j$, we summarize class $A$ by a median across instances, using a log transform for skewed features (\cref{app:iqr_aggregation}).
We scale the difference between class summaries $\tilde{x}_{A,j}$ and $\tilde{x}_{B,j}$ by the interquartile range $\mathrm{IQR}_j$ estimated on an offline reference corpus.
We bound each feature's contribution and weight both views equally ($\alpha=0.5$):
\begin{equation}
  \begin{gathered}
    u_j = |\tilde{x}_{A,j}-\tilde{x}_{B,j}|/\mathrm{IQR}_j,
    \qquad d_j = \frac{u_j}{1+u_j},\\
    D_{\mathrm{joint}}(A,B) =
    (1-\alpha)D_{\mathrm{stat}}+\alpha D_{\mathrm{dyn}}.
  \end{gathered}
  \label{eq:joint_dist}
\end{equation}
$D_{\mathrm{stat}}$ averages $d_j$ over the static features.
For $D_{\mathrm{dyn}}$, we average within each module and then across modules active on both problems (\cref{app:iqr_aggregation}), omitting branching if either probe ends at the root.

For analysis, we call a pair close in a view at distance $\le\tau_{\mathrm{dist}}=0.30$, defining three evaluation regimes that isolate cross-view agreement (R1) from single-view matches in solver behavior alone (R2) or matrix structure alone (R3; sampling protocol in \cref{app:regime_rules}).

\subsection{Reusing and Adapting Coupled Strategies}
\label{sec:method_transfer}

For each source class $\mathcal D_k$, we store its default profile $\phi(\mathcal D_k)$ alongside the strategy $\sigma_k^\star$ and search experience $\mathcal E_k$ obtained during customization.
The profile describes how the solver behaved before customization. The strategy records which changes helped.
For a new target $\mathcal D_{\mathrm{new}}$, we select the closest source in the library $\mathcal L$ by comparing default profiles.
\begin{equation}
  k^\star = \arg\min_{1\leq k\leq K}
  D_{\mathrm{joint}}(\mathcal D_{\mathrm{new}},\mathcal D_k).
  \label{eq:retrieval}
\end{equation}

\textbf{Zero-shot reuse.}
The cut selector in \cref{sec:method_intra} applies its ranking rule only to batches of at least $128$ cuts at non-root nodes.
If we copy only the selector, it may seldom see such batches under SCIP's default separation schedule.
Our primary zero-shot protocol deploys the full bundle $\sigma_{k^\star}^\star$ without target search or LLM calls, keeping callbacks with the settings shaping their inputs.
Outside coverage ($\min_k D_{\mathrm{dyn}}(\mathcal D_{\mathrm{new}},\mathcal D_k)>\tau_{\mathrm{dist}}$), optional guards omit $\pi_{k^\star}^\star$ while keeping $(\theta_{k^\star}^\star,\rho_{k^\star}^\star)$ (\texttt{Callback-Strip Gate}) or abstain to $\sigma_0$ (\texttt{Safe-Gate}).

\textbf{Warm-start adaptation.}
Transferring the separation schedule preserves when SCIP looks for cuts, but the target LP still determines which cuts appear, so a source batch threshold can leave a selector underused on the target.
Under $B_{\mathrm{low}}=16$, warm-start adaptation preloads $\mathcal E_{k^\star}$ into $\mathcal E$ and uses four initialization trials—up to three distinct strategies retrieved or recombined from compatible sources (stripping callbacks outside $\tau_{\mathrm{dist}}$) plus one LLM call on $\bar{\tau}(\sigma_0)$ filling the remaining slots—leaving $12$ Stage~2 trials, whereas cold-start $16$-trial search runs four fixed switches and two LLM proposals before $10$ Stage~2 trials (\cref{fig:method_overview}c, \cref{app:alg_pseudocode}).

In remaining trials, Stage~2 combines target traces with $\mathcal E_{k^\star}$, steering edits toward verified module couplings while skipping mechanisms falsified on the source.
The LLM can retune inherited rules or synthesize new callbacks.
For example, if target non-root batches mostly fall below $128$ cuts, the LLM can lower the threshold.
The next trace shows whether the selector acts more often and lowers simplex iterations per node without slowing the dual bound.

%% file: sections/04_experiments.tex
\section{Experiments}
\label{sec:experiments}

Our evaluation follows the three stages in \cref{fig:method_overview}: \emph{diagnosing} module bottlenecks to refine coupled components within a problem class (\cref{sec:exp_intra}), \emph{matching} problem classes under default SCIP (\cref{sec:exp_profile}), and \emph{reusing} or adapting retrieved strategies on unseen problems (\cref{sec:exp_transfer}).

\subsection{Experimental Setup}
\label{sec:exp_setup}

\begin{table}[!htb]
  \centering
  \caption{\textbf{Intra-problem design.} \textbf{(a)} Class-mean PDI and relative reduction in class-mean PDI ($\pm$ test SEM; $64$ unseen instances/class, $300$\,s), five-class macro-mean $\Delta$PDI, and $\#1$ share across the six $100$-trial methods (\texttt{FSB}, $136$D tuners, and per-instance pairwise tests in \cref{app:exp_intra_more,tab:app_pairwise_n320}).
  \textbf{(b)} $36$ \texttt{MIPLIB 2017} models ($4$ unseen solver seeds, $600$\,s; $300$\,s and runtime-stratified breakdown in \cref{app:exp_miplib36}): arithmetic-mean Time ($338.2 \to 295.4$\,s, $-12.7\%$) and per-model relative $\Delta$Time and $\Delta$PDI.}
  \label{tab:main_intra}
  {\scriptsize
  \textbf{(a) Standard Combinatorial Optimization Benchmarks ($320$ Unseen Test Instances @ $300\text{s}$)}\\[1.5pt]
  \setlength{\tabcolsep}{2.6pt}
  \renewcommand{\arraystretch}{1.12}
  \resizebox{\textwidth}{!}{%
  \begin{tabular}{lccccccc}
    \toprule
    \textbf{Method} & \textbf{Set Cover} & \textbf{MIS} & \textbf{MKP} & \textbf{Comb.\ Auction} & \textbf{Cap.\ Fac.\ Loc.} & \textbf{\tablepair{Mean\\$\Delta$PDI ($\uparrow$)}} & \textbf{\tablepair{\#1 Share\\($/320$)}} \\[5.5pt]
    \midrule
    \texttt{SCIP-default} (RPB) & \tablepair{$2802.7$\\($0.0\%$)} & \tablepair{$545.7$\\($0.0\%$)} & \tablepair{$155.9$\\($0.0\%$)} & \tablepair{$1306.6$\\($0.0\%$)} & \tablepair{$746.5$\\($0.0\%$)} & $0.0\%$ & --- \\[5.5pt]
    \texttt{SCIP-Presets} ($7$) & \tablepair{$2308.4$\\($+17.6 \pm 1.5\%$)} & \tablepair{$545.0$\\($+0.1 \pm 0.1\%$)} & \tablepair{$123.5$\\($+20.8 \pm 2.0\%$)} & \tablepair{$1304.8$\\($+0.1 \pm 0.0\%$)} & \tablepair{$743.6$\\($+0.4 \pm 0.2\%$)} & $+7.8\%$ & --- \\[5.5pt]
    \midrule
    \texttt{SMAC (7D)} & \tablepair{$2147.5$\\($+23.4 \pm 1.9\%$)} & \tablepair{$459.5$\\($+15.8 \pm 3.0\%$)} & \tablepair{$103.9$\\($+33.3 \pm 2.8\%$)} & \tablepair{$1293.8$\\($+1.0 \pm 1.0\%$)} & \tablepair{$605.4$\\($+18.9 \pm 3.2\%$)} & $+18.5\%$ & $30/320$ ($9.4\%$) \\[5.5pt]
    \texttt{GP-BO (7D)} & \tablepair{$2145.7$\\($+23.4 \pm 1.9\%$)} & \tablepair{$441.4$\\($+19.1 \pm 3.1\%$)} & \tablepair{$\mathbf{89.6}$\\($\mathbf{+42.5 \pm 2.3\%}$)} & \tablepair{$1290.3$\\($+1.2 \pm 0.9\%$)} & \tablepair{$612.6$\\($+17.9 \pm 2.8\%$)} & $+20.9\%$ & $51/320$ ($15.9\%$) \\[5.5pt]
    \midrule
    \texttt{LLM4Branch} & \tablepair{$2800.0$\\($+0.1 \pm 0.1\%$)} & \tablepair{$454.2$\\($+16.8 \pm 3.1\%$)} & \tablepair{$144.2$\\($+7.5 \pm 2.2\%$)} & \tablepair{$1283.7$\\($+1.7 \pm 1.0\%$)} & \tablepair{$742.0$\\($+0.6 \pm 0.2\%$)} & $+5.4\%$ & $6/320$ ($1.9\%$) \\[5.5pt]
    \texttt{MILP-Evo} & \tablepair{$2799.1$\\($+0.1 \pm 0.1\%$)} & \tablepair{$232.7$\\($+57.4 \pm 1.9\%$)} & \tablepair{$164.4$\\($-5.4 \pm 2.5\%$)} & \tablepair{$1250.8$\\($+4.3 \pm 1.0\%$)} & \tablepair{$523.4$\\($+29.9 \pm 1.9\%$)} & $+17.2\%$ & $30/320$ ($9.4\%$) \\[5.5pt]
    \texttt{CoMILP} & \tablepair{$2480.3$\\($+11.5 \pm 1.4\%$)} & \tablepair{$337.2$\\($+38.2 \pm 2.1\%$)} & \tablepair{$155.9$\\($-0.0 \pm 2.1\%$)} & \tablepair{$1319.1$\\($-1.0 \pm 1.0\%$)} & \tablepair{$629.7$\\($+15.7 \pm 1.8\%$)} & $+12.9\%$ & $3/320$ ($0.9\%$) \\[5.5pt]
    \midrule
    \textbf{TRACE (Ours)} & \tablepair{$\mathbf{2055.0}$\\($\mathbf{+26.7 \pm 1.6\%}$)} & \tablepair{$\mathbf{112.7}$\\($\mathbf{+79.3 \pm 0.8\%}$)} & \tablepair{$91.3$\\($+41.5 \pm 2.0\%$)} & \tablepair{$\mathbf{1232.0}$\\($\mathbf{+5.7 \pm 0.9\%}$)} & \tablepair{$\mathbf{415.4}$\\($\mathbf{+44.4 \pm 1.6\%}$)} & $\mathbf{+39.5\%}$ & $\mathbf{200/320}$ ($\mathbf{62.5\%}$) \\[5.5pt]
    \bottomrule
  \end{tabular}%
  }

  \vspace{4.5pt}
  \textbf{(b) Industrial Benchmark \texttt{MIPLIB 2017} ($36$ Industrial Instances $\times$ $4$ Unseen Solver Seeds $= 144$ Test Solves @ $600\text{s}$)}\\[1.5pt]
  \setlength{\tabcolsep}{0pt}
  \renewcommand{\arraystretch}{1.12}
  \begin{tabular*}{\textwidth}{@{\extracolsep{\fill}}lccccc@{}}
    \toprule
    \textbf{Method ($100$ Trials)} & \textbf{Time ($\text{s}\downarrow$)} & \textbf{$\Delta$Time ($\uparrow$)} & \textbf{$\mathrm{SGM}_1$ $\Delta$Time ($\uparrow$)} & \textbf{Solved ($/144\uparrow$)} & \textbf{$\Delta$PDI ($\uparrow$)} \\
    \midrule
    \texttt{SCIP-default} & $338.2\text{s}$ & $0.0\%$ & $0.0\%$ & $79/144$ & $0.0\%$ \\
    \texttt{GP-BO (7D)} & $319.1\text{s}$ & $+13.6\%$ & $+17.3\%$ & $79/144$ & $+22.0\%$ \\
    \texttt{SMAC (7D)} & $315.1\text{s}$ & $+12.2\%$ & $+15.3\%$ & $82/144$ & $+22.5\%$ \\
    \texttt{LLM4Branch} & $336.1\text{s}$ & $+2.2\%$ & $+2.7\%$ & $79/144$ & $+0.5\%$ \\
    \texttt{MILP-Evo} & $327.6\text{s}$ & $+7.4\%$ & $+10.9\%$ & $79/144$ & $+3.3\%$ \\
    \texttt{CoMILP} & $323.8\text{s}$ & $+11.8\%$ & $+14.4\%$ & $79/144$ & $+20.8\%$ \\
    \midrule
    \textbf{TRACE (Ours)} & $\mathbf{295.4\textbf{s}}$ & $\mathbf{+24.5\%}$ & $\mathbf{+30.4\%}$ & $\mathbf{84/144}$ & $\mathbf{+29.4\%}$ \\
    \bottomrule
  \end{tabular*}
  }
\end{table}

\textbf{Benchmarks.}
For intra-problem design, we evaluate five standard benchmarks \citep{gasse2019exact,prouvost2020ecole}: set cover \citep{balas1980set}, maximum independent set (MIS) \citep{bergman2016decision}, multidimensional knapsack (MKP) \citep{kellerer2004knapsack}, combinatorial auctions \citep{leyton2000towards}, and capacitated facility location \citep{cornuejols1991comparison}.
In each class, we search on three training instances at $1.0\times$ scale ($150$\,s) and test without retuning on $64$ unseen instances ($300$\,s), plus $16$ unseen instances per scale from $0.6\times$ to $2.0\times$ ($180$--$600$\,s).
Unlike these parametric families, each of the $36$ \texttt{MIPLIB 2017} benchmarks \citep{gleixner2021miplib} is a single industrial \texttt{.mps} instance; we search on training solver seeds and test each frozen strategy on four unseen solver seeds ($300$ and $600$\,s; \cref{app:exp_setup}).
For cross-problem profiling, we use $843$ \texttt{MILP-Evolve} classes \citep{li2025towards}.
For cross-problem reuse, we add GISP \citep{colombi2017generalized}, FCMCNF \citep{hewitt2010combining}, and MaxSAT \citep{ansotegui2013sat} to form an eight-source library $\mathcal L$, testing on $36$ targets ($16$ instances each at $300$\,s) stratified evenly across R1--R3 ($12$ per regime) to separate view agreement from single-view divergence (\cref{tab:app_regimes}).

\textbf{Baselines.}
References include default SCIP and the best of seven SCIP presets (full strong branching, FSB, in \cref{app:exp_intra_more}).
Black-box tuners SMAC \citep{hutter2011sequential,lindauer2022smac3} and GP-BO \citep{snoek2012practical} search $7$ global controls ($136$ module parameters in \cref{app:exp_intra_more}).
LLM baselines cover single-module branching in LLM4Branch \citep{hou2025llm4branch}, branching and cut-selection evolution in MILP-Evo \citep{nie2026milpevo}, and run-summary tree search in CoMILP \citep{comilp2026}.

\textbf{Evaluation protocol.}
All runs use single-threaded SCIP 10.0.2 with PySCIPOpt 6.3.0 \citep{maher2016pyscipopt,hojny2025scip}.
Every LLM method uses \texttt{gpt-6.2-sol} under the same trial budget: $B=100$ for intra-problem design and $B_{\mathrm{low}}=16$ for target adaptation.
Corpus profiling over $843$ classes uses $60$\,s probes (\cref{sec:exp_profile}); transfer probes three training instances up to $120$\,s ($\alpha=0.5$, $\tau_{\mathrm{dist}}=0.30$; \cref{tab:app_hyperparams}).
Relative reductions against $\sigma_0$ are computed within each benchmark class, fixed \texttt{MIPLIB} model, or transfer target and averaged with equal weight alongside $\mathrm{SGM}_1$ time (\cref{eq:app_sgm}); TRACE confirms candidates on disjoint solver seeds before export (\cref{app:search_details}, with baseline export rules and common-rule checks in \cref{app:exp_intra_more}).

\subsection{Intra-Problem Component Design}
\label{sec:exp_intra}

\begin{figure}[!t]
  \centering
  \includegraphics[width=0.67\linewidth]{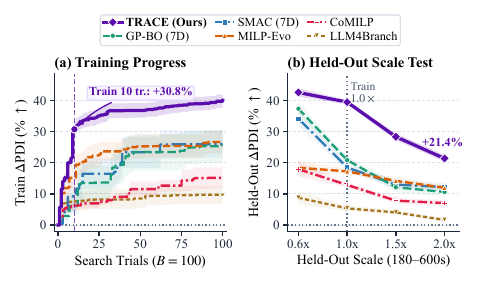}
  \caption{Mean relative PDI reduction across five benchmarks ($\pm 1$ SEM): \textbf{(a)} best-so-far \emph{training} progress ($3$ training instances, $150$\,s; $3$-seed mean for TRACE), and \textbf{(b)} \emph{held-out} scale test ($180$--$600$\,s) of the $1.0\times$ strategy.}
  \label{fig:main_intra}
\end{figure}

\textbf{Benchmark performance.}
Coordinating upstream settings with in-node callbacks resolves bottlenecks across problem classes that neither layer handles alone (\cref{tab:main_intra}a).
Under $100$ trials, $7$D parameter tuners improve separation-driven Set Cover and MKP (\texttt{GP-BO} leads MKP at $42.5\%$ vs.\ $41.5\%$ for TRACE), whereas callback-only baselines accelerate branching-heavy MIS ($57.4\%$) while leaving Set Cover unchanged ($0.1\%$), and expanding tuners directly to $136$ parameters drops gains to $8.3\%$ and $6.6\%$ (\cref{app:exp_intra_more}).
Because the best single-layer baseline shifts across classes, even picking the strongest external method separately per class in hindsight averages $31.5\%$ PDI reduction, compared with $39.5\%$ for TRACE from one unified search ($200/320$ instance wins; \cref{tab:app_pairwise_n320}).
TRACE passes every $100$-trial baseline's training score within $10$ trials (\cref{fig:main_intra}a), retains $37.9\%$ under a per-class solver-CPU cap charging pruning and confirmation (\cref{tab:app_eqbudget_holdout}), and preserves $21.4\%$ at $2.0\times$ scale without retuning (\cref{fig:main_intra}b, \cref{tab:app_multiscale}).

\textbf{Coupled strategy space.}
Cross-module coordination drives most of the gain, while callbacks add targeted improvements when node-level ranking limits progress (\cref{tab:main_ablation}, Group~B).
Restricting Stage~2 to single-module edits (\texttt{B1}, $13.0\%$) loses two-thirds of the $1.0\times$ gain because schedules and rules cannot adapt together, and tuning the discrete $136$-parameter grid (\texttt{B2}, $21.2\%$) drops to $4.3\%$ at $2.0\times$.
Open parameters and phase rules (\texttt{B3}, $30.9\%$ and $14.5\%$) already perform well on Set Cover, whereas allowing callback synthesis lifts the five-class average in all three searches ($36.7 \pm 5.0\% \to 40.6 \pm 1.5\%$ at $1.0\times$; $21.3 \pm 5.9\% \to 25.1 \pm 3.4\%$ at $2.0\times$), improving MIS in every run ($77.9\% \to 83.1\%$), avoiding \texttt{B3}'s Seed-1 fallback on Cap.\ Fac.\ Loc., and leading by $1.1$ and $2.1$\,pp on the other two seeds (\cref{tab:app_3seed_repeats}).

\begin{table}[!t]
  \centering
  \caption{Mean test PDI reduction across five benchmarks (\textbf{Conf.} counts confirmed classes vs.\ $\sigma_0$; Stage-1, unconfirmed, and $3$-seed details in \cref{app:exp_intra_more,tab:app_3seed_repeats}).}
  \label{tab:main_ablation}
  \scriptsize
  \setlength{\tabcolsep}{2.4pt}
  \renewcommand{\arraystretch}{1.08}
  \resizebox{0.74\linewidth}{!}{%
  \begin{tabular}{@{}lcccc@{}}
    \toprule
    \textbf{Search Variant} & \textbf{$1.0\times$} & \textbf{$2.0\times$} & \textbf{$\Delta$ vs.\ Full} & \textbf{Conf.\ ($/5$)} \\
    \midrule
    \textbf{TRACE (Full, $B{=}100$)} & $\mathbf{+39.5\%}$ & $\mathbf{+21.4\%}$ & --- & $\mathbf{5/5}$ \\
    Stage-1 Fixed Probes Only ($6$ trials) & $+9.9\%$ & $+4.8\%$ & $-29.6 / -16.6\text{ pp}$ & $3/5$ \\
    \midrule
    \multicolumn{5}{@{}l}{\textit{Group A: Search mechanisms ($B{=}100$, three-layer space)}} \\
    \texttt{A1}: w/o $10$-Module Diagnostics & $+29.2\%$ & $+9.6\%$  & $-10.3 / -11.8\text{ pp}$ & $3/5$ \\
    \texttt{A2}: w/o Stage-1 Macro Probing & $+4.1\%$  & $-1.2\%$  & $-35.5 / -22.6\text{ pp}$ & $3/5$ \\
    \texttt{A3}: Greedy Single-Chain & $+17.6\%$ & $+5.8\%$  & $-22.0 / -15.6\text{ pp}$ & $4/5$ \\
    \texttt{A4}: w/o Reflection \& Memory $\mathcal{E}$ & $+21.9\%$ & $+7.9\%$  & $-17.6 / -13.5\text{ pp}$ & $4/5$ \\
    \texttt{A5}: w/o LOO Module Pruning & $+10.7\%$ & $+4.0\%$  & $-28.9 / -17.4\text{ pp}$ & $3/5$ \\
    \midrule
    \multicolumn{5}{@{}l}{\textit{Group B: Strategy space ($B{=}100$, full mechanisms)}} \\
    \texttt{B1}: Single-Module Edits Only & $+13.0\%$ & $+7.4\%$  & $-26.6 / -14.0\text{ pp}$ & $3/5$ \\
    \texttt{B2}: $136$D Parameter Grid Only & $+21.2\%$ & $+4.3\%$  & $-18.3 / -17.1\text{ pp}$ & $5/5$ \\
    \texttt{B3}: Open $\theta$ $+$ Phase Rules $\rho$ (No $\pi$) & $+30.9\%$ & $+14.5\%$ & $-8.6 / -6.9\text{ pp}$ & $4/5$ \\
    \bottomrule
  \end{tabular}%
  }
\end{table}

\textbf{Search mechanisms.}
Stage-1 macro probing and ten-module traces serve distinct roles: macro probes expose upstream regimes, and module traces sustain generalization across scales (\cref{tab:main_ablation}, Group~A).
The six fixed probes reduce held-out PDI by $9.9\%$ alone and $22.3\%$ once paired with the two trace-guided Stage-1 proposals (\cref{tab:app_stage1_only}); without Stage~1 (\texttt{A2}), search proposes zero macro switches in $500$ trials and achieves $4.1\%$ (\cref{app:exp_intra_more}).
With Stage~1 retained, withholding ten-module diagnostics (\texttt{A1}) reaches $29.2\%$ at training scale yet drops from $21.4\%$ to $9.6\%$ at $2.0\times$—below $7$D tuners (\cref{tab:app_multiscale})—while removing tree search, shared memory, or LOO pruning (\texttt{A3}--\texttt{A5}) lowers gains at both scales beyond TRACE's $3$-seed SD ($1.5$ and $3.4$\,pp).

\textbf{Repeated solves on industrial models.}
Coupled diagnosis also accelerates repeated solving on fixed industrial formulations (\cref{tab:main_intra}b).
Across $36$ \texttt{MIPLIB 2017} models evaluated on four unseen solver seeds, TRACE solves $84/144$ runs within $600$\,s (vs.\ $79$ for $\sigma_0$, solving all four seeds of \texttt{neos-4738912-atrato} in $153.1$\,s against $600$\,s baseline timeouts) and cuts mean solve time from $338.2$ to $295.4$\,s ($-12.7\%$; $24.5\%$ per-model).
PDI improves on $31$ models, stays unchanged on $4$ after fallback, and worsens on $1$ (\texttt{leo1}, $-10.7\%$), outperforming all three LLM baselines in model-level PDI tests ($p_{\mathrm{Holm}}<0.03$; full comparisons in \cref{app:exp_miplib36}).

\subsection{Matching Problems Under Default SCIP}
\label{sec:exp_profile}

A $100$-trial search takes over ten solver core-hours per class, motivating matching from short traces under fixed $\sigma_0$.

\begin{figure}[!t]
  \centering
  \includegraphics[width=0.67\linewidth]{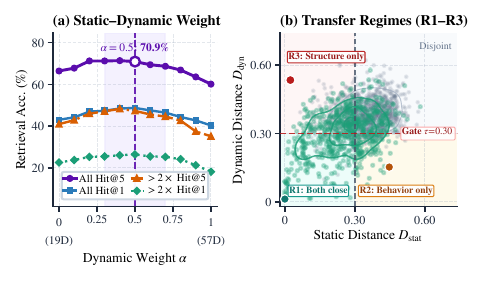}
  \caption{\textbf{(a)} Same-type retrieval vs.\ weight $\alpha$. \textbf{(b)} Static vs.\ behavioral distances and R1--R3 regimes ($\tau_{\mathrm{dist}}{=}0.30$; \cref{tab:app_regimes}).}
  \label{fig:main_profile}
  
\end{figure}

\textbf{Behavioral divergence.}
Short default probes capture reproducible solver dynamics that correlate weakly with static formulation distances (Spearman $\rho=0.19$ across $843$ classes), while between-class module distances average $1.5$--$4.0$ times cross-seed variation (\cref{app:exp_profile_more,tab:app_module_snr,fig:app_ortho_snr}).
Dynamic module distances cluster into three correlated groups (cutting planes, LP with branching, and heuristics with propagation) while presolve stays weakly coupled with in-tree search, mirroring why coupled modules need joint edits (\cref{fig:app_ortho_snr}a).
In \cref{fig:main_profile}b (\cref{app:case_transfer}), presolving strips decoupled continuous blocks from microchip scheduling to expose packing bottlenecks shared with combinatorial auctions (R2), whereas two assignment models share near-identical matrices yet diverge in deep branching (R3).

\begin{table}[!t]
  \centering
  \caption{Leave-one-out same-type retrieval (\texttt{Hit@1} and \texttt{Hit@5}) on $667$ non-singleton queries from $843$ \texttt{MILP-Evolve} classes, overall and under $>2\times$ variable shifts (\cref{app:exp_profile_more}).}
  \label{tab:main_profile}
  \footnotesize
  \setlength{\tabcolsep}{0pt}
  \renewcommand{\arraystretch}{1.12}
  \begin{tabular*}{\columnwidth}{@{\extracolsep{\fill}}lcccc@{}}
    \toprule
    & \multicolumn{2}{c}{\textbf{All Queries}} & \multicolumn{2}{c}{\textbf{$>2\times$ Scale Shift}} \\
    \cmidrule(lr){2-3} \cmidrule(l){4-5}
    \textbf{Profile} & \textbf{Hit@1} & \textbf{Hit@5} & \textbf{Hit@1} & \textbf{Hit@5} \\
    \midrule
    Random & $1.1\%$ & $5.1\%$ & $1.0\%$ & $4.9\%$ \\
    Dynamic ($57$D) & $40.3\%$ & $60.1\%$ & $18.1\%$ & $35.1\%$ \\
    Static ($19$D) & $43.0\%$ & $66.4\%$ & $22.6\%$ & $40.9\%$ \\
    \midrule
    \textbf{Joint ($76$D)} & $\mathbf{48.7\%}$ & $\mathbf{70.9\%}$ & $\mathbf{26.4\%}$ & $\mathbf{47.3\%}$ \\
    \bottomrule
  \end{tabular*}
\end{table}

\textbf{Problem retrieval.}
Combining static structure with active-module runtime traces improves problem matching because each view resolves the other's blind spot (\cref{tab:main_profile}).
Joint profiling lifts top-$1$ same-type retrieval to $48.7\%$ over static ($43.0\%$) and runtime ($40.3\%$) views, preserving its lead under $>2\times$ variable shifts ($26.4\%$ \texttt{Hit@1}) and across $\alpha \in [0.35, 0.65]$ (\cref{fig:main_profile}a; \cref{app:exp_profile_more}): static ratios anchor root-solved probes without tree features, while module effort and yield shares match presolve-reshaped models.

\subsection{Cross-Problem Reuse and Adaptation}
\label{sec:exp_transfer}

Sharing a modeling type does not guarantee compatible solver bottlenecks, so we evaluate retrieval by solve time and PDI on unseen target instances.

\begin{table}[!t]
  \centering
  \caption{Transfer from eight sources to $36$ stratified targets ($576$ test instances at $300$\,s); $\Delta$T and $\Delta$PDI report mean per-target relative reductions over $\sigma_0$ across R1--R3 ($12$ targets each; bold marks column best). \textbf{(a)} Zero-shot reuse; the last three rows fix TRACE's retrieved source. \textbf{(b)} Held-out performance after $16$-trial target adaptation.}
  \label{tab:main_transfer}
  {\scriptsize
  \setlength{\tabcolsep}{2.2pt}
  \renewcommand{\arraystretch}{1.12}
  \resizebox{0.74\linewidth}{!}{%
  \begin{tabular}{@{}lcccccc@{}}
    \multicolumn{7}{@{}c@{}}{\textbf{(a) Zero-shot reuse without LLM calls}} \\[1pt]
    \toprule
    \textbf{Profile or layers} & \textbf{R1} & \textbf{R2} & \textbf{R3} & \textbf{$\Delta$T} & \textbf{$\mathrm{SGM}_1$} & \textbf{$\Delta$PDI} \\
    \midrule
    Random Source & $-30.9\%$ & $-20.3\%$ & $+1.4\%$ & $-16.6\%$ & $121.5\text{s}$ & $-36.0\%$ \\
    Static ($19$D) & $+16.3\%$ & $-11.1\%$ & $+12.3\%$ & $+5.8\%$ & $78.4\text{s}$ & $+5.3\%$ \\
    Dynamic ($57$D) & $-39.6\%$ & $\mathbf{+25.0\%}$ & $+12.5\%$ & $-0.7\%$ & $80.9\text{s}$ & $+4.4\%$ \\
    \textbf{TRACE-ZeroShot ($76$D)} & $+16.3\%$ & $+20.9\%$ & $\mathbf{+15.4\%}$ & $\mathbf{+17.5\%}$ & $\mathbf{72.1\textbf{s}}$ & $\mathbf{+17.2\%}$ \\
    \texttt{TRACE-ZeroShot + Safe-Gate} & $\mathbf{+16.5\%}$ & $+15.4\%$ & $+2.6\%$ & $+11.5\%$ & $83.3\text{s}$ & $+14.2\%$ \\
    \midrule
    $\hookrightarrow$ Params $\theta^\star$ only & $+11.1\%$ & $+17.9\%$ & $+8.9\%$ & $+12.6\%$ & $75.6\text{s}$ & $+13.5\%$ \\
    $\hookrightarrow$ Params $+$ rules $(\theta^\star,\rho^\star)$ & $+11.8\%$ & $+22.5\%$ & $+9.8\%$ & $+14.7\%$ & $73.9\text{s}$ & $+15.1\%$ \\
    $\hookrightarrow$ Bare code $\pi^\star$ only & $-4.3\%$ & $+8.8\%$ & $-2.6\%$ & $+0.7\%$ & $99.4\text{s}$ & $-1.8\%$ \\
    \bottomrule
    \addlinespace[4.5pt]
    \multicolumn{7}{@{}c@{}}{\textbf{(b) Adaptation over $16$ trials}} \\[1pt]
    \toprule
    \textbf{Method} & \textbf{R1} & \textbf{R2} & \textbf{R3} & \textbf{$\Delta$T} & \textbf{$\mathrm{SGM}_1$} & \textbf{$\Delta$PDI} \\
    \midrule
    \textbf{TRACE-Warm16} & $\mathbf{+24.1\%}$ & $\mathbf{+40.0\%}$ & $\mathbf{+52.5\%}$ & $\mathbf{+38.8\%}$ & $\mathbf{49.9\textbf{s}}$ & $\mathbf{+41.1\%}$ \\
    \texttt{TRACE-Cold16} & $+22.6\%$ & $+32.8\%$ & $+49.4\%$ & $+34.9\%$ & $55.2\text{s}$ & $+29.4\%$ \\
    \texttt{SMAC (7D)} & $+13.1\%$ & $+26.1\%$ & $+37.8\%$ & $+25.6\%$ & $63.3\text{s}$ & $+34.1\%$ \\
    \texttt{CoMILP} & $+18.9\%$ & $+25.0\%$ & $+31.1\%$ & $+25.0\%$ & $71.6\text{s}$ & $+26.8\%$ \\
    \texttt{MILP-Evo} & $+10.6\%$ & $+11.8\%$ & $+30.4\%$ & $+17.6\%$ & $76.0\text{s}$ & $+24.9\%$ \\
    \texttt{GP-BO (7D)} & $+3.7\%$ & $+13.0\%$ & $+28.0\%$ & $+14.9\%$ & $76.0\text{s}$ & $+16.4\%$ \\
    \texttt{LLM4Branch} & $+6.5\%$ & $+10.1\%$ & $+23.5\%$ & $+13.4\%$ & $81.9\text{s}$ & $+17.0\%$ \\
    \bottomrule
  \end{tabular}%
  }
  }
\end{table}

\textbf{When joint retrieval helps.}
Joint profiling stabilizes zero-shot reuse by avoiding severe single-view mismatches within library coverage (\cref{tab:main_transfer}a).
Across $36$ stratified targets, direct reuse cuts solve time by $17.5\%$ ($95\%$ CI $[5.4,28.8]\%$) and PDI by $17.2\%$ without LLM calls, with one slowdown beyond $20\%$ versus four static and three dynamic (and $36/36$ identical choices under out-of-fold scaling; \cref{app:iqr_aggregation}).
On the $20$ targets where single views pick different sources, joint retrieval saves $14.4\%$ time while static and dynamic matching average $-6.6\%$ and $-18.4\%$.
It also saves $23.3\%$ time on $12$ targets with no same-family source in $\mathcal L$; on the other $24$, masking same-family sources shifts time savings from $+14.6\%$ to $-5.0\%$, versus $-25.4\%$ static and $-38.6\%$ dynamic under the same mask (\cref{app:exp_transfer_more}).

\textbf{What transfers and managing risk.}
Companion settings carry most of the transferred speedup and create the states where callbacks act (\cref{tab:main_transfer}a).
Fixing the source, $(\theta^\star,\rho^\star)$ alone saves $14.7\%$ time on the stratified targets ($8.5\%$ on $24$ random targets), versus $0.7\%$ ($-0.4\%$) for bare callbacks and $17.5\%$ ($7.9\%$) for the full bundle, while lifting active callback decisions from $51.7$ to $100.5$ per solve (\cref{app:case_transfer}).
Removing callbacks outside $\tau_{\mathrm{dist}}=0.30$ raises random-sample savings from $7.9\%$ to $10.1\%$ and lowers stratified savings from $17.5\%$ to $15.0\%$, whereas falling back to $\sigma_0$ avoids all observed $>20\%$ slowdowns across both samples ($7.3\%$ and $11.5\%$ retained; \cref{tab:app_unstrat_zs24}).

\begin{figure}[!t]
  \centering
  \includegraphics[width=0.67\linewidth]{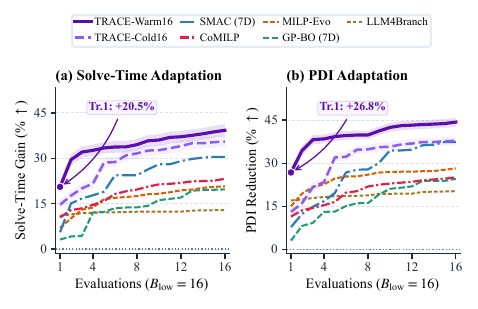}
  \caption{$16$-trial adaptation on $36$ targets: best-so-far \emph{training} gain in \textbf{(a)} time and \textbf{(b)} PDI (held-out in \cref{tab:main_transfer}b).}
  \label{fig:main_transfer}
  
\end{figure}

\textbf{Low-budget adaptation.}
Warm starts accelerate early search and improve held-out PDI (\cref{tab:main_transfer}b).
By trial four, the best strategy found reduces training solve time by $32.6\%$ on average, compared with $21.6\%$ for cold starts (\cref{fig:main_transfer}a).
After $16$ trials, \texttt{TRACE-Warm16} improves both held-out solve time and PDI over direct reuse on $29/36$ targets, including all $12$ in R3 (\cref{tab:app_zs36_full,tab:app_ws36_full}).
Its $38.8\%$ time reduction exceeds that of all five external baselines ($p_{\mathrm{Holm}}<0.004$).
The advantage over \texttt{TRACE-Cold16} is clearer for PDI ($41.1\%$ vs.\ $29.4\%$, $25/36$ wins, median paired gain $1.49$\,pp, $p_{\mathrm{Holm}}=0.034$) than for solve time ($38.8\%$ vs.\ $34.9\%$, $p=0.070$; \cref{tab:app_warm16_stats}).

\textbf{When adaptation pays off.}
Given the source library, direct reuse breaks even against default SCIP after an estimated $12$ solves.
Warm-start adaptation takes $163$ solves, or $95$ excluding pruning and confirmation.
Compared with direct reuse, adaptation saves an extra $31.36$\,s per solve on average and recovers its added cost after $277$ solves (\cref{tab:app_kstar_36}).

%% file: sections/05_conclusion.tex
\section{Conclusion}
\label{sec:conclusion}

A strategy designed with an LLM for one MILP class can accelerate solves in another without further LLM calls.
TRACE uses execution traces to identify which solver components to revise together.
Our ablations suggest that dependencies among these components also matter for reuse.
After matching classes by formulation structure and solver behavior, TRACE transfers decision rules along with the settings that shape their inputs.
Across $36$ stratified target classes, direct reuse reduced both PDI and solve time on average relative to default SCIP.

\textbf{Limitations and future work.}
TRACE relies on SCIP-specific interfaces, and direct reuse can slow down targets poorly covered by its eight source classes.
An open question for agentic MILP solvers is how to use execution traces to guide search over a broader design space.
An agent could construct a feasible starting solution to improve the primal bound, derive valid inequalities to tighten the dual bound, or test an equivalent formulation.
An LLM post-trained on the costs and outcomes of past edits could use early traces and the expected number of solves to decide which changes warrant testing.

\FloatBarrier

\section*{AI Use Statement}

Large language models (LLMs) are invoked via API calls as part of the evaluated methods in our experiments (\cref{sec:exp_setup}), where TRACE and the LLM-based baselines query an LLM to propose and refine solver configurations and Python callback code within the SCIP evaluation loop.
Aside from this experimental evaluation, generative AI tools were used only for routine editorial polishing.

\section*{Impact Statement}

This paper presents work whose goal is to advance machine learning for combinatorial optimization by automating the customization and cross-problem reuse of MILP solver components.
Lowering the expertise barrier for solver tuning can make open-source solvers more practical for teams without dedicated solver engineers across scheduling, energy, and logistics, while strategy reuse reduces the compute cost of repeatedly searching from scratch.
Because automated customization executes synthesized Python callbacks and can suffer runtime regressions on out-of-distribution instances, practical deployments should run solver evaluations in isolated sandboxes, restrict code synthesis to exactness-preserving non-pruning interfaces with independent primal and dual-bound verification (\cref{app:strategy_spec}), and apply distance-gated fallback to default solver settings (\cref{sec:method_transfer}).

%% file: sections/appendix.tex
\crefalias{section}{appendix}
\crefalias{subsection}{appendix}
\counterwithin{figure}{section}
\counterwithin{table}{section}
\counterwithin{equation}{section}

\makeatletter
\pdfbookmark[1]{Appendix Contents}{appendix.contents}
\begin{center}
  {\Large\bfseries Appendix Contents}
\end{center}
\vspace{0.8em}
{\small
  \setcounter{tocdepth}{2}%
  \setlength{\parskip}{4pt}%
  \@starttoc{toc}%
}
\makeatother
\newpage

\input{sections/appendix/a_solver_metrics}
\input{sections/appendix/b_extended_related}
\input{sections/appendix/c_search}
\input{sections/appendix/d_profile}
\input{sections/appendix/e_experiments}
\input{sections/appendix/f_cases}
\input{sections/appendix/g_prompts}

%% file: sections/appendix/a_solver_metrics.tex
\section{SCIP Background and Evaluation Metrics}
\label{app:solver}

This appendix details the internal workflow of modern branch-and-bound MILP solvers across the ten modules $\mathcal{M}$ ($|\mathcal{M}| = 10$ in SCIP \citep{achterberg2009scip,bestuzheva2021scip}) referenced in \cref{sec:preliminaries}, together with the definitions of solve time $T(I;\sigma)$ and the primal--dual integral $\mathrm{PDI}(I;\sigma)$.

\subsection{Ten Branch-and-Bound Modules}
\label{app:solver_modules}

To solve the minimization problem $\min_{x} \{c^\top x : Ax \le b,\, x_j \in \mathbb{Z}\ \forall j \in \mathcal{J}\}$ in \cref{eq:milp}, modern general-purpose solvers combine branch-and-bound tree search \citep{land1960automatic} with cutting-plane generation and constraint-programming inference.
Throughout execution, the solver maintains two global quantities over elapsed time $t \in [0, T_{\max}]$: a \emph{primal upper bound} $p(t)$ given by the objective value of the best integer-feasible solution (\emph{incumbent}) found so far, and a \emph{dual lower bound} $d(t)$ given by the minimum relaxation bound across all remaining open subproblems.
Optimality is certified once the open-node pool becomes empty or $p(t)$ and $d(t)$ close within numerical tolerance.

\begin{figure}[!htbp]
  \centering
  \includegraphics[width=0.94\textwidth]{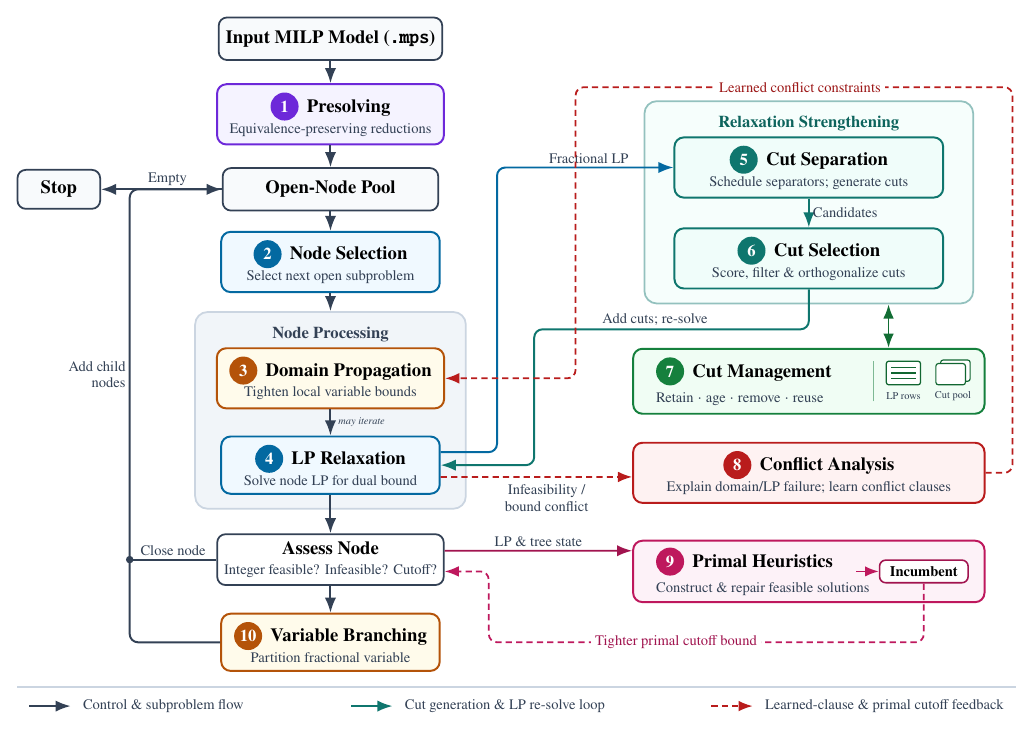}
  \caption{\textbf{MILP branch-and-bound solving workflow and cross-module feedback loops across the customizable module set $\mathcal{M}$ (Modules 1--10).} Solid dark arrows trace subproblem and state flow; solid teal arrows trace the cut-generation and LP re-optimization cycle; dashed arrows depict learned conflict clauses feeding back into domain propagation and tighter primal cutoff bounds pruning open subproblems during node assessment.}
  \label{fig:app_solver_workflow}
\end{figure}

As illustrated by the global control flow in \cref{fig:app_solver_workflow} and the worked micro-examples in \cref{fig:app_module_decisions}, the solving lifecycle is governed by ten interacting modules:
\begin{enumerate}[leftmargin=*,nosep,topsep=3pt,itemsep=2.5pt]
  \item \textbf{Presolving (Module 1)} applies equivalence-preserving algebraic reductions before tree search \citep{achterberg2020presolve}, such as fixing variables, removing redundant rows, tightening coefficients, and probing logical implications, to shrink the formulation passed to the root node.
  \item \textbf{Node Selection (Module 2)} chooses the next subproblem from the open-node pool, balancing deep dives toward integer-feasible solutions against best-bound expansion (selecting the open node with lowest dual lower bound $\mathrm{LB}$) that raises the global dual bound.

\begin{figure}[t]
  \centering
  \includegraphics[width=0.80\textwidth]{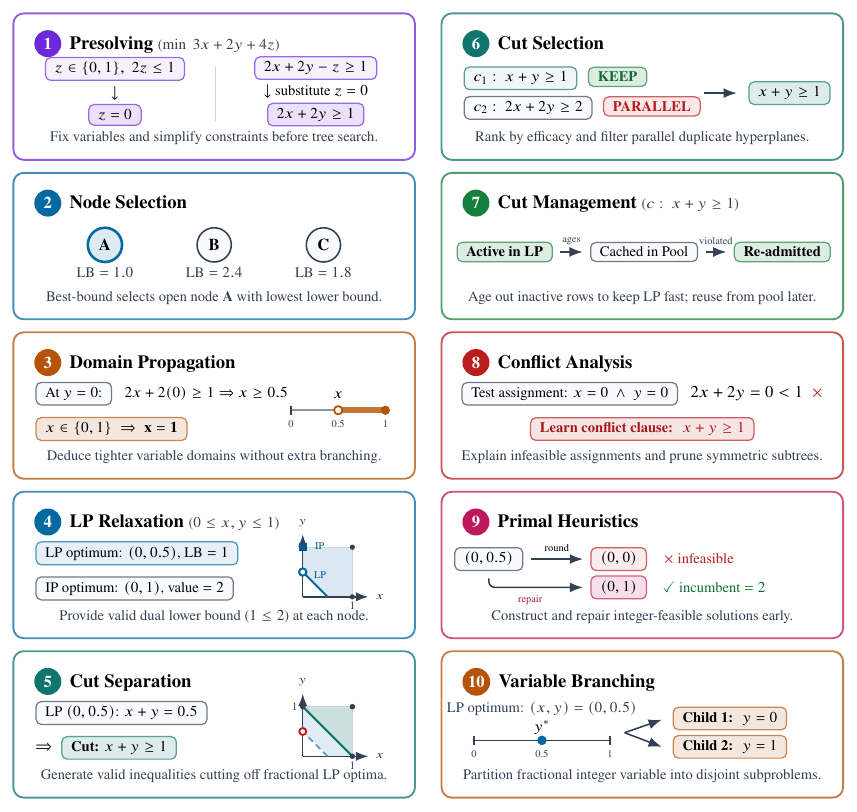}
  \caption{\textbf{Illustrative local decisions of the ten solver modules $\mathcal{M}$ on a unified $0$--$1$ minimization example.} Given $\min_{x,y,z \in \{0,1\}} 3x + 2y + 4z$ s.t.\ $2x + 2y - z \ge 1$ and $2z \le 1$, Panel \textbf{1} fixes $z = 0$ to obtain the reduced two-variable subproblem $\min_{x,y \in \{0,1\}} 3x + 2y$ s.t.\ $2x + 2y \ge 1$ (unique LP optimum $(0, 0.5)$ with $\mathrm{LB} = 1$; unique integer optimum $(0, 1)$ with value $2$), on which Panels \textbf{2--10} illustrate each module's local mathematical decision.}
  \label{fig:app_module_decisions}
\end{figure}

  \item \textbf{Domain Propagation (Module 3)} performs fast constraint-based bound deduction on local variable domains before and during node processing \citep{achterberg2007constraint}, tightening integer bounds or detecting local infeasibility without branching.
  \item \textbf{LP Relaxation (Module 4)} drops integrality on the active node subproblem and solves the resulting continuous linear program to obtain a local dual lower bound. Nodes whose LP is infeasible or whose dual bound cannot beat the incumbent cutoff are pruned immediately; integer-feasible LP optima update the incumbent.
  \item \textbf{Cut Separation (Module 5)} invokes families of separators (e.g., mixed-integer rounding, cover, clique, and Gomory cuts \citep{cornuejols2008valid}) whenever the node LP optimum remains fractional, generating candidate valid inequalities that cut off the fractional point without removing any integer-feasible point.
  \item \textbf{Cut Selection (Module 6)} scores, filters, and orthogonalizes candidate cuts \citep{wesselmann2012implementing}, balancing geometric efficacy and objective parallelism against pairwise hyperplane redundancy (\cref{fig:app_module_decisions}, Panel 6), before admitting selected cuts into the LP and triggering re-optimization.
  \item \textbf{Cut Management (Module 7)} governs the multi-node lifetime of generated cuts, aging inactive rows out of the active LP to keep simplex iterations fast while caching useful inequalities in a global cut pool for re-admission if violated later.
  \item \textbf{Conflict Analysis (Module 8)} inspects domain-propagation or LP-bound failures by tracing back the minimal responsible bound changes to learn valid conflict clauses \citep{achterberg2007conflict}, which are fed back to propagation to prune symmetric or related subtrees.
  \item \textbf{Primal Heuristics (Module 9)} leverage the current relaxation and tree state via rounding, diving, repair, and large-neighborhood improvement routines \citep{danna2005exploring,berthold2006primal} to discover and improve incumbents early, tightening the global primal cutoff bound.
  \item \textbf{Variable Branching (Module 10)} selects a fractional integer variable when an unpruned node remains fractional (combining strong-branching lookahead and historical pseudocosts \citep{achterberg2005branching}), partitioning its domain into disjoint child subproblems added back to the open-node pool.
\end{enumerate}

\textbf{Cross-module runtime couplings.}
\Cref{fig:app_solver_workflow} illustrates why modifying one or two modules in isolation often yields limited or fragile gains.
Aggressive \emph{Cut Separation} (Module 5) without selective \emph{Cut Selection} (Module 6) and row aging in \emph{Cut Management} (Module 7) enlarges the active basis, slowing subsequent \emph{LP Relaxation} re-solves (Module 4) and reducing node throughput under a fixed time limit.
Conversely, an early incumbent from \emph{Primal Heuristics} (Module 9) tightens the cutoff bound during node assessment, pruning open subproblems before expensive \emph{Variable Branching} (Module 10) runs, while clauses learned by \emph{Conflict Analysis} (Module 8) pay off only when \emph{Domain Propagation} (Module 3) propagates them.
These interactions motivate the trace-guided multi-module search and leave-one-out pruning in \cref{sec:method}.

\subsection{Solve Time and Primal--Dual Integral}
\label{app:metrics}

\begin{figure}[!htbp]
  \centering
  \includegraphics[width=0.82\textwidth]{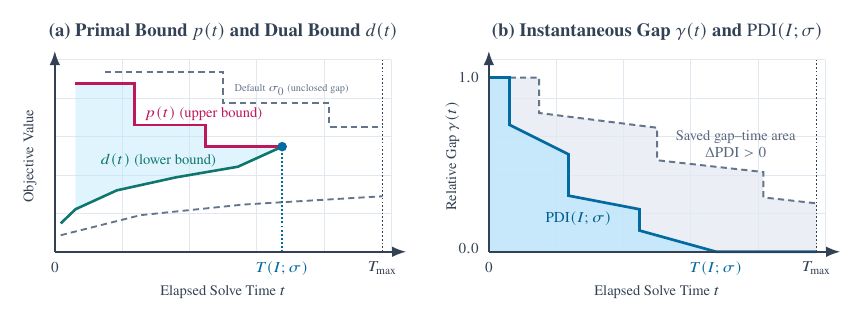}
  \caption{\textbf{Solve time and Primal--Dual Integral (PDI) on a minimization instance.} \textbf{(a)} Trajectories of the primal upper bound $p(t)$ (entering upon the first feasible incumbent) and dual lower bound $d(t)$ under a customized strategy $\sigma$ (solid, closing the gap at $T(I;\sigma) < T_{\max}$) versus default $\sigma_0$ (dashed, leaving an unclosed gap at $T_{\max}$). \textbf{(b)} Corresponding bounded relative gap $\gamma(t) \in [0,1]$, whose time integral over $[0, T_{\max}]$ defines $\mathrm{PDI}(I;\sigma)$.}
  \label{fig:app_pdi_metric}
\end{figure}

We evaluate solver strategies $\sigma \in \Sigma$ under wall-clock limit $T_{\max}$ using two complementary metrics (\cref{fig:app_pdi_metric}):

\textbf{Solve Time $T(I;\sigma)$.}
For each instance $I$, $T(I;\sigma) \in (0, T_{\max}]$ denotes the elapsed wall-clock time until global optimality (or infeasibility) is proven, capped at $T_{\max}$ if the instance times out.
When aggregating solve times across an instance set, we follow standard MIP benchmarking practice \citep{achterberg2007constraint} and report the shifted geometric mean (\cref{eq:app_sgm}) to prevent trivial fast instances or timeout caps from dominating arithmetic averages.

\textbf{Primal--Dual Integral $\mathrm{PDI}(I;\sigma)$.}
Capped solve time alone neither differentiates strategies on hard instances where both runs hit $T_{\max}$ with very different remaining gaps, nor credits anytime progress when one strategy discovers strong incumbents and tight dual bounds much earlier than another.
Following \citet{berthold2013measuring}, let $p(t)$ and $d(t)$ denote the best primal and dual bounds at time $t \in [0, T_{\max}]$.
The instantaneous bounded relative primal--dual gap $\gamma\big(p(t), d(t)\big) \in [0, 1]$ is defined piecewise as
\begin{equation}
  \gamma\big(p(t), d(t)\big) =
  \begin{cases}
    1, & \text{if no finite primal or dual bound exists, or } p(t)\cdot d(t) < 0, \\[3pt]
    0, & \text{if } |p(t) - d(t)| = 0, \\[3pt]
    1, & \text{if } p(t)\cdot d(t) = 0 \text{ with } p(t) \neq d(t), \\[3pt]
    \dfrac{|p(t) - d(t)|}{\max\big\{|p(t)|,\, |d(t)|\big\}}, & \text{otherwise.}
  \end{cases}
  \label{eq:bounded_gap}
\end{equation}
The \emph{primal--dual integral} over $[0, T_{\max}]$ measures the area under the instantaneous gap curve in SCIP's native percentage-seconds (\cref{fig:app_pdi_metric}b):
\begin{equation}
  \mathrm{PDI}(I; \sigma) = 100 \int_{0}^{T_{\max}} \gamma\big(p(t), d(t)\big)\,\mathrm{d}t \;\in\; [0,\, 100\,T_{\max}].
  \label{eq:pdi}
\end{equation}
Because $p(t)$ and $d(t)$ are piecewise-constant step functions updated at solver bound-change events, \cref{eq:pdi} is computed exactly as a finite sum over event intervals (matching the $0.01\,T_{\mathrm{train}}$ denominator floor in \cref{eq:reward,eq:app_time_pdi}, while relative percentage improvements $\Delta\mathrm{PDI}$ are scale-invariant).
Once optimality is certified at $T(I;\sigma) \le T_{\max}$, $p(t) = d(t)$ and hence $\gamma(t) = 0$ on $[T(I;\sigma), T_{\max}]$, so lower $\mathrm{PDI}(I;\sigma)$ simultaneously rewards earlier feasible solutions, faster dual bound tightening, and shorter time to optimality.

%% file: sections/appendix/b_extended_related.tex
\section{Extended Related Work}
\label{app:extended_related}

This appendix expands on the four research areas summarized in \cref{sec:related}: solver parameter configuration (\cref{app:rel_ac}), neural policies for MILP (\cref{app:rel_l2o}), LLM-driven solver customization (\cref{app:rel_llm}), and problem representation and strategy reuse (\cref{app:rel_transfer}). \Cref{tab:app_baselines} compares the module scope, customization layers, and runtime feedback signals of all experimental baselines.

\subsection{Solver Parameter Configuration}
\label{app:rel_ac}

General-purpose MILP solvers such as SCIP \citep{achterberg2009scip,bestuzheva2021scip}, Gurobi \citep{gurobi}, and COPT \citep{ge2022cardinal} expose hundreds of parameters controlling presolving, cut separation, LP reoptimization, primal heuristics, and branching. Classical algorithm configuration methods tune these parameters for a target distribution using black-box search, including iterated local search in ParamILS \citep{hutter2009paramils,hutter2010automated}, genetic search in GGA \citep{ansotegui2009gender}, random-forest surrogates in SMAC and SMAC3 \citep{hutter2011sequential,lindauer2022smac3}, and Gaussian-process Bayesian optimization \citep{snoek2012practical}. Instance-specific portfolio selectors such as SATzilla \citep{xu2008satzilla}, ISAC \citep{kadioglu2010isac}, Hydra-MIP \citep{xu2011hydramip}, and AutoFolio \citep{lindauer2015autofolio} extract instance features to choose among a fixed set of candidate parameter vectors; SATzilla and Hydra-MIP in particular combine static formulation statistics with short default probing runs. Inside the solver, online schedulers adjust effort within a single subsystem, such as bandit-based neighborhood selection in adaptive LNS \citep{hendel2022adaptive} and learned heuristic schedules \citep{chmiela2021learning}.

These approaches operate directly on \texttt{.mps} instances, yet remain limited in three respects when customizing internal solver behavior. First, they search over predefined scalar parameters $\theta$ and cannot introduce new cut-ranking criteria, gated branching rules, or cross-module phase switches. Second, black-box surrogates observe only scalar run outcomes such as solve time or PDI, making sample efficiency degrade rapidly when the search space expands from a few global controls to module-level parameters (\cref{sec:exp_intra}). Third, portfolio selectors choose among fixed parameter configurations and do not transfer synthesized callback code whose behavior depends on companion solver settings. TRACE builds on the idea of short default probing to construct a ten-module behavioral profile, while using module-level execution traces during search to coordinate parameters $\theta$, phase rules $\rho$, and Python callbacks $\pi$.

\subsection{Neural Policies for MILP}
\label{app:rel_l2o}

Machine learning can guide individual solver decisions or help construct complete solutions \citep{zhang2023survey}.
Apollo-MILP \citep{liu2025apollo} alternates variable prediction with trust-region search to decide which variables to fix.
DiffILO \citep{geng2025differentiable} uses a differentiable reformulation to learn heuristic ILP solutions without solver supervision.

Within a solver, a neural policy often controls one decision using a constraint--variable graph \citep{gasse2019exact}, while other modules retain their default settings. Representative policies target four decisions:
(1)~\emph{variable branching}, including online ranking imitation of strong branching \citep{khalil2016learning}, offline bipartite-GCN imitation \citep{gasse2019exact}, hybrid CPU--GPU distillation \citep{gupta2020hybrid}, tree-state modulation \citep{zarpellon2021parameterizing}, reinforcement learning over tree MDPs \citep{scavuzzo2022learning}, and symbolic rule discovery in Symb4CO \citep{kuang2024rethinking};
(2)~\emph{cut selection}, using reinforcement learning \citep{tang2020reinforcement}, lookahead imitation \citep{paulus2022learning}, or hierarchical sequence models \citep{wang2023learning};
(3)~\emph{node selection}, via learned pairwise node comparators \citep{he2014learning,labassi2022learning}; and
(4)~\emph{primal heuristics and large neighborhood search}, predicting partial variable fixings or sub-MIP neighborhoods \citep{song2020general,nair2020solving,sonnerat2021learning,wu2021learning}.

TRACE differs from single-module neural policies in supervision cost, runtime overhead, and module scope. Neural policies typically require thousands of expert solver states or extensive environment rollouts per distribution, incur feature-extraction and inference cost at each decision point, and can degrade under scale or distribution shifts \citep{nair2020solving}. Moreover, a policy attached to one module cannot alter upstream presolving, separation budgets, or LP reoptimization when the primary bottleneck lies elsewhere. TRACE designs lightweight CPU strategies from a small number of unlabeled \texttt{.mps} instances by coordinating parameters, phase rules, and selectively gated Python callbacks across modules. At the same time, our $76$-dimensional problem profile complements neural approaches by selecting structurally and behaviorally matched training classes for bipartite GNNs under limited data budgets (\cref{sec:exp_profile}).

\subsection{LLM-Driven Solver Customization}
\label{app:rel_llm}

\textbf{Standalone heuristic evolution vs.\ internal solver customization.}
LLMs have been widely used to evolve standalone optimization heuristics, including island-based program search in FunSearch \citep{romera2024mathematical}, thought--code co-evolution in EoH \citep{liu2024evolution}, reflective evolution in ReEvo \citep{ye2024reevo}, and cooperative destroy--repair evolution in G-LNS \citep{zhao2026g}. In standalone heuristics, the synthesized function forms the main search loop and scalar objective values directly reflect rule quality. Inside an exact MILP solver, by contrast, any custom component interacts with a ten-module branch-and-bound engine (\cref{fig:app_solver_workflow}). Because upstream parameters and phase rules determine both the solver states seen by downstream callbacks and how often those callbacks run, scalar run scores alone neither localize module bottlenecks nor distinguish an ineffective rule from one whose activation guard never fired.

\textbf{LLM methods for MILP solver components.}
STRCMP \citep{li2025strcmp} conditions an LLM on graph embeddings to generate solver code for combinatorial optimization problems.
Methods that customize components within MILP solvers fall into three groups:
\begin{enumerate}[leftmargin=*,nosep,topsep=2pt,itemsep=2pt]
  \item \emph{Static parameter tuning and single-subsystem customization.} LDST \citep{you2026ldst} parses solver logs into structured diagnostics to guide sparse LLM edits over a curated $45$-parameter SCIP whitelist under a scalar objective, without dynamic phase rules, synthesized callbacks, or cross-class reuse. Within individual subsystems, LLM4Branch \citep{hou2025llm4branch} evolves branching scores over candidate variable features followed by Bayesian coefficient tuning; EvoCut \citep{yazdani2025evocut} generates cutting-plane scripts from domain descriptions; LLM-LNS \citep{ye2025llmlns} evolves neighborhood selection rules for LNS; and \citet{zheng2026cutting} prompt an LLM for separator configuration and stage-aware cut selection within cutting-plane management. Tuning static parameters alone cannot alter in-node candidate ranking, while confining customization to a single subsystem leaves bottlenecks in other modules unresolved and provides no cross-problem reuse of coupled strategies.
  \item \emph{Multi-plugin code evolution.} MILP-Evo \citep{nie2026milpevo} evolves custom branching and cut-selection plugins with two-island MAP-Elites, Jolly-MILP \citep{guo2026jolly} coordinates a fixed three-hook template (presolve switches, root cut selection, and depth-partitioned branching) via evolutionary crossover from end-to-end scalar fitness, and Evo-B\&B \citep{chen2026evobnb} co-evolves branching and node-selection scores while using probe behavior signatures for phenotypic diversity under default upstream settings. Unlike TRACE, these frameworks restrict customization to two or three predetermined hooks rather than diagnosing bottlenecks dynamically across all ten solver modules, do not track rule trigger counts or apply leave-one-out (LOO) pruning to remove inactive edits, and do not profile unseen \texttt{.mps} classes for distance-gated strategy retrieval.
  \item \emph{Parameter and bounded-rule tree search.} CoMILP \citep{comilp2026}, an independent concurrent ICLR 2027 framework (OpenReview: \url{https://openreview.net/forum?id=FdtAdPaxYj}), applies progressive-widening MCTS directly to \texttt{.mps} instances over multi-module parameters, temporary overrides, and bounded scoring formulas. Architecturally, it differs from TRACE in three ways: (i)~its decision rules are restricted to $3$-term rank-normalized linear residuals ($\|\alpha_m\|_1 \le 0.75$) over fixed built-in features for cut selection and branching only---with branching rules capped at depth $\le 8$ and at most $32$ decisions per solve, and dynamic overrides restricted to temporary $1$--$64$-node windows applied at most $3$ times---rather than general stateful \texttt{PySCIPOpt} callbacks (\texttt{Branchrule}, \texttt{Cutsel}, \texttt{Nodesel}, \texttt{Heur}) and permanent phase transitions; (ii)~it guides search via coarse run-level progress summaries without ten-module yield/trigger counters or in-search and terminal leave-one-out (LOO) module pruning; and (iii)~it addresses reuse only \emph{within a single problem family} by running $5 \times 60 = 300$ candidate evaluations across $200$ training and $100$ validation instances ($113.4$ hours per family via a Hydra-style GNN selector), with no cross-problem-class retrieval or zero-shot transfer across distinct MILP formulations (\cref{app:rel_transfer}). Experimentally, CoMILP's original benchmark study tunes one target instance at a time across solver seeds (consuming $9.65$M tokens per $100$-trial search in its multi-agent tool-calling loop), whereas our Phase-1 benchmark evaluates class-level generalization from $3$ training instances ($150$\,s) to $64$ unseen $1.0\times$ instances ($300$\,s, with no $10^6$-node cap) and $16$ unseen $2.0\times$ instances ($600$\,s) under a shared single-pass prompt budget.
\end{enumerate}

\textbf{External coding agents and optimization harnesses.}
Recent work also pairs optimization solvers with external LLM coding agents \citep{huang2026much}. \citet{huang2026much} apply online LLM reasoning to open MIP instances by inspecting and reformulating models, writing external primal heuristics or cut generators, and coordinating external solving scripts to assist with bound proofs. Such workflows intervene outside a single solver kernel and may invoke LLM reasoning at solve time or alter the formulation. TRACE addresses a different setting: it keeps the single-core SCIP solver and input \texttt{.mps} formulation fixed, performs search offline, and exports self-contained strategies that run with zero test-time LLM calls and transfer across scales and related problem classes.

\subsection{Problem Representation and Strategy Reuse}
\label{app:rel_transfer}

\citet{chen2023representing} analyze the expressiveness of bipartite GNNs for MILP feasibility and optimality.
The same graph representation also supports instance generation. G2MILP \citep{geng2023deep} reconstructs masked parts of constraint--variable graphs, while MILP-StuDio \citep{liu2024milpstudio} recombines blocks of the constraint matrix.
To study reuse across problem classes, we use the diverse formulations generated by MILP-Evolve \citep{li2025towards} and test whether solver behavior helps identify related classes (\cref{sec:exp_profile}).

Running a full customization search from scratch on every new MILP class is expensive, motivating strategy reuse across problems. Prior work has explored two directions. First, static-similarity configuration methods such as MILPTune \citep{hosny2024automatic} embed pre-presolve formulation features to recommend historical parameter settings. Pre-presolve statistics alone can mislead retrieval in both directions (\cref{sec:method_profile,app:case_transfer}): auxiliary variables or redundant rows that presolve removes within milliseconds can inflate static distance between problems that share the same post-presolve bottleneck (R2), whereas formulations with nearly identical constraint matrices can diverge from root LP closure to deep tree search when right-hand-side capacities tighten (R3). Second, existing LLM solver-design methods either search from scratch per target or restrict reuse to a single homogeneous family: CoMILP \citep{comilp2026} trains a within-family Hydra-style GNN portfolio over $200$ training and $100$ validation instances ($5 \times 60 = 300$ candidate evaluations, $113.4$ hours per family) without cross-problem-class retrieval or zero-shot transfer across distinct MILP formulations, while Jolly-MILP \citep{guo2026jolly} tests applying an evolved population from one synthetic dataset directly to others without profiling unseen \texttt{.mps} targets, retrieving from a multi-source library, or gating incompatible callbacks.

Reusing custom code across problems also introduces state coupling between layers. A callback executes on LP bases, cut batches, and incumbents shaped by the solver configuration used during its design. Copying callbacks alone to a target solver under default settings can leave their activation conditions unmet or overload node LPs, whereas transferring callbacks together with their companion parameters and phase rules preserves the solver regime in which they were validated and provides a strong initialization for low-budget target adaptation (\cref{sec:method_transfer,sec:exp_transfer}).

%% file: sections/appendix/c_search.tex
\section{Intra-Problem Search Details}
\label{app:algorithm}

This appendix complements \cref{sec:method_intra,sec:method_transfer} with the search pseudocode and tree-search rules (\cref{app:alg_pseudocode}), the ten-module strategy space and exactness checks (\cref{app:strategy_spec}), the construction of the behavior summary $\bar{\tau}(\sigma)$ (\cref{app:behavior_template}), and the native \texttt{SCIP 10.0.2} parameter catalogs (\cref{app:param_catalog}).

\subsection{Search Algorithm and Tree Operations}
\label{app:alg_pseudocode}
\label{app:search_details}

Algorithm~\ref{alg:intra_search} summarizes the behavior-guided intra-problem component search and LOO pruning procedure of TRACE, covering both offline cold-start design ($\Sigma_{\text{init}} = \varnothing, \mathcal{E} = \varnothing$) and online low-budget warm-start adaptation (\cref{sec:method_transfer}).

\begin{algorithm}[H]
  \caption{Behavior-guided strategy search with leave-one-out pruning}
  \label{alg:intra_search}
  \begin{algorithmic}[1]
    \STATE {\bfseries Input:} Training instances $\mathcal{I}_{\text{train}}$, default configuration $\sigma_0$, budget $B$, initial seed strategies $\Sigma_{\text{init}}$ ($\varnothing$ for cold-start; retrieved source seeds for warm-start), initial experience memory $\mathcal{E}$ ($\varnothing$ for cold-start; $\mathcal{E}_{k^\star}$ for warm-start).
    \STATE \textbf{Output} Strategy $\sigma^\star$ and search experience $\mathcal E$.
    \STATE Evaluate $\sigma_0$ on $\mathcal I_{\mathrm{train}}$ to form $\bar\tau(\sigma_0)$. Initialize $\mathcal T\leftarrow\{(\sigma_0,0,\bar\tau(\sigma_0))\}$, $\hat\sigma\leftarrow\sigma_0$, $t\leftarrow 0$, $u\leftarrow 0$.
    \IF{$\Sigma_{\text{init}} = \varnothing$}
      \STATE Form $M_0 = 8$ Stage-1 probes $\Sigma_1$ ($6$ for $B=16$): single-subsystem switches plus $2$ composite configurations from the Stage-1 probing prompt (\cref{app:prompt_stage1}) on $\bar{\tau}(\sigma_0)$.
    \ELSE
      \STATE Form $M_0 = 4$ Stage-1 candidates $\Sigma_1$: queue distinct retrieved seeds $\Sigma_{\text{init}}$ (stripping callbacks when $\min_k D_{\text{dyn}} > \tau_{\mathrm{dist}}$) and fill the remaining $4 - |\Sigma_{\text{init}}|$ slots via one call to the Stage-1 probing prompt (\cref{app:prompt_stage1}) on $\bar{\tau}(\sigma_0)$.
    \ENDIF
    \FOR{each $\sigma \in \Sigma_1$ \COMMENT{Stage 1. Probe solver sensitivity}}
      \STATE Evaluate $\sigma$ on $\mathcal{I}_{\text{train}}$ to obtain $(R(\sigma), \bar{\tau}(\sigma))$; attach as child of $\sigma_0$ in $\mathcal{T}$; $t \leftarrow t + 1$; update $\hat{\sigma}$ and $\mathcal{E}$.
    \ENDFOR
    \WHILE{$t < B$ \COMMENT{Stage 2: Behavior-guided tree expansion (\cref{fig:method_overview}a-2)}}
      \STATE \emph{(Parent selection)} Freeze persistently lagging root branches; select active parent $(\sigma_{\text{par}}, R(\sigma_{\text{par}}), \bar{\tau}(\sigma_{\text{par}})) \in \mathcal{T}$ via PW-UCT (\cref{eq:app_pwuct,eq:app_widening}).
      \STATE \emph{(Module selection)} Invoke the module-selection prompt (\cref{app:prompt_planner}) comparing $\bar{\tau}(\sigma_{\text{par}})$ and $\bar{\tau}(\sigma_0)$ with $\mathcal{E}$ to select $1$--$3$ coupled modules $\mathcal{M}_{\text{edit}}$ and edit layer (escalating to callback synthesis if $u \ge L_{\text{stag}}$ and node-level bottlenecks persist).
      \STATE \emph{(Candidate synthesis)} Load parameter domains, sub-solver tables, and API specs only for $\mathcal{M}_{\text{edit}}$; invoke the candidate-synthesis prompt (\cref{app:prompt_proposer}) to produce $\sigma'$ passing syntax and exactness checks.
      \STATE \emph{(Evaluation \& reflection)} Run $\sigma'$ on $\mathcal{I}_{\text{train}}$, attach $(\sigma', R(\sigma'), \bar{\tau}(\sigma'))$ as child of $\sigma_{\text{par}}$ in $\mathcal{T}$, $t \leftarrow t + 1$; invoke the post-trial reflection prompt (\cref{app:prompt_reflection}) on $\Delta\bar{\tau}$ to update $\mathcal{E}$.
      \IF{$R(\sigma') > R(\hat{\sigma})$}
        \STATE $\hat{\sigma}\leftarrow\sigma',\ u\leftarrow 0$. If $|\mathcal{M}_{\hat{\sigma}}|\ge 3$ and $t<B$, run LOO tests (\cref{eq:loo_ablation}). If a pruned child is evaluated, add it to $\mathcal T$ and increment $t$.
      \ELSE
        \STATE $u \leftarrow u + 1$.
      \ENDIF
      \STATE \emph{(Cross-branch crossover)} Right after Stage~1 and periodically every $10$ trials (while $t < B$), recombine non-overlapping validated module edits from distinct elite branches (detailed below) at zero LLM proposal cost, evaluate on $\mathcal{I}_{\text{train}}$, attach to $\mathcal{T}$, and update $t, \hat{\sigma}, \mathcal{E}$.
    \ENDWHILE
    \STATE \textbf{Terminal LOO \& confirmation:} Re-evaluate leading frontier candidates under paired multi-seed confirmation against $\sigma_0$ (falling back to $\sigma_0$ if below the empirical noise margin) and apply terminal LOO pruning (detailed below), returning $\sigma^\star$ and $\mathcal{E}$.
  \end{algorithmic}
\end{algorithm}

\textbf{Training scores $R(\sigma)$ across task settings.}
Within each experiment, TRACE and all search-based baselines (\texttt{SMAC}, \texttt{GP-BO}, \texttt{LLM4Branch}, \texttt{MILP-Evo}, and \texttt{CoMILP}) optimize the exact same paired training objective $R(\sigma) = \frac{1}{|\mathcal{I}_{\mathrm{train}}|} \sum_{I \in \mathcal{I}_{\mathrm{train}}} r(I;\sigma,\sigma_0)$ against $\sigma_0$ under per-instance budget $T_{\mathrm{train}}$. Let $r_{\mathrm{PDI}}(I) = \mathrm{clip}\!\left(\frac{\mathrm{PDI}(I;\sigma_0) - \mathrm{PDI}(I;\sigma)}{\max(0.01\,T_{\mathrm{train}},\, \mathrm{PDI}(I;\sigma_0))}, -2, 1\right)$ (where SCIP logs PDI in percentage-seconds $100\int_0^{T_{\mathrm{train}}}\gamma(t)\,\mathrm{d}t$, so the $0.01\,T_{\mathrm{train}}$ floor acts only on near-trivial runs and is never triggered on the five standard benchmarks where $\mathrm{PDI}(I;\sigma_0)\ge 90$), and let $L_{\mathrm{PAR2}}(I;\sigma)$ equal solve time $t(I;\sigma)$ when optimal and $2\,T_{\mathrm{train}}$ otherwise, with $r_{\mathrm{time}}(I) = \mathrm{clip}\!\left(1 - \frac{L_{\mathrm{PAR2}}(I;\sigma)}{\max(1,\, L_{\mathrm{PAR2}}(I;\sigma_0))}, -2, 1\right)$:
\begin{itemize}[leftmargin=*,nosep,topsep=2pt,itemsep=2pt]
  \item \emph{Five standard PDI benchmarks (\cref{sec:exp_intra}, \cref{tab:main_intra}a, \cref{tab:main_ablation}, \cref{app:behavior_walkthrough}).} Because these benchmarks evaluate anytime PDI, all methods optimize pure PDI reduction $r(I;\sigma,\sigma_0) = r_{\mathrm{PDI}}(I)$ (\cref{eq:reward}), even when an improved candidate certifies optimality on a training seed before $T_{\mathrm{train}}=150$\,s (e.g., Seed~3 in \cref{app:behavior_walkthrough}).
  \item \emph{\texttt{MIPLIB 2017} (\cref{tab:main_intra}b) and $16$-trial target adaptation (\cref{tab:main_transfer}b).} Because both evaluations measure solve time alongside PDI and include instances solvable within $T_{\mathrm{train}}$, all methods optimize the composite per-instance reward:
\end{itemize}
\begin{equation}
  r(I;\sigma,\sigma_0) =
  \begin{cases}
    \mathrm{clip}\!\big(0.75\, r_{\mathrm{time}}(I) + 0.25\, r_{\mathrm{PDI}}(I),\, -2,\, 1\big), & \text{if $\sigma_0$ proves optimality within $T_{\mathrm{train}}$,}\\
    \mathrm{clip}\!\big(r_{\mathrm{PDI}}(I) + 0.5\,\frac{T_{\mathrm{train}} - t(I;\sigma)}{T_{\mathrm{train}}},\, -2,\, 1.5\big), & \text{if only $\sigma$ proves optimality within $T_{\mathrm{train}}$,}\\
    r_{\mathrm{PDI}}(I), & \text{if neither proves optimality within $T_{\mathrm{train}}$,}
  \end{cases}
  \label{eq:app_time_pdi}
\end{equation}
while any candidate failing execution, feasibility, or bound-consistency checks (\cref{app:strategy_spec,tab:app_status_handling}) receives $r = -2.0$.

\textbf{Strategy tree and shared experience.}
A node stores $(\sigma,R(\sigma),\bar{\tau}(\sigma))$.
Keeping a branch with moderate in-tree separation lets a later trial test a new cut selector even if disabling separation initially scored better.
The memory $\mathcal E$ lets other branches use observations such as the batch sizes for which that selector deferred to SCIP.

\textbf{Progressive-widening UCT and branch freezing.}
Let $\mathcal{V}$ denote valid active nodes in $\mathcal{T}$ and $N_{\text{total}}$ the total evaluations. For $v \in \mathcal{V}$ with training score $R(v)$, subtree best score $R_{\text{sub}}(v) = \max_{u \in \mathcal{T}(v)} R(u)$, and evaluated direct children $n_{\text{ch}}(v)$, we score $v$ by
\begin{equation}
  Q(v) = (1 - \beta)\, R(v) + \beta\, R_{\text{sub}}(v), \qquad
  \mathrm{UCT}(v) = Q(v) + c \sqrt{\frac{\ln(N_{\text{total}} + 1)}{1 + n_{\text{ch}}(v)}}.
  \label{eq:app_pwuct}
\end{equation}
Here $\beta = 0.2$ weights subtree potential, $Q(v)$ subtracts a mild depth penalty $0.015\max(0,\mathrm{depth}(v)-6)$, and $c_{\mathrm{eff}} \in \{0.6, 1.4\}\cdot 0.30\,\mathrm{clip}(\max R - \min R, 0.4, 1.0)$ scales exploration on exploit and explore slots. Because parameter and code edits have an unbounded branching factor, let $\mathcal{V}_{\mathrm{elite}} \subseteq \mathcal{V}$ denote the top three positive-reward frontier nodes and $R_{\max} = \max_{u \in \mathcal{V}} R(u)$; the maximum number of direct children of $v$ follows a two-tier progressive-widening schedule \citep{couetoux2011continuous}:
\begin{equation}
  C(v) =
  \begin{cases}
    \max\!\big(8,\; \lfloor 2.2\sqrt{1 + N_{\mathrm{total}}} \rfloor\big), & \text{if $v \in \mathcal{V}_{\mathrm{elite}}$,}\\[2pt]
    1, & \text{if $v \notin \mathcal{V}_{\mathrm{elite}}$, $R_{\max} > 0.05$,}\\
       &\quad \text{$R(v) < R_{\max} - 0.10$, and $R_{\mathrm{sub}}(v) = R(v)$,}\\[2pt]
    2, & \text{otherwise,}
  \end{cases}
  \label{eq:app_widening}
\end{equation}
concentrating branching capacity on elite subtrees while capping non-elite nodes at two direct children (or one for lagging unimproved leaves), and relaxing sequentially only if all active nodes reach their cap. Stage-1 root branches with at least four evaluations whose best descendant still trails the global incumbent by $\ge 0.08$ without setting a new branch peak are frozen so remaining trials focus on competitive subtrees.

\textbf{Initial candidates.}
For the $100$-trial cold-start search, six probes respectively disable separation, limit root and tree cuts, disable presolving, use primal simplex at nodes, disable optional primal heuristics, or prioritize inference branching, and two LLM proposals from \cref{app:prompt_stage1} complete the eight-trial Stage~1 (under $B_{\mathrm{low}}=16$, cold-start \texttt{TRACE-Cold16} uses the first four switches plus two LLM proposals).
In $16$-trial warm-start adaptation (\texttt{TRACE-Warm16}), Stage~1 omits the fixed single-subsystem switches and uses four trials ($M_0=4$): it first evaluates the distinct retrieved seeds $\Sigma_{\mathrm{init}}$---within behavioral coverage ($\min_k D_{\mathrm{dyn}} \le \tau_{\mathrm{dist}}$), the primary bundle $\sigma^\star_{k^\star}$, a non-conflicting subspace combination across compatible sources ($D_{\mathrm{dyn}} \le 0.32$), and the dynamic-nearest source ($1$--$3$ trials); outside $\tau_{\mathrm{dist}}$, the callback-stripped settings $(\theta^\star_{k^\star},\rho^\star_{k^\star})$ and their callback-free subspace combination ($1$--$2$ trials)---and fills the remaining $4 - |\Sigma_{\mathrm{init}}|$ slots ($1$--$3$ trials) with one call to \cref{app:prompt_stage1} conditioned on $\bar{\tau}(\sigma_0)$ and the retrieved prior, after which trials~$5$--$16$ run Stage~2 tree expansion with $\mathcal{E}$ initialized to $\mathcal{E}_{k^\star}$.

\textbf{Cross-branch crossover.}
After Stage~1 and every $10$ trials in Stage~2, TRACE combines nonconflicting edits from promising branches.
It evaluates the resulting strategy on $\mathcal I_{\mathrm{train}}$ and adds it to $\mathcal T$ without an LLM proposal.

\textbf{Pruning during search and at termination.}
For the incumbent $\hat{\sigma}$, leave-one-out tests identify the set $\mathcal M_{\mathrm{drop}}$ in \cref{eq:loo_ablation}.
We retain $\hat{\sigma}$ when $\mathcal M_{\mathrm{drop}}$ is empty or contains all modified modules.
\begin{itemize}[leftmargin=*,nosep,topsep=2pt,itemsep=2pt]
  \item \textbf{Mid-search ablation.} For a new best strategy with at least three modified modules, we test individual removals in batch. If a nonempty proper subset is flagged, we evaluate the joint removal and add the resulting child to $\mathcal T$.
  \item \textbf{Terminal confirmation.} After the $B$ search trials, we compare up to the top six diversified frontier candidates exceeding the empirical noise margin $\varepsilon_{\mathrm{sel}} = \max\!\big(0.02,\, 2\,\mathrm{SD}_{\mathrm{shift}} / \sqrt{N_{\mathrm{pairs}}}\big)$ (where $\mathrm{SD}_{\mathrm{shift}}$ is the paired reward standard deviation of $\sigma_0$ against itself across randomization shifts) with $\sigma_0$ on fresh, disjoint confirmation seeds (e.g., training shifts $\{0,1\}$, confirmation shift $2$, and held-out test shifts $\{3,4,5,6\}$ on \texttt{MIPLIB 2017}). Confirmed candidates are ranked by a risk-averse score $\bar{R} - 0.25\max(0, R_{\mathrm{train}} - R_{\mathrm{conf}}) - 0.15\,\mathrm{SD}(R) - 0.25\max(0, -R_{\min}) - \eta\,|\mathcal{M}_\sigma|$ ($\eta = \min(0.002, 0.015\max(0,\bar{R}))$); if no candidate exceeds $\varepsilon_{\mathrm{sel}}$ on confirmation, TRACE falls back to $\sigma_0$. Otherwise, we run final LOO removal tests and retain the highest-scoring confirmed strategy.
\end{itemize}
Individual LOO tests do not count against $B$. An evaluated joint removal during search counts as one trial. We report the solver time for LOO and confirmation separately in \cref{tab:app_cost_tokens}.

\textbf{Structured experience memory $\mathcal{E}$.}
After each trial, post-trial reflection compares pre-run predictions with the measured shift $\Delta\bar{\tau}$ and records entries keyed by a canonical mechanism identifier \texttt{key} (\texttt{module}, \texttt{condition}, \texttt{lesson}, \texttt{next\_action}, and \texttt{verdict} $\in \{\texttt{supported}, \texttt{contradicted}, \texttt{inconclusive}\}$). Entries that share a key across branches merge their evidence counts, making verified mechanisms and refuted ideas available to subsequent trials and warm-start transfers.

\begin{table}[!htbp]
  \centering
  \caption{Default hyperparameters for intra-problem tree search and cross-problem retrieval.}
  \label{tab:app_hyperparams}
  \footnotesize
  \setlength{\tabcolsep}{3pt}
  \renewcommand{\arraystretch}{1.12}
  \begin{tabularx}{\linewidth}{@{}llc>{\raggedright\arraybackslash}X@{}}
    \toprule
    \textbf{Stage} & \textbf{Parameter \& Symbol} & \textbf{Default} & \textbf{Role} \\
    \midrule
    Tree initialization & Stage-1 probes $M_0$ & $8$ ($6+2$) & $6$ single-subsystem switches $+$ $2$ LLM proposals \\
    Cross-branch merge & Crossover period & $10$ trials & Zero-proposal recombination across elite branches \\
    Node expansion & Coupled modules per edit $|\mathcal{M}_{\text{edit}}|$ & $1$--$3$ & Max modules jointly modified per step \\
    Layered escalation & Parameter plateau rounds $L_{\text{stag}}$ & $6$ & Unimproved rounds before callback synthesis \\
    PW-UCT & Subtree $\beta$ / elite cap & $0.2$ / $\lfloor 2.2\sqrt{1{+}N_{\mathrm{total}}}\rfloor$ & Subtree weight \& elite / non-elite ($2$ or $1$) child caps \\
    Training \& LOO & Limit $T_{\text{train}}$ / margin $\varepsilon$ & $150\text{s}$ / $0.005$ & Training limit \& LOO margin (\cref{eq:loo_ablation}) \\
    Cross-problem profile & $T_{\mathrm{probe}}$ / $\alpha$ / $\tau_{\mathrm{dist}}$ & $120\text{s}$ / $0.5$ / $0.30$ & Probe ($60\text{s}$ in \cref{app:exp_profile_more}), \cref{eq:joint_dist} \& gate \\
    \bottomrule
  \end{tabularx}
\end{table}

\subsection{Strategy Space and Exactness Checks}
\label{app:strategy_spec}

\textbf{Ten-module layer coverage and interface contracts.}
Across the ten solver modules $\mathcal{M}$ (\texttt{presolve}, \texttt{separation}, \texttt{cut\_selection}, \texttt{cut\_management}, \texttt{heuristics}, \texttt{propagation}, \texttt{conflict\_analysis}, \texttt{lp}, \texttt{node\_selection}, \texttt{branching}), customization layers match each module's execution frequency and kernel interface:
\begin{itemize}[leftmargin=*,nosep,topsep=2pt,itemsep=2pt]
  \item All $10$ modules support native parameters $\theta_m$ and event-driven phase rules $\rho_m$.
  \item Five modules exposing node-level \texttt{PySCIPOpt} plugin hooks (\texttt{Branchrule} for \texttt{branching}, \texttt{Cutsel} for \texttt{cut\_selection}, \texttt{Heur} for \texttt{heuristics}, \texttt{Nodesel} for \texttt{node\_selection}, and \texttt{Prop} for \texttt{propagation}; \cref{app:prompts}) are addressable in the search grammar for custom Python callbacks $\pi_m$, whereas high-frequency inner kernels (\texttt{lp}, \texttt{cut\_management}, \texttt{conflict\_analysis}, \texttt{presolve}, and \texttt{separation}) are controlled strictly in C through $(\theta_m, \rho_m)$ ($\pi_m = \varnothing$). Across all $116$ confirmed exported strategies, deployed callbacks use exclusively the four exactness-preserving non-pruning interfaces (\texttt{Branchrule}, \texttt{Cutsel}, \texttt{Nodesel}, and \texttt{Heur}), with zero custom \texttt{Prop} callbacks retained.
\end{itemize}
Concretely:
(1)~native parameters $\theta_m$ cover global presets (\texttt{presolving}, \texttt{separating}, \texttt{heuristics}, \texttt{emphasis}) and verified SCIP~10.x parameters (\cref{app:param_catalog}), together with resets of inherited settings to $\sigma_0$;
(2)~phase rules $\rho_m = \{(e_\ell, g_\ell, a_\ell)\}_{\ell=1}^{K_m}$ ($K_m \le 6$) map a low-frequency solver event $e_\ell \in \{\texttt{FIRSTLPSOLVED}, \texttt{NODEFOCUSED}, \texttt{BESTSOLFOUND}\}$ and conjunction of state guards $g_\ell$ (node count, depth, stagnation nodes, optimality gap, or incumbent status) to a verified parameter transition or bounded-window override $a_\ell$ that reverts automatically upon expiry (e.g., \cref{app:case_intra}); and
(3)~custom callbacks $\pi_m$ instantiate either structured scoring hooks grounded in SCIP module interfaces (e.g., top-$K$ strong-branching prescreening, rank-normalized cut scoring, or feature-weighted sub-MIP neighborhood selection solved by SCIP's C engine) or full \texttt{PySCIPOpt} callback classes implementing \texttt{def install(model, config):} and exposing call counts, active decisions, and callback runtime through \texttt{@property def statistics(self) -> dict}.

\textbf{Mapping to prompt edit types.}
The five \texttt{edit\_type} values in our prompt schemas (\cref{app:prompts}) map onto the three layers in \cref{eq:strategy_space} as follows: \texttt{config} edits native parameters $\theta_m$; \texttt{phase\_policy} edits phase rules $\rho_m$; \texttt{scorer} (structured scoring hooks) and \texttt{operator} (synthesized \texttt{PySCIPOpt} callback classes) both instantiate $\pi_m$; and \texttt{simplify} removes or resets inherited parameters, rules, or callbacks without adding new logic.

\textbf{Exactness guards, post-solve verification, and run-status accounting.}
The four non-pruning callback interfaces used by all $116$ exported strategies preserve MILP exactness by SCIP's C contract: \texttt{Branchrule} chooses a fractional integer variable for SCIP's C kernel to split into complementary child domains; \texttt{Cutsel} orders valid inequalities already generated by SCIP's built-in C separators; \texttt{Nodesel} reorders open leaves without pruning; and \texttt{Heur} submits candidate primal vectors checked by SCIP's \texttt{checkSol}/\texttt{trySol} routines. Pre-compilation validation blocks edits to time limits (\texttt{limits/*}), numerical tolerances (\texttt{numerics/*}), threading (\texttt{parallel/*}, \texttt{lp/threads}), and approximate presets (\texttt{CPSOLVER}, \texttt{NUMERICS}). After each run, we check returned incumbents against the original constraints and integrality requirements. When a trusted optimal value is available (from $\sigma_0$ proving optimality or published \texttt{MIPLIB 2017} reference optima such as \texttt{neos-4738912-atrato}), we compare the reported optimum against that value within $10^{-6}$ tolerance; for incomplete runs, we check reported dual bounds for consistency with all verified feasible solutions. Any candidate failing these checks (including any \texttt{Prop} candidate tested during search) receives $r=-2.0$ and is excluded from $\mathcal{T}$, and no exported strategy retained a custom propagator. \Cref{tab:app_status_handling} summarizes how training and held-out evaluations score all four solver run outcomes.

\begin{table}[!htbp]
  \centering
  \caption{Solver run-status accounting across training search and held-out test evaluation (PDI in SCIP percentage-seconds $100\int_0^{T_{\max}}\gamma(t)\,\mathrm{d}t$).}
  \label{tab:app_status_handling}
  \scriptsize
  \setlength{\tabcolsep}{4pt}
  \renewcommand{\arraystretch}{1.14}
  \begin{tabular}{p{0.24\textwidth}p{0.25\textwidth}p{0.18\textwidth}p{0.26\textwidth}}
    \toprule
    \textbf{Run Outcome} & \textbf{Training Search ($T_{\mathrm{train}}$)} & \textbf{Held-Out Time $T$} & \textbf{Held-Out $\mathrm{PDI}(I;\sigma)$} \\
    \midrule
    Certified optimal ($T \le T_{\max}$, checks pass) & Paired $r(I)$ via \cref{eq:reward} or \cref{eq:app_time_pdi} & Measured $T(I;\sigma)$ & Measured trajectory integral \\
    Timeout with verified incumbent (\texttt{timelimit}) & Paired $r(I)$ ($L_{\mathrm{PAR2}} = 2\,T_{\mathrm{train}}$) & Capped at $T_{\max}$ & Measured trajectory integral ($< 100\,T_{\max}$) \\
    Timeout with no incumbent (\texttt{timelimit}, $\gamma(t)\equiv 1$) & Paired $r(I)$ with $\mathrm{PDI}=100\,T_{\mathrm{train}}$ & Capped at $T_{\max}$ & $100\,T_{\max}$ (unit gap over $[0, T_{\max}]$) \\
    Crash, timeout error, or failed exactness check & $r(I) = -2.0$ (excluded from $\mathcal{T}$, counts against $B$) & Capped at $T_{\max}$ & $\max\{\mathrm{PDI}(I;\sigma_0),\, 100\,T_{\max}\}$ penalty \\
    \bottomrule
  \end{tabular}
\end{table}

\subsection{Behavior Summary Construction}
\label{app:behavior_template}

Feeding thousands of raw console log lines directly into an LLM buries actionable bottlenecks beneath verbose solver output. Following the three-part layout of \cref{fig:method_overview}a-1, we aggregate cross-instance medians and per-instance paired deltas from solver records into two scoped templates: a global three-block summary (Template~C.1) used during module selection (\cref{app:prompt_planner}) to locate dominant modules, and a target-module sub-solver contrast table (Template~C.2) expanded solely for the selected modules during candidate synthesis (\cref{app:prompt_proposer}); see \cref{app:behavior_walkthrough} for a step-by-step trial walkthrough.

To quantify bound stalls concisely, let $S_P \in [0, 1]$ (\emph{primal stagnation share}) and $S_D \in [0, 1]$ (\emph{dual stagnation share}) denote the longest continuous elapsed-time interval without a primal upper-bound $p(t)$ or dual lower-bound $d(t)$ improvement divided by total run time in the $57$D behavioral profile (\cref{tab:app_dynamic_57d}; online search digests additionally log the tail stagnation fraction elapsed since the last bound update). \Cref{tab:app_behavior_blocks} maps each block one-to-one to its underlying solver record and diagnostic role.

\begin{table}[!htbp]
  \centering
  \caption{One-to-one correspondence between underlying solver records, template fields, and diagnostic roles of the three blocks in $\bar{\tau}(\sigma)$.}
  \label{tab:app_behavior_blocks}
  \footnotesize
  \setlength{\tabcolsep}{4pt}
  \begin{tabular}{p{0.17\textwidth}p{0.21\textwidth}p{0.25\textwidth}p{0.30\textwidth}}
    \toprule
    \textbf{Block (\cref{fig:method_overview}a-1)} & \textbf{Underlying Solver Record} & \textbf{Template Fields} & \textbf{Extracted Content \& Diagnostic Question} \\
    \midrule
    \textbf{Block 1:} 10-module \& sub-solver effort--yield (top-left) & Terminal SCIP tables across all $10$ modules (\texttt{Presolvers}, \texttt{Root}, \texttt{LP}, \texttt{Tree}, \texttt{Separators}, \texttt{Cutselectors}, \texttt{Heuristics}, \texttt{Branching}, \texttt{Propagators}, \texttt{Conflicts}) + depth-$\ge 2$ SB/pseudocost agreement & \texttt{module\_bottlenecks}, \texttt{time\_breakdown}, \texttt{target\_module\_evidence} & One-line runtime share and yield across all $10$ modules for module selection; \texttt{[baseline, parent]} metrics and Top-5 built-in sub-solvers on selected modules for candidate synthesis. Answers: \emph{which module and built-in routine waste compute?} \\
    \addlinespace[3pt]
    \textbf{Block 2:} Bound convergence \& stagnation (right) & Bound-update event stream $(t, \text{nodes}, p(t), d(t), \gamma(t))$ + terminal solve time $T$ and $\mathrm{PDI}$ & \texttt{result}, \texttt{delta\_vs\_parent}, \texttt{gap\_trajectory}, $S_P$, $S_D$ & Paired gains vs.\ $\sigma_0$ and $\sigma_{\text{par}}$; progress snapshots at $1\%, 5\%, 25\%, 50\%, 100\%$ of time limit; stagnation shares $(S_P, S_D)$. Answers: \emph{does search stall from scarce early incumbents ($S_P$ high) or flat dual bounds ($S_D$ high)?} \\
    \addlinespace[3pt]
    \textbf{Block 3:} Custom rule \& component execution stats (bottom-left) & Phase-switch rule trigger counters and custom Python component \texttt{.statistics} dictionaries & \texttt{plugin\_activity\_summary}, \texttt{activity\_warnings} & Rule triggers (\texttt{trig}), window reversions (\texttt{rev}), and Python callback calls, active decisions (vs.\ deferring to SCIP), and \texttt{callback\_seconds}. Answers: \emph{was an edit genuinely tested, never executed (\texttt{trig=0}) due to strict thresholds, or slowed by Python overhead?} \\
    \bottomrule
  \end{tabular}
\end{table}

\begin{schemaBox}{Template C.1 --- Global Three-Block Behavior Summary (Input to Module Selection)}
# ==============================================================================
# [Block 1] Ten-Module One-Line Effort-Yield Digest (
# ==============================================================================
module_bottlenecks:
  presolve:          "t=<sec>(<pct>
  separation:        "t=<sec>(<pct>
  cut_management:    "pool_t=<sec>(<pct>
  cut_selection:     "calls=<rounds>, sel=<selected>/<candidates>(<pct>
  heuristics:        "t=<sec>(<pct>
  branching:         "sb_t=<sec>(<pct>
  lp:                "node_lp_t=<sec>(<pct>
  propagation:       "t=<sec>(<pct>
  conflict_analysis: "t=<sec>(<pct>
  node_selection:    "nodes=<focused>, left=<open_nodes>, depth=<max_depth>, dual_stag=<S_D>

# ==============================================================================
# [Block 2] Paired Outcomes, Marginal Delta vs. Parent, and 5-Quantile Trajectory
# ==============================================================================
result:
  baseline_mean_time_s: <float>   # Default configuration sigma_0 mean solve time (s)
  mean_time_s:          <float>   # Current parent strategy sigma_par mean solve time (s)
  time_impr_pct:        <float>   # Relative solve-time improvement over sigma_0 (
  baseline_mean_pdi:    <float>   # Default configuration sigma_0 mean PDI
  mean_pdi:             <float>   # Current parent strategy sigma_par mean PDI
  pdi_impr_pct:         <float>   # Relative PDI reduction over sigma_0 (
  per_instance:                   # Paired [sigma_0, sigma_par] status/time/pdi/gap/nodes per instance
    - {status: [<str>, <str>], time_s: [<float>, <float>], pdi: [<float>, <float>], gap: [<float>, <float>], nodes: [<int>, <int>]}

delta_vs_parent:                  # Marginal change of sigma_par relative to its own parent
  {delta_parent_time_s: <float>, delta_parent_pdi: <float>, delta_parent_time_impr_pct: <float>, delta_parent_pdi_impr_pct: <float>}

gap_trajectory:                   # Cross-instance median snapshots at 1
  - {frac: 0.01, seconds: <float>, nodes: <int>, gap: <float>}
  - {frac: 0.05, seconds: <float>, nodes: <int>, gap: <float>}
  - {frac: 0.25, seconds: <float>, nodes: <int>, gap: <float>}
  - {frac: 0.50, seconds: <float>, nodes: <int>, gap: <float>}
  - {frac: 1.00, seconds: <float>, nodes: <int>, gap: <float>}

# ==============================================================================
# [Block 3] Execution Statistics of Custom Phase Rules and Python Components
# ==============================================================================
plugin_activity_summary:
  dynamic_rules: {<rule_id>: "trig=<triggers>,rev=<window_reversions>,err=<errors>"}
  scorers:       {<module>:  "calls=<calls>,dec=<active_decisions>,byp=<gate_bypasses>,err=<errors>"}
  custom:        {<module>:  {calls: <int>, successful_selections: <int>, callback_seconds: <float>}}
activity_warnings: [<zero_trigger_or_callback_warning_tags>]
\end{schemaBox}

\begin{schemaBox}{Template C.2 --- Scoped Target-Module Sub-Solver Contrast (Input to Candidate Synthesis)}
# Expanded exclusively for the 1-3 bottleneck modules M_edit selected during module selection:
target_module_evidence:
  modules:
    <selected_module_m>:
      metrics_baseline_vs_parent:       # Left: default sigma_0 median; Right: parent sigma_par median
        <module_metric_1>: [<baseline_val>, <parent_val>]
        <module_metric_2>: [<baseline_val>, <parent_val>]
      parent_top_subcomponents:         # Top-5 built-in sub-solvers by runtime under parent sigma_par
        <subsolver_name_1>:
          seconds:          <float>     # Cumulative wall-clock time spent in this built-in routine
          calls:            <int>       # Total invocations
          applied_or_found: <int>       # Cuts admitted to LP (separators) or incumbents found (heuristics)
          yield_ratio:      <float>     # Cut application ratio or best-incumbent updates
      baseline_top_subcomponents:       # Corresponding Top-5 built-in sub-solvers under default sigma_0
        <subsolver_name_1>: {...}
  plugin_activity: <execution_stats_for_selected_modules>
\end{schemaBox}

\subsection{SCIP Parameter Spaces}
\label{app:param_catalog}

This subsection lists the two standardized \texttt{SCIP 10.0.2} parameter spaces used by the parameter-configuration baselines (\texttt{SMAC 7D/136D}, \texttt{GP-BO 7D/136D}) and LLM search methods in \cref{sec:experiments,app:experiments}:
(1)~the $7$-dimensional global control space (\cref{tab:app_7d_space}), and
(2)~the $136$-dimensional ten-module native parameter catalog paired with $4$ top-level macro presets (\cref{tab:app_136d_space}).
Every parameter name and candidate domain is verified against \texttt{SCIP 10.0.2}, excluding time limits (\texttt{limits/*}), numerical tolerances (\texttt{numerics/*}), and threading parameters (\texttt{parallel/*}, \texttt{lp/threads}).

\textbf{1. $7$-Dimensional Global Control Space.}\label{app:param_7d}
\Cref{tab:app_7d_space} specifies the $7$ discrete global controls searched by \texttt{SMAC (7D)} and \texttt{GP-BO (7D)}, spanning $4 \times 3 \times 4 \times 4 \times 4 \times 5 \times 7 = 26{,}880$ discrete combinations (where \texttt{DEFAULT} leaves the corresponding \texttt{SCIP 10.0.2} setting unchanged).

\begin{table}[!htbp]
  \centering
  \caption{Complete specification of the $7$-dimensional global SCIP control parameter space ($26{,}880$ discrete combinations).}
  \label{tab:app_7d_space}
  \scriptsize
  \setlength{\tabcolsep}{4pt}
  \renewcommand{\arraystretch}{1.18}
  \begin{tabular}{cp{0.14\textwidth}p{0.22\textwidth}p{0.25\textwidth}p{0.28\textwidth}}
    \toprule
    \textbf{\#} & \textbf{Control Variable} & \textbf{Mapped SCIP Parameter / API} & \textbf{Candidate Domain (\texttt{DEFAULT} = Unchanged)} & \textbf{Functional Role} \\
    \midrule
    1 & \texttt{emphasis} & \texttt{model.setEmphasis(...)} & \{\texttt{DEFAULT}, \texttt{COUNTER}, \texttt{FEASIBILITY}, \texttt{OPTIMALITY}\} & Global solver emphasis preset \\
    2 & \texttt{heuristics} & Batch-sets \texttt{heuristics/<h>/freq} across $19$ heuristics & \{\texttt{DEFAULT}, \texttt{OFF} ($-1$), \texttt{AGGRESSIVE} ($1$)\} & Jointly toggles $19$ built-in primal heuristics: \texttt{coefdiving}, \texttt{crossover}, \texttt{feaspump}, \texttt{fracdiving}, \texttt{guideddiving}, \texttt{linesearchdiving}, \texttt{objpscostdiving}, \texttt{pscostdiving}, \texttt{rens}, \texttt{rins}, \texttt{rootsoldiving}, \texttt{rounding}, \texttt{shifting}, \texttt{undercover}, \texttt{veclendiving}, \texttt{alns}, \texttt{mutation}, \texttt{reoptsols}, \texttt{trivialnegation} \\
    3 & \texttt{tree\_sep\_rounds} & \texttt{separating/\allowbreak{}maxrounds} & \{\texttt{DEFAULT}, \texttt{0}, \texttt{5}, \texttt{20}\} & Maximum cut-separation rounds per in-tree node (depth $\ge 1$) \\
    4 & \texttt{root\_sep\_rounds} & \texttt{separating/\allowbreak{}maxroundsroot} & \{\texttt{DEFAULT}, \texttt{0}, \texttt{50}, \texttt{200}\} & Maximum cut-separation rounds at the root node \\
    5 & \texttt{presolve\_rounds} & \texttt{presolving/\allowbreak{}maxrounds} & \{\texttt{DEFAULT}, \texttt{0}, \texttt{10}, \texttt{500}\} & Global presolving round cap ($0$ disables presolving) \\
    6 & \texttt{lp\_algorithm} & \texttt{lp/\allowbreak{}initalgorithm} \& \texttt{lp/\allowbreak{}resolvealgorithm} & \{\texttt{DEFAULT}, \texttt{s}, \texttt{p}, \texttt{d}, \texttt{b}\} & Initial and resolve LP algorithms (automatic \texttt{s}, primal simplex \texttt{p}, dual simplex \texttt{d}, barrier \texttt{b}; barrier uses \texttt{d} on resolve) \\
    7 & \texttt{branching\_rule} & \texttt{branching/<rule>/\allowbreak{}priority} $= 10^6$ & \{\texttt{DEFAULT}, \texttt{relpscost}, \texttt{pscost}, \texttt{fullstrong}, \texttt{mostinf}, \texttt{inference}, \texttt{random}\} & Elevates the selected built-in branching rule priority to take over variable branching \\
    \bottomrule
  \end{tabular}
\end{table}

\textbf{2. $136$-Dimensional Ten-Module Native Parameter Catalog.}\label{app:param_136d}
\Cref{tab:app_136d_space} lists all $136$ native SCIP parameters grouped across the $10$ solver modules (Presolve $14$, Cut management $12$, Separation $17$, Cut selection $10$, Heuristics $26$, Branching $17$, Conflict analysis $15$, Propagation $13$, LP relaxation $6$, and Node selection $6$) together with the $4$ top-level macro presets (in this partition, \texttt{cut\_management} groups global separation-round caps, cut-admission budgets, and cut-pool aging controls under SCIP's \texttt{separating/*} namespace, whereas \texttt{separation} groups the $17$ individual cut-generator frequencies \texttt{separating/<sep>/freq}).
\texttt{SMAC (136D)}, \texttt{GP-BO (136D)}, and the parameter-only ablation \texttt{B2} (\cref{tab:main_ablation}, with $\rho_m = \varnothing$ and $\pi_m = \varnothing$) optimize strictly over this discrete $136$-parameter $+$ $4$-macro grid, ensuring an identical parameter domain when comparing trace-guided tree search against black-box surrogates. In full TRACE (and \texttt{B3}), Stage~2 loads reference entries only for the $1$--$3$ selected modules (extending \cref{tab:app_136d_space} with built-in branching-rule priorities \texttt{branching/<rule>/priority} and LP algorithm selectors \texttt{lp/initalgorithm}, \texttt{lp/resolvealgorithm}) into the candidate-synthesis prompt (\cref{app:prompt_proposer}) and validates any type-admissible \texttt{SCIP 10.0.2} setting outside protected namespaces.

{\scriptsize
\setlength{\tabcolsep}{4pt}
\renewcommand{\arraystretch}{1.14}
\begin{longtable}{p{0.15\textwidth}p{0.28\textwidth}p{0.21\textwidth}p{0.28\textwidth}}
  \caption{Complete $136$-dimensional ten-module native SCIP parameter catalog and $4$ top-level macro presets.}
  \label{tab:app_136d_space} \\
  \toprule
  \textbf{Module (Count)} & \textbf{SCIP Parameter} & \textbf{Candidate Values} & \textbf{Functional Description} \\
  \midrule
  \endfirsthead
  \multicolumn{4}{l}{\scriptsize\itshape \Cref{tab:app_136d_space} (continued from previous page)} \\
  \toprule
  \textbf{Module (Count)} & \textbf{SCIP Parameter} & \textbf{Candidate Values} & \textbf{Functional Description} \\
  \midrule
  \endhead
  \midrule
  \multicolumn{4}{r}{\scriptsize\itshape (Continued on next page)} \\
  \endfoot
  \bottomrule
  \endlastfoot
    Macro presets ($4$) & \texttt{macro:emphasis} & \{\texttt{DEFAULT}, \texttt{EASYCIP}, \texttt{FEASIBILITY}, \texttt{OPTIMALITY}, \texttt{HARDLP}, \texttt{COUNTER}, \texttt{PHASEFEAS}, \texttt{PHASEIMPROVE}, \texttt{PHASEPROOF}, \texttt{BENCHMARK}\} & Global search emphasis preset (\texttt{model.setEmphasis}) \\
     & \texttt{macro:presolving} & \{\texttt{DEFAULT}, \texttt{FAST}, \texttt{AGGRESSIVE}, \texttt{OFF}\} & Global presolving aggressiveness preset (\texttt{model.setPresolve}) \\
     & \texttt{macro:separating} & \{\texttt{DEFAULT}, \texttt{FAST}, \texttt{AGGRESSIVE}, \texttt{OFF}\} & Global cut-separation aggressiveness preset (\texttt{model.setSeparating}) \\
     & \texttt{macro:heuristics} & \{\texttt{DEFAULT}, \texttt{FAST}, \texttt{AGGRESSIVE}, \texttt{OFF}\} & Global primal-heuristic aggressiveness preset (\texttt{model.setHeuristics}) \\
    \midrule
    Presolve ($14$) & \texttt{presolving/\allowbreak{}maxrounds} & \{\texttt{-1}, \texttt{0}, \texttt{1}, \texttt{2}, \texttt{3}, \texttt{5}, \texttt{10}, \texttt{20}, \texttt{50}, \texttt{100}\} & Global presolving round limit (-1 unlimited, 0 disabled) \\
     & \texttt{presolving/\allowbreak{}abortfac} & \{\texttt{0.0}, \texttt{0.0002}, \texttt{0.0008}, \texttt{0.002}, \texttt{0.01}\} & Minimum reduction ratio before aborting presolve \\
     & \texttt{presolving/\allowbreak{}donotaggr} & \{\texttt{False}, \texttt{True}\} & Forbid simple variable aggregation in presolve \\
     & \texttt{presolving/\allowbreak{}donotmultaggr} & \{\texttt{False}, \texttt{True}\} & Forbid multi-aggregation of variables in presolve \\
     & \texttt{presolving/\allowbreak{}domcol/\allowbreak{}maxrounds} & \{\texttt{-1}, \texttt{0}, \texttt{1}, \texttt{2}, \texttt{3}, \texttt{5}, \texttt{10}, \texttt{20}, \texttt{50}, \texttt{100}\} & Dominated-column presolver round limit \\
     & \texttt{presolving/\allowbreak{}domcol/\allowbreak{}predbndstr} & \{\texttt{False}, \texttt{True}\} & Enable predicated bound strengthening in domcol \\
     & \texttt{presolving/\allowbreak{}dualcomp/\allowbreak{}maxrounds} & \{\texttt{-1}, \texttt{0}, \texttt{1}, \texttt{2}, \texttt{3}, \texttt{5}, \texttt{10}, \texttt{20}, \texttt{50}, \texttt{100}\} & Dual compensation presolver round limit \\
     & \texttt{presolving/\allowbreak{}dualinfer/\allowbreak{}maxrounds} & \{\texttt{-1}, \texttt{0}, \texttt{1}, \texttt{2}, \texttt{3}, \texttt{5}, \texttt{10}, \texttt{20}, \texttt{50}, \texttt{100}\} & Dual inference presolver round limit \\
     & \texttt{presolving/\allowbreak{}dualsparsify/\allowbreak{}maxrounds} & \{\texttt{-1}, \texttt{0}, \texttt{1}, \texttt{2}, \texttt{3}, \texttt{5}, \texttt{10}, \texttt{20}, \texttt{50}, \texttt{100}\} & Dual sparsification presolver round limit \\
     & \texttt{presolving/\allowbreak{}gateextraction/\allowbreak{}maxrounds} & \{\texttt{-1}, \texttt{0}, \texttt{1}, \texttt{2}, \texttt{3}, \texttt{5}, \texttt{10}, \texttt{20}, \texttt{50}, \texttt{100}\} & Logic gate extraction presolver round limit \\
     & \texttt{presolving/\allowbreak{}implics/\allowbreak{}maxrounds} & \{\texttt{-1}, \texttt{0}, \texttt{1}, \texttt{2}, \texttt{3}, \texttt{5}, \texttt{10}, \texttt{20}, \texttt{50}, \texttt{100}\} & Implication graph presolver round limit \\
     & \texttt{presolving/\allowbreak{}redvub/\allowbreak{}maxrounds} & \{\texttt{-1}, \texttt{0}, \texttt{1}, \texttt{2}, \texttt{3}, \texttt{5}, \texttt{10}, \texttt{20}, \texttt{50}, \texttt{100}\} & Redundant variable upper bound presolver round limit \\
     & \texttt{presolving/\allowbreak{}sparsify/\allowbreak{}maxrounds} & \{\texttt{-1}, \texttt{0}, \texttt{1}, \texttt{2}, \texttt{3}, \texttt{5}, \texttt{10}, \texttt{20}, \texttt{50}, \texttt{100}\} & Constraint sparsification presolver round limit \\
     & \texttt{presolving/\allowbreak{}tworowbnd/\allowbreak{}maxrounds} & \{\texttt{-1}, \texttt{0}, \texttt{1}, \texttt{2}, \texttt{3}, \texttt{5}, \texttt{10}, \texttt{20}, \texttt{50}, \texttt{100}\} & Two-row bound tightening presolver round limit \\
    \midrule
    Cut management ($12$) & \texttt{separating/\allowbreak{}maxrounds} & \{\texttt{-1}, \texttt{0}, \texttt{1}, \texttt{2}, \texttt{3}, \texttt{5}, \texttt{10}, \texttt{20}, \texttt{50}, \texttt{100}\} & Max separation rounds per local tree node \\
     & \texttt{separating/\allowbreak{}maxroundsroot} & \{\texttt{-1}, \texttt{0}, \texttt{1}, \texttt{2}, \texttt{3}, \texttt{5}, \texttt{10}, \texttt{20}, \texttt{50}, \texttt{100}\} & Max separation rounds at the root node \\
     & \texttt{separating/\allowbreak{}maxcuts} & \{\texttt{0}, \texttt{20}, \texttt{32}, \texttt{50}, \texttt{100}, \texttt{200}, \texttt{500}\} & Max cuts added per tree separation round \\
     & \texttt{separating/\allowbreak{}maxcutsroot} & \{\texttt{0}, \texttt{50}, \texttt{100}, \texttt{300}, \texttt{500}, \texttt{1000}, \texttt{2000}, \texttt{4000}\} & Max cuts added per root separation round \\
     & \texttt{separating/\allowbreak{}maxcutsgenfactor} & \{\texttt{0.5}, \texttt{1.0}, \texttt{2.0}, \texttt{4.0}\} & Generated cut pool factor at tree nodes \\
     & \texttt{separating/\allowbreak{}maxcutsrootgenfactor} & \{\texttt{0.5}, \texttt{1.0}, \texttt{2.0}, \texttt{4.0}\} & Generated cut pool factor at root \\
     & \texttt{separating/\allowbreak{}maxstallrounds} & \{\texttt{-1}, \texttt{0}, \texttt{1}, \texttt{2}, \texttt{3}, \texttt{5}, \texttt{10}, \texttt{20}, \texttt{50}, \texttt{100}\} & Max tree separation stalling rounds without dual gain \\
     & \texttt{separating/\allowbreak{}maxstallroundsroot} & \{\texttt{-1}, \texttt{0}, \texttt{1}, \texttt{2}, \texttt{3}, \texttt{5}, \texttt{10}, \texttt{20}, \texttt{50}, \texttt{100}\} & Max root separation stalling rounds without dual gain \\
     & \texttt{separating/\allowbreak{}maxbounddist} & \{\texttt{0.0}, \texttt{0.25}, \texttt{0.5}, \texttt{0.75}, \texttt{1.0}\} & Max relative bound distance of nodes eligible for cuts \\
     & \texttt{separating/\allowbreak{}minefficacy} & \{\texttt{1e-05}, \texttt{5e-05}, \texttt{0.0001}, \texttt{0.0005}, \texttt{0.001}\} & Minimum cut efficacy in local tree nodes \\
     & \texttt{separating/\allowbreak{}minefficacyroot} & \{\texttt{1e-05}, \texttt{5e-05}, \texttt{0.0001}, \texttt{0.0005}, \texttt{0.001}\} & Minimum cut efficacy at the root node \\
     & \texttt{separating/\allowbreak{}poolfreq} & \{\texttt{-1}, \texttt{0}, \texttt{1}, \texttt{2}, \texttt{5}, \texttt{10}, \texttt{20}, \texttt{50}\} & Global cut-pool separation frequency \\
    \midrule
    Separation ($17$) & \texttt{separating/\allowbreak{}gomory/\allowbreak{}freq} & \{\texttt{-1}, \texttt{0}, \texttt{1}, \texttt{2}, \texttt{5}, \texttt{10}, \texttt{20}, \texttt{50}\} & Gomory mixed-integer cut separator frequency \\
     & \texttt{separating/\allowbreak{}gomorymi/\allowbreak{}freq} & \{\texttt{-1}, \texttt{0}, \texttt{1}, \texttt{2}, \texttt{5}, \texttt{10}, \texttt{20}, \texttt{50}\} & Gomory MI tableau separator frequency \\
     & \texttt{separating/\allowbreak{}cmir/\allowbreak{}freq} & \{\texttt{-1}, \texttt{0}, \texttt{1}, \texttt{2}, \texttt{5}, \texttt{10}, \texttt{20}, \texttt{50}\} & Complemented MIR cut separator frequency \\
     & \texttt{separating/\allowbreak{}flowcover/\allowbreak{}freq} & \{\texttt{-1}, \texttt{0}, \texttt{1}, \texttt{2}, \texttt{5}, \texttt{10}, \texttt{20}, \texttt{50}\} & Generalized flow-cover cut separator frequency \\
     & \texttt{separating/\allowbreak{}knapsackcover/\allowbreak{}freq} & \{\texttt{-1}, \texttt{0}, \texttt{1}, \texttt{2}, \texttt{5}, \texttt{10}, \texttt{20}, \texttt{50}\} & Lifted knapsack-cover cut separator frequency \\
     & \texttt{separating/\allowbreak{}zerohalf/\allowbreak{}freq} & \{\texttt{-1}, \texttt{0}, \texttt{1}, \texttt{2}, \texttt{5}, \texttt{10}, \texttt{20}, \texttt{50}\} & \{0, 1/2\}-Chvatal-Gomory cut separator frequency \\
     & \texttt{separating/\allowbreak{}aggregation/\allowbreak{}freq} & \{\texttt{-1}, \texttt{0}, \texttt{1}, \texttt{2}, \texttt{5}, \texttt{10}, \texttt{20}, \texttt{50}\} & CMIR row-aggregation separator frequency \\
     & \texttt{separating/\allowbreak{}clique/\allowbreak{}freq} & \{\texttt{-1}, \texttt{0}, \texttt{1}, \texttt{2}, \texttt{5}, \texttt{10}, \texttt{20}, \texttt{50}\} & Clique-table conflict cut separator frequency \\
     & \texttt{separating/\allowbreak{}impliedbounds/\allowbreak{}freq} & \{\texttt{-1}, \texttt{0}, \texttt{1}, \texttt{2}, \texttt{5}, \texttt{10}, \texttt{20}, \texttt{50}\} & Implied-bound cut separator frequency \\
     & \texttt{separating/\allowbreak{}strongcg/\allowbreak{}freq} & \{\texttt{-1}, \texttt{0}, \texttt{1}, \texttt{2}, \texttt{5}, \texttt{10}, \texttt{20}, \texttt{50}\} & Strong Chvatal-Gomory separator frequency \\
     & \texttt{separating/\allowbreak{}mixing/\allowbreak{}freq} & \{\texttt{-1}, \texttt{0}, \texttt{1}, \texttt{2}, \texttt{5}, \texttt{10}, \texttt{20}, \texttt{50}\} & Variable-bound mixing cut separator frequency \\
     & \texttt{separating/\allowbreak{}mcf/\allowbreak{}freq} & \{\texttt{-1}, \texttt{0}, \texttt{1}, \texttt{2}, \texttt{5}, \texttt{10}, \texttt{20}, \texttt{50}\} & Multi-commodity-flow network separator frequency \\
     & \texttt{separating/\allowbreak{}oddcycle/\allowbreak{}freq} & \{\texttt{-1}, \texttt{0}, \texttt{1}, \texttt{2}, \texttt{5}, \texttt{10}, \texttt{20}, \texttt{50}\} & Odd-hole conflict cycle separator frequency \\
     & \texttt{separating/\allowbreak{}disjunctive/\allowbreak{}freq} & \{\texttt{-1}, \texttt{0}, \texttt{1}, \texttt{2}, \texttt{5}, \texttt{10}, \texttt{20}, \texttt{50}\} & Split disjunctive cut separator frequency \\
     & \texttt{separating/\allowbreak{}rapidlearning/\allowbreak{}freq} & \{\texttt{-1}, \texttt{0}, \texttt{1}, \texttt{2}, \texttt{5}, \texttt{10}, \texttt{20}, \texttt{50}\} & Rapid-learning conflict/inferential separator frequency \\
     & \texttt{separating/\allowbreak{}rlt/\allowbreak{}freq} & \{\texttt{-1}, \texttt{0}, \texttt{1}, \texttt{2}, \texttt{5}, \texttt{10}, \texttt{20}, \texttt{50}\} & Reformulation-linearization technique (RLT) cut frequency \\
     & \texttt{separating/\allowbreak{}flower/\allowbreak{}freq} & \{\texttt{-1}, \texttt{0}, \texttt{1}, \texttt{2}, \texttt{5}, \texttt{10}, \texttt{20}, \texttt{50}\} & Flower/hypergraph overlap cut separator frequency \\
    \midrule
    Cut selection ($10$) & \texttt{cutselection/\allowbreak{}hybrid/\allowbreak{}efficacyweight} & \{\texttt{0.5}, \texttt{0.75}, \texttt{1.0}, \texttt{1.5}, \texttt{2.0}\} & Hybrid cut selector weight on efficacy \\
     & \texttt{cutselection/\allowbreak{}hybrid/\allowbreak{}intsupportweight} & \{\texttt{0.0}, \texttt{0.05}, \texttt{0.1}, \texttt{0.25}, \texttt{0.5}\} & Hybrid cut selector weight on integer support \\
     & \texttt{cutselection/\allowbreak{}hybrid/\allowbreak{}objparalweight} & \{\texttt{0.0}, \texttt{0.05}, \texttt{0.1}, \texttt{0.25}, \texttt{0.5}\} & Hybrid cut selector weight on objective parallelism \\
     & \texttt{cutselection/\allowbreak{}hybrid/\allowbreak{}minortho} & \{\texttt{0.5}, \texttt{0.7}, \texttt{0.8}, \texttt{0.9}, \texttt{0.95}\} & Minimum pairwise cut orthogonality in tree \\
     & \texttt{cutselection/\allowbreak{}hybrid/\allowbreak{}minorthoroot} & \{\texttt{0.5}, \texttt{0.7}, \texttt{0.8}, \texttt{0.9}, \texttt{0.95}\} & Minimum pairwise cut orthogonality at root \\
     & \texttt{cutselection/\allowbreak{}ensemble/\allowbreak{}priority} & \{\texttt{7000}, \texttt{8500}\} & Ensemble cut selector priority (8500 preempts hybrid=8000) \\
     & \texttt{cutselection/\allowbreak{}ensemble/\allowbreak{}maxcuts} & \{\texttt{50}, \texttt{100}, \texttt{200}, \texttt{500}\} & Max cuts selected per round by ensemble selector \\
     & \texttt{cutselection/\allowbreak{}dynamic/\allowbreak{}priority} & \{\texttt{7000}, \texttt{8500}\} & Dynamic cut selector priority (8500 preempts hybrid=8000) \\
     & \texttt{cutselection/\allowbreak{}dynamic/\allowbreak{}mingain} & \{\texttt{0.0}, \texttt{0.005}, \texttt{0.01}, \texttt{0.025}, \texttt{0.05}\} & Minimum LP dual gain threshold in dynamic cut selector \\
     & \texttt{cutselection/\allowbreak{}dynamic/\allowbreak{}minortho} & \{\texttt{0.5}, \texttt{0.7}, \texttt{0.8}, \texttt{0.9}, \texttt{0.95}\} & Minimum orthogonality in dynamic cut selector \\
    \midrule
    Heuristics ($26$) & \texttt{heuristics/\allowbreak{}rins/\allowbreak{}freq} & \{\texttt{-1}, \texttt{0}, \texttt{1}, \texttt{2}, \texttt{5}, \texttt{10}, \texttt{15}, \texttt{20}, \texttt{50}\} & Relaxation induced neighborhood search (RINS) frequency \\
     & \texttt{heuristics/\allowbreak{}rens/\allowbreak{}freq} & \{\texttt{-1}, \texttt{0}, \texttt{1}, \texttt{2}, \texttt{5}, \texttt{10}, \texttt{20}, \texttt{50}\} & Relaxation enforced neighborhood search (RENS) frequency \\
     & \texttt{heuristics/\allowbreak{}alns/\allowbreak{}freq} & \{\texttt{-1}, \texttt{0}, \texttt{1}, \texttt{2}, \texttt{5}, \texttt{10}, \texttt{20}, \texttt{50}\} & Adaptive large neighborhood search (ALNS) frequency \\
     & \texttt{heuristics/\allowbreak{}feaspump/\allowbreak{}freq} & \{\texttt{-1}, \texttt{0}, \texttt{1}, \texttt{2}, \texttt{5}, \texttt{10}, \texttt{20}, \texttt{50}\} & Objective feasibility pump heuristic frequency \\
     & \texttt{heuristics/\allowbreak{}rounding/\allowbreak{}freq} & \{\texttt{-1}, \texttt{0}, \texttt{1}, \texttt{2}, \texttt{5}, \texttt{10}, \texttt{20}, \texttt{50}\} & LP fractional rounding withlocks heuristic frequency \\
     & \texttt{heuristics/\allowbreak{}oneopt/\allowbreak{}freq} & \{\texttt{-1}, \texttt{0}, \texttt{1}, \texttt{2}, \texttt{5}, \texttt{10}, \texttt{20}, \texttt{50}\} & Single-variable 1-opt incumbent improvement frequency \\
     & \texttt{heuristics/\allowbreak{}localbranching/\allowbreak{}freq} & \{\texttt{-1}, \texttt{0}, \texttt{1}, \texttt{2}, \texttt{5}, \texttt{10}, \texttt{20}, \texttt{50}\} & Hamming-ball local-branching LNS frequency \\
     & \texttt{heuristics/\allowbreak{}crossover/\allowbreak{}freq} & \{\texttt{-1}, \texttt{0}, \texttt{1}, \texttt{2}, \texttt{5}, \texttt{10}, \texttt{15}, \texttt{20}, \texttt{50}\} & Solution pool crossover LNS heuristic frequency \\
     & \texttt{heuristics/\allowbreak{}dins/\allowbreak{}freq} & \{\texttt{-1}, \texttt{0}, \texttt{1}, \texttt{2}, \texttt{5}, \texttt{10}, \texttt{20}, \texttt{50}\} & Distance induced neighborhood search (DINS) frequency \\
     & \texttt{heuristics/\allowbreak{}gins/\allowbreak{}freq} & \{\texttt{-1}, \texttt{0}, \texttt{1}, \texttt{2}, \texttt{5}, \texttt{10}, \texttt{20}, \texttt{50}\} & Graph-induced neighborhood sub-MIP heuristic frequency \\
     & \texttt{heuristics/\allowbreak{}mutation/\allowbreak{}freq} & \{\texttt{-1}, \texttt{0}, \texttt{1}, \texttt{2}, \texttt{5}, \texttt{10}, \texttt{20}, \texttt{50}\} & Random variable-fixing mutation LNS frequency \\
     & \texttt{heuristics/\allowbreak{}proximity/\allowbreak{}freq} & \{\texttt{-1}, \texttt{0}, \texttt{1}, \texttt{2}, \texttt{5}, \texttt{10}, \texttt{20}, \texttt{50}\} & Proximity-guided binary search heuristic frequency \\
     & \texttt{heuristics/\allowbreak{}trustregion/\allowbreak{}freq} & \{\texttt{-1}, \texttt{0}, \texttt{1}, \texttt{2}, \texttt{5}, \texttt{10}, \texttt{20}, \texttt{50}\} & Trust-region neighborhood sub-MIP frequency \\
     & \texttt{heuristics/\allowbreak{}adaptivediving/\allowbreak{}freq} & \{\texttt{-1}, \texttt{0}, \texttt{1}, \texttt{2}, \texttt{5}, \texttt{10}, \texttt{20}, \texttt{50}\} & Adaptive portfolio diving heuristic frequency \\
     & \texttt{heuristics/\allowbreak{}conflictdiving/\allowbreak{}freq} & \{\texttt{-1}, \texttt{0}, \texttt{1}, \texttt{2}, \texttt{5}, \texttt{10}, \texttt{20}, \texttt{50}\} & Conflict-lock guided diving heuristic frequency \\
     & \texttt{heuristics/\allowbreak{}farkasdiving/\allowbreak{}freq} & \{\texttt{-1}, \texttt{0}, \texttt{1}, \texttt{2}, \texttt{5}, \texttt{10}, \texttt{20}, \texttt{50}\} & Farkas dual-ray feasibility diving frequency \\
     & \texttt{heuristics/\allowbreak{}fracdiving/\allowbreak{}freq} & \{\texttt{-1}, \texttt{0}, \texttt{1}, \texttt{2}, \texttt{5}, \texttt{10}, \texttt{20}, \texttt{50}\} & Least-fractionality LP diving frequency \\
     & \texttt{heuristics/\allowbreak{}guideddiving/\allowbreak{}freq} & \{\texttt{-1}, \texttt{0}, \texttt{1}, \texttt{2}, \texttt{5}, \texttt{10}, \texttt{20}, \texttt{50}\} & Incumbent-guided LP diving frequency \\
     & \texttt{heuristics/\allowbreak{}objpscostdiving/\allowbreak{}freq} & \{\texttt{-1}, \texttt{0}, \texttt{1}, \texttt{2}, \texttt{5}, \texttt{10}, \texttt{20}, \texttt{50}\} & Objective pseudocost diving frequency \\
     & \texttt{heuristics/\allowbreak{}pscostdiving/\allowbreak{}freq} & \{\texttt{-1}, \texttt{0}, \texttt{1}, \texttt{2}, \texttt{5}, \texttt{10}, \texttt{20}, \texttt{50}\} & Pseudocost LP diving frequency \\
     & \texttt{heuristics/\allowbreak{}rootsoldiving/\allowbreak{}freq} & \{\texttt{-1}, \texttt{0}, \texttt{1}, \texttt{2}, \texttt{5}, \texttt{10}, \texttt{20}, \texttt{50}\} & Root LP solution diving frequency \\
     & \texttt{heuristics/\allowbreak{}lpface/\allowbreak{}freq} & \{\texttt{-1}, \texttt{0}, \texttt{1}, \texttt{2}, \texttt{5}, \texttt{10}, \texttt{15}, \texttt{20}, \texttt{50}\} & Optimal LP-face sub-MIP heuristic frequency \\
     & \texttt{heuristics/\allowbreak{}intshifting/\allowbreak{}freq} & \{\texttt{-1}, \texttt{0}, \texttt{1}, \texttt{2}, \texttt{5}, \texttt{10}, \texttt{20}, \texttt{50}\} & Integer relaxation shifting heuristic frequency \\
     & \texttt{heuristics/\allowbreak{}shifting/\allowbreak{}freq} & \{\texttt{-1}, \texttt{0}, \texttt{1}, \texttt{2}, \texttt{5}, \texttt{10}, \texttt{20}, \texttt{50}\} & Continuous/integer constraint shifting frequency \\
     & \texttt{heuristics/\allowbreak{}simplerounding/\allowbreak{}freq} & \{\texttt{-1}, \texttt{0}, \texttt{1}, \texttt{2}, \texttt{5}, \texttt{10}, \texttt{20}, \texttt{50}\} & Fast zero-LP lock rounding frequency \\
     & \texttt{heuristics/\allowbreak{}rens/\allowbreak{}maxnodes} & \{\texttt{50}, \texttt{100}, \texttt{250}, \texttt{500}, \texttt{1000}, \texttt{5000}\} & Max B\&B nodes explored inside RENS sub-MIP \\
    \midrule
    Branching ($17$) & \texttt{branching/\allowbreak{}scorefac} & \{\texttt{0.05}, \texttt{0.1}, \texttt{0.167}, \texttt{0.25}, \texttt{0.4}\} & Product/sum balance factor for child LP dual gains \\
     & \texttt{branching/\allowbreak{}preferbinary} & \{\texttt{False}, \texttt{True}\} & Prefer binary variables over general integers when branching \\
     & \texttt{branching/\allowbreak{}relpscost/\allowbreak{}maxdepth} & \{\texttt{-1}, \texttt{0}, \texttt{5}, \texttt{10}, \texttt{20}, \texttt{50}, \texttt{100}\} & Max depth to execute reliability strong branching \\
     & \texttt{branching/\allowbreak{}relpscost/\allowbreak{}maxlookahead} & \{\texttt{1}, \texttt{3}, \texttt{5}, \texttt{9}, \texttt{15}, \texttt{30}\} & Non-improving lookahead limit in strong branching \\
     & \texttt{branching/\allowbreak{}relpscost/\allowbreak{}inititer} & \{\texttt{0}, \texttt{10}, \texttt{50}, \texttt{100}, \texttt{500}, \texttt{1000}\} & Simplex iteration cap per strong-branching probe \\
     & \texttt{branching/\allowbreak{}relpscost/\allowbreak{}initcand} & \{\texttt{10}, \texttt{25}, \texttt{50}, \texttt{100}, \texttt{200}\} & Max unreliable candidates probed per node \\
     & \texttt{branching/\allowbreak{}relpscost/\allowbreak{}maxreliable} & \{\texttt{2.0}, \texttt{3.0}, \texttt{5.0}, \texttt{8.0}, \texttt{12.0}\} & Upper pseudocost observation count for reliability \\
     & \texttt{branching/\allowbreak{}relpscost/\allowbreak{}minreliable} & \{\texttt{0.5}, \texttt{1.0}, \texttt{2.0}, \texttt{3.0}\} & Lower pseudocost observation count for reliability \\
     & \texttt{branching/\allowbreak{}relpscost/\allowbreak{}usehyptestforreliability} & \{\texttt{False}, \texttt{True}\} & Use statistical hypothesis testing for reliability \\
     & \texttt{branching/\allowbreak{}relpscost/\allowbreak{}dynamiclookahead} & \{\texttt{False}, \texttt{True}\} & Dynamically adapt strong-branching lookahead budget \\
     & \texttt{branching/\allowbreak{}relpscost/\allowbreak{}dynamicweights} & \{\texttt{False}, \texttt{True}\} & Dynamically weight pseudocost vs conflict/inference scores \\
     & \texttt{branching/\allowbreak{}relpscost/\allowbreak{}degeneracyaware} & \{\texttt{0}, \texttt{1}, \texttt{2}\} & Degeneracy-aware strong-branching mode (0 off, 1/2 active) \\
     & \texttt{branching/\allowbreak{}relpscost/\allowbreak{}discountfactor} & \{\texttt{0.0}, \texttt{0.1}, \texttt{0.2}, \texttt{0.4}, \texttt{0.6}\} & Exponential decay factor for historical pseudocosts \\
     & \texttt{branching/\allowbreak{}relpscost/\allowbreak{}filtercandssym} & \{\texttt{False}, \texttt{True}\} & Filter symmetric branching candidates via orbitope/sym \\
     & \texttt{branching/\allowbreak{}relpscost/\allowbreak{}maxbdchgs} & \{\texttt{-1}, \texttt{1}, \texttt{3}, \texttt{5}, \texttt{10}, \texttt{20}\} & Max domain bound tightens extracted per SB probe \\
     & \texttt{branching/\allowbreak{}relpscost/\allowbreak{}maxbounddist} & \{\texttt{0.25}, \texttt{0.5}, \texttt{0.75}, \texttt{1.0}\} & Max relative cutoff bound distance to invoke relpscost \\
     & \texttt{branching/\allowbreak{}relpscost/\allowbreak{}sbiterquot} & \{\texttt{0.1}, \texttt{0.25}, \texttt{0.5}, \texttt{0.75}, \texttt{1.0}\} & Max strong-branching share of total node LP iterations \\
    \midrule
    Conflict analysis ($15$) & \texttt{conflict/\allowbreak{}enable} & \{\texttt{False}, \texttt{True}\} & Global enable switch for conflict analysis \\
     & \texttt{conflict/\allowbreak{}useprop} & \{\texttt{False}, \texttt{True}\} & Derive conflict clauses from propagation infeasibilities \\
     & \texttt{conflict/\allowbreak{}usesb} & \{\texttt{False}, \texttt{True}\} & Derive conflict clauses from infeasible strong-branch probes \\
     & \texttt{conflict/\allowbreak{}usepseudo} & \{\texttt{False}, \texttt{True}\} & Analyze pseudo-solution cutoff conflicts \\
     & \texttt{conflict/\allowbreak{}usegenres} & \{\texttt{False}, \texttt{True}\} & Use generalized resolution conflict analysis \\
     & \texttt{conflict/\allowbreak{}allowlocal} & \{\texttt{False}, \texttt{True}\} & Permit locally valid conflict constraints in subtrees \\
     & \texttt{conflict/\allowbreak{}separate} & \{\texttt{False}, \texttt{True}\} & Separate violated conflict clauses into LP cut pool \\
     & \texttt{conflict/\allowbreak{}repropagate} & \{\texttt{False}, \texttt{True}\} & Repropagate conflict clauses along active branch path \\
     & \texttt{conflict/\allowbreak{}maxstoresize} & \{\texttt{0}, \texttt{1000}, \texttt{5000}, \texttt{10000}, \texttt{20000}, \texttt{50000}\} & Max conflict store size before age eviction \\
     & \texttt{conflict/\allowbreak{}reconvlevels} & \{\texttt{-1}, \texttt{0}, \texttt{1}, \texttt{2}, \texttt{5}, \texttt{10}\} & Reconvergence levels tracked in conflict graph \\
     & \texttt{conflict/\allowbreak{}fuiplevels} & \{\texttt{-1}, \texttt{0}, \texttt{1}, \texttt{2}, \texttt{5}, \texttt{10}\} & First-UIP cut levels extracted per conflict \\
     & \texttt{conflict/\allowbreak{}maxconss} & \{\texttt{-1}, \texttt{0}, \texttt{5}, \texttt{10}, \texttt{20}, \texttt{50}\} & Max conflict constraints added per infeasibility event \\
     & \texttt{conflict/\allowbreak{}maxlploops} & \{\texttt{-1}, \texttt{0}, \texttt{1}, \texttt{2}, \texttt{4}, \texttt{8}\} & Max iterative LP bound-tightening conflict loops \\
     & \texttt{conflict/\allowbreak{}lpiterations} & \{\texttt{-1}, \texttt{5}, \texttt{10}, \texttt{20}, \texttt{50}, \texttt{100}\} & Simplex iterations per infeasible-LP conflict ray \\
     & \texttt{conflict/\allowbreak{}restartnum} & \{\texttt{0}, \texttt{100}, \texttt{500}, \texttt{1000}, \texttt{5000}\} & Conflict count threshold to trigger root restart \\
    \midrule
    Propagation ($13$) & \texttt{propagating/\allowbreak{}maxrounds} & \{\texttt{-1}, \texttt{0}, \texttt{1}, \texttt{2}, \texttt{3}, \texttt{5}, \texttt{10}, \texttt{20}, \texttt{50}, \texttt{100}\} & Max domain propagation rounds at local tree nodes \\
     & \texttt{propagating/\allowbreak{}maxroundsroot} & \{\texttt{-1}, \texttt{0}, \texttt{1}, \texttt{2}, \texttt{3}, \texttt{5}, \texttt{10}, \texttt{20}, \texttt{50}, \texttt{100}, \texttt{1000}\} & Max domain propagation rounds at root \\
     & \texttt{propagating/\allowbreak{}abortoncutoff} & \{\texttt{False}, \texttt{True}\} & Stop remaining propagators immediately upon node cutoff \\
     & \texttt{propagating/\allowbreak{}obbt/\allowbreak{}freq} & \{\texttt{-1}, \texttt{0}, \texttt{1}, \texttt{2}, \texttt{5}, \texttt{10}, \texttt{20}, \texttt{50}\} & Optimization-based bound tightening (OBBT) LP propagator freq \\
     & \texttt{propagating/\allowbreak{}pseudoobj/\allowbreak{}freq} & \{\texttt{-1}, \texttt{0}, \texttt{1}, \texttt{2}, \texttt{5}, \texttt{10}, \texttt{20}, \texttt{50}\} & Objective bound domain propagation frequency \\
     & \texttt{propagating/\allowbreak{}redcost/\allowbreak{}freq} & \{\texttt{-1}, \texttt{0}, \texttt{1}, \texttt{2}, \texttt{5}, \texttt{10}, \texttt{20}, \texttt{50}\} & LP reduced-cost variable fixing propagator frequency \\
     & \texttt{propagating/\allowbreak{}rootredcost/\allowbreak{}freq} & \{\texttt{-1}, \texttt{0}, \texttt{1}, \texttt{2}, \texttt{5}, \texttt{10}, \texttt{20}, \texttt{50}\} & Root reduced-cost tightening frequency \\
     & \texttt{propagating/\allowbreak{}probing/\allowbreak{}freq} & \{\texttt{-1}, \texttt{0}, \texttt{1}, \texttt{2}, \texttt{5}, \texttt{10}, \texttt{20}, \texttt{50}\} & Tentative binary fixing probing propagator frequency \\
     & \texttt{propagating/\allowbreak{}genvbounds/\allowbreak{}freq} & \{\texttt{-1}, \texttt{0}, \texttt{1}, \texttt{2}, \texttt{5}, \texttt{10}, \texttt{20}, \texttt{50}\} & Generalized variable-bound propagator frequency \\
     & \texttt{propagating/\allowbreak{}vbounds/\allowbreak{}freq} & \{\texttt{-1}, \texttt{0}, \texttt{1}, \texttt{2}, \texttt{5}, \texttt{10}, \texttt{20}, \texttt{50}\} & Variable-bound graph topological propagator frequency \\
     & \texttt{propagating/\allowbreak{}dualfix/\allowbreak{}freq} & \{\texttt{-1}, \texttt{0}, \texttt{1}, \texttt{2}, \texttt{5}, \texttt{10}, \texttt{20}, \texttt{50}\} & Dual objective-lock variable fixing frequency \\
     & \texttt{propagating/\allowbreak{}symmetry/\allowbreak{}freq} & \{\texttt{-1}, \texttt{0}, \texttt{1}, \texttt{2}, \texttt{5}, \texttt{10}, \texttt{20}, \texttt{50}\} & Symmetry orbital/lexicographic propagation frequency \\
     & \texttt{propagating/\allowbreak{}probing/\allowbreak{}maxdepth} & \{\texttt{-1}, \texttt{0}, \texttt{5}, \texttt{10}, \texttt{20}, \texttt{50}, \texttt{100}\} & Max tree depth where probing propagation runs \\
    \midrule
    LP relaxation ($6$) & \texttt{lp/\allowbreak{}solvefreq} & \{\texttt{-1}, \texttt{0}, \texttt{1}, \texttt{2}, \texttt{5}, \texttt{10}, \texttt{20}, \texttt{50}\} & Node LP relaxation solve frequency (-1 never, 1 every node, k periodic) \\
     & \texttt{lp/\allowbreak{}solvedepth} & \{\texttt{-1}, \texttt{0}, \texttt{5}, \texttt{10}, \texttt{50}, \texttt{100}\} & Max tree depth at which node LP relaxations are solved \\
     & \texttt{lp/\allowbreak{}resolveiterfac} & \{\texttt{-1.0}, \texttt{0.25}, \texttt{0.5}, \texttt{1.0}, \texttt{2.0}\} & Iteration cap factor relative to root LP for node reopt \\
     & \texttt{lp/\allowbreak{}resolveitermin} & \{\texttt{100}, \texttt{250}, \texttt{500}, \texttt{1000}, \texttt{2000}, \texttt{5000}\} & Minimum simplex iterations allowed when \texttt{resolveiterfac} $> 0$ \\
     & \texttt{lp/\allowbreak{}fastmip} & \{\texttt{0}, \texttt{1}\} & Simplex fast-MIP abort/pricing mode (0 standard, 1 fast) \\
     & \texttt{lp/\allowbreak{}presolving} & \{\texttt{False}, \texttt{True}\} & Enable internal LP solver presolving during initial LPs \\
    \midrule
    Node selection ($6$) & \texttt{nodeselection/\allowbreak{}estimate/\allowbreak{}bestnodefreq} & \{\texttt{0}, \texttt{5}, \texttt{10}, \texttt{50}, \texttt{100}, \texttt{500}, \texttt{1000}\} & Periodic best-lower-bound node selection interval in estimate \\
     & \texttt{nodeselection/\allowbreak{}estimate/\allowbreak{}minplungedepth} & \{\texttt{-1}, \texttt{0}, \texttt{5}, \texttt{10}, \texttt{20}, \texttt{50}, \texttt{100}\} & Minimum depth-first plunging depth before switching node \\
     & \texttt{nodeselection/\allowbreak{}estimate/\allowbreak{}maxplungedepth} & \{\texttt{-1}, \texttt{0}, \texttt{5}, \texttt{10}, \texttt{20}, \texttt{50}, \texttt{100}\} & Maximum depth-first plunging depth before backtracking \\
     & \texttt{nodeselection/\allowbreak{}estimate/\allowbreak{}maxplungequot} & \{\texttt{0.05}, \texttt{0.1}, \texttt{0.25}, \texttt{0.5}, \texttt{1.0}\} & Max relative dual bound gap allowed during plunging \\
     & \texttt{nodeselection/\allowbreak{}hybridestim/\allowbreak{}bestnodefreq} & \{\texttt{0}, \texttt{10}, \texttt{100}, \texttt{500}, \texttt{1000}, \texttt{2000}\} & Best-bound selection interval in hybridestim selector \\
     & \texttt{nodeselection/\allowbreak{}hybridestim/\allowbreak{}estimweight} & \{\texttt{0.0}, \texttt{0.05}, \texttt{0.1}, \texttt{0.25}, \texttt{0.5}\} & Best-estimate vs best-bound weight in hybridestim \\
\end{longtable}
}

%% file: sections/appendix/d_profile.tex
\clearpage
\section{Problem Profiling and Cross-Problem Retrieval}
\label{app:profile}

This appendix specifies the $76$-dimensional problem profile $\phi(\mathcal{D}) = [\phi_{\text{stat}}(\mathcal{D}); \phi_{\text{dyn}}(\mathcal{D})]$ used for cross-problem matching and retrieval in \cref{sec:method_profile,sec:method_transfer}, covering the $19$ static and $57$ behavioral feature definitions (\cref{app:profile_tables}), feature scaling and module-wise distance aggregation (\cref{app:iqr_aggregation}), and the target-problem regimes used in cross-problem evaluation (\cref{app:regime_rules}). Intra-problem behavior summaries $\bar{\tau}(\sigma)$ appear in \cref{app:behavior_template}.

\subsection{76-Dimensional Feature Definitions}
\label{app:profile_tables}

All $76$ features in $\phi(\mathcal{D}) = [\phi_{\text{stat}}(\mathcal{D}); \phi_{\text{dyn}}(\mathcal{D})] \in \mathbb{R}^{19+57}$ are dimensionless shares, per-call conversion rates, or normalized quantile ratios, excluding variable/constraint names and raw dimensions $(M, N)$. Let $A \in \mathbb{R}^{M \times N}$, $b \in \mathbb{R}^M$, $c \in \mathbb{R}^N$, row nonzeros $r_i = \|A_{i,\cdot}\|_0$, column degrees $k_j = \|A_{\cdot,j}\|_0$, quantile operator $P_q(\cdot)$, probe runtime $T_{\text{run}}$, probe limit $T_{\text{lim}}$, and primal/dual stagnation shares $S_P, S_D \in [0, 1]$. \cref{tab:app_static_19d,tab:app_dynamic_57d} list all $19$ static and $57$ dynamic features.

\begin{table}[H]
  \centering
  \caption{The $19$ scale-free static structural features $\phi_{\text{stat}}(\mathcal{D}) \in \mathbb{R}^{19}$ ($3$ sub-blocks, $0\text{s}$ solve cost).}
  \label{tab:app_static_19d}
  \scriptsize
  \setlength{\tabcolsep}{3.0pt}
  \begin{tabular}{cllp{0.26\textwidth}cp{0.20\textwidth}}
    \toprule
    \textbf{\#} & \textbf{Sub-Block} & \textbf{Feature Name} & \textbf{Definition} & \textbf{Trans.} & \textbf{Structural Meaning} \\
    \midrule
    1 & \texttt{static\_var\_obj} & \texttt{binary\_var\_share} & $N_{\text{bin}} / N$ (incl.\ $\{0,1\}$ ints) & id & $0$--$1$ combinatorial share \\
    2 & ($5$D) & \texttt{integer\_var\_share} & $N_{\text{int}} / N$ (non-binary ints) & id & General integer lattice share \\
    3 & & \texttt{continuous\_var\_share} & $N_{\text{cont}} / N$ & id & Continuous flow/slack share \\
    4 & & \texttt{obj\_nonzero\_share} & $|\{j : |c_j| > 0\}| / N$ & id & Objective support density \\
    5 & & \texttt{obj\_coeff\_dispersion} & $\mathrm{IQR}(|c_{\neq 0}|) / \mathrm{med}(|c_{\neq 0}|)$ & $\log_{1+}$ & Cost weight dispersion \\
    \midrule
    6 & \texttt{static\_bipartite} & \texttt{cons\_to\_var\_ratio} & $M / N$ & $\log_{1+}$ & Aspect ratio of constraint matrix \\
    7 & ($6$D) & \texttt{matrix\_density\_permille} & $1000 \cdot \mathrm{nnz}(A) / (M N)$ & $\log_{1+}$ & Normalized matrix density (per-mille) \\
    8 & & \texttt{row\_deg\_share\_med} & $P_{50}(r) / N$ & id & Median variable share per row \\
    9 & & \texttt{row\_deg\_dispersion} & $(P_{90}(r)-P_{10}(r)) / \max(1,P_{50}(r))$ & $\log_{1+}$ & Row degree heterogeneity \\
    10 & & \texttt{col\_deg\_dispersion} & $(P_{90}(k)-P_{10}(k)) / \max(1,P_{50}(k))$ & $\log_{1+}$ & Column degree heterogeneity \\
    11 & & \texttt{col\_hub\_ratio} & $P_{99}(k) / \max(1,P_{50}(k))$ & $\log_{1+}$ & Global hub/master variable presence \\
    \midrule
    12 & \texttt{static\_polyhedral} & \texttt{unit\_coeff\_row\_share} & $|\{i:\max_j|a_{ij}|=\min_{a_{ij}\neq 0}|a_{ij}|\}|/M$ & id & Incidence vs.\ weighted rows \\
    13 & ($8$D) & \texttt{coeff\_dynamic\_range} & $\max|a_{ij}| / \min_{a_{ij}\neq 0}|a_{ij}|$ & $\log_{1+}$ & Big-$M$ \& numerical conditioning \\
    14 & & \texttt{set\_packing\_share} & Share of $\sum_{j \in S_i} x_j \le 1$ ($x_j \in \{0,1\}$) & id & Clique/packing conflict structure \\
    15 & & \texttt{set\_covering\_share} & Share of $\sum_{j \in S_i} x_j \ge 1$ ($x_j \in \{0,1\}$) & id & Covering/clause satisfaction rows \\
    16 & & \texttt{equality\_partition\_flow\_share} & Share of equality rows ($l_i = u_i$) & id & Partitioning \& flow conservation \\
    17 & & \texttt{knapsack\_capacity\_share} & Share of same-sign weighted $\sum w_j x_j \le C$ & id & Knapsack \& resource capacity rows \\
    18 & & \texttt{mixed\_sign\_linking\_share} & Share of mixed-sign rows (e.g.\ $x \le M y$) & id & Fixed-charge \& VUB linking rows \\
    19 & & \texttt{rhs\_tightness\_med} & $\mathrm{med}_i \min(1, |b_i| / \sum_j |a_{ij}|)$ & id & Relative RHS polyhedral tightness \\
    \bottomrule
  \end{tabular}
\end{table}

\Needspace{14\baselineskip}
{\scriptsize
\setlength{\tabcolsep}{3pt}
\begin{longtable}{@{}cllp{0.25\textwidth}cp{0.216\textwidth}@{}}
  \caption{The $57$ ten-module dynamic behavioral features $\phi_{\text{dyn}}(\mathcal{D}) \in \mathbb{R}^{57}$ from a short default run under $\sigma_0$ ($\log_{1+}$ denotes $\log(1+\max(0,x))$).}
  \label{tab:app_dynamic_57d} \\
  \toprule
  \textbf{\#} & \textbf{Module} & \textbf{Feature Name} & \textbf{Definition} & \textbf{Trans.} & \textbf{Runtime Dynamics Captured} \\
  \midrule
  \endfirsthead
  \toprule
  \textbf{\#} & \textbf{Module} & \textbf{Feature Name} & \textbf{Definition} & \textbf{Trans.} & \textbf{Runtime Dynamics Captured} \\
  \midrule
  \endhead
  \midrule
  \multicolumn{6}{r}{\emph{Continued on next page}} \\
  \endfoot
  \bottomrule
  \endlastfoot
  20 & \texttt{presolve} & \texttt{presolve\_time\_share} & $T_{\text{pres}} / T_{\text{run}}$ & id & Presolving runtime share \\
  21 & ($5$D) & \texttt{variable\_reduction} & $1 - N_{\text{pres}} / N$ & id & Presolve variable reduction ratio \\
  22 & & \texttt{constraint\_reduction} & $1 - M_{\text{pres}} / M$ & id & Presolve row reduction ratio \\
  23 & & \texttt{presolve\_rounds} & Max presolve rounds executed & $\log_{1+}$ & Presolve pass depth \\
  24 & & \texttt{restarts} & $\max(0, \text{runs} - 1)$ & $\log_{1+}$ & Solver restart count \\
  \midrule
  25 & \texttt{cut\_selection} & \texttt{selected\_fraction} & $N_{\text{sel}} / (N_{\text{sel}} + N_{\text{filt}})$ & id & Native cut admission ratio \\
  26 & ($6$D) & \texttt{candidates\_per\_round} & Median candidate cuts per round & $\log_{1+}$ & Per-round cut batch size \\
  27 & & \texttt{cut\_density} & Median cut $\mathrm{nnz} / N_{\text{pres}}$ & id & Cut row density (LP load) \\
  28 & & \texttt{efficacy\_dispersion} & Median within-round $\mathrm{IQR}(e)/\mathrm{med}(|e|)$ & $\log_{1+}$ & Cut efficacy spread \\
  29 & & \texttt{cut\_parallelism} & Median pairwise cut $|\cos\theta|$ & id & Pairwise geometric redundancy \\
  30 & & \texttt{objective\_parallelism} & Median cut--objective $|\cos\theta|$ & id & Alignment with objective normal \\
  \midrule
  31 & \texttt{separation} & \texttt{separation\_time\_share} & $\sum_s T_{\text{sep},s} / T_{\text{run}}$ & id & Total separation runtime share \\
  32 & ($6$D) & \texttt{cuts\_applied\_per\_call} & Applied cuts $/$ separator calls & $\log_{1+}$ & Per-call effective cut yield \\
  33 & & \texttt{low\_application\_time\_share} & $\sum_s T_{\text{sep},s}(1-\min(1,\text{rat}_s))/T_{\text{run}}$ & id & Time wasted on low-yield separators \\
  34 & & \texttt{root\_call\_share} & Root separator calls $/$ total calls & id & Root-focused vs.\ in-tree separation \\
  35 & & \texttt{node\_lp\_time\_share} & $T_{\text{node\_lp}} / T_{\text{run}}$ & id & Downstream node-LP re-solve load \\
  36 & & \texttt{dual\_stagnation} & Longest unimproved dual span $/ T_{\text{run}}$ ($S_D$) & id & Dual lower-bound stall fraction \\
  \midrule
  37 & \texttt{cut\_management} & \texttt{cutpool\_time\_share} & $T_{\text{cutpool}} / T_{\text{run}}$ & id & Global cut-pool management share \\
  38 & ($5$D) & \texttt{max\_pool\_size} & Peak global cut-pool row count & $\log_{1+}$ & Cut-pool memory \& scan load \\
  39 & & \texttt{pool\_application\_yield} & Pool-applied cuts $/$ pooled cuts & id & Cached cut reuse yield \\
  40 & & \texttt{pool\_root\_call\_share} & Root pool calls $/$ total pool calls & id & Root vs.\ tree pool activity \\
  41 & & \texttt{applied\_cuts\_per\_constraint} & Total applied cuts $/ M_{\text{pres}}$ & $\log_{1+}$ & Active cut inflation vs.\ reduced rows \\
  \midrule
  42 & \texttt{heuristics} & \texttt{heuristic\_time\_share} & $\sum_h T_{\text{heur},h} / T_{\text{run}}$ & id & Total primal heuristic time share \\
  43 & ($6$D) & \texttt{first\_solution\_fraction} & First-incumbent time $/ T_{\text{lim}}$ ($1$ if none) & id & Early feasibility difficulty \\
  44 & & \texttt{solution\_found} & $\mathbb{I}[\text{incumbent found}]$ & id & Probe feasibility indicator \\
  45 & & \texttt{solutions\_per\_call} & Feasible solutions $/$ heuristic calls & $\log_{1+}$ & Per-call feasible yield \\
  46 & & \texttt{best\_per\_call} & Incumbent updates $/$ heuristic calls & $\log_{1+}$ & Per-call incumbent improvement rate \\
  47 & & \texttt{primal\_stagnation} & Longest unimproved primal span $/ T_{\text{run}}$ ($S_P$) & id & Primal upper-bound stall fraction \\
  \midrule
  48 & \texttt{propagation} & \texttt{propagation\_time\_share} & $(T_{\text{prop}}+T_{\text{cons\_prop}})/T_{\text{run}}$ & id & Total domain propagation share \\
  49 & ($6$D) & \texttt{domain\_reductions\_per\_call} & Domain tightenings $/$ prop calls & $\log_{1+}$ & Per-call bound deduction yield \\
  50 & & \texttt{propagation\_cutoff\_rate} & Propagation cutoffs $/$ prop calls & id & Direct infeasibility pruning rate \\
  51 & & \texttt{repropagations\_per\_node} & Re-propagations $/$ focused nodes & $\log_{1+}$ & Learned-clause back-propagation rate \\
  52 & & \texttt{sb\_propagation\_time\_share} & Propagation time inside SB $/ T_{\text{run}}$ & id & Strong-branching propagation cost \\
  53 & & \texttt{standalone\_propagator\_share} & Standalone prop calls $/$ all prop calls & id & Standalone vs.\ constraint propagators \\
  \midrule
  54 & \texttt{conflict\_analysis} & \texttt{conflict\_time\_share} & $(T_{\text{conf}}+T_{\text{conf\_lp}})/T_{\text{run}}$ & id & Conflict analysis \& LP share \\
  55 & ($5$D) & \texttt{conflict\_success\_rate} & Successful conflict calls $/$ total calls & id & Clause learning success ratio \\
  56 & & \texttt{conflicts\_per\_call} & Learned clauses $/$ conflict calls & $\log_{1+}$ & Per-call conflict clause yield \\
  57 & & \texttt{conflict\_literals\_mean} & Mean literals per learned clause & $\log_{1+}$ & Clause compactness \& pruning reach \\
  58 & & \texttt{bound\_exceeding\_conflict\_share} & Bound-exceeding LP conflicts $/$ total & id & Optimality vs.\ feasibility conflicts \\
  \midrule
  59 & \texttt{lp} & \texttt{lp\_total\_time\_share} & $(T_{\text{node}}+T_{\text{div}}+T_{\text{sb}}+T_{\text{conf}})/T_{\text{run}}$ & id & Total solver-wide LP workload share \\
  60 & ($6$D) & \texttt{dual\_lp\_time\_share} & Dual simplex time $/ T_{\text{node\_lp}}$ & id & Dual vs.\ primal/barrier LP share \\
  61 & & \texttt{lp\_iters\_per\_call} & Node-LP iterations $/$ node-LP calls & $\log_{1+}$ & Per-node warm-start simplex effort \\
  62 & & \texttt{lp\_iter\_speed} & Node-LP iterations $/ T_{\text{node\_lp}}$ & $\log_{1+}$ & Simplex pivot throughput (basis sparsity) \\
  63 & & \texttt{zero\_iter\_lp\_call\_share} & Zero-iteration optimal node-LP share & id & Immediate parent-basis optimality rate \\
  64 & & \texttt{first\_root\_lp\_time\_share} & Initial root LP time $/ T_{\text{run}}$ & id & Continuous root relaxation cost \\
  \midrule
  65 & \texttt{node\_selection} & \texttt{depth\_median} & Median focused-node depth & $\log_{1+}$ & Typical branch-and-bound dive depth \\
  66 & ($6$D) & \texttt{depth\_spread} & Focused-node depth $\mathrm{IQR}$ & $\log_{1+}$ & Breadth-vs.-depth tree dispersion \\
  67 & & \texttt{child\_transition\_rate} & Parent-to-child focus transition rate & id & Plunging vs.\ cross-subtree jumping \\
  68 & & \texttt{open\_nodes\_per\_focus} & Mean open-node pool $/$ focused nodes & id & Open-frontier growth rate \\
  69 & & \texttt{primal\_stagnation} & Shared $S_P$ (paired with open frontier) & id & Urgency for feasibility plunging \\
  70 & & \texttt{dual\_stagnation} & Shared $S_D$ (paired with open frontier) & id & Urgency for best-bound expansion \\
  \midrule
  71 & \texttt{branching} & \texttt{sb\_time\_share} & $T_{\text{sb}} / T_{\text{run}}$ & id & Strong-branching runtime share \\
  72 & ($6$D) & \texttt{sb\_work\_share} & $\text{It}_{\text{sb}} / (\text{It}_{\text{sb}} + \text{It}_{\text{node\_lp}})$ & id & Lookahead share of total LP pivots \\
  73 & & \texttt{sb\_iterations\_per\_branch} & Strong-branching pivots per branch & $\log_{1+}$ & Per-branch lookahead LP cost \\
  74 & & \texttt{candidate\_count} & Median fractional integer candidates & $\log_{1+}$ & Per-node branching choice width \\
  75 & & \texttt{pseudocost\_margin} & Median top-1 vs.\ top-2 pseudocost gap & id & Pseudocost ranking sharpness \\
  76 & & \texttt{native\_pseudocost\_agreement} & Depth-$\ge 2$ SB agreement with top-1 PS & id & Redundancy of costly SB lookahead \\
\end{longtable}
}

\textbf{Shared stagnation entries.}
In \cref{tab:app_dynamic_57d} ($57$ entries computed from $55$ distinct scalars), $S_D$ appears in both \texttt{separation} (\#36, $6$D) and \texttt{node\_selection} (\#70, $6$D), and $S_P$ appears in both \texttt{heuristics} (\#47, $6$D) and \texttt{node\_selection} (\#69, $6$D). This keeps each per-module distance $D_m$ self-contained and retains $(S_P, S_D)$ on root-solved probes where \texttt{node\_selection} is inactive; when all $10$ modules are active (\cref{app:iqr_aggregation}), each shared stagnation scalar receives combined weight $2 \times \frac{1}{10 \times 6} = \frac{1}{30}$ in $D_{\text{dyn}}$.

\subsection{Feature Scaling and Distance Aggregation}
\label{app:iqr_aggregation}

We compute the distances in \cref{eq:joint_dist} in two steps.
\begin{enumerate}[leftmargin=*,nosep,topsep=2pt,itemsep=2pt]
  \item \textbf{Aggregation and scaling.} Each feature is summarized by its median across instances of a class. For skewed features we apply $\log(1+\max(0,x))$ before the median for static features and after it for behavioral features. We estimate each $\mathrm{IQR}_j$ once on the offline corpus of $843$ generators and use the same scale for all source and target problems (deactivating zero-IQR boolean features, falling back to $\max - \min$ on zero-IQR continuous features, and excluding constant features; refitting $\mathrm{IQR}_j$ out-of-fold with all $36$ transfer targets excluded leaves all $36/36$ joint ($+17.5\%$ time, $+17.2\%$ PDI) and static ($+5.8\%$, $+5.3\%$) selections in \cref{sec:exp_transfer} unchanged, and $31/36$ behavioral selections identical ($-0.7\% \to +0.5\%$ time, $+4.4\% \to +9.9\%$ PDI)).
  \item \textbf{Averaging across active modules.} Problems solved at the root node do not enter tree search during probing, leaving in-tree modules such as \texttt{node\_selection} and \texttt{branching} without observations. When comparing $(\mathcal{D}_A, \mathcal{D}_B)$, we include only modules $\mathcal{M}_{\text{act}}(A, B)$ observed on both problems, averaging bounded feature distances within each module $D_m(A, B) = \frac{1}{|\mathcal{F}_m|} \sum_{j \in \mathcal{F}_m} d_j(A, B)$ first and then equally across $m \in \mathcal{M}_{\text{act}}(A, B)$: $D_{\text{dyn}}(A, B) = \frac{1}{|\mathcal{M}_{\text{act}}(A, B)|} \sum_{m \in \mathcal{M}_{\text{act}}(A, B)} D_m(A, B)$. Five- and six-feature modules thus receive equal weight, and root-solved problems are not compared against deep-tree problems on unrecorded tree features.
\end{enumerate}

\subsection{Target Regimes for Cross-Problem Evaluation}
\label{app:regime_rules}

Cross-problem retrieval directly selects the nearest source problem under $D_{\mathrm{joint}}$ ($\alpha=0.5$) via \cref{eq:retrieval}.
To sample $12$ targets in each regime, we compare each target with the eight sources as specified in \cref{tab:app_regimes}.
Here $k_J$, $k_D$, and $k_S$ index the nearest joint, behavioral, and structural matches.
The $36$ targets and their R1--R3 group assignments are stratified once from the $60$\,s repository screen (\cref{sec:exp_profile}; priority order $\mathrm{R1} \to \mathrm{R2} \to \mathrm{R3}$) and held fixed during $120$\,s transfer deployment ($30/36$ joint source selections remain identical across the two probe horizons).
Across the $835$ non-source classes in the $843$-class corpus at $\tau_{\mathrm{dist}}=0.30$, $106$ ($12.7\%$) fall in R1, $98$ ($11.7\%$) in R2, $327$ ($39.2\%$) in R3, $288$ ($34.5\%$) are distant from all eight sources in both views ($\min_k d_{\text{stat},k} > 0.30$ and $\min_k d_{\text{dyn},k} > 0.30$), and $16$ ($1.9\%$) lie on boundary ties ($k_S = k_D$ with $d_{\text{dyn}} \le 0.30 < d_{\text{stat}}$ or $\min_k d_{\text{dyn},k} \le 0.30 < d_{\text{dyn}}(k_S)$).
Within each regime pool, deterministic screening ranks candidates by closeness in R1 ($D_{\mathrm{joint}}(k_J)$) and view contrast in R2 ($d_{\text{stat}}(k_D)-d_{\text{dyn}}(k_D)$) and R3 ($d_{\text{dyn}}(k_S)-d_{\text{stat}}(k_S)$), subject to per-source and per-type diversity caps and solvable $300$\,s default times ($18$--$275$\,s).
All $36$ sampled targets are evaluated without distance filtering; at deployment time, $\min_k D_{\mathrm{dyn}} > \tau_{\mathrm{dist}}$ (matching $D_{\mathrm{dyn}}(\mathcal{D}_{\mathrm{new}},\mathcal{D}_{k^\star}) > \tau_{\mathrm{dist}}$ on $35/36$ stratified and $24/24$ random targets) triggers callback stripping in warm-start initialization and \texttt{Callback-Strip Gate}, or full abstention to $\sigma_0$ in \texttt{Safe-Gate} (\cref{tab:main_transfer}a, \cref{tab:app_transfer_matrix,tab:app_unstrat_zs24}).

\begin{table}[!htbp]
  \centering
  \caption{Target-problem stratification criteria for the \textbf{R1 / R2 / R3} evaluation groups ($\tau_{\mathrm{dist}}=0.30$).}
  \label{tab:app_regimes}
  \footnotesize
  \setlength{\tabcolsep}{4pt}
  \begin{tabular}{p{0.23\textwidth}p{0.39\textwidth}p{0.31\textwidth}}
    \toprule
    \textbf{Regime} & \textbf{Stratification Condition ($\tau_{\mathrm{dist}}=0.30$)} & \textbf{Source--Target Relationship} \\
    \midrule
    \textbf{R1} (Structurally \& Behaviorally Similar) & At $k_J$: $d_{\text{stat}} \le 0.30$ and $d_{\text{dyn}} \le 0.30$ & A library source is close in both static structure and runtime behavior \\
    \textbf{R2} (Shared-Bottleneck) & At $k_D$: $d_{\text{dyn}} \le 0.30$ and $d_{\text{stat}} > 0.30$ (with $k_S \neq k_D$) & Behaviorally nearest source is statically distant; static matching picks a different source \\
    \textbf{R3} (Static-Illusion) & At $k_S$: $d_{\text{stat}} \le 0.30$ and $d_{\text{dyn}} > 0.30$ (with $\min_k d_{\text{dyn},k} > 0.30$) & Statically similar source diverges at runtime, and no library source is behaviorally close \\
    \bottomrule
  \end{tabular}
\end{table}

%% file: sections/appendix/e_experiments.tex
\clearpage
\section{Experimental Setup and Additional Results}
\label{app:experiments}

This appendix complements \cref{sec:experiments} in the order of the main text. \Cref{tab:app_exp_overview} summarizes all experimental evaluations, scales, main findings, and table or figure indices. We then detail benchmark specifications, evaluation metrics, statistical tests, and baseline implementations in \cref{app:exp_setup} (with the $7$-dimensional and $136$-dimensional SCIP parameter catalogs listed in \cref{app:param_catalog}), followed by additional intra-problem results (\cref{app:exp_intra_more}), detailed \texttt{MIPLIB 2017} results (\cref{app:exp_miplib36}), additional $76$-dimensional profile analyses (\cref{app:exp_profile_more}), and cross-problem reuse, $16$-trial adaptation, and compute-amortization results (\cref{app:exp_transfer_more}).

\begin{table}[!htbp]
  \centering
  \caption{Experimental design, main findings, and references to the corresponding figures and tables.}
  \label{tab:app_exp_overview}
  \fontsize{8}{9.15}\selectfont
  \setlength{\tabcolsep}{2.5pt}
  \renewcommand{\arraystretch}{1.06}
  \begin{tabular}{@{}>{\raggedright\arraybackslash}p{0.13\textwidth}>{\raggedright\arraybackslash}p{0.18\textwidth}>{\raggedright\arraybackslash}p{0.22\textwidth}>{\raggedright\arraybackslash}p{0.29\textwidth}>{\raggedright\arraybackslash}p{0.13\textwidth}@{}}
    \toprule
    \textbf{Stage} & \textbf{Experiment Module} & \textbf{Evaluation Object \& Scale} & \textbf{Main Finding} & \textbf{Index} \\
    \midrule
    \textbf{I. Intra-Problem Design} (\cref{sec:method_intra,sec:exp_intra})
      & \textbf{1.1 Unseen-instance generalization}
      & $5$ standard benchmarks with $64$ unseen test instances each ($300$\,s)
      & TRACE reduces PDI by $39.5\%$ on average and ranks first on $62.5\%$ of instances among the six tuned methods
      & \cref{tab:main_intra}a; \cref{tab:app_extra_intra_baselines,tab:app_pairwise_n320,fig:app_win_margin} \\
    \cmidrule(lr){2-5}
      & \textbf{1.2 Equal-compute \& equal-token audit}
      & $3$ training instances ($150\text{s}$) and held-out $1.0\times$/$2.0\times$ tests at matched LLM token and strict total SCIP CPU budgets
      & TRACE reaches $33.9\%$--$36.5\%$ held-out $\Delta$PDI at matched baseline token budgets ($0.30$--$3.41\text{M}$) and $37.9\%$ ($25.3\%$ at $2.0\times$) under strict equal total SCIP CPU ($10.09\text{h}$)
      & \cref{fig:main_intra}a; \cref{fig:app_conv_2x3,tab:app_cost_tokens,tab:app_eqbudget_holdout,fig:app_budget_pareto} \\
    \cmidrule(lr){2-5}
      & \textbf{1.3 Scale, horizon \& seed generalization}
      & Zero-shot $0.6\times$--$2.0\times$ scale extrapolation ($180$--$600\text{s}$), $0$--$300\text{s}$ anytime curves, and $16$ unseen solver seeds
      & Frozen $1.0\times$ strategies retain a $21.4\%$ PDI reduction at $2.0\times$ scale and generalize across longer horizons and solver seeds
      & \cref{fig:main_intra}b; \cref{fig:app_anytime_2x3,tab:app_multiscale,tab:app_seed16} \\
    \cmidrule(lr){2-5}
      & \textbf{1.4 Search-mechanism ablations (\texttt{A1--A5})}
      & Stage-1-only baselines ($6$ fixed / all $8$) and $25$ independent $100$-trial re-search runs (\texttt{A1--A5}, $1.0\times$ \& $2.0\times$)
      & Fixed Stage-1 probes alone reach $9.9\%$ ($4.8\%$ at $2.0\times$); removing Stage~1 leaves $4.1\%$, and removing module diagnostics drops $2.0\times$ gain from $21.4\%$ to $9.6\%$
      & \cref{tab:main_ablation}; \cref{tab:app_stage1_only,fig:app_search_ablation}a \\
    \cmidrule(lr){2-5}
      & \textbf{1.5 Coupled strategy space (\texttt{B1--B3})}
      & $15$ independent $100$-trial re-search runs restricting edits to single modules, $\theta$ only, or $\theta+\rho$ without $\pi$ ($1.0\times$ \& $2.0\times$)
      & Single-module edits give a $13.0\%$ PDI reduction. Adding phase rules and Python callbacks improves generalization across scales
      & \cref{tab:main_ablation}; \cref{fig:app_search_ablation}b \\
    \cmidrule(lr){2-5}
      & \textbf{1.6 Industrial \texttt{MIPLIB 2017}}
      & $36$ industrial instances $\times$ $4$ unseen solver seeds ($144$ runs at $300\text{s}$ \& $600\text{s}$)
      & TRACE reduces per-instance relative solve time by $24.5\%$ and PDI by $29.4\%$, improving PDI on $31$ instances, falling back safely on $4$, and regressing on $1$ (\texttt{leo1})
      & \cref{tab:main_intra}b; \cref{app:cases,tab:app_miplib36_300s,tab:app_miplib36_600s_tiers,fig:app_miplib36_curves,tab:app_miplib36_full} \\
    \midrule
    \textbf{II. $76$D Problem Profile} (\cref{sec:method_profile,sec:exp_profile})
      & \textbf{2.1 Cross-scale retrieval \& complementarity}
      & $843$ \texttt{MILP-Evolve} classes ($354{,}903$ pairs; $667$ non-singleton queries): all-pairs and $>2\times$ scale \texttt{Hit@1/5}, $\alpha$ curve, and $10$-module SNR
      & Static and behavioral distances correlate weakly ($\rho=0.19$). The joint profile leads in same-type \texttt{Hit@1/5}, including across scale changes
      & \cref{tab:main_profile}, \cref{fig:main_profile}a; \cref{tab:app_module_snr,fig:app_ortho_snr} \\
    \cmidrule(lr){2-5}
      & \textbf{2.2 Transfer regime separation (\textbf{R1--R3})}
      & $(D_{\text{stat}}, D_{\text{dyn}})$ partition around $\tau_{\mathrm{dist}}=0.30$ and explicit mathematical formulation pairs
      & The views can agree (R1), or two classes can be close in behavior alone (R2) or in structure alone (R3)
      & \cref{fig:main_profile}b; \cref{tab:app_regimes,app:case_transfer} \\
    \cmidrule(lr){2-5}
      & \textbf{2.3 External GNN training selection}
      & $14$ target modeling types $\times$ $6$ budgets ($B \in \{5,\dots,120\}$), $10{,}080$ independent bipartite-GNN runs
      & On \texttt{Log-Gap}, five training classes selected by the joint profile yield lower prediction error than $120$ randomly selected classes
      & \cref{tab:app_gnn_budgets,fig:app_gnn_curves} \\
    \midrule
    \textbf{III. Cross-Problem Reuse} (\cref{sec:method_transfer,sec:exp_transfer})
      & \textbf{3.1 Zero-shot $8 \times 36$ \& unstratified transfer}
      & $\mathcal{L}_{1:8}$ across $8 \times 36 = 288$ stratified pairs ($576$ test solves per method; $4{,}608$ cached matrix solves) plus $N=24$ unstratified random unseen classes ($0$ LLM calls)
      & Joint matching leads in within-target time ranking ($12/36$ top-1), cuts severe regressions to $1/36$ ($0/36$ and $0/24$ with \texttt{Safe-Gate}), and improves $21/24$ unstratified random targets
      & \cref{tab:main_transfer}a; \cref{tab:app_zs36_full,tab:app_transfer_matrix,tab:app_unstrat_zs24} \\
    \cmidrule(lr){2-5}
      & \textbf{3.2 Coupled bundle vs.\ bare code}
      & Full $(\theta^\star,\rho^\star,\pi^\star)$ vs.\ $\theta^\star$-only, $(\theta^\star,\rho^\star)$, and bare Python code $\pi^\star$ across all $36$ unseen targets
      & Callbacks alone degrade PDI by $1.8\%$. Pairing them with companion parameters and phase rules improves time on $24/36$ targets ($14.7\% \to 17.5\%$)
      & \cref{tab:main_transfer}a; \cref{app:case_transfer} \\
    \cmidrule(lr){2-5}
      & \textbf{3.3 $16$-trial adaptation \& payback $K^*$}
      & All $36$ unseen targets ($576$ solves, $B_{\text{low}} = 16$): problem-level ($N=36$) Holm--Bonferroni audit and break-even $K^*$
      & Warm starts accelerate early training search ($+32.6\%$ $\Delta$Time by trial~$4$, exceeding all external baselines' $16$-trial training scores of $+12.8\%$--$30.5\%$) and improve held-out PDI ($41.1\%$ vs.\ $29.4\%$, $p_{\mathrm{Holm}}=0.034$; time $38.8\%$ vs.\ $34.9\%$, $p=0.070$), breaking even at $K^*=12$ solves (zero-shot) and $K^*_{\mathrm{eval}}=95$ ($K^*_{\mathrm{full}}=163$ incl.\ LOO/confirmation)
      & \cref{tab:main_transfer}b, \cref{fig:main_transfer}; \cref{fig:app_warm16_pdi,tab:app_warm16_stats,tab:app_ws36_full,tab:app_kstar_36} \\
    \bottomrule
  \end{tabular}
\end{table}

\subsection{Benchmarks and Baseline Setup}
\label{app:exp_setup}

\textbf{1. Standard Combinatorial Benchmarks, Multi-Scale Dimensions, and Source Library.}
\Cref{sec:exp_intra} evaluates five standard combinatorial optimization benchmarks from the learning-to-optimize literature \citep{gasse2019exact,prouvost2020ecole} (Entries 1--5 in \cref{tab:app_bench8}). For cross-problem reuse in \cref{sec:exp_transfer}, the offline library $\mathcal{L}_{1:8}$ adds three further source classes (Entries 6--8), covering set covering and packing, graph independent sets, multidimensional knapsacks, fixed-charge network flows, and maximum satisfiability formulations. \Cref{tab:app_bench8} lists the $1.0\times$ generator parameters, training and test splits, and instance dimensions across the four evaluation scales ($0.6\times, 1.0\times, 1.5\times, 2.0\times$). For multi-scale tests (\cref{sec:exp_intra,tab:app_multiscale}), each method deploys the single frozen strategy exported from $1.0\times$ training without retuning or further LLM calls across the $64$ unseen $1.0\times$ test instances ($300$\,s) and $16$ unseen scaled instances per problem at each of $0.6\times, 1.5\times,$ and $2.0\times$ ($5 \times (64 + 3 \times 16) = 560$ held-out evaluations across the four scales), with time limits scaled proportionally to $180, 300, 450,$ and $600$\,s.

\begin{table}[!htbp]
  \centering
  \caption{Generator parameters, evaluation splits, and concrete multi-scale dimensions of the $8$ standard combinatorial MILP problems.}
  \label{tab:app_bench8}
  \scriptsize
  \setlength{\tabcolsep}{3.5pt}
  \renewcommand{\arraystretch}{1.18}
  \begin{tabular}{cp{0.17\textwidth}p{0.13\textwidth}p{0.19\textwidth}p{0.16\textwidth}p{0.23\textwidth}}
    \toprule
    \textbf{\#} & \textbf{Problem \& Citation} & \textbf{Task Role} & \textbf{$1.0\times$ Base Parameters} & \textbf{Train / $1.0\times$ Test} & \textbf{Zero-Shot Multi-Scale Sizes ($0.6\times / 1.0\times / 1.5\times / 2.0\times$)} \\
    \midrule
    1 & \textbf{Set Cover} \citep{balas1980set} & \cref{sec:exp_intra} main + \cref{sec:exp_transfer} $\mathcal{L}_{1:8}$ & $1700$ rows, $1000$ cols, density $0.05$ & $3$ train ($150\text{s}$, $100$ trials) / $64$ unseen ($300\text{s}$) & Rows $\times$ cols: $(1020, 600)$, $(1700, 1000)$, $(2550, 1500)$, $(3400, 2000)$ (expected col degree $85$) \\
    2 & \textbf{Max.\ Indep.\ Set} (\texttt{MIS}) \citep{bergman2016decision} & \cref{sec:exp_intra} main + \cref{sec:exp_transfer} $\mathcal{L}_{1:8}$ & Barab\'asi--Albert graph, $1100$ nodes, affinity $4$ & $3$ train ($150\text{s}$, $100$ trials) / $64$ unseen ($300\text{s}$) & Graph nodes: $660 / 1100 / 1650 / 2200$ (fixed affinity $4$, mean degree $8$) \\
    3 & \textbf{Multidim.\ Knapsack} (\texttt{MKP}) \citep{kellerer2004knapsack} & \cref{sec:exp_intra} main + \cref{sec:exp_transfer} $\mathcal{L}_{1:8}$ & $600$ items, $16$ knapsack constraints & $3$ train ($150\text{s}$, $100$ trials) / $64$ unseen ($300\text{s}$) & (Items, knapsacks): $(360, 12)$, $(600, 16)$, $(900, 20)$, $(1200, 24)$ \\
    4 & \textbf{Comb.\ Auction} \citep{leyton2000towards} & \cref{sec:exp_intra} main + \cref{sec:exp_transfer} $\mathcal{L}_{1:8}$ & $600$ items, $4000$ bundle bids & $3$ train ($150\text{s}$, $100$ trials) / $64$ unseen ($300\text{s}$) & (Items, bids): $(360, 2400)$, $(600, 4000)$, $(900, 6000)$, $(1200, 8000)$ \\
    5 & \textbf{Cap.\ Fac.\ Loc.} \citep{cornuejols1991comparison} & \cref{sec:exp_intra} main + \cref{sec:exp_transfer} $\mathcal{L}_{1:8}$ & $240$ customers, $80$ facilities, cap/dem ratio $5.0$ & $3$ train ($150\text{s}$, $100$ trials) / $64$ unseen ($300\text{s}$) & (Customers, facilities): $(144, 48)$, $(240, 80)$, $(360, 120)$, $(480, 160)$ \\
    6 & \textbf{Gen.\ Indep.\ Set} (\texttt{GISP}) \citep{colombi2017generalized} & \cref{sec:exp_transfer} library $\mathcal{L}_{1:8}$ & Erd\H{o}s--R\'enyi graph, $100$--$130$ nodes, $p=0.4$ & $3$ train ($150\text{s}$, $100$ trials) / source library member & --- \\
    7 & \textbf{Fixed-Charge Flow} (\texttt{FCMCNF}) \citep{hewitt2010combining} & \cref{sec:exp_transfer} library $\mathcal{L}_{1:8}$ & $20$--$30$ nodes, $30$--$45$ commodities, $p=0.3$ & $3$ train ($150\text{s}$, $100$ trials) / source library member & --- \\
    8 & \textbf{Max.\ Satisfiability} (\texttt{MaxSAT}) \citep{ansotegui2013sat} & \cref{sec:exp_transfer} library $\mathcal{L}_{1:8}$ & $75$--$125$ variable-clause bipartite graph, $p=0.5$ & $3$ train ($150\text{s}$, $100$ trials) / source library member & --- \\
    \bottomrule
  \end{tabular}
\end{table}

\textbf{2. Industrial \texttt{MIPLIB 2017} Protocol, Evaluation Metrics, and Statistical Tests.}
From a single-threaded run over the $240$-instance \texttt{MIPLIB 2017} Benchmark set \citep{gleixner2021miplib}, we stratify by default runtime to select $36$ representative industrial instances across network design, crew pairing, public transport and railway timetabling, multiproduct shipment, vehicle routing, PCB assembly, open-pit mining, opinion dynamics, and telecommunications. Half are solvable within $300$\,s under default SCIP ($25$--$220$\,s, testing wall-clock speedup), and half exceed $300$\,s (testing anytime PDI reduction and timeout resolution).
Because each \texttt{MIPLIB 2017} benchmark is a single \texttt{.mps} model, we follow standard solver benchmarking practice \citep{achterberg2007constraint,gleixner2021miplib} and vary SCIP's randomization seeds (\texttt{randomization/permutationseed} and \texttt{randomization/randomseedshift}, which permute row and column orderings and perturb internal simplex and branching tie-breaking) to separate training and test runs. All methods run $B = 100$ trials on training seeds, freeze the exported strategy, and evaluate on four unseen test seeds (\texttt{shifts = [3, 4, 5, 6]}, giving $36 \times 4 = 144$ test runs) at both $300$\,s and $600$\,s limits.

Alongside arithmetic mean solve-time reduction ($\Delta\text{Time}$) and primal--dual integral reduction ($\Delta\text{PDI}$, \cref{eq:pdi}), we report the $1$\,s-shifted geometric mean solve time ($\mathrm{SGM}_1$) \citep{achterberg2007constraint,gleixner2021miplib}:
\begin{equation}
  \mathrm{SGM}_s(T_1, \dots, T_n) = \exp\!\left( \frac{1}{n} \sum_{i=1}^{n} \ln(T_i + s) \right) - s, \qquad s = 1\text{s}.
  \label{eq:app_sgm}
\end{equation}
This shift prevents fast instances from dominating an unshifted geometric mean while reducing the influence of timeout caps compared with an arithmetic mean. In intra-problem head-to-head and ablation comparisons (\cref{sec:exp_intra}), we use two-sided paired Wilcoxon signed-rank tests with Holm--Bonferroni step-down correction $p_{\text{Holm},(k)} = \min\!\big(1, \max_{j \le k} (M - j + 1)\, p_{(j)}\big)$ across $M$ ordered $p$-values $p_{(1)} \le \dots \le p_{(M)}$. Directional error-reduction and transfer comparisons in \cref{sec:exp_profile,sec:exp_transfer} report one-sided paired Wilcoxon $p$-values.

\textbf{3. Baseline Customization Spaces, Runtime Feedback, and Implementation.}
All baselines and TRACE run on single-threaded \texttt{SCIP 10.0.2} with \texttt{PySCIPOpt 6.3.0} on \texttt{Intel Xeon Platinum 8362} CPUs ($2.80$\,GHz, one dedicated physical core per solver process with \texttt{OMP/BLAS} threads fixed to $1$; GNN runs in \cref{app:exp_profile_more} use \texttt{NVIDIA A100-80GB} GPUs), sharing the same training instances, trial budget ($B = 100$ or $B_{\mathrm{low}} = 16$), backbone LLM (\texttt{gpt-6.2-sol}), and evaluation pipeline. All LLM calls use JSON-schema output mode (\texttt{response\_format = json\_object}), \texttt{max\_tokens = 10,000}, and up to three automated syntax/validation repair retries per proposal; candidates remaining invalid receive $r = -2.0$ and count against the trial budget (\cref{tab:app_status_handling}). For baseline fidelity, \texttt{MILP-Evo} uses its two-island MAP-Elites operators scored by the shared reward $R(\sigma)$ (\cref{eq:reward,eq:app_time_pdi}), and \texttt{CoMILP} \citep{comilp2026} is reproduced under the same single-pass progressive-widening MCTS budget over the $136$-parameter catalog, bounded $1$--$64$-node window overrides ($\le 3$ applications), and $3$-term rank-normalized linear cut/branching residuals (with branching capped at depth $\le 8$ and $\le 32$ decisions per solve, matching its action space while replacing its original multi-agent tool-calling harness so all LLM baselines share one solver, model, and evaluation protocol; \cref{app:rel_llm}). Complete anonymized source code, baseline implementations, synthesized strategies, and per-run JSON logs are packaged for release. \Cref{tab:app_baselines} compares module scope, customization layers, runtime feedback signals, and implementation details across all methods (see \cref{tab:app_7d_space,tab:app_136d_space} for the $7$D and $136$D parameter spaces).

\begin{table}[!htbp]
  \centering
  \caption{Comparison of customization spaces, runtime feedback signals, and implementation details across baselines and TRACE.}
  \label{tab:app_baselines}
  \scriptsize
  \setlength{\tabcolsep}{3pt}
  \renewcommand{\arraystretch}{1.18}
  \begin{tabular}{p{0.13\textwidth}p{0.11\textwidth}p{0.10\textwidth}p{0.10\textwidth}p{0.12\textwidth}p{0.18\textwidth}p{0.17\textwidth}}
    \toprule
    \textbf{Method} & \textbf{Module Scope} & \textbf{Params $\theta_m$} & \textbf{Phase Rules $\rho_m$} & \textbf{Custom Code $\pi_m$} & \textbf{Runtime Feedback Signal} & \textbf{Implementation Details} \\
    \midrule
    \texttt{SCIP-default} & Full solver default & --- & --- & --- & --- & Unmodified default SCIP (RPB branching); $0.0\%$ reference \\
    \texttt{FSB} & Single \texttt{branching} & Priority top & --- & Built-in exact child-LP probing & --- & Sets \texttt{branching/\allowbreak{}fullstrong/\allowbreak{}priority} $= 10^6$ ($0$ search trials) \\
    \texttt{SCIP-Presets} & Global macro presets & $7$ built-in presets & --- & --- & Training scalar score $R(\sigma)$ & Evaluates all $7$ official safe \texttt{FAST/OFF} preset combinations ($7$ trials) \\
    \midrule
    \texttt{SMAC (7D)} & $7$D global controls (\cref{tab:app_7d_space}) & $7$ discrete controls & --- & --- & Training scalar score $R(\sigma)$ & \texttt{SMAC3} Random Forest surrogate + EI over $26{,}880$ combinations ($100$ trials) \\
    \texttt{GP-BO (7D)} & $7$D global controls (\cref{tab:app_7d_space}) & $7$ discrete controls & --- & --- & Training scalar score $R(\sigma)$ & Sobol design + Mat\'ern-$5/2$ Gaussian Process BO over $7$D space ($100$ trials) \\
    \texttt{SMAC (136D)} & $10$-module catalog (\cref{tab:app_136d_space}) & $136$ params + $4$ macros & --- & --- & Training scalar score $R(\sigma)$ & \texttt{SMAC3} Random Forest surrogate directly over full $10$-module catalog ($100$ trials) \\
    \texttt{GP-BO (136D)} & $10$-module catalog (\cref{tab:app_136d_space}) & $136$ params + $4$ macros & --- & --- & Training scalar score $R(\sigma)$ & Mat\'ern-$5/2$ Gaussian Process BO directly over full $10$-module catalog ($100$ trials) \\
    \midrule
    \texttt{LLM4Branch} \citep{hou2025llm4branch} & Single \texttt{branching} & --- & --- & Nonlinear scoring function over $91$ candidate features & Combined score $R(\sigma)$, mean $\Delta\text{Time}$ (\%), mean $\Delta\text{PDI}$ (\%), plus traceback on error & \texttt{OpenEvolve} island code evolution ($90$ trials, $\le 10$ node-normalized features) + BO coefficient tuning ($10$ trials) \\
    \texttt{MILP-Evo} \citep{nie2026milpevo} & Fixed \texttt{branching} + \texttt{cut\_selection} & --- & --- & Full \texttt{Custom\allowbreak{}BranchingRule} \& \texttt{Custom\allowbreak{}Cutsel} classes & Instance solve statuses, mean solve time, B\&B node count, final gap, mean PDI, and MAP-Elites code descriptors & Official two-island MAP-Elites loop (generator, mutator, crossover, repairer, reflector) for $100$ trials \\
    \texttt{CoMILP} \citep{comilp2026} & $10$-module params \& bounded rules & $136$ params ($\le 8$ edited/step) & Temporary $1$--$64$ node windows ($\le 3$ uses) & $3$-term linear cut/branch residuals (\texttt{branching} depth $\le 8$, $\le 32$ calls) & Normalized PDI score and run-level bound/node progress summary (no $10$-module yield or trigger counts) & Progressive-widening MCTS over parameters and bounded rules ($100$ trials), single frozen strategy \\
    \midrule
    \textbf{TRACE (Ours)} & $10$ modules ($1$--$3$ coupled modules/step) & \checkmark{} (Stage-1 probing + Stage-2 tuning) & \checkmark{} (root-to-tree \& stagnation switches + window rules) & \checkmark{} (gated scoring policies \& full \texttt{PySCIPOpt} callbacks) & Score $R(\sigma)$ + three-block behavior summary $\bar{\tau}(\sigma)$ ($10$-module effort and yield, bound stalls, callback trigger counts) & Two-stage tree search with LOO pruning; $76$D profile retrieval, coupled transfer, and warm-start adaptation \\
    \bottomrule
  \end{tabular}
\end{table}

\subsection{Additional Intra-Problem Results}
\label{app:exp_intra_more}

This subsection provides five analyses supporting \cref{sec:exp_intra}: (1)~additional reference baselines together with instance-level pairwise win rates and margin distributions across all $320$ unseen test instances; (2)~per-benchmark convergence curves together with equal-compute and equal-token budget comparisons; (3)~generalization across anytime horizons ($0$--$300$\,s), instance scales ($0.6\times$--$2.0\times$), and $16$ unseen solver seeds; (4)~Stage-1-only probe baselines and $100$-trial re-search ablations of the search mechanisms (\texttt{A1--A5}) and strategy space (\texttt{B1--B3}); and (5)~multi-seed search robustness across independent $100$-trial runs.

\textbf{1. Additional Reference Baselines, Instance-Level Pairwise Win Rates, and Margin Distributions.}
\Cref{tab:app_extra_intra_baselines} reports the per-class held-out PDI and relative reductions ($\pm$ test SEM across $64$ unseen instances per class at $300$\,s) for zero-search full strong branching (\texttt{FSB}) and $100$-trial direct black-box tuning over the full $136$-parameter catalog (\texttt{SMAC 136D}, \texttt{GP-BO 136D}), complementing \cref{tab:main_intra}a. Exhaustive child-LP probing in \texttt{FSB} degrades five-class mean PDI by $-71.5\%$, while expanding \texttt{SMAC} and \texttt{GP-BO} from $7$ global controls ($+18.5\%$ and $+20.9\%$) to $136$ module parameters drops mean gains to $+8.3\%$ and $+6.6\%$ under the same $100$-trial budget.

\begin{table}[!htbp]
  \centering
  \caption{Per-class held-out PDI and relative reduction in class-mean PDI ($\pm$ test SEM, $64$ unseen instances per class at $300$\,s) for full strong branching (\texttt{FSB}) and $136$D black-box parameter tuners, complementing \cref{tab:main_intra}a (\texttt{SCIP-default} reference included for comparison). Across all $50$ method--benchmark cells in \cref{tab:main_intra}a and this table, $49/50$ pass exactness checks on all $64/64$ test instances; the sole exception is \texttt{GP-BO (136D)} on \texttt{MKP} (\texttt{seed 113}), where concurrent-LP and aggressive OBBT settings reported a false optimal dual bound ($9224.0 < 9247.0$ verified feasible), yielding $+37.8\%$ across the $63$ valid pairs ($\sigma_0$ mean $155.4 \to 96.7$) or $564.0$ ($-261.7\%$, five-class mean $-53.3\%$) when charging \cref{tab:app_status_handling}'s $30{,}000$ penalty over all $64$ instances.}
  \label{tab:app_extra_intra_baselines}
  \scriptsize
  \setlength{\tabcolsep}{2.8pt}
  \renewcommand{\arraystretch}{1.14}
  \resizebox{\textwidth}{!}{%
  \begin{tabular}{lcccccc}
    \toprule
    \textbf{Method} & \textbf{Set Cover} & \textbf{MIS} & \textbf{MKP} & \textbf{Comb.\ Auction} & \textbf{Cap.\ Fac.\ Loc.} & \textbf{Mean $\Delta$PDI ($\uparrow$)} \\
    \midrule
    \texttt{SCIP-default} (RPB) & $2802.7$ ($0.0\%$) & $545.7$ ($0.0\%$) & $155.9$ ($0.0\%$) & $1306.6$ ($0.0\%$) & $746.5$ ($0.0\%$) & $0.0\%$ \\
    \texttt{FSB} (Full Strong) & $4342.5$ ($-54.9 \pm 4.9\%$) & $1738.5$ ($-218.6 \pm 26.6\%$) & $234.8$ ($-50.6 \pm 3.4\%$) & $1694.3$ ($-29.7 \pm 1.6\%$) & $775.3$ ($-3.9 \pm 0.7\%$) & $-71.5\%$ \\
    \texttt{SMAC (136D)} & $2518.7$ ($+10.1 \pm 0.9\%$) & $468.8$ ($+14.1 \pm 4.1\%$) & $103.9$ ($+33.3 \pm 1.9\%$) & $1306.7$ ($-0.0 \pm 0.0\%$) & $867.0$ ($-16.1 \pm 4.4\%$) & $+8.3\%$ \\
    \texttt{GP-BO (136D)} & $2799.3$ ($+0.1 \pm 0.1\%$) & $545.1$ ($+0.1 \pm 0.1\%$) & $96.7$ ($+37.8 \pm 1.7\%$) & $1307.9$ ($-0.1 \pm 0.1\%$) & $783.1$ ($-4.9 \pm 2.8\%$) & $+6.6\%$ \\
    \bottomrule
  \end{tabular}%
  }
\end{table}

\begin{figure}[!htbp]
  \centering
  \includegraphics[width=0.72\textwidth]{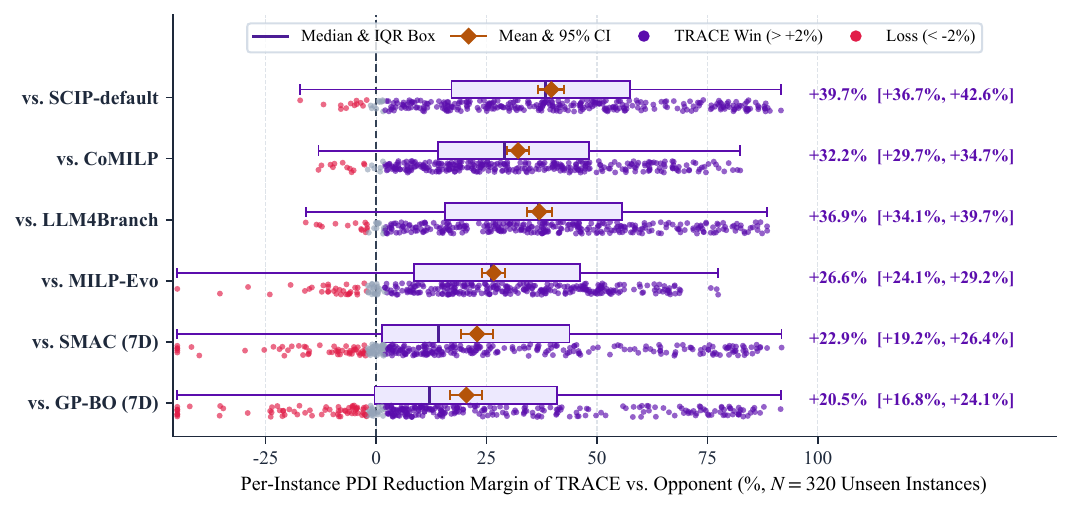}
  \caption{Instance-level pairwise relative PDI reduction distribution of \textbf{TRACE} against each competing method across all $320$ unseen test instances ($5 \times 64$, $300\text{s}$ limit).}
  \label{fig:app_win_margin}
\end{figure}

Across all $320$ unseen test instances ($5 \times 64$ at $300$\,s, \cref{tab:main_intra}a), we measure for each instance $i$ and competing method $\text{opp}$ the relative pairwise PDI reduction $m_i = \big(\mathrm{PDI}_{\text{opp}}(i) - \mathrm{PDI}_{\text{TRACE}}(i)\big) / \mathrm{PDI}_{\text{opp}}(i) \times 100\%$, treating differences within $\pm 2\%$ as ties. As shown in \cref{tab:app_pairwise_n320,fig:app_win_margin}, TRACE wins $72.2\%$--$94.4\%$ of instances with positive medians against all six competitors (and positive lower quartiles against five of six; $[-0.4\%, +40.9\%]$ vs.\ \texttt{GP-BO 7D}, $p_{\text{Holm}} \le 5.2 \times 10^{-24}$), showing that improvements hold across instances rather than coming from a few outliers.

\begin{table}[!htbp]
  \centering
  \caption{Instance-level $1$-vs-$1$ pairwise win/tie/loss counts, net PDI reduction margins ($10{,}000$-draw bootstrap $95\%$ CIs and medians with IQR), and Holm--Bonferroni corrected Wilcoxon $p$-values across all $320$ unseen test instances ($300\text{s}$).}
  \label{tab:app_pairwise_n320}
  \scriptsize
  \setlength{\tabcolsep}{3.0pt}
  \renewcommand{\arraystretch}{1.15}
  \resizebox{\textwidth}{!}{%
  \begin{tabular}{lcccccc}
    \toprule
    \textbf{Pairwise Matchup (\textbf{TRACE} vs.\ Opponent)} & \textbf{Win / Tie / Loss ($/320$)} & \textbf{Win Rate} & \textbf{Mean Net $\Delta$PDI} & \textbf{$95\%$ Bootstrap CI} & \textbf{Median Net $\Delta$PDI [IQR]} & \textbf{$p_{\text{Holm}}$} \\
    \midrule
    \textbf{TRACE} vs.\ \texttt{SCIP-default} & $\mathbf{298} / 10 / 12$ & $\mathbf{93.1\%}$ & $\mathbf{+39.66\%}$ & $[+36.69\%, +42.56\%]$ & $+38.35\%$ $[+17.1\%, +57.5\%]$ & $\mathbf{1.1 \times 10^{-51}}$ \\
    \textbf{TRACE} vs.\ \texttt{CoMILP}       & $\mathbf{302} / 6 / 12$  & $\mathbf{94.4\%}$ & $\mathbf{+32.15\%}$ & $[+29.66\%, +34.66\%]$ & $+28.98\%$ $[+14.1\%, +48.2\%]$ & $\mathbf{2.5 \times 10^{-51}}$ \\
    \textbf{TRACE} vs.\ \texttt{LLM4Branch}   & $\mathbf{294} / 12 / 14$ & $\mathbf{91.9\%}$ & $\mathbf{+36.93\%}$ & $[+34.08\%, +39.72\%]$ & $+36.80\%$ $[+15.7\%, +55.6\%]$ & $\mathbf{2.7 \times 10^{-51}}$ \\
    \textbf{TRACE} vs.\ \texttt{MILP-Evo}     & $\mathbf{268} / 20 / 32$ & $\mathbf{83.8\%}$ & $\mathbf{+26.65\%}$ & $[+24.07\%, +29.21\%]$ & $+26.14\%$ $[+8.7\%, +46.2\%]$  & $\mathbf{2.3 \times 10^{-43}}$ \\
    \textbf{TRACE} vs.\ \texttt{SMAC (7D)}    & $\mathbf{231} / 37 / 52$ & $\mathbf{72.2\%}$ & $\mathbf{+22.85\%}$ & $[+19.17\%, +26.44\%]$ & $+14.19\%$ $[+1.4\%, +43.8\%]$  & $\mathbf{4.2 \times 10^{-29}}$ \\
    \textbf{TRACE} vs.\ \texttt{GP-BO (7D)}   & $\mathbf{231} / 23 / 66$ & $\mathbf{72.2\%}$ & $\mathbf{+20.46\%}$ & $[+16.77\%, +24.06\%]$ & $+12.01\%$ $[-0.4\%, +40.9\%]$ & $\mathbf{5.2 \times 10^{-24}}$ \\
    \bottomrule
  \end{tabular}%
  }
\end{table}

\begin{figure}[!htbp]
  \centering
  \includegraphics[width=0.96\textwidth]{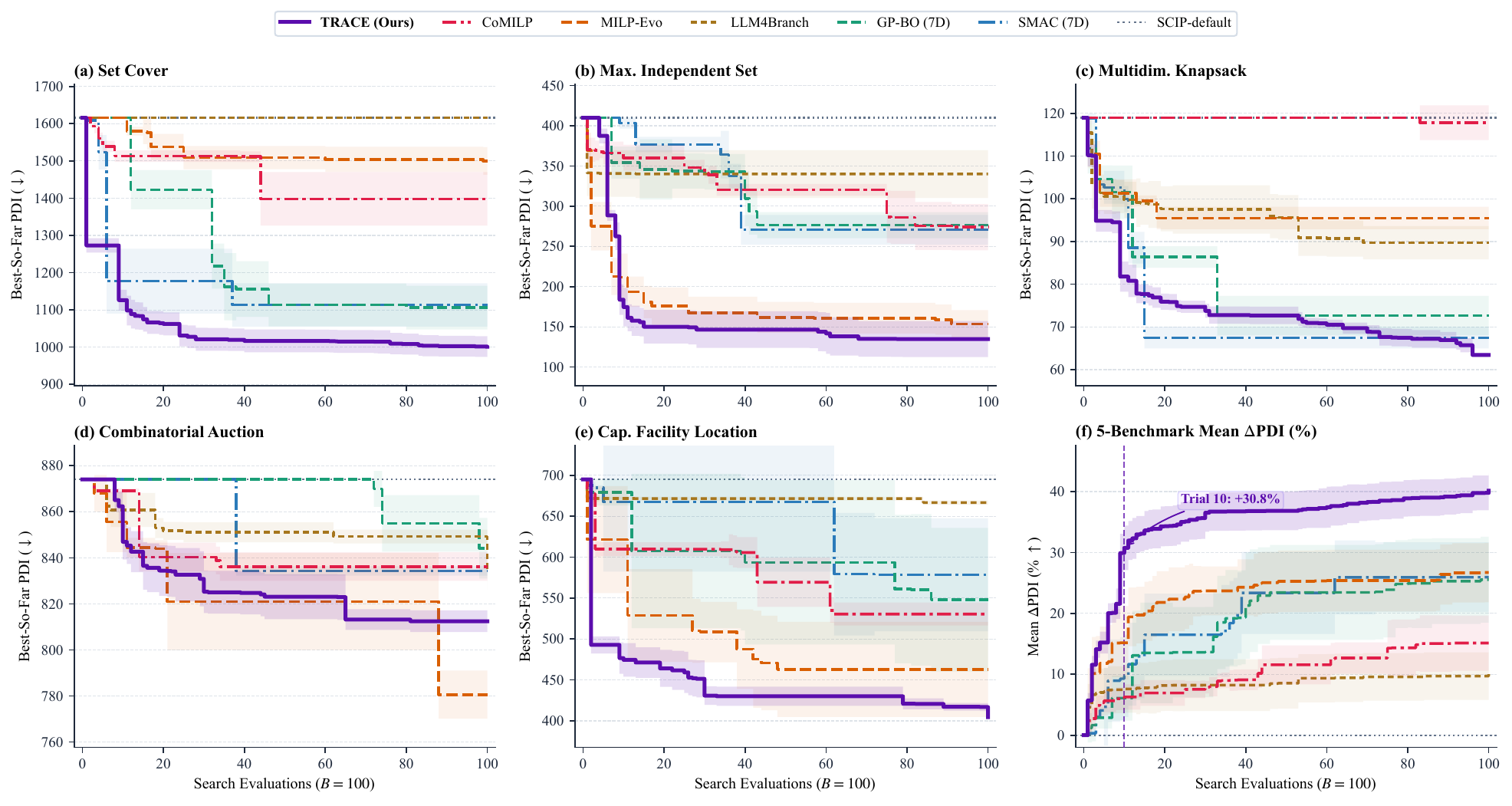}
  \caption{Per-benchmark and $5$-benchmark mean $100$-trial \emph{training} search convergence trajectories ($3$ training instances per class, $150$\,s; $3$-seed mean $\pm$ SEM for TRACE).}
  \label{fig:app_conv_2x3}
\end{figure}

\textbf{2. Per-Benchmark Convergence and Equal-Compute / Equal-Token Comparisons.}
\Cref{fig:app_conv_2x3} plots the $100$-trial search trajectories on each of the five benchmarks. On separation-heavy \texttt{Set Cover} and \texttt{Cap.\ Fac.\ Loc.} as well as branching-dominated \texttt{MIS}, Stage-1 probing lowers PDI within the first eight trials, after which Stage-2 coupled refinements and callbacks continue to improve the incumbent.

\Cref{tab:app_cost_tokens} reports mean LLM calls, measured prompt and completion tokens, valid feasible evaluation rates (the share of trials finding a verified feasible solution within $150$\,s; for example, nine aggressive parameter vectors from \texttt{SMAC 136D} on \texttt{Cap.\ Fac.\ Loc.} found no primal solution within $150$\,s, giving a five-benchmark mean of $98.2\%$), and total SCIP CPU core-hours per $100$-trial run on the three training instances ($150$\,s cap, so $100 \times 3 \times 150 / 3600 = 12.50$\,h bounds the $100$ primary candidate evaluations). Because Stage~2 passes the ten-module behavior summary and the scoped catalog for $1$--$3$ modules, a $100$-trial run of TRACE uses $7.44$\,M input tokens, $0.22$\,M output tokens (fewer than \texttt{MILP-Evo}'s $0.33$\,M), and $269$ LLM calls (fewer than \texttt{CoMILP}'s $312$; note that in \texttt{CoMILP}'s original multi-agent tool-calling loop \citep[Table~29]{comilp2026}, a $100$-trial single-instance search consumes $9.65$\,M tokens, exceeding TRACE's $7.66$\,M, whereas our single-pass reproduction uses $3.46$\,M tokens). Its total SCIP cost averages $13.37$ core-hours: $10.31$\,h for the $100$ primary candidate evaluations (below the $12.50$\,h cap because faster candidates finish early), $1.85$\,h for mid-search LOO probes, and $1.21$\,h for terminal multi-seed confirmation and final LOO tests (compared with $0.14$--$0.77$\,h confirmation on baselines).

\begin{figure}[!htbp]
  \centering
  \includegraphics[width=0.96\textwidth]{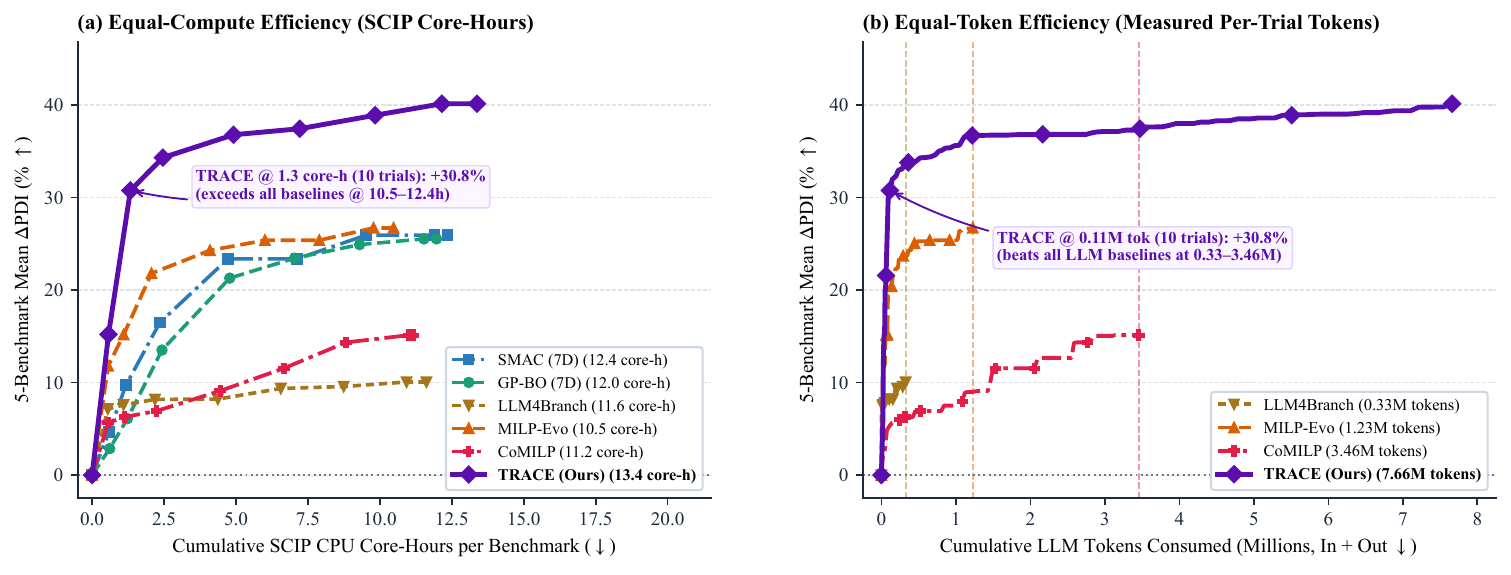}
  \caption{Equal-budget offline \emph{training} search trajectories across $5$ standard benchmarks ($3$ training instances, $150\text{s}$ cap): \textbf{(a)}~training gain vs.\ cumulative SCIP CPU core-hours (terminal markers include multi-shift confirmation and LOO pruning); \textbf{(b)}~training gain vs.\ actual measured per-trial cumulative LLM tokens (prompt $+$ completion, in millions; vertical dashed guides mark \texttt{LLM4Branch}'s $0.33\text{M}$, \texttt{MILP-Evo}'s $1.23\text{M}$, and \texttt{CoMILP}'s $3.46\text{M}$ full $100$-trial budgets).}
  \label{fig:app_budget_pareto}
\end{figure}

\Cref{fig:app_budget_pareto} compares search trajectories at matched cumulative SCIP core-hours (\cref{fig:app_budget_pareto}a) and matched cumulative LLM tokens (\cref{fig:app_budget_pareto}b):
\begin{itemize}[leftmargin=*,nosep,topsep=2pt,itemsep=2pt]
  \item \emph{Matched SCIP core-hours (\cref{fig:app_budget_pareto}a).} At $1.3$ core-hours (trial $10$, including LOO overhead), TRACE reaches a $30.8\%$ training PDI reduction, exceeding the $100$-trial training endpoints of all baselines after $10.5$--$12.9$ core-hours (and retaining the highest held-out test gain in \cref{tab:app_cost_tokens}).
  \item \emph{Matched LLM token budgets (\cref{fig:app_budget_pareto}b).} Stage-1 probing (trials $1$--$8$: six fixed probes, one Stage-1 probing LLM call, and eight reflections, using $0.06$\,M tokens for $+21.6\%$ $\Delta\text{PDI}$) and periodic zero-LLM crossovers keep early token use low. TRACE reaches $+30.8\%$ by trial $10$ using $0.11$\,M measured tokens, below the full $100$-trial budgets of \texttt{LLM4Branch} ($0.33$\,M), \texttt{MILP-Evo} ($1.23$\,M), and \texttt{CoMILP} ($3.46$\,M). At those three token budgets (trials $15$--$16$, $32$, and $60$), TRACE reaches $+33.7\%$, $+36.7\%$, and $+37.4\%$ training PDI reductions, compared with $+10.1\%$, $+26.7\%$, and $+15.1\%$ at trial $100$ for the respective baselines ($+5.4\%$, $+17.2\%$, and $+12.9\%$ on held-out test instances).
\end{itemize}

\begin{table}[!htbp]
  \centering
  \caption{Mean offline search compute on $3$ training instances ($150\text{s}$ cap; SCIP CPU core-hours include $100$-trial primary solves $+$ in-search LOO $+$ terminal multi-shift confirmation), measured LLM API calls and token usage, valid feasible evaluation rate, and held-out $N=64$ test $\Delta\text{PDI}$ per $100$-trial run ($5$-benchmark average).}
  \label{tab:app_cost_tokens}
  \scriptsize
  \setlength{\tabcolsep}{3.2pt}
  \renewcommand{\arraystretch}{1.15}
  \begin{tabular}{lccccccc}
    \toprule
    \textbf{Method} & \textbf{Trials} & \textbf{LLM Calls} & \textbf{Input Tokens} & \textbf{Output Tokens} & \textbf{\shortstack{Valid Feasible\\Rate}} & \textbf{\shortstack{SCIP Core-Hours\\($\downarrow$)}} & \textbf{\shortstack{Unseen $N=64$\\$\Delta$PDI ($\uparrow$)}} \\
    \midrule
    \texttt{SCIP-Presets} & $7$   & $0$   & $0.00\text{M}$ & $0.00\text{M}$ & $100.0\%$ & $1.14\text{h}$  & $+7.8\%$ \\
    \texttt{SMAC (7D)}    & $100$ & $0$   & $0.00\text{M}$ & $0.00\text{M}$ & $100.0\%$ & $12.35\text{h}$ & $+18.5\%$ \\
    \texttt{GP-BO (7D)}   & $100$ & $0$   & $0.00\text{M}$ & $0.00\text{M}$ & $100.0\%$ & $11.97\text{h}$ & $+20.9\%$ \\
    \texttt{SMAC (136D)}  & $100$ & $0$   & $0.00\text{M}$ & $0.00\text{M}$ & $98.2\%$  & $12.87\text{h}$ & $+8.3\%$ \\
    \texttt{GP-BO (136D)} & $100$ & $0$   & $0.00\text{M}$ & $0.00\text{M}$ & $99.6\%$  & $12.76\text{h}$ & $+6.6\%$ \\
    \texttt{LLM4Branch}   & $100$ & $89$  & $0.29\text{M}$ & $0.03\text{M}$ & $97.4\%$  & $11.62\text{h}$ & $+5.4\%$ \\
    \texttt{MILP-Evo}     & $100$ & $178$ & $0.89\text{M}$ & $0.33\text{M}$ & $94.2\%$  & $10.48\text{h}$ & $+17.2\%$ \\
    \texttt{CoMILP}       & $100$ & $312$ & $3.28\text{M}$ & $0.18\text{M}$ & $99.6\%$  & $11.15\text{h}$ & $+12.9\%$ \\
    \midrule
    \textbf{TRACE (Ours)} & $\mathbf{100}$ & $\mathbf{269}$ & $\mathbf{7.44\textbf{M}}$ & $\mathbf{0.22\textbf{M}}$ & $\mathbf{98.2\%}$ & $\mathbf{13.37\textbf{h}}$ & $\mathbf{+39.5\%}$ \\
    \bottomrule
  \end{tabular}
\end{table}

\textbf{Held-out test evaluation at matched LLM token and strict equal total SCIP CPU budgets.}
To verify that the matched-budget training superiority in \cref{fig:app_budget_pareto} transfers directly to held-out unseen instances, we truncate the five canonical \cref{tab:main_intra}a Full TRACE runs (\texttt{llm\_v7} on all five classes) on every benchmark to the largest trial prefix $\texttt{trials[:k]}$ satisfying four strict offline resource caps, execute the identical isolated fresh-shift confirmation (\texttt{shift=2}), $\varepsilon_{\mathrm{sel}}$ noise-margin fallback, and terminal LOO pruning solely on $\texttt{trials[:k]}$, and evaluate the exported strategies zero-shot on all $320$ unseen $1.0\times$ instances ($300$\,s) and $80$ unseen $2.0\times$ instances ($600$\,s; \cref{tab:app_eqbudget_holdout}):
(1)~at \texttt{LLM4Branch}'s token budget ($0.303\text{M} \le 0.325\text{M}$ tokens, $2.98\text{h}$ strict total SCIP CPU, $k=14.8$ mean trials; per-class $k \in \{12,14,15,15,18\}$), TRACE confirms $4/5$ classes (falling back to $\sigma_0$ on \texttt{Comb.\ Auction}) and achieves $+33.9\%$ held-out $\Delta\text{PDI}$ at $1.0\times$ and $+24.1\%$ at $2.0\times$ (vs.\ $+5.4\% / +1.6\%$ for $100$-trial \texttt{LLM4Branch}, $p = 1.9 \times 10^{-45} / 1.0 \times 10^{-10}$), already outperforming all five $100$-trial baselines at both scales ($p_{\mathrm{Holm}} \le 2.4 \times 10^{-8}$ and $8.2 \times 10^{-8}$) in under $3.0$ core-hours;
(2)~at \texttt{MILP-Evo}'s token budget ($1.193\text{M} \le 1.227\text{M}$ tokens, $5.34\text{h}$ strict total SCIP CPU, $k=32.2$, $4/5$ confirmed), TRACE reaches $+36.4\%$ at $1.0\times$ and $+24.5\%$ at $2.0\times$ (vs.\ $+17.2\% / +12.0\%$ for \texttt{MILP-Evo}, $p = 1.0 \times 10^{-32} / 3.0 \times 10^{-10}$);
(3)~at \texttt{CoMILP}'s token budget ($3.407\text{M} \le 3.456\text{M}$ tokens, $9.32\text{h}$ strict total SCIP CPU, $k=65.0$, $4/5$ confirmed), TRACE achieves $+36.5\%$ and $+24.9\%$ (vs.\ $+12.9\% / +7.0\%$ for \texttt{CoMILP}, $p = 7.5 \times 10^{-47} / 4.8 \times 10^{-11}$); and
(4)~under a strict per-class equal-total-SCIP-CPU cap (\texttt{B\_cpu\_strict}, $k=69.6$, where total SCIP CPU charging $100\%$ of primary trials plus all mid-search LOO, multi-seed confirmation, and final LOO solves is bounded on every benchmark by the minimum total SCIP CPU across all five $100$-trial baselines, averaging $7.15 + 1.24 + 1.71 = \mathbf{10.09\textbf{h}}$, or $9.63\text{h}$ under \cref{tab:app_cost_tokens}'s formula, vs.\ $10.48$--$12.35\text{h}$ across baselines), TRACE confirms all $5/5$ classes and achieves $+37.9\%$ at $1.0\times$ and $+25.3\%$ at $2.0\times$, beating every $100$-trial baseline by $+17.0$ to $+32.5$\,pp at $1.0\times$ ($p_{\mathrm{Holm}} \le 2.1 \times 10^{-19}$) and $+13.1$ to $+23.7$\,pp at $2.0\times$ ($p_{\mathrm{Holm}} \le 3.6 \times 10^{-9}$).

\begin{table}[!htbp]
  \centering
  \caption{Held-out $1.0\times$ ($320$ unseen instances at $300$\,s) and $2.0\times$ ($80$ unseen instances at $600$\,s) performance of the five canonical \cref{tab:main_intra}a Full TRACE searches strictly truncated to matched baseline LLM token budgets and strict per-class minimum baseline total SCIP CPU (charging $100\%$ of primary trials $+$ mid-search LOO $+$ multi-seed confirmation $+$ final LOO solves; two-sided paired Wilcoxon $p$-values vs.\ the matched $100$-trial baseline, or Holm-corrected maximum $p_{\mathrm{Holm}}$ across all five $100$-trial baselines for \texttt{B\_cpu\_strict}).}
  \label{tab:app_eqbudget_holdout}
  \scriptsize
  \setlength{\tabcolsep}{2.5pt}
  \renewcommand{\arraystretch}{1.14}
  \resizebox{\textwidth}{!}{%
  \begin{tabular}{lcccccccc}
    \toprule
    \textbf{Matched Offline Budget Arm} & \textbf{Mean $k$} & \textbf{Tokens (Cap)} & \textbf{Strict Total SCIP CPU} & \textbf{Conf.} & \textbf{$1.0\times$ $\Delta$PDI $\pm$ SEM} & \textbf{$2.0\times$ $\Delta$PDI $\pm$ SEM} & \textbf{Matched $100$-Trial Baseline ($1.0\times / 2.0\times$)} & \textbf{Paired Wilcoxon $p$ ($1.0\times / 2.0\times$)} \\
    \midrule
    \textbf{\texttt{B\_tok\_L4B}} ($\le$ \texttt{LLM4Branch} tok) & $14.8$ & $0.30\text{M}$ ($0.33\text{M}$) & $1.60{+}0.34{+}1.04 = \mathbf{2.98\textbf{h}}$ & $4/5$ & $\mathbf{+33.9 \pm 0.7\%}$ & $\mathbf{+24.1 \pm 0.9\%}$ & \texttt{LLM4Branch}: $+5.4\% / +1.6\%$ ($+28.6 / +22.5\text{ pp}$) & $1.9 \times 10^{-45} / 1.0 \times 10^{-10}$ \\
    \textbf{\texttt{B\_tok\_MEV}} ($\le$ \texttt{MILP-Evo} tok)   & $32.2$ & $1.19\text{M}$ ($1.23\text{M}$) & $3.32{+}0.67{+}1.35 = \mathbf{5.34\textbf{h}}$ & $4/5$ & $\mathbf{+36.4 \pm 0.7\%}$ & $\mathbf{+24.5 \pm 0.9\%}$ & \texttt{MILP-Evo}: $+17.2\% / +12.0\%$ ($+19.1 / +12.5\text{ pp}$) & $1.0 \times 10^{-32} / 3.0 \times 10^{-10}$ \\
    \textbf{\texttt{B\_tok\_COM}} ($\le$ \texttt{CoMILP} tok)     & $65.0$ & $3.41\text{M}$ ($3.46\text{M}$) & $6.78{+}1.17{+}1.37 = \mathbf{9.32\textbf{h}}$ & $4/5$ & $\mathbf{+36.5 \pm 0.7\%}$ & $\mathbf{+24.9 \pm 1.0\%}$ & \texttt{CoMILP}: $+12.9\% / +7.0\%$ ($+23.6 / +17.9\text{ pp}$) & $7.5 \times 10^{-47} / 4.8 \times 10^{-11}$ \\
    \textbf{\texttt{B\_cpu\_strict}} ($\le \min_5$ SCIP CPU)      & $69.6$ & $4.35\text{M}$ (---)            & $7.15{+}1.24{+}1.71 = \mathbf{10.09\textbf{h}}$ & $\mathbf{5/5}$ & $\mathbf{+37.9 \pm 0.7\%}$ & $\mathbf{+25.3 \pm 1.0\%}$ & All $5$ ($10.48$--$12.35\text{h}$): $+5.4$--$20.9\% / +1.6$--$12.2\%$ & $p_{\mathrm{Holm}} \le 2.1 \times 10^{-19} / 3.6 \times 10^{-9}$ \\
    \midrule
    \textit{Ref.: Full TRACE ($100$ trials)}                      & $100.0$ & $7.66\text{M}$ (---)           & $10.31{+}1.85{+}1.21 = 13.37\text{h}$ & $5/5$ & $+39.5 \pm 0.7\%$ & $+21.4 \pm 1.0\%$ & --- & --- \\
    \bottomrule
  \end{tabular}%
  }
\end{table}

\textbf{Baseline confirmation-rule symmetry audit.}
Four of the five $100$-trial baselines in \cref{tab:main_intra}a (\texttt{SMAC 7D}, \texttt{GP-BO 7D}, \texttt{LLM4Branch}, and \texttt{MILP-Evo}) already execute the identical fresh-shift confirmation and $\varepsilon_{\mathrm{sel}}$ fallback-to-$\sigma_0$ selection procedure ($0.43$--$0.70$\,h confirmation SCIP CPU included in \cref{tab:app_cost_tokens}): confirmation passes $5/5$ classes for \texttt{SMAC 7D} and \texttt{GP-BO 7D} (replacing overfitting training-argmax vectors on \texttt{MKP}/\texttt{Cap.\ Fac.\ Loc.} and \texttt{MIS}/\texttt{Cap.\ Fac.\ Loc.}), abstains to $\sigma_0$ on $2/5$ classes for \texttt{LLM4Branch} (\texttt{Set Cover}, \texttt{Cap.\ Fac.\ Loc.}; zeroing residual timer jitter shifts $1.0\times$ $+5.35\% \to +5.21\%$ and $2.0\times$ $+1.63\% \to +1.59\%$), and abstains on $1/5$ for \texttt{MILP-Evo} (\texttt{Set Cover}; on \texttt{MKP}, its exported strategy passed fresh-shift confirmation at $+17.3\%$ on training instances before regressing $-5.4\%$ out-of-sample). Applying the same $\varepsilon_{\mathrm{sel}}$ fallback rule to \texttt{CoMILP} (whose native MCTS exports its best terminal reward node) triggers fallback only on \texttt{MKP} ($-0.01\% \to 0.00\%$ at $1.0\times$), shifting its five-class mean by $+0.002$\,pp at $1.0\times$ ($+12.88\% \to +12.88\%$) and $+0.06$\,pp at $2.0\times$ ($+7.05\% \to +7.11\%$). Even under an oracle post-hoc clamp replacing every negative held-out class of every baseline with $0.0\%$, baseline $1.0\times$ means reach at most $20.9\%$ (\texttt{GP-BO 7D}), $18.5\%$ (\texttt{SMAC 7D}), $18.3\%$ (\texttt{MILP-Evo}), $13.1\%$ (\texttt{CoMILP}), and $5.2\%$ (\texttt{LLM4Branch}) --- still $17.1$--$32.7$\,pp below \texttt{B\_cpu\_strict} ($+37.9\%$) and Full TRACE ($+39.5\%$).

\begin{figure}[!htbp]
  \centering
  \includegraphics[width=0.96\textwidth]{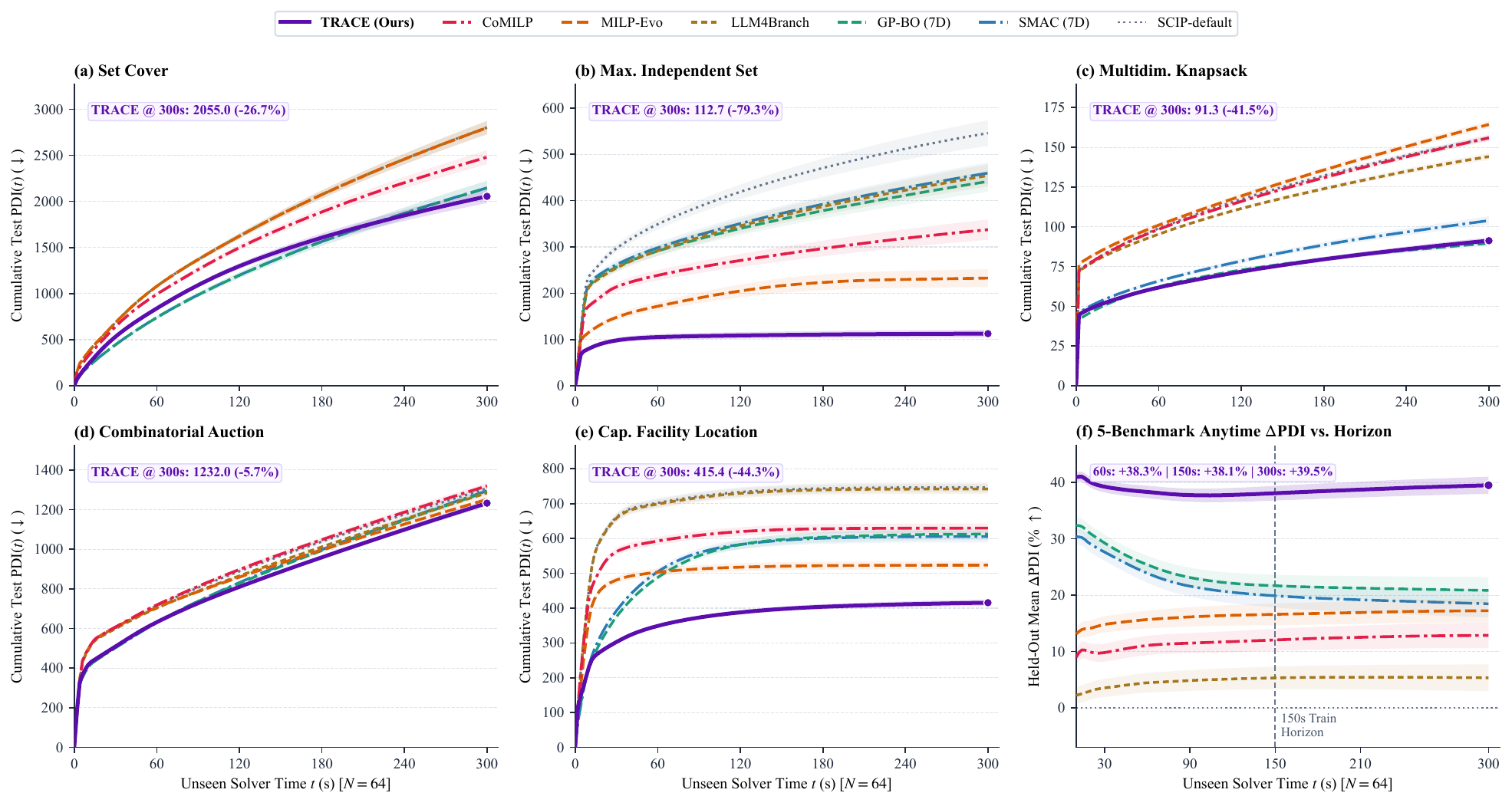}
  \caption{Held-out anytime cumulative $\mathrm{PDI}(t)$ trajectories over $t \in [0, 300]\text{s}$ ($N = 64$ unseen instances per benchmark; panel badges report reduction in class-mean $\mathrm{PDI}(300\text{s})$).}
  \label{fig:app_anytime_2x3}
\end{figure}

\textbf{3. Anytime Horizon, Multi-Scale, and Solver-Seed Generalization.}
We evaluate strategies trained on three $1.0\times$ instances ($150$\,s limit) along three generalization axes:
(1)~\emph{Anytime $0$--$300$\,s trajectories (\cref{fig:app_anytime_2x3}).} Across $64$ unseen instances per benchmark, TRACE maintains the lowest five-benchmark cumulative PDI throughout $0$--$300$\,s (leading four of five classes, while \texttt{GP-BO 7D} edges TRACE $89.6$ vs.\ $91.3$ at $300$\,s on \texttt{MKP}), extending smoothly past the $150$\,s training horizon ($+38.1\%$ mean $\Delta\text{PDI}$ at $150$\,s and $+39.5\%$ at $300$\,s).
(2)~\emph{Zero-shot $0.6\times$--$2.0\times$ scale extrapolation (\cref{tab:app_multiscale}).} TRACE leads at all four scales, moving from $+42.60\%$ ($0.6\times$) and $+39.51\%$ ($1.0\times$, $N=64$ test split matching \cref{tab:main_intra}a) to $+28.37\%$ ($1.5\times$) and $+21.39\%$ at $2.0\times$ ($54.1\%$ retention of its $1.0\times$ gain).
(3)~\emph{$16$ unseen solver seeds (\cref{tab:app_seed16}).} Varying row and column permutations and internal tie-breaking on a fixed reference instance per benchmark ($300$\,s), TRACE ranks first on all five benchmarks ($+44.9\%$ mean $\Delta\text{PDI}$). Across both \cref{tab:main_intra}a and \cref{tab:app_seed16}, changes on \texttt{Comb.\ Auction} remain small across methods ($-1.0\%$ to $+5.7\%$ across unseen instances and $-2.1\%$ to $+6.6\%$ across solver seeds): default SCIP's set-packing clique cuts and reliability pseudocost branching already close most of the root gap quickly, leaving the remaining gap in small symmetric tail subtrees.

\begin{table}[!htbp]
  \centering
  \caption{Zero-shot multi-scale extrapolation ($5$-benchmark mean $\Delta\text{PDI}$ across $0.6\times$--$2.0\times$ unseen instances; all strategies trained strictly at $1.0\times$, with $1.0\times$ reporting the $N=64$ test split from \cref{tab:main_intra}a and $0.6\times, 1.5\times, 2.0\times$ evaluated on $N=16$ unseen scaled instances per benchmark under scale-proportional time limits).}
  \label{tab:app_multiscale}
  \scriptsize
  \setlength{\tabcolsep}{5.5pt}
  \renewcommand{\arraystretch}{1.15}
  \begin{tabular}{lccccc}
    \toprule
    \textbf{Method (Trained at $1.0\times$)} & \textbf{$0.6\times$ ($180\text{s}$)} & \textbf{$1.0\times$ ($300\text{s}$)} & \textbf{$1.5\times$ ($450\text{s}$)} & \textbf{$2.0\times$ ($600\text{s}$)} & \textbf{Retention ($2.0\times / 1.0\times$)} \\
    \midrule
    \textbf{TRACE (Ours)} & $\mathbf{+42.60\%}$ & $\mathbf{+39.51\%}$ & $\mathbf{+28.37\%}$ & $\mathbf{+21.39\%}$ & $54.1\%$ \\
    \texttt{GP-BO (7D)}   & $+37.38\%$ & $+20.85\%$ & $+12.13\%$ & $+10.61\%$ & $50.9\%$ \\
    \texttt{SMAC (7D)}    & $+34.20\%$ & $+18.48\%$ & $+12.99\%$ & $+12.18\%$ & $65.9\%$ \\
    \texttt{MILP-Evo}     & $+18.40\%$ & $+17.25\%$ & $+14.18\%$ & $+11.97\%$ & $69.4\%$ \\
    \texttt{CoMILP}       & $+17.93\%$ & $+12.88\%$ & $+7.83\%$  & $+7.05\%$  & $54.7\%$ \\
    \texttt{LLM4Branch}   & $+8.77\%$  & $+5.35\%$  & $+4.04\%$  & $+1.63\%$  & $30.5\%$ \\
    \bottomrule
  \end{tabular}
\end{table}

\begin{table}[!htbp]
  \centering
  \caption{Generalization across $16$ unseen solver randomization seeds on a fixed reference instance per benchmark ($300\text{s}$ limit, mean $\Delta\text{PDI} \pm \mathrm{SEM}$).}
  \label{tab:app_seed16}
  \scriptsize
  \setlength{\tabcolsep}{5pt}
  \renewcommand{\arraystretch}{1.15}
  \begin{tabular}{lcccccc}
    \toprule
    \textbf{Benchmark} & \texttt{SMAC (7D)} & \texttt{GP-BO (7D)} & \texttt{LLM4Branch} & \texttt{MILP-Evo} & \texttt{CoMILP} & \textbf{TRACE (Ours)} \\
    \midrule
    \texttt{Set Cover}       & $+40.1 \pm 1.3\%$ & $+40.4 \pm 1.3\%$ & $-0.1 \pm 0.2\%$ & $+0.5 \pm 0.1\%$  & $+22.8 \pm 1.7\%$ & $\mathbf{+47.0 \pm 1.1\%}$ \\
    \texttt{MIS}             & $+19.0 \pm 4.8\%$ & $+22.9 \pm 6.6\%$ & $+47.7 \pm 2.3\%$ & $+56.7 \pm 2.6\%$ & $+47.7 \pm 3.3\%$ & $\mathbf{+73.1 \pm 1.7\%}$ \\
    \texttt{MKP}             & $+36.1 \pm 3.2\%$ & $+40.2 \pm 2.7\%$ & $+11.1 \pm 4.5\%$ & $+8.6 \pm 3.2\%$  & $+3.2 \pm 3.1\%$  & $\mathbf{+45.2 \pm 4.2\%}$ \\
    \texttt{Comb.\ Auction}  & $+5.1 \pm 1.8\%$  & $+3.7 \pm 2.4\%$  & $-2.1 \pm 1.8\%$  & $+6.1 \pm 1.9\%$  & $+4.0 \pm 1.4\%$  & $\mathbf{+6.6 \pm 2.0\%}$ \\
    \texttt{Cap.\ Fac.\ Loc.} & $+26.4 \pm 3.2\%$ & $+29.2 \pm 2.1\%$ & $+35.9 \pm 0.8\%$ & $+42.3 \pm 1.3\%$ & $-3.0 \pm 1.9\%$  & $\mathbf{+52.7 \pm 1.3\%}$ \\
    \bottomrule
  \end{tabular}
\end{table}

\textbf{4. Stage-1 Probe Baselines and End-to-End Re-Search Ablations.}
First, to isolate how much of TRACE's performance comes from Stage-1 initialization versus Stage-2 coupled refinement, we evaluate two Stage-1-only baselines across all five benchmarks under the identical disjoint multi-shift confirmation, $\varepsilon_{\mathrm{sel}}$ noise-margin fallback, LOO decomposition, and held-out $1.0\times$ ($N=64$, $300$\,s) and $2.0\times$ ($N=16$, $600$\,s) protocol used for Full TRACE and \texttt{A1--B3}:
\texttt{Stage1-6Fixed} (the six problem-agnostic fixed single-subsystem switches in \cref{app:alg_pseudocode}, reused identically across all five standard benchmarks and all $36$ \texttt{MIPLIB 2017} instances with $0$ LLM calls) and \texttt{Stage1-All8} (all eight Stage-1 candidates, adding the two Stage-1 LLM composite configurations proposed from $\bar{\tau}(\sigma_0)$).
On the training instances (\cref{eq:reward}, \cref{fig:main_intra}a), five-benchmark mean best-so-far training PDI reduction progresses from $+20.0\%$ after \texttt{Stage1-6Fixed} (trials $1$--$6$) to $+21.6\%$ after \texttt{Stage1-All8} (trials $1$--$8$), $+30.8\%$ by trial~$10$, and $+40.1\%$ at trial~$100$ for Full TRACE, compared with $+25.5\%$ and $+25.9\%$ at trial~$100$ for \texttt{GP-BO (7D)} and \texttt{SMAC (7D)}.
On held-out test instances (\cref{tab:app_stage1_only}), \texttt{Stage1-6Fixed} passes confirmation on $3/5$ classes (\texttt{Set Cover}, \texttt{MIS}, \texttt{MKP}; falling back to $\sigma_0$ on \texttt{Comb.\ Auction} and \texttt{Cap.\ Fac.\ Loc.}) and achieves $+9.9\%$ mean $\Delta\text{PDI}$ at $1.0\times$ ($-29.6$\,pp below Full TRACE, $p = 2.4 \times 10^{-43}$) and $+4.8\%$ at $2.0\times$ ($-16.6$\,pp, $p = 4.7 \times 10^{-11}$; unconfirmed raw training-argmax \texttt{Stage1-6Fixed-Raw}: $+11.5\%$ and $+4.4\%$).
Adding the two trace-guided Stage-1 LLM proposals in \texttt{Stage1-All8} ($3/5$ confirmed) raises held-out $\Delta\text{PDI}$ to $+22.3\%$ at $1.0\times$ ($-17.2$\,pp vs.\ Full TRACE, $p = 1.1 \times 10^{-38}$, driven by \texttt{MIS} rising from $-0.2\%$ to $+60.2\%$) and $+8.8\%$ at $2.0\times$ ($-12.6$\,pp, $p = 6.5 \times 10^{-10}$; unconfirmed raw \texttt{Stage1-All8-Raw}: $+21.5\%$ and $+7.6\%$).
Notably, running $92$ additional parameter-only trials in \texttt{B2} ($+21.2\%$ at $1.0\times$, $+4.3\%$ at $2.0\times$) does not improve over \texttt{Stage1-All8} at $1.0\times$ and lowers $2.0\times$ retention from $+8.8\%$ to $+4.3\%$, whereas Stage-2 coupled refinement over $(\theta,\rho,\pi)$ confirms all $5/5$ classes and lifts held-out gains to $+39.5\%$ at $1.0\times$ and $+21.4\%$ at $2.0\times$.

\begin{table}[!htbp]
  \centering
  \caption{Per-benchmark held-out $\Delta\text{PDI}$ ($\pm$ test SEM) for Stage-1-only baselines under the standard $\varepsilon_{\mathrm{sel}}$ confirmation rule (\texttt{Stage1-6Fixed}, \texttt{Stage1-All8}) and unconfirmed raw training-argmax (\texttt{-Raw}) across \textbf{(a)}~$1.0\times$ unseen instances ($N=64$ per class, $320$ total at $300$\,s) and \textbf{(b)}~$2.0\times$ zero-shot scale extrapolation ($N=16$ per class, $80$ total at $600$\,s), with two-sided paired Wilcoxon $p$-values vs.\ Full TRACE ($B=100$).}
  \label{tab:app_stage1_only}
  \scriptsize
  \setlength{\tabcolsep}{2.6pt}
  \renewcommand{\arraystretch}{1.13}
  \resizebox{\textwidth}{!}{%
  \begin{tabular}{lcccccccc}
    \toprule
    \textbf{Variant} & \textbf{Set Cover} & \textbf{MIS} & \textbf{MKP} & \textbf{Comb.\ Auction} & \textbf{Cap.\ Fac.\ Loc.} & \textbf{Mean $\Delta$PDI} & \textbf{Conf.} & \textbf{$p$ vs.\ Full} \\
    \midrule
    \multicolumn{9}{@{}l}{\textit{(a) Unseen $1.0\times$ Held-Out Test ($N = 64$ per benchmark $= 320$ instances @ $300\text{s}$)}} \\
    \texttt{Stage1-6Fixed} ($6$ fixed, $0$ LLM) & $+17.6 \pm 1.5\%$ & $-0.2 \pm 3.6\%$ & $+32.0 \pm 2.9\%$ & $0.0\%$ ($\sigma_0$) & $0.0\%$ ($\sigma_0$) & $+9.9\%$ & $3/5$ & $2.4 \times 10^{-43}$ \\
    \texttt{Stage1-All8} ($6$ fixed $+$ $2$ LLM) & $+17.6 \pm 1.5\%$ & $+60.2 \pm 1.5\%$ & $+33.6 \pm 2.7\%$ & $0.0\%$ ($\sigma_0$) & $0.0\%$ ($\sigma_0$) & $+22.3\%$ & $3/5$ & $1.1 \times 10^{-38}$ \\
    \texttt{Stage1-6Fixed-Raw} (unconfirmed) & $+17.6 \pm 1.5\%$ & $+18.7 \pm 2.6\%$ & $+18.1 \pm 2.4\%$ & $+0.0 \pm 0.1\%$ & $+3.0 \pm 0.4\%$ & $+11.5\%$ & --- & $4.6 \times 10^{-49}$ \\
    \texttt{Stage1-All8-Raw} (unconfirmed) & $+17.6 \pm 1.5\%$ & $+57.7 \pm 1.5\%$ & $+26.9 \pm 2.0\%$ & $+2.1 \pm 1.0\%$ & $+3.0 \pm 0.4\%$ & $+21.5\%$ & --- & $1.3 \times 10^{-43}$ \\
    \textbf{TRACE (Full, $B=100$)} & $\mathbf{+26.7 \pm 1.6\%}$ & $\mathbf{+79.3 \pm 0.8\%}$ & $\mathbf{+41.5 \pm 2.0\%}$ & $\mathbf{+5.7 \pm 0.9\%}$ & $\mathbf{+44.4 \pm 1.6\%}$ & $\mathbf{+39.5\%}$ & $\mathbf{5/5}$ & --- \\
    \midrule
    \multicolumn{9}{@{}l}{\textit{(b) Zero-Shot $2.0\times$ Scale Extrapolation ($N = 16$ per benchmark $= 80$ instances @ $600\text{s}$)}} \\
    \texttt{Stage1-6Fixed} ($6$ fixed, $0$ LLM) & $+1.1 \pm 1.2\%$ & $-2.3 \pm 2.3\%$ & $+25.1 \pm 2.1\%$ & $0.0\%$ ($\sigma_0$) & $0.0\%$ ($\sigma_0$) & $+4.8\%$ & $3/5$ & $4.7 \times 10^{-11}$ \\
    \texttt{Stage1-All8} ($6$ fixed $+$ $2$ LLM) & $+1.1 \pm 1.2\%$ & $+16.0 \pm 3.7\%$ & $+26.7 \pm 2.5\%$ & $0.0\%$ ($\sigma_0$) & $0.0\%$ ($\sigma_0$) & $+8.8\%$ & $3/5$ & $6.5 \times 10^{-10}$ \\
    \texttt{Stage1-6Fixed-Raw} (unconfirmed) & $+1.1 \pm 1.2\%$ & $-0.7 \pm 2.9\%$ & $+21.7 \pm 2.6\%$ & $+0.5 \pm 0.2\%$ & $-0.7 \pm 0.7\%$ & $+4.4\%$ & --- & $2.0 \times 10^{-11}$ \\
    \texttt{Stage1-All8-Raw} (unconfirmed) & $+1.1 \pm 1.2\%$ & $+14.9 \pm 2.9\%$ & $+23.3 \pm 2.3\%$ & $-0.7 \pm 0.8\%$ & $-0.7 \pm 0.7\%$ & $+7.6\%$ & --- & $3.0 \times 10^{-11}$ \\
    \textbf{TRACE (Full, $B=100$)} & $\mathbf{+2.2\%}$ & $\mathbf{+36.5\%}$ & $\mathbf{+30.7\%}$ & $\mathbf{+3.6\%}$ & $\mathbf{+34.0\%}$ & $\mathbf{+21.4\%}$ & $\mathbf{5/5}$ & --- \\
    \bottomrule
  \end{tabular}%
  }
\end{table}

Second, removing a module from a finished strategy measures its contribution to that particular strategy; to test how the search process itself affects the result, we rerun the $100$-trial search with one mechanism disabled (\texttt{A1--A5}) or one restriction on the strategy space (\texttt{B1--B3}).
Across the five benchmarks, this gives $40$ searches on the same three training instances per class with a $150$\,s limit and the same LLM.
For each variant we evaluate the exported strategies on $320$ unseen instances at $1.0\times$ and $80$ at $2.0\times$.
If confirmation returns $\sigma_0$, the reduction is zero.
Across the five classes, full TRACE and \texttt{B2} pass confirmation on $5/5$ classes, \texttt{A3}, \texttt{A4}, and \texttt{B3} on $4/5$, and \texttt{A1}, \texttt{A2}, \texttt{A5}, and \texttt{B1} on $3/5$ (\cref{tab:main_ablation}).
Evaluating the unconfirmed training-best strategy directly on all $64$ unseen test instances shows that every fallback run in \texttt{A1}--\,\texttt{B3} actually regressed on held-out test instances ($-0.46\%$ to $-19.88\%$ at $1.0\times$ and $-0.17\%$ to $-22.65\%$ at $2.0\times$): omitting confirmation fallback therefore lowers five-class held-out means further from $+29.21\%$ to $+25.78\%$ ($1.0\times$) and $+9.55\%$ to $+4.31\%$ ($2.0\times$) on \texttt{A1}, from $+4.06\%$ to $+0.66\%$ ($1.0\times$) and $-1.18\%$ to $-4.32\%$ ($2.0\times$) on \texttt{A2}, from $+17.55\%$ to $+15.60\%$ on \texttt{A3}, from $+21.87\%$ to $+20.73\%$ on \texttt{A4}, from $+10.66\%$ to $+6.59\%$ ($1.0\times$) and $+4.04\%$ to $+0.27\%$ ($2.0\times$) on \texttt{A5}, from $+12.96\%$ to $+10.70\%$ on \texttt{B1}, and from $+30.94\%$ to $+30.11\%$ on \texttt{B3}.
Confirmation fallback therefore prevents unconfirmed ablated incumbents from degrading held-out performance.

Mechanism logs across the $500$ primary search trials ($5 \times 100$) explain why Stage-1 probing, trace diagnostics, and LOO pruning are all required:
(i)~in full TRACE, Block-3 execution counters trigger inactive-component warnings in $150/500$ trials ($30.0\%$, including $54$ trials where synthesized phase rules never fired and $96$ trials where custom scorers or callbacks made zero active decisions), guiding $16$ explicit \texttt{simplify} edits and $20$ accepted mid-search LOO prunings, while post-trial trace comparisons classify $129/277$ ($46.6\%$) canonical hypotheses in $\mathcal{E}$ as \texttt{contradicted}, $64/277$ ($23.1\%$) as \texttt{supported}, and $84/277$ ($30.3\%$) as \texttt{inconclusive}; and
(ii)~in \texttt{A2} (removing Stage-1 probing across $500$ trials), without contrastive Stage-1 probe traces at $\sigma_0$ the search never proposes a macro subsystem switch ($0/500$ trials), escalates into callback synthesis at trial~$1$ on four of five benchmarks (and trial~$7$ on \texttt{MKP}) under unmodified default upstream settings ($53.0\%$ callback trials vs.\ $26.8\%$ starting at trials~$9$--$17$ in Full TRACE), and collapses onto a single root branch on \texttt{Set Cover} and \texttt{MIS}, leaving held-out gains at $+4.06\%$ ($1.0\times$) and $-1.18\%$ ($2.0\times$).
Meanwhile, keeping all Stage-1 probes and trace mechanisms on the discrete $136$-parameter grid (\texttt{B2}) plateaus at $+21.18\%$ and $+4.31\%$ under this budget (comparable to \texttt{GP-BO 7D} at $+20.85\%$), whereas open native parameters with dynamic phase rules (\texttt{B3}: $+30.94\%$ and $+14.49\%$) and callbacks (full: $+39.51\%$ and $+21.39\%$) unlock the remaining gains; stripping dynamic phase rules $\rho$ from \texttt{B3}'s exported strategies while holding its open static parameters $\theta$ fixed (\texttt{B3 w/o} $\rho$) lowers five-benchmark mean $\Delta\text{PDI}$ to $+26.43\%$ at $1.0\times$ and $+11.67\%$ at $2.0\times$ (\texttt{Set Cover} $+29.0\% \to +18.2\%$ and $+2.4\% \to +2.3\%$; \texttt{MIS} $+78.9\% \to +75.5\%$ and $+31.0\% \to +21.8\%$; \texttt{MKP} $+41.7\% \to +35.1\%$ and $+32.2\% \to +28.5\%$; \texttt{Comb.\ Auction} $+5.0\% \to +3.4\%$ and $+6.9\% \to +5.8\%$; \texttt{Cap.\ Fac.\ Loc.} $0.0\%$ fallback), confirming that event-driven phase rules $\rho$ contribute directly within fixed $(\theta,\rho)$ strategies ($+4.51$\,pp at $1.0\times$ and $+2.82$\,pp at $2.0\times$), while expanding the search space to include Python callbacks $\pi$ lifts three-seed macro performance across all three seeds ($+3.9$\,pp at $1.0\times$ and $+3.8$\,pp at $2.0\times$; \cref{tab:app_3seed_repeats}). Independently, removing ten-module diagnostics inside the full three-layer space (\texttt{A1}) drops $1.0\times$ and $2.0\times$ reductions to $+29.21\%$ and $+9.55\%$.
For fixed exported strategies, two-sided paired Wilcoxon tests across held-out test instances ($N=320$ at $1.0\times$ / $N=80$ at $2.0\times$) give $p = 8.0\times 10^{-17} / 1.3\times 10^{-9}$ vs.\ \texttt{A1}, $2.6\times 10^{-52} / 1.1\times 10^{-12}$ vs.\ \texttt{A2}, $1.6\times 10^{-33} / 8.8\times 10^{-10}$ vs.\ \texttt{A3}, $6.0\times 10^{-37} / 9.4\times 10^{-11}$ vs.\ \texttt{A4}, $2.2\times 10^{-38} / 1.1\times 10^{-11}$ vs.\ \texttt{A5}, $8.4\times 10^{-30} / 1.1\times 10^{-6}$ vs.\ \texttt{B1}, $1.7\times 10^{-26} / 2.8\times 10^{-9}$ vs.\ \texttt{B2}, and $3.4\times 10^{-5} / 2.2\times 10^{-3}$ vs.\ \texttt{B3}; cross-seed search variation across independent $100$-trial runs is evaluated in \cref{tab:app_3seed_repeats}.

\begin{figure}[!htbp]
  \centering
  \includegraphics[width=0.96\textwidth]{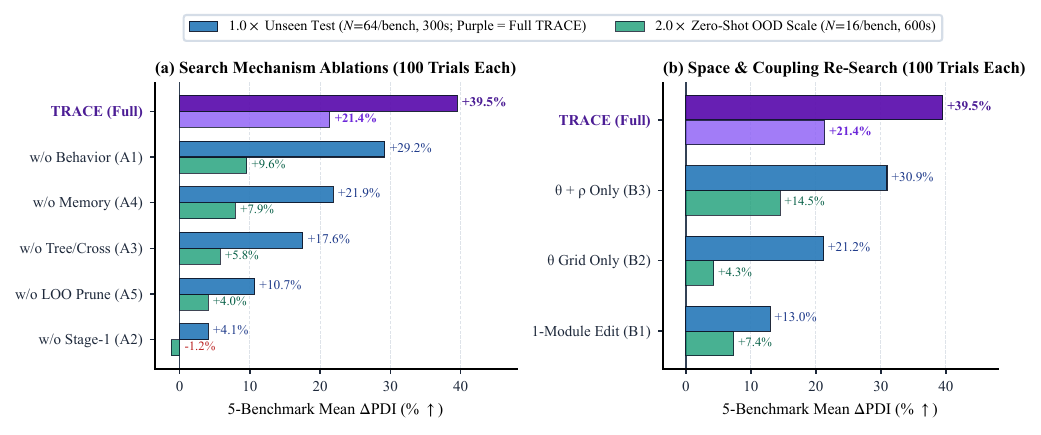}
  \caption{End-to-end $100$-trial re-search ablations ($40$ independent runs, $5$-benchmark mean $\Delta\text{PDI}$ [\% $\uparrow$] on $1.0\times$ unseen test [$N=64$, $300\text{s}$] and $2.0\times$ zero-shot scale extrapolation [$N=16$, $600\text{s}$]): \textbf{(a)}~search mechanism ablations (\texttt{A1--A5}); \textbf{(b)}~customization-space and multi-module coupling re-search ablations (\texttt{B1--B3}).}
  \label{fig:app_search_ablation}
\end{figure}

\textbf{5. Multi-Seed Search Robustness.}
To assess sensitivity to stochastic LLM sampling during search, we run three independent $100$-trial searches per benchmark ($B=100$, $150$\,s training limit) for both full TRACE ($\theta + \rho + \pi$) and callback-free \texttt{B3} ($\theta + \rho$, no $\pi$; $30$ independent $100$-trial runs $= 3{,}000$ primary solver trials in total), with Seed~1 corresponding to the frozen primary runs in \cref{tab:main_intra}a and \cref{tab:main_ablation}.
\Cref{tab:app_3seed_repeats} reports the held-out $\Delta\text{PDI}$ and confirmation fallback markers ($\sigma_0$) for every search seed together with the three-seed mean and sample standard deviation on $64$ unseen instances per benchmark at $1.0\times$ ($300$\,s) and $16$ unseen instances at $2.0\times$ ($600$\,s).
Full TRACE confirms all $15/15$ searches and exhibits low run-to-run variance on the five-benchmark aggregate, achieving $+39.5\%$, $+40.0\%$, and $+42.3\%$ at $1.0\times$ ($+40.6 \pm 1.5\%$) and $+21.4\%$, $+27.9\%$, and $+26.2\%$ at $2.0\times$ ($+25.1 \pm 3.4\%$), so Seed~1 in \cref{tab:main_intra}a lies slightly below the three-seed mean.
Comparing against \texttt{B3} ($14/15$ confirmed; $+30.9\%$, $+38.9\%$, and $+40.2\%$ at $1.0\times$, averaging $+36.7 \pm 5.0\%$, and $+21.3 \pm 5.9\%$ at $2.0\times$) clarifies where Python callbacks contribute beyond parameters and phase rules: on separation-budget-dominated \texttt{Set Cover}, $(\theta,\rho)$ already captures the gain ($+30.0 \pm 1.1\%$ vs.\ $+27.6 \pm 1.6\%$), whereas full TRACE leads the three-seed mean on four of five classes at $1.0\times$, consistently lifting branching-heavy \texttt{MIS} on every seed ($+77.9 \pm 2.8\% \to +83.1 \pm 3.8\%$ at $1.0\times$; $+29.4 \pm 2.2\% \to +39.2 \pm 6.5\%$ at $2.0\times$), leading the five-benchmark aggregate even on Seeds~2 and~3 where \texttt{B3} incurs zero confirmation fallbacks ($+40.0\%$ vs.\ $+38.9\%$ and $+42.3\%$ vs.\ $+40.2\%$ at $1.0\times$; $+27.9\%$ vs.\ $+24.3\%$ and $+26.2\%$ vs.\ $+25.0\%$ at $2.0\times$), and avoiding \texttt{B3}'s Seed-1 confirmation fallback on \texttt{Cap.\ Fac.\ Loc.} (unconfirmed raw $-4.2\% / -4.0\%$, whereas Seeds~2--3 confirm at $+46.9\%$ and $+50.1\%$).

\begin{table}[!htbp]
  \centering
  \caption{Multi-seed search robustness of \textbf{TRACE (Full, $\theta + \rho + \pi$)} and callback-free \textbf{\texttt{B3} ($\theta + \rho$, no $\pi$)} across three independent $100$-trial searches per benchmark ($30$ full $100$-trial runs $= 3{,}000$ primary solver trials; Seed~1 matches \cref{tab:main_intra}a and \cref{tab:main_ablation}, with $\sigma_0$ marking disjoint-shift confirmation fallback; held-out $\Delta\text{PDI}$ on $N=64$ unseen instances at $1.0\times$ [$300\text{s}$] and $N=16$ unseen instances at $2.0\times$ [$600\text{s}$]).}
  \label{tab:app_3seed_repeats}
  \scriptsize
  \setlength{\tabcolsep}{4.2pt}
  \renewcommand{\arraystretch}{1.14}
  \begin{tabular}{lcccccccc}
    \toprule
    & \multicolumn{4}{c}{\textbf{Unseen $1.0\times$ ($N=64$, $300\text{s}$)}} & \multicolumn{4}{c}{\textbf{Zero-Shot $2.0\times$ ($N=16$, $600\text{s}$)}} \\
    \cmidrule(lr){2-5}\cmidrule(lr){6-9}
    \textbf{Variant \& Benchmark} & \textbf{Seed 1} & \textbf{Seed 2} & \textbf{Seed 3} & \textbf{Mean $\pm$ Std} & \textbf{Seed 1} & \textbf{Seed 2} & \textbf{Seed 3} & \textbf{Mean $\pm$ Std} \\
    \midrule
    \multicolumn{9}{@{}l}{\textit{(a) \textbf{TRACE (Full)}: Native parameters $\theta$ $+$ dynamic phase rules $\rho$ $+$ Python callbacks $\pi$ ($15/15$ confirmed)}} \\
    \texttt{Set Cover}       & $+26.7\%$ & $+26.8\%$ & $+29.4\%$ & $+27.6 \pm 1.6\%$ & $+2.2\%$  & $+1.3\%$  & $+0.6\%$  & $+1.4 \pm 0.8\%$ \\
    \texttt{MIS}             & $+79.3\%$ & $+86.9\%$ & $+83.2\%$ & $\mathbf{+83.1 \pm 3.8\%}$ & $+36.5\%$ & $+46.6\%$ & $+34.5\%$ & $\mathbf{+39.2 \pm 6.5\%}$ \\
    \texttt{MKP}             & $+41.5\%$ & $+37.2\%$ & $+46.0\%$ & $\mathbf{+41.6 \pm 4.4\%}$ & $+30.7\%$ & $+29.2\%$ & $+27.2\%$ & $+29.0 \pm 1.8\%$ \\
    \texttt{Comb.\ Auction}  & $+5.7\%$  & $+1.4\%$  & $+6.7\%$  & $\mathbf{+4.6 \pm 2.8\%}$  & $+3.6\%$  & $+2.2\%$  & $+8.9\%$  & $\mathbf{+4.9 \pm 3.5\%}$ \\
    \texttt{Cap.\ Fac.\ Loc.} & $+44.4\%$ & $+47.8\%$ & $+46.0\%$ & $\mathbf{+46.1 \pm 1.7\%}$ & $+34.0\%$ & $+60.0\%$ & $+59.8\%$ & $\mathbf{+51.3 \pm 15.0\%}$ \\
    \textbf{$5$-Benchmark Mean (Full)} & $\mathbf{+39.5\%}$ & $\mathbf{+40.0\%}$ & $\mathbf{+42.3\%}$ & $\mathbf{+40.6 \pm 1.5\%}$ & $\mathbf{+21.4\%}$ & $\mathbf{+27.9\%}$ & $\mathbf{+26.2\%}$ & $\mathbf{+25.1 \pm 3.4\%}$ \\
    \midrule
    \multicolumn{9}{@{}l}{\textit{(b) \textbf{\texttt{B3} (No Callbacks $\pi$)}: Open native parameters $\theta$ $+$ dynamic phase rules $\rho$ only ($14/15$ confirmed)}} \\
    \texttt{Set Cover}       & $+29.0\%$ & $+31.1\%$ & $+29.9\%$ & $\mathbf{+30.0 \pm 1.1\%}$ & $+2.4\%$  & $+3.2\%$  & $+2.1\%$  & $\mathbf{+2.6 \pm 0.5\%}$ \\
    \texttt{MIS}             & $+78.9\%$ & $+79.9\%$ & $+74.7\%$ & $+77.9 \pm 2.8\%$ & $+31.0\%$ & $+30.3\%$ & $+27.0\%$ & $+29.4 \pm 2.2\%$ \\
    \texttt{MKP}             & $+41.7\%$ & $+32.9\%$ & $+43.3\%$ & $+39.3 \pm 5.6\%$ & $+32.2\%$ & $+25.1\%$ & $+37.4\%$ & $\mathbf{+31.6 \pm 6.2\%}$ \\
    \texttt{Comb.\ Auction}  & $+5.0\%$  & $+3.9\%$  & $+3.0\%$  & $+4.0 \pm 1.0\%$  & $+6.9\%$  & $+3.7\%$  & $+0.3\%$  & $+3.6 \pm 3.3\%$ \\
    \texttt{Cap.\ Fac.\ Loc.} & $0.0\%$ ($\sigma_0$) & $+46.9\%$ & $+50.1\%$ & $+32.3 \pm 28.0\%$ & $0.0\%$ ($\sigma_0$) & $+59.4\%$ & $+58.4\%$ & $+39.3 \pm 34.0\%$ \\
    \textbf{$5$-Benchmark Mean (\texttt{B3})} & $+30.9\%$ & $+38.9\%$ & $+40.2\%$ & $+36.7 \pm 5.0\%$ & $+14.5\%$ & $+24.3\%$ & $+25.0\%$ & $+21.3 \pm 5.9\%$ \\
    \bottomrule
  \end{tabular}
\end{table}

\subsection{Detailed \texttt{MIPLIB 2017} Results}
\label{app:exp_miplib36}

\textbf{1. Dual-Horizon Summary, Pairwise Significance, and Search Convergence.}
\Cref{tab:main_intra}b reports the $600$\,s evaluation across all seven methods on $36$ \texttt{MIPLIB 2017} instances ($144$ unseen test runs); \cref{tab:app_miplib36_300s} gives the corresponding $300$\,s summary and \cref{tab:app_miplib36_600s_tiers} breaks down the $600$\,s results across solvable ($<300$\,s) and hard ($>300$\,s) runtime tiers. At $600$\,s, TRACE lowers mean PDI on $31/36$ instances (shortening mean solve time on $19/36$, tying on $16/36$ via $15$ dual-$600$\,s timeouts plus one fallback tie at $199.2$\,s on \texttt{CMS750\_4}, and slowing solve time on $1/36$, \texttt{roll3000}, $79.5 \to 88.6$\,s, where PDI still improves by $+10.5\%$), falls back to $\sigma_0$ on four, and regresses in PDI on one (\texttt{leo1}, $-10.7\%$). On \texttt{leo1}, default SCIP's $600$\,s PDI fluctuates by $54\%$ across seeds ($3539.8$--$5451.2$); TRACE improves $300$\,s PDI on three of four unseen seeds ($+4.1\%$ mean) and wins $600$\,s test shift~$5$ by $+10.5\%$, so the single disjoint $600$\,s confirmation seed (\texttt{shift=2}) exceeded $\varepsilon_{\mathrm{sel}}$ and did not trigger fallback, even though late node-LP growth degraded two other $600$\,s seeds (four of five tuned baselines also regress on \texttt{leo1} at $600$\,s---\texttt{GP-BO} $-18.5\%$, \texttt{SMAC} $-15.2\%$, \texttt{MILP-Evo} $-301.0\%$, and \texttt{CoMILP} $-2.8\%$---while \texttt{LLM4Branch} falls back to $0.0\%$). Normal timeouts with a verified incumbent integrate their measured bound trajectory (\cref{tab:app_status_handling}), whereas runs finishing with no feasible incumbent or terminating with an execution error (e.g., \texttt{MILP-Evo} shift~$6$ on \texttt{leo1}) receive $T_{\max}$ in time and SCIP's $100 \times T_{\max}$ penalty in PDI. Averaging the four unseen seeds per instance first ($N=36$ clustered Wilcoxon tests on $\Delta\text{PDI}$ at $600$\,s), TRACE leads \texttt{CoMILP} on $23/1/12$ instances ($p = 9.48 \times 10^{-3}$; $18$ vs.\ $2$ in solve time), \texttt{MILP-Evo} on $27/4/5$ ($p = 1.26 \times 10^{-4}$), and \texttt{LLM4Branch} on $31/4/1$ ($p = 1.54 \times 10^{-6}$; $p_{\mathrm{Holm}} \le 0.028$ across all three LLM baselines), and leads \texttt{GP-BO}/\texttt{SMAC} on $21/2/13$ ($p = 0.106$ and $0.130$, with solve-time wins of $13$ vs.\ $6$ and $15$ vs.\ $6$). Across all $144$ paired seed runs ($\pm 2\%$ tie band, two-sided Wilcoxon tests):
\begin{itemize}[leftmargin=*,nosep,topsep=2pt,itemsep=2pt]
  \item \emph{$600$\,s horizon.} TRACE outperforms all five tuned baselines, recording $85 / 14 / 45$ win/tie/loss runs against \texttt{GP-BO (7D)} ($p = 1.79 \times 10^{-3}$), $75 / 20 / 49$ against \texttt{SMAC (7D)} ($p = 3.31 \times 10^{-3}$), $88 / 2 / 54$ against \texttt{CoMILP} ($p = 1.25 \times 10^{-4}$), $90 / 20 / 34$ against \texttt{MILP-Evo} ($p = 7.18 \times 10^{-8}$), and $110 / 19 / 15$ against \texttt{LLM4Branch} ($p = 7.04 \times 10^{-17}$).
  \item \emph{$300$\,s horizon.} TRACE also leads every baseline, recording $86 / 11 / 47$ against \texttt{GP-BO (7D)} ($p = 2.63 \times 10^{-4}$), $75 / 15 / 54$ against \texttt{SMAC (7D)} ($p = 1.15 \times 10^{-3}$), $102 / 3 / 39$ against \texttt{CoMILP} ($p = 1.75 \times 10^{-8}$), $101 / 17 / 26$ against \texttt{MILP-Evo} ($p = 5.66 \times 10^{-14}$), and $120 / 16 / 8$ against \texttt{LLM4Branch} ($p = 2.76 \times 10^{-19}$).
\end{itemize}

\begin{table}[!htbp]
  \centering
  \caption{Held-out $300\text{s}$ evaluation across $36$ \texttt{MIPLIB 2017} industrial instances ($4$ unseen solver seeds each $= 144$ test solves; complementing the $600\text{s}$ results in \cref{tab:main_intra}b).}
  \label{tab:app_miplib36_300s}
  \scriptsize
  \setlength{\tabcolsep}{3.0pt}
  \renewcommand{\arraystretch}{1.12}
  \resizebox{\textwidth}{!}{%
  \begin{tabular}{lccccccc}
    \toprule
    \textbf{Method ($100$ Trials)} & \textbf{Time ($\text{s}\downarrow$)} & \textbf{$\Delta$Time ($\uparrow$)} & \textbf{$\mathrm{SGM}_1$ $\Delta$Time ($\uparrow$)} & \textbf{Solved ($/144\uparrow$)} & \textbf{$\Delta$PDI ($\uparrow$)} & \textbf{$<300\text{s}$ ($\Delta$Time / $\Delta$PDI)} & \textbf{$>300\text{s}$ ($\Delta$Time / $\Delta$PDI)} \\
    \midrule
    \texttt{SCIP-default} & $198.8\text{s}$ & $0.0\%$ & $0.0\%$ & $74/144$ & $0.0\%$ & $0.0\% / 0.0\%$ & $0.0\% / 0.0\%$ \\
    \texttt{GP-BO (7D)} & $182.1\text{s}$ & $+13.1\%$ & $+16.7\%$ & $77/144$ & $+27.6\%$ & $+23.7\% / +26.3\%$ & $+2.6\% / +28.9\%$ \\
    \texttt{SMAC (7D)} & $181.9\text{s}$ & $+11.1\%$ & $+13.9\%$ & $78/144$ & $+27.9\%$ & $+18.7\% / +27.0\%$ & $+3.5\% / +28.8\%$ \\
    \texttt{LLM4Branch} & $196.7\text{s}$ & $+2.2\%$ & $+2.7\%$ & $74/144$ & $+1.6\%$ & $+4.4\% / +3.8\%$ & $+0.0\% / -0.6\%$ \\
    \texttt{MILP-Evo} & $191.3\text{s}$ & $+6.7\%$ & $+10.0\%$ & $76/144$ & $+4.5\%$ & $+12.4\% / +15.3\%$ & $+0.9\% / -6.2\%$ \\
    \texttt{CoMILP} & $187.6\text{s}$ & $+11.2\%$ & $+13.7\%$ & $77/144$ & $+22.1\%$ & $+19.9\% / +26.0\%$ & $+2.6\% / +18.2\%$ \\
    \midrule
    \textbf{TRACE (Ours)} & $\mathbf{170.3\textbf{s}}$ & $\mathbf{+23.1\%}$ & $\mathbf{+27.8\%}$ & $\mathbf{83/144}$ & $\mathbf{+34.8\%}$ & $\mathbf{+38.0\% / +35.6\%}$ & $\mathbf{+8.1\% / +34.0\%}$ \\
    \bottomrule
  \end{tabular}%
  }
\end{table}

\begin{table}[!htbp]
  \centering
  \caption{Runtime-tier-stratified held-out $600\text{s}$ summary ($\Delta\text{Time} / \Delta\text{PDI}$ relative to \texttt{SCIP-default} $= 0.0\% / 0.0\%$) across the $18$ solvable ($<300\text{s}$ default runtime) and $18$ hard ($>300\text{s}$ default runtime) \texttt{MIPLIB 2017} instances ($72$ unseen test solves per tier, complementing \cref{tab:main_intra}b and \cref{fig:app_miplib36_curves}b).}
  \label{tab:app_miplib36_600s_tiers}
  \scriptsize
  \setlength{\tabcolsep}{3.5pt}
  \renewcommand{\arraystretch}{1.14}
  \resizebox{\textwidth}{!}{%
  \begin{tabular}{lcccccc}
    \toprule
    \textbf{Tier ($600\text{s}$ Limit)} & \texttt{GP-BO (7D)} & \texttt{SMAC (7D)} & \texttt{LLM4Branch} & \texttt{MILP-Evo} & \texttt{CoMILP} & \textbf{TRACE (Ours)} \\
    \midrule
    Solvable ($<300\text{s}$, $18$ inst.) & $+23.8\% / +24.8\%$ & $+18.8\% / +25.0\%$ & $+4.4\% / +3.3\%$  & $+12.4\% / +16.6\%$ & $+19.9\% / +26.6\%$ & $\mathbf{+37.9\% / +32.1\%}$ \\
    Hard ($>300\text{s}$, $18$ inst.)     & $+3.4\% / +19.3\%$  & $+5.7\% / +19.9\%$  & $+0.0\% / -2.3\%$  & $+2.4\% / -10.1\%$  & $+3.7\% / +15.0\%$  & $\mathbf{+11.0\% / +26.6\%}$ \\
    \bottomrule
  \end{tabular}%
  }
\end{table}

\begin{figure}[!htbp]
  \centering
  \includegraphics[width=0.95\textwidth]{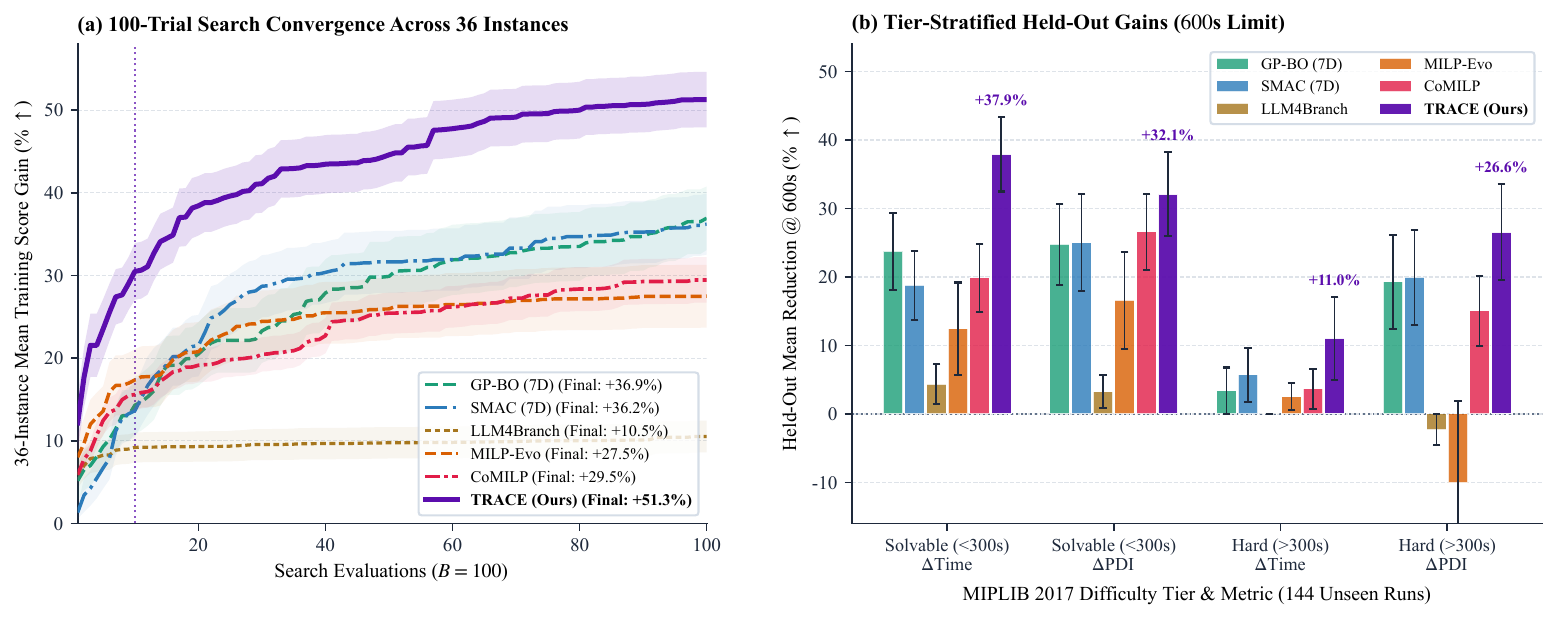}
  \caption{\texttt{MIPLIB 2017} $36$-instance aggregate dynamics: \textbf{(a)}~$100$-evaluation search convergence (mean $\pm$ SEM); \textbf{(b)}~tier-stratified held-out $\Delta\text{Time}$ and $\Delta\text{PDI}$ across solvable ($<300\text{s}$) and hard ($>300\text{s}$) industrial instances at the $600\text{s}$ limit.}
  \label{fig:app_miplib36_curves}
\end{figure}

\Cref{fig:app_miplib36_curves,tab:app_miplib36_full} report per-instance solve times, PDI reductions, $100$-trial search convergence curves, tier-stratified gains, and adopted customization layers across all $36$ instances. Among the $36$ exported strategies, $25$ include phase rules $\rho_m$ and $19$ include Python callbacks $\pi_m$. Three-layer strategies ($\theta+\rho+\pi$) account for the speedups on \texttt{binkar10\_1}, \texttt{mik-250-20-75-4}, \texttt{istanbul-no-cutoff}, and \texttt{neos-4738912-atrato}; on the last instance, default SCIP and all five tuned baselines time out at $600$\,s on all four seeds, whereas TRACE proves optimality on all four seeds in $153.1$\,s on average.

{\fontsize{5.4}{6.8}\selectfont
\setlength{\tabcolsep}{1.2pt}
\renewcommand{\arraystretch}{1.14}
\begin{longtable}{@{}rlrrrrrrp{0.215\textwidth}@{}}
  \caption{\normalsize Per-instance held-out results ($T$ in seconds and $\Delta\text{PDI}$) across all $36$ \texttt{MIPLIB 2017} instances ($600$\,s limit, mean over $4$ unseen solver seeds) for all seven methods, together with adopted customization layers and modules in TRACE.}
  \label{tab:app_miplib36_full} \tabularnewline
  \toprule
  \textbf{\#} & \textbf{Instance} & \textbf{Def.\ ($T$/PDI)} & \textbf{GP-BO} & \textbf{SMAC} & \textbf{LLM4Br.} & \textbf{MILP-Evo} & \textbf{CoMILP} & \raggedright \textbf{TRACE ($T$, $\Delta$PDI; Layers \& Modules)} \tabularnewline
  \midrule
  \endfirsthead
  \multicolumn{9}{@{}l}{\scriptsize\textit{\Cref{tab:app_miplib36_full} (continued): Per-instance held-out results ($T$ in seconds and $\Delta\text{PDI}$) across all seven methods on} \texttt{\scriptsize MIPLIB 2017} \scriptsize\textit{($600$\,s limit).}} \tabularnewline
  \toprule
  \textbf{\#} & \textbf{Instance} & \textbf{Def.\ ($T$/PDI)} & \textbf{GP-BO} & \textbf{SMAC} & \textbf{LLM4Br.} & \textbf{MILP-Evo} & \textbf{CoMILP} & \raggedright \textbf{TRACE ($T$, $\Delta$PDI; Layers \& Modules)} \tabularnewline
  \midrule
  \endhead
  \midrule
  \multicolumn{9}{r@{}}{\scriptsize\textit{Continued on next page}} \tabularnewline
  \endfoot
  \bottomrule
  \endlastfoot
  1 & \texttt{binkar10\_1} & $35.9$ / $42.3$ & $32.0$ ($+8.3\%$) & $37.2$ ($-2.4\%$) & $39.5$ ($-3.3\%$) & $35.9$ ($0.0\%$) & $23.9$ ($\mathbf{+8.8\%}$) & \raggedright $\mathbf{21.2}$ ($+4.7\%$; $\theta{+}\rho{+}\pi$: \texttt{presolve, lp, sep, cut\_mgmt, cutsel, branch, heur}) \tabularnewline
  2 & \texttt{air05} & $67.5$ / $799.6$ & $57.2$ ($+45.2\%$) & $56.8$ ($\mathbf{+45.7\%}$) & $67.5$ ($0.0\%$) & $67.5$ ($0.0\%$) & $55.8$ ($+40.5\%$) & \raggedright $\mathbf{33.7}$ ($+42.3\%$; $\theta{+}\rho$: \texttt{sep, cut\_mgmt, branch, heur}) \tabularnewline
  3 & \texttt{roll3000} & $79.5$ / $688.5$ & $79.5$ ($0.0\%$) & $79.5$ ($0.0\%$) & $79.5$ ($0.0\%$) & $79.5$ ($0.0\%$) & $\mathbf{78.1}$ ($+8.2\%$) & \raggedright $88.6$ ($\mathbf{+10.5\%}$; $\theta{+}\rho{+}\pi$: \texttt{lp, sep, cutsel, branch, heur}) \tabularnewline
  4 & \texttt{timtab1} & $120.5$ / $2490.8$ & $66.9$ ($\mathbf{+44.6\%}$) & $71.7$ ($+42.5\%$) & $120.5$ ($0.0\%$) & $120.5$ ($0.0\%$) & $127.8$ ($+12.7\%$) & \raggedright $\mathbf{63.1}$ ($+39.5\%$; $\theta{+}\rho$: \texttt{sep, heur}) \tabularnewline
  5 & \texttt{mas76} & $121.8$ / $175.5$ & $45.0$ ($+48.6\%$) & $58.5$ ($+53.9\%$) & $121.8$ ($0.0\%$) & $121.8$ ($0.0\%$) & $65.2$ ($+45.5\%$) & \raggedright $\mathbf{44.6}$ ($\mathbf{+61.9\%}$; $\theta{+}\rho$: \texttt{cut\_mgmt, branch, heur, prop}) \tabularnewline
  6 & \texttt{eil33-2} & $159.8$ / $2524.1$ & $63.5$ ($+60.6\%$) & $\mathbf{49.8}$ ($\mathbf{+72.0\%}$) & $98.4$ ($+39.9\%$) & $58.9$ ($+68.4\%$) & $86.9$ ($+44.7\%$) & \raggedright $61.4$ ($+66.8\%$; $\theta$: \texttt{cut\_mgmt, branch}) \tabularnewline
  7 & \texttt{pg5\_34} & $600.0$ / $1031.9$ & $600.0$ ($+95.6\%$) & $\mathbf{582.3}$ ($+97.2\%$) & $600.0$ ($0.0\%$) & $600.0$ ($\mathbf{+98.0\%}$) & $600.0$ ($+71.5\%$) & \raggedright $600.0$ ($+82.3\%$; $\theta{+}\pi$: \texttt{lp, cut\_mgmt, cutsel, branch}) \tabularnewline
  8 & \texttt{sct2} & $600.0$ / $357.6$ & $600.0$ ($+0.6\%$) & $600.0$ ($\mathbf{+8.9\%}$) & $600.0$ ($0.0\%$) & $600.0$ ($0.0\%$) & $600.0$ ($-17.1\%$) & \raggedright $600.0$ ($0.0\%$; fallback $\sigma_0$) \tabularnewline
  9 & \texttt{bppc4-08} & $600.0$ / $1891.6$ & $600.0$ ($\mathbf{+24.9\%}$) & $600.0$ ($+22.8\%$) & $600.0$ ($0.0\%$) & $600.0$ ($0.0\%$) & $600.0$ ($+7.7\%$) & \raggedright $600.0$ ($0.0\%$; fallback $\sigma_0$) \tabularnewline
  10 & \texttt{mcsched} & $371.1$ / $2300.5$ & $142.4$ ($+43.0\%$) & $\mathbf{137.7}$ ($+45.0\%$) & $371.1$ ($0.0\%$) & $237.3$ ($+35.9\%$) & $182.2$ ($+49.4\%$) & \raggedright $153.4$ ($\mathbf{+57.7\%}$; $\theta{+}\pi$: \texttt{cut\_mgmt, branch}) \tabularnewline
  11 & \texttt{reblock115} & $600.0$ / $2273.3$ & $600.0$ ($\mathbf{+76.9\%}$) & $600.0$ ($+71.8\%$) & $600.0$ ($0.0\%$) & $600.0$ ($+4.5\%$) & $600.0$ ($+23.6\%$) & \raggedright $600.0$ ($+17.2\%$; $\theta{+}\rho$: \texttt{cut\_mgmt, branch}) \tabularnewline
  12 & \texttt{50v-10} & $600.0$ / $4346.5$ & $600.0$ ($+15.4\%$) & $600.0$ ($+19.7\%$) & $600.0$ ($0.0\%$) & $600.0$ ($+2.9\%$) & $600.0$ ($+27.6\%$) & \raggedright $600.0$ ($\mathbf{+37.1\%}$; $\theta{+}\rho$: \texttt{lp, cut\_mgmt, heur}) \tabularnewline
  13 & \texttt{swath1} & $25.1$ / $569.8$ & $15.1$ ($+24.7\%$) & $16.4$ ($-4.1\%$) & $17.6$ ($+17.4\%$) & $\mathbf{12.5}$ ($+31.3\%$) & $18.7$ ($+24.0\%$) & \raggedright $\mathbf{12.5}$ ($\mathbf{+33.8\%}$; $\theta{+}\pi$: \texttt{lp, conflict, sep, cutsel, branch, heur}) \tabularnewline
  14 & \texttt{pg} & $45.2$ / $1390.3$ & $16.1$ ($+68.2\%$) & $40.2$ ($+91.7\%$) & $45.2$ ($0.0\%$) & $\mathbf{15.5}$ ($\mathbf{+95.5\%}$) & $\mathbf{15.5}$ ($+95.4\%$) & \raggedright $19.2$ ($+86.2\%$; $\theta$: \texttt{conflict, cut\_mgmt, heur}) \tabularnewline
  15 & \texttt{piperout-08} & $37.6$ / $2349.3$ & $27.3$ ($+47.7\%$) & $26.5$ ($\mathbf{+49.4\%}$) & $37.6$ ($0.0\%$) & $37.6$ ($0.0\%$) & $\mathbf{23.9}$ ($+39.3\%$) & \raggedright $24.0$ ($+32.8\%$; $\theta{+}\rho{+}\pi$: \texttt{presolve, sep, cutsel, nodesel, heur}) \tabularnewline
  16 & \texttt{neos-1582420} & $41.0$ / $672.8$ & $42.6$ ($-1.3\%$) & $42.6$ ($-0.4\%$) & $32.7$ ($+4.7\%$) & $59.5$ ($-6.5\%$) & $36.5$ ($+2.3\%$) & \raggedright $\mathbf{17.9}$ ($\mathbf{+19.4\%}$; $\theta$: \texttt{sep, branch, heur}) \tabularnewline
  17 & \texttt{mik-250-20-75-4} & $61.5$ / $104.6$ & $61.5$ ($0.0\%$) & $61.5$ ($0.0\%$) & $61.5$ ($0.0\%$) & $61.5$ ($0.0\%$) & $31.8$ ($+41.0\%$) & \raggedright $\mathbf{21.0}$ ($\mathbf{+77.6\%}$; $\theta{+}\rho{+}\pi$: \texttt{lp, cut\_mgmt, cutsel, nodesel, heur}) \tabularnewline
  18 & \texttt{neos-1445765} & $55.0$ / $2610.4$ & $\mathbf{41.5}$ ($+5.7\%$) & $55.0$ ($0.0\%$) & $55.0$ ($0.0\%$) & $55.0$ ($0.0\%$) & $50.8$ ($+21.8\%$) & \raggedright $43.4$ ($\mathbf{+30.3\%}$; $\theta{+}\rho{+}\pi$: \texttt{presolve, cut\_mgmt, branch}) \tabularnewline
  19 & \texttt{n5-3} & $67.8$ / $1308.7$ & $67.8$ ($0.0\%$) & $62.0$ ($+9.0\%$) & $67.8$ ($0.0\%$) & $\mathbf{27.4}$ ($\mathbf{+67.4\%}$) & $59.2$ ($+39.6\%$) & \raggedright $51.5$ ($+12.8\%$; $\theta{+}\rho$: \texttt{lp, sep, branch, heur}) \tabularnewline
  20 & \texttt{seymour1} & $91.7$ / $300.7$ & $83.0$ ($+9.9\%$) & $91.7$ ($0.0\%$) & $91.7$ ($0.0\%$) & $91.7$ ($0.0\%$) & $90.5$ ($\mathbf{+27.5\%}$) & \raggedright $\mathbf{62.5}$ ($+4.7\%$; $\theta{+}\rho{+}\pi$: \texttt{lp, sep, cutsel, branch, heur}) \tabularnewline
  21 & \texttt{istanbul-no-cutoff} & $147.8$ / $4848.1$ & $147.8$ ($0.0\%$) & $110.4$ ($+17.9\%$) & $147.8$ ($0.0\%$) & $122.9$ ($+15.0\%$) & $137.4$ ($+4.7\%$) & \raggedright $\mathbf{65.2}$ ($\mathbf{+21.8\%}$; $\theta{+}\rho{+}\pi$: \texttt{lp, sep, cutsel, branch, nodesel, heur}) \tabularnewline
  22 & \texttt{rocI-4-11} & $206.8$ / $11051.5$ & $\mathbf{150.7}$ ($\mathbf{+26.6\%}$) & $167.7$ ($+20.5\%$) & $206.8$ ($0.0\%$) & $206.8$ ($0.0\%$) & $205.9$ ($+1.1\%$) & \raggedright $194.7$ ($+6.6\%$; $\theta{+}\pi$: \texttt{cut\_mgmt, branch, heur}) \tabularnewline
  23 & \texttt{rmatr100-p10} & $215.2$ / $2410.0$ & $\mathbf{117.8}$ ($\mathbf{+57.0\%}$) & $128.2$ ($+54.2\%$) & $215.2$ ($0.0\%$) & $186.9$ ($+28.0\%$) & $201.5$ ($+17.0\%$) & \raggedright $158.3$ ($+26.8\%$; $\theta{+}\rho{+}\pi$: \texttt{sep, cut\_mgmt, cutsel, branch, nodesel, heur}) \tabularnewline
  24 & \texttt{CMS750\_4} & $\mathbf{199.2}$ / $1443.2$ & $\mathbf{199.2}$ ($0.0\%$) & $\mathbf{199.2}$ ($0.0\%$) & $\mathbf{199.2}$ ($0.0\%$) & $\mathbf{199.2}$ ($0.0\%$) & $206.2$ ($\mathbf{+4.3\%}$) & \raggedright $\mathbf{199.2}$ ($0.0\%$; fallback $\sigma_0$) \tabularnewline
  25 & \texttt{ic97\_potential} & $600.0$ / $695.6$ & $600.0$ ($\mathbf{+25.7\%}$) & $600.0$ ($+23.5\%$) & $600.0$ ($-41.1\%$) & $600.0$ ($0.0\%$) & $600.0$ ($-12.3\%$) & \raggedright $600.0$ ($+1.1\%$; $\theta{+}\rho$: \texttt{lp, cut\_mgmt, branch, nodesel, heur}) \tabularnewline
  26 & \texttt{neos-4738912-atrato} & $600.0$ / $1107.5$ & $600.0$ ($0.0\%$) & $600.0$ ($0.0\%$) & $600.0$ ($0.0\%$) & $600.0$ ($0.0\%$) & $600.0$ ($+22.8\%$) & \raggedright $\mathbf{153.1}$ ($\mathbf{+76.2\%}$; $\theta{+}\rho{+}\pi$: \texttt{lp, cut\_mgmt, branch, heur}) \tabularnewline
  27 & \texttt{seymour} & $600.0$ / $1935.0$ & $600.0$ ($0.0\%$) & $600.0$ ($+2.2\%$) & $600.0$ ($0.0\%$) & $600.0$ ($0.0\%$) & $600.0$ ($\mathbf{+12.8\%}$) & \raggedright $600.0$ ($+5.0\%$; $\theta{+}\rho$: \texttt{lp, cut\_mgmt, branch, heur}) \tabularnewline
  28 & \texttt{neos-4338804-snowy} & $600.0$ / $2404.0$ & $600.0$ ($+37.9\%$) & $600.0$ ($+41.6\%$) & $600.0$ ($0.0\%$) & $600.0$ ($-19.8\%$) & $600.0$ ($+23.6\%$) & \raggedright $600.0$ ($\mathbf{+56.3\%}$; $\rho{+}\pi$: \texttt{cutsel, nodesel}) \tabularnewline
  29 & \texttt{assign1-5-8} & $600.0$ / $3271.1$ & $600.0$ ($+11.6\%$) & $600.0$ ($-8.9\%$) & $600.0$ ($0.0\%$) & $600.0$ ($0.0\%$) & $600.0$ ($\mathbf{+15.5\%}$) & \raggedright $600.0$ ($+15.3\%$; $\theta{+}\rho{+}\pi$: \texttt{cut\_mgmt, cutsel, branch, nodesel}) \tabularnewline
  30 & \texttt{ran14x18-disj-8} & $600.0$ / $3634.0$ & $600.0$ ($-8.2\%$) & $600.0$ ($-12.1\%$) & $600.0$ ($0.0\%$) & $600.0$ ($-19.4\%$) & $600.0$ ($\mathbf{+25.1\%}$) & \raggedright $600.0$ ($+15.6\%$; $\theta{+}\rho$: \texttt{cut\_mgmt, branch, nodesel}) \tabularnewline
  31 & \texttt{supportcase18} & $600.0$ / $4735.6$ & $600.0$ ($+27.5\%$) & $600.0$ ($+20.9\%$) & $600.0$ ($0.0\%$) & $600.0$ ($+12.2\%$) & $600.0$ ($-5.3\%$) & \raggedright $600.0$ ($\mathbf{+28.4\%}$; $\theta{+}\rho{+}\pi$: \texttt{presolve, cut\_mgmt, cutsel, branch}) \tabularnewline
  32 & \texttt{leo1} & $600.0$ / $4356.8$ & $600.0$ ($-18.5\%$) & $600.0$ ($-15.2\%$) & $600.0$ ($0.0\%$) & $600.0$ ($-301.0\%$) & $600.0$ ($-2.8\%$) & \raggedright $600.0$ ($-10.7\%$; $\theta{+}\rho{+}\pi$: \texttt{presolve, cut\_mgmt, cutsel, branch, nodesel}) \tabularnewline
  33 & \texttt{rococoC10-001000} & $600.0$ / $5653.1$ & $600.0$ ($0.0\%$) & $600.0$ ($0.0\%$) & $600.0$ ($0.0\%$) & $600.0$ ($0.0\%$) & $600.0$ ($\mathbf{+16.0\%}$) & \raggedright $600.0$ ($0.0\%$; fallback $\sigma_0$) \tabularnewline
  34 & \texttt{swath3} & $424.4$ / $3427.4$ & $429.4$ ($+9.3\%$) & $268.5$ ($+34.3\%$) & $424.4$ ($0.0\%$) & $397.3$ ($+5.3\%$) & $359.1$ ($+15.5\%$) & \raggedright $\mathbf{145.8}$ ($\mathbf{+71.9\%}$; $\theta{+}\rho$: \texttt{conflict, cut\_mgmt, branch, nodesel, heur, prop}) \tabularnewline
  35 & \texttt{cost266-UUE} & $600.0$ / $5310.6$ & $600.0$ ($0.0\%$) & $600.0$ ($0.0\%$) & $600.0$ ($0.0\%$) & $600.0$ ($0.0\%$) & $600.0$ ($+7.5\%$) & \raggedright $600.0$ ($\mathbf{+23.6\%}$; $\theta{+}\rho{+}\pi$: \texttt{cut\_mgmt, cutsel, nodesel, heur}) \tabularnewline
  36 & \texttt{uct-subprob} & $600.0$ / $6104.7$ & $600.0$ ($+5.3\%$) & $600.0$ ($\mathbf{+6.9\%}$) & $600.0$ ($0.0\%$) & $600.0$ ($0.0\%$) & $600.0$ ($-10.3\%$) & \raggedright $600.0$ ($+1.8\%$; $\theta{+}\rho{+}\pi$: \texttt{sep, branch, heur}) \tabularnewline
\end{longtable}
}

\subsection{Additional Profiling Results}
\label{app:exp_profile_more}

\begin{figure}[!htbp]
  \centering
  \includegraphics[width=0.98\textwidth]{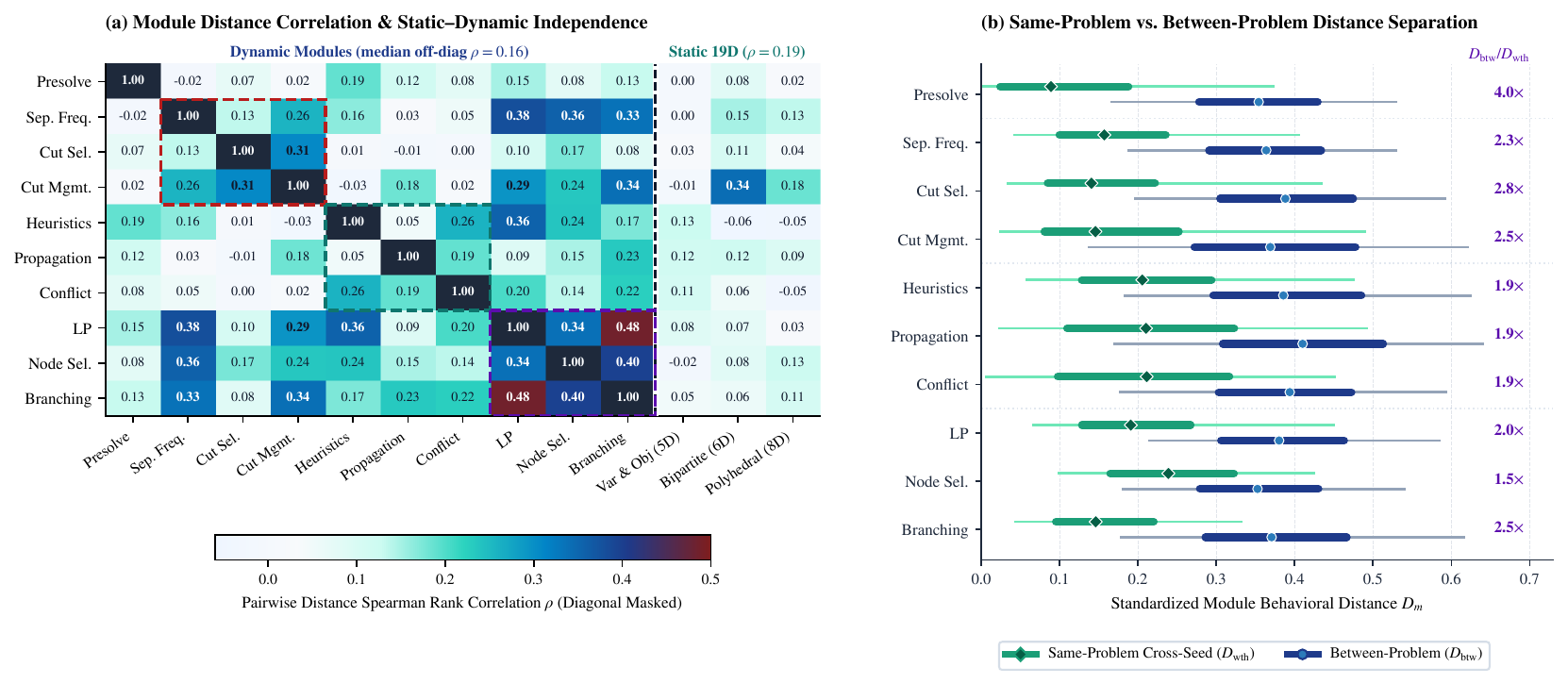}
  \caption{\textbf{(a)}~Pairwise distance Spearman rank correlations across the $10$ dynamic modules and $3$ static structural sub-blocks (dashed boxes mark strongly correlated cut, primal/propagation, and tree/LP module groups); \textbf{(b)}~same-problem cross-seed distance $D_{\text{wth}}$ vs.\ between-problem distance $D_{\text{btw}}$ across the $10$ dynamic modules.}
  \label{fig:app_ortho_snr}
\end{figure}

\begin{figure}[!htbp]
  \centering
  \includegraphics[width=0.90\textwidth]{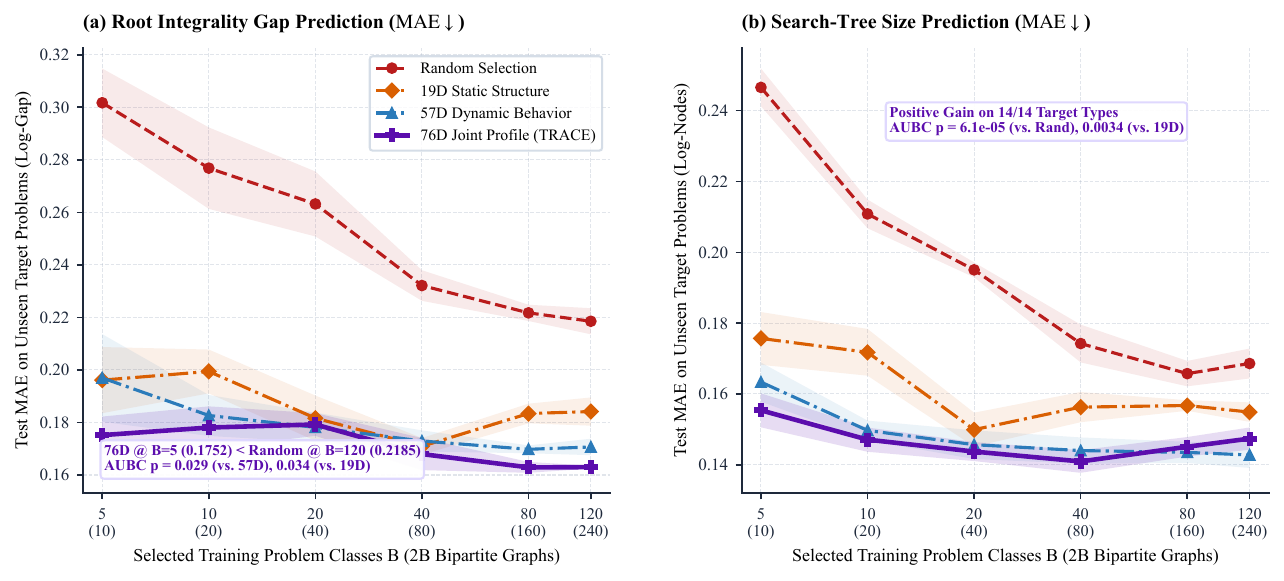}
  \caption{External bipartite-GNN cross-problem training selection ($10{,}080$ runs): \textbf{(a)}~root integrality gap test MAE vs.\ training budget $B$; \textbf{(b)}~search-tree size test MAE vs.\ $B$ (mean $\pm$ SEM across splits).}
  \label{fig:app_gnn_curves}
\end{figure}

This subsection provides two supporting analyses for \cref{sec:exp_profile}:
(1)~cross-seed stability and cross-module distance correlations across the $10$ dynamic modules (\cref{tab:app_module_snr,fig:app_ortho_snr}), and
(2)~the split protocol and per-budget test error curves for external bipartite-GNN training-problem selection (\cref{tab:app_gnn_budgets,fig:app_gnn_curves}).

\textbf{1. Repository Filtering, Cross-Seed Stability, and Cross-Module Correlation.}
We run all $2{,}018$ problem generator scripts in \texttt{MILP-Evolve} \citep{li2025towards} across three random instance seeds (\texttt{71, 72, 73}) with a $60$\,s default SCIP limit. Filtering out easy classes solved within $45$\,s as well as infeasible or load-timeout scripts leaves $843$ problem classes with complete static and dynamic features ($493$ remaining in root LP or cutting stages at $60$\,s and $350$ entering tree branching; seeds \texttt{71, 72} estimate median and IQR statistics while seed \texttt{73} serves as an unseen test instance).

To check that $60$\,s probes reflect problem characteristics rather than random seed noise, \cref{tab:app_module_snr,fig:app_ortho_snr}b compare two distances on each module $m$: the within-class cross-seed distance $D_{\text{wth}}$ (between instances of the same class generated with different seeds) and the between-class distance $D_{\text{btw}}$ (between distinct problem classes). Pure noise would yield $D_{\text{btw}} / D_{\text{wth}} \approx 1$; across all $10$ dynamic modules, $D_{\text{btw}} / D_{\text{wth}}$ ranges from $1.48\times$ to $3.98\times$ (e.g., \texttt{presolve} $3.98\times$, \texttt{cut\_selection} $2.76\times$, \texttt{branching} $2.54\times$).

\Cref{fig:app_ortho_snr}a reports pairwise Spearman rank correlations of distances across the $10$ dynamic modules and $3$ static sub-blocks:
\begin{itemize}[leftmargin=*,nosep,topsep=2pt,itemsep=2pt]
  \item \emph{Complementarity between static and dynamic views.} The overall static and dynamic distances correlate at $\rho = 0.19$, while the $3 \times 10$ static--dynamic sub-block correlations in \cref{fig:app_ortho_snr}a average $\bar{\rho} = 0.071$ ($|\rho| \le 0.13$ for presolve, cut selection, heuristics, and conflict analysis), confirming that formulation statistics do not determine runtime behavior (\cref{app:case_transfer}).
  \item \emph{Correlated module groups.} Across the ten dynamic modules (median off-diagonal $\rho = 0.16$), correlations concentrate in three interacting groups:
  (i)~tree search and LP reoptimization (\texttt{lp}, \texttt{node\_selection}, \texttt{branching}; peaking at $\rho = 0.48$ for \texttt{lp}--\texttt{branching} and $\rho = 0.40$ for \texttt{node\_selection}--\texttt{branching}), where branching choices affect child dual-simplex iterations and open-node bounds;
  (ii)~cutting-plane modules (\texttt{separation}, \texttt{cut\_selection}, \texttt{cut\_management}; $\rho = 0.13$--$0.31$, plus $\rho = 0.38$ between \texttt{separation} and \texttt{lp}), where separator volume and cut filtering jointly govern LP basis growth (\cref{app:case_intra}); and
  (iii)~primal heuristics with propagation and conflict learning (\texttt{heuristics}, \texttt{propagation}, \texttt{conflict\_analysis}; $\rho = 0.05$--$0.26$), where diving fixings trigger domain propagation and conflict analysis. By contrast, \texttt{presolve} correlates weakly with in-tree modules ($|\rho| \le 0.15$) because it removes redundant formulation blocks before tree search (\cref{app:case_transfer}).
\end{itemize}

\begin{table}[!htbp]
  \centering
  \caption{Activation share, same-problem cross-seed distance ($D_{\text{wth}}$), between-problem distance ($D_{\text{btw}}$), separation ratio ($D_{\text{btw}} / D_{\text{wth}}$), and single-module retrieval accuracy across the $3$ static sub-blocks and $10$ dynamic modules (each dynamic module's \texttt{Hit@1 / Hit@5} is evaluated over the subset of the $667$ non-singleton queries where that module is active, given by \textbf{Active Share}).}
  \label{tab:app_module_snr}
  \scriptsize
  \setlength{\tabcolsep}{3.6pt}
  \renewcommand{\arraystretch}{1.14}
  \resizebox{\textwidth}{!}{%
  \begin{tabular}{llcccccc}
    \toprule
    \textbf{View} & \textbf{Sub-Block / Module} & \textbf{Dim} & \textbf{Active Share} & \textbf{Same-Problem $D_{\text{wth}}$} & \textbf{Between-Problem $D_{\text{btw}}$} & \textbf{$D_{\text{btw}} / D_{\text{wth}}$} & \textbf{Single-View Hit@1 / Hit@5} \\
    \midrule
    \textbf{Static ($19$D)} & \texttt{var\_obj} $+$ \texttt{bipartite} $+$ \texttt{polyhedral} & $5+6+8$ & $100\%$ & $0.000$ & --- & Deterministic & $\mathbf{43.0\% / 66.4\%}$ \\
    \midrule
    \multirow{10}{*}{\textbf{Dynamic ($57$D)}}
      & \texttt{presolve}          & $5$ & $100\%$ & $0.089$ & $0.354$ & $\mathbf{3.98\times}$ & $20.8\% / 39.7\%$ \\
      & \texttt{separation}        & $6$ & $93\%$  & $0.157$ & $0.364$ & $\mathbf{2.32\times}$ & $27.5\% / 43.9\%$ \\
      & \texttt{cut\_selection}    & $6$ & $89\%$  & $0.141$ & $0.388$ & $\mathbf{2.76\times}$ & $30.5\% / 48.4\%$ \\
      & \texttt{cut\_management}   & $5$ & $89\%$  & $0.146$ & $0.369$ & $\mathbf{2.53\times}$ & $23.5\% / 45.4\%$ \\
      & \texttt{heuristics}        & $6$ & $100\%$ & $0.206$ & $0.386$ & $\mathbf{1.88\times}$ & $22.1\% / 39.5\%$ \\
      & \texttt{propagation}       & $6$ & $100\%$ & $0.210$ & $0.410$ & $\mathbf{1.95\times}$ & $21.4\% / 40.7\%$ \\
      & \texttt{conflict\_analysis}& $5$ & $85\%$  & $0.211$ & $0.394$ & $\mathbf{1.86\times}$ & $20.1\% / 34.5\%$ \\
      & \texttt{lp}                & $6$ & $97\%$  & $0.191$ & $0.380$ & $\mathbf{1.99\times}$ & $26.5\% / 46.2\%$ \\
      & \texttt{node\_selection}   & $6$ & $41\%$  & $0.239$ & $0.353$ & $\mathbf{1.48\times}$ & $20.7\% / 42.2\%$ \\
      & \texttt{branching}         & $6$ & $41\%$  & $0.146$ & $0.371$ & $\mathbf{2.54\times}$ & $27.7\% / 55.0\%$ \\
    \bottomrule
  \end{tabular}%
  }
\end{table}

\textbf{2. External Bipartite-GNN Training Selection Protocol and Per-Budget Results.}
\citet{li2025towards} show that training on diverse MILP classes improves downstream GNN generalization. Here we test budgeted training-problem selection: given three unlabeled \texttt{.mps} instances of a new target problem type, select $B$ training classes from an external repository to train a constraint--variable \texttt{Bipartite-GNN} \citep{gasse2019exact}. Following \citet{li2025towards}, the GNN takes raw bipartite graphs as input to predict two $[0, 1]$-normalized logarithmic targets. Let $z_{\text{LP}}$ denote the initial root LP objective, $z_{\text{IP}}$ the optimal (or best incumbent) integer objective, $\gamma_{\text{root}} = \min\!\big(1, |z_{\text{IP}} - z_{\text{LP}}| / \max(1, |z_{\text{IP}}|, |z_{\text{LP}}|)\big) \in [0, 1]$ the normalized root integrality gap, and $N_{\text{nodes}}$ the branch-and-bound node count under default SCIP:
\begin{equation}
  y_{\text{gap}} = \frac{\ln(1 + \kappa\,\gamma_{\text{root}})}{\ln(1 + \kappa)} \;\; (\kappa = 20), \qquad
  y_{\text{nodes}} = \min\!\left(1,\; \frac{\ln(1 + N_{\text{nodes}})}{\ln(1 + N_{\max})}\right) \;\; (N_{\max} = 20{,}000).
  \label{eq:app_gnn_targets}
\end{equation}
Because $\gamma_{\text{root}}$ is right-skewed near zero across MILP classes, $\ln(1 + \kappa\gamma_{\text{root}})$ with $\kappa = 20$ increases resolution on small root gaps while dividing by $\ln(1 + \kappa)$ maps $\gamma_{\text{root}} = 1$ to $y_{\text{gap}} = 1$.

Each of the $843$ classes carries a ground-truth modeling type label ($321$ distinct types; leave-one-out same-type \texttt{Hit@1}/\texttt{Hit@5} in \cref{tab:main_profile,tab:app_module_snr} queries the $667$ classes whose type has at least two generators, while keeping all $842$ non-self classes in the candidate pool). For GNN selection, we evaluate all $14$ modeling types with at least $11$ classes across five random splits per type (paired Wilcoxon tests in \cref{tab:app_gnn_budgets} treat the $N=14$ type-level AUBC means as paired units). Each split samples $2$--$3$ classes of the target type as query anchors (probed on two seeds each to match deployment from unlabeled target instances), holds out $60\%$ ($7$--$21$ classes) of that type for testing, and leaves the remaining $819$--$834$ repository classes (including $2$--$11$ non-anchor, non-test generators of the target type, with all type labels hidden) as the candidate pool. Random, $57$D Dynamic, $19$D Static, and $76$D Joint ($\alpha = 0.5$) rank the pool and select nested prefixes of $B \in \{5, 10, 20, 40, 80, 120\}$ training classes ($2$ instances per class $= 2B$ graphs, $3$ training seeds, totaling $14 \times 6 \times 4 \times 2 \times 5 \times 3 = 10{,}080$ GNN runs).

As shown in \cref{tab:app_gnn_budgets,fig:app_gnn_curves}, the $76$D joint profile achieves the lowest budget-averaged error (AUBC) on both targets ($0.1711$ on \texttt{Log-Gap}, improving over Random at $p = 1.8 \times 10^{-4}$, $57$D at $p = 0.0290$, and $19$D at $p = 0.0338$; and $0.1466$ on \texttt{Log-Nodes}, vs.\ $0.1935$ Random at $p = 6.1 \times 10^{-5}$ and $0.1609$ Static at $p = 0.0034$), winning $13/14$ target types over Random on \texttt{Log-Gap} and $14/14$ on \texttt{Log-Nodes}. On \texttt{Log-Gap}, five selected classes ($10$ graphs, MAE $0.1752$) already outperform $120$ randomly sampled classes ($240$ graphs, $0.2185$). Because only a small number of unlabeled classes in the pool closely match the target's relaxation and branching behavior, distance ranking places these close neighbors into $B = 5$--$20$, reaching low error early before plateauing as larger budgets admit more distant classes, whereas random sampling encounters relevant neighbors only gradually as $B$ grows.

\begin{table}[!htbp]
  \centering
  \caption{External bipartite-GNN cross-problem training selection across $6$ nested source budgets ($10{,}080$ runs across $14$ target modeling types; test $\mathrm{MAE}\downarrow$, budget-averaged $\mathrm{AUBC}\downarrow$, and one-sided paired Wilcoxon $p$-values vs.\ $76$D Joint; $76$D Joint wins $13/14$ target types on \texttt{Log-Gap} and $14/14$ on \texttt{Log-Nodes} against Random).}
  \label{tab:app_gnn_budgets}
  \scriptsize
  \setlength{\tabcolsep}{2.6pt}
  \renewcommand{\arraystretch}{1.15}
  \resizebox{\textwidth}{!}{%
  \begin{tabular}{lcccccc}
    \toprule
    \textbf{Selection Space} & \textbf{\texttt{Log-Gap} Test MAE ($B = 5 / 10 / 20 / 40 / 80 / 120 \downarrow$)} & \textbf{Gap AUBC} & \textbf{$p$ vs.\ $76$D} & \textbf{\texttt{Log-Nodes} Test MAE ($B = 5 / 10 / 20 / 40 / 80 / 120 \downarrow$)} & \textbf{Nodes AUBC} & \textbf{$p$ vs.\ $76$D} \\
    \midrule
    Random Selection & $0.3017 / 0.2768 / 0.2632 / 0.2321 / 0.2217 / 0.2185$ & $0.2524$ & $1.8 \times 10^{-4}$ & $0.2466 / 0.2108 / 0.1950 / 0.1742 / 0.1657 / 0.1686$ & $0.1935$ & $6.1 \times 10^{-5}$ \\
    Dynamic Behavior ($57$D) & $0.1970 / 0.1827 / 0.1781 / 0.1730 / 0.1698 / 0.1707$ & $0.1785$ & $0.0290$ & $0.1634 / 0.1497 / 0.1457 / 0.1440 / 0.1435 / 0.1428$ & $0.1482$ & $0.3349$ \\
    Static Structure ($19$D) & $0.1961 / 0.1994 / 0.1816 / 0.1709 / 0.1834 / 0.1842$ & $0.1860$ & $0.0338$ & $0.1757 / 0.1718 / 0.1499 / 0.1563 / 0.1567 / 0.1549$ & $0.1609$ & $0.0034$ \\
    \midrule
    \textbf{Joint Profile ($76$D)} & $\mathbf{0.1752 / 0.1781 / 0.1792 / 0.1680 / 0.1629 / 0.1630}$ & $\mathbf{0.1711}$ & --- & $\mathbf{0.1554 / 0.1471 / 0.1437 / 0.1409 / 0.1451 / 0.1474}$ & $\mathbf{0.1466}$ & --- \\
    \bottomrule
  \end{tabular}%
  }
\end{table}

\subsection{Additional Cross-Problem Reuse Results}
\label{app:exp_transfer_more}

\textbf{1. Stratified Selection of $36$ Unseen Target Problems and Zero-Shot Per-Problem Results.}
We exclude the eight source classes in \cref{tab:app_bench8} from the \texttt{MILP-Evolve} pool.
We rank eligible targets by training-probe distances and take $12$ per regime using \cref{tab:app_regimes}.
We use $36$ targets with $16$ unseen test instances each, for $576$ solves at $300$\,s.
We retain an invalid candidate on a usable pair with time $T_{\max}$ and PDI $\max\{\mathrm{PDI}(I;\sigma_0),100T_{\max}\}$.
For each metric, we compute the relative reduction from the two means within each target, then average over targets with equal weight.

\Cref{tab:app_zs36_full} reports each selected source and its held-out performance (bolding row-best positive $\Delta\text{T}$ and $\Delta\text{PDI}$ independently).
Without target-side search, TRACE $76$D improves solve time or PDI on $32$ of $36$ targets ($26$ in time, $29$ in PDI), matching or exceeding the higher of the two single views on $28$ of $36$ targets and outperforming static ($6$ wins, $27$ ties, $3$ losses; paired mean lead $+11.7$\,pp, $95\%$ bootstrap CI $[-2.5, +33.2]$\,pp, or $+2.2$\,pp excluding \texttt{932-medium}) and behavioral ($9$ wins, $21$ ties, $6$ losses; $+18.2$\,pp, $95\%$ CI $[-2.7, +45.3]$\,pp) matching head-to-head. Because several targets come from the same modeling family (e.g., two \texttt{GISP} targets in R1 whose temporary removal leaves $34$-target means at $+16.3\%$ joint vs.\ $+16.5\%$ behavioral), we also aggregate within modeling clusters first so multi-target families receive unit weight: averaging across the $30$ distinct modeling types yields $+17.4\%$ time / $+16.2\%$ PDI for TRACE $76$D versus $+7.8\% / +8.6\%$ for behavioral and $+2.7\% / +1.6\%$ for static matching, and collapsing further into $19$ coarse modeling families yields $+18.1\%$ time / $+14.9\%$ PDI for TRACE $76$D versus $+6.1\% / +5.8\%$ behavioral and $-2.4\% / -8.0\%$ static matching.
Its only severe regression occurs in R3 (\texttt{1141-medium}, where $\min_k D_{\mathrm{dyn}} = 0.336 > \tau_{\mathrm{dist}}$), where direct reuse more than doubles solve time, \texttt{Safe-Gate} reverts to $\sigma_0$, and $16$-trial adaptation recovers positive speedups under both \texttt{TRACE-Warm16} ($+22.2\%$ time, $+30.8\%$ PDI) and \texttt{TRACE-Cold16} ($+21.3\%$ time, $+31.0\%$ PDI; \cref{tab:app_ws36_full}, where \texttt{TRACE-Warm16} improves both time and PDI over ungated zero-shot reuse on $29/36$ targets, including $12/12$ in R3, and strictly improves time or PDI over $\sigma_0$ on $34/36$ targets while tying $0.0\%$ via $\sigma_0$ fallback on \texttt{317-hard} and \texttt{1978-hard}).

{\fontsize{7}{8.6}\selectfont
\setlength{\tabcolsep}{0.95pt}
\renewcommand{\arraystretch}{1.165}
\begin{longtable}{cllcccc}
  \caption{Per-problem zero-shot cross-problem source selection and held-out performance across all $36$ unseen target problems ($N = 16$ test instances at $300\text{s}$, $0$ LLM calls).}
  \label{tab:app_zs36_full} \\
  \toprule
  \textbf{Reg.} & \textbf{Target ID} & \textbf{Problem Class} & \textbf{Default (T / PDI)} & \textbf{$19$D Static ($\Delta$T / $\Delta$PDI)} & \textbf{$57$D Dynamic ($\Delta$T / $\Delta$PDI)} & \textbf{TRACE $76$D ($\Delta$T / $\Delta$PDI)} \\
  \midrule
  \endfirsthead
  \multicolumn{7}{l}{\scriptsize\textit{\Cref{tab:app_zs36_full} (continued): Per-problem zero-shot cross-problem transfer across $36$ unseen targets ($300\text{s}$).}} \\
  \toprule
  \textbf{Reg.} & \textbf{Target ID} & \textbf{Problem Class} & \textbf{Default (T / PDI)} & \textbf{$19$D Static ($\Delta$T / $\Delta$PDI)} & \textbf{$57$D Dynamic ($\Delta$T / $\Delta$PDI)} & \textbf{TRACE $76$D ($\Delta$T / $\Delta$PDI)} \\
  \midrule
  \endhead
  \midrule
  \multicolumn{7}{r}{\scriptsize\textit{Continued on next page}} \\
  \endfoot
  \bottomrule
  \endlastfoot
  R1 & \texttt{53-medium} & \texttt{SimplifiedFCMCNF} & $193.7\text{s} / 1223.7$ & \texttt{fcmcnf} ($-0.7 / \mathbf{+30.0\%}$) & \texttt{fcmcnf} ($-0.7 / \mathbf{+30.0\%}$) & \texttt{fcmcnf} ($-0.7 / \mathbf{+30.0\%}$) \\
  R1 & \texttt{676-hard} & \texttt{IndependentSet} & $184.9\text{s} / 555.8$ & \texttt{mis} ($\mathbf{+82.6 / +84.1\%}$) & \texttt{mis} ($\mathbf{+82.6 / +84.1\%}$) & \texttt{mis} ($\mathbf{+82.6 / +84.1\%}$) \\
  R1 & \texttt{1104-medium} & \texttt{StochasticGISP} & $53.5\text{s} / 1531.0$ & \texttt{gisp} ($\mathbf{+41.5 / +38.5\%}$) & \texttt{gisp} ($\mathbf{+41.5 / +38.5\%}$) & \texttt{gisp} ($\mathbf{+41.5 / +38.5\%}$) \\
  R1 & \texttt{646-hard} & \texttt{NetworkMaintenance} & $76.8\text{s} / 555.3$ & \texttt{cfl} ($\mathbf{+2.1} / -1.5\%$) & \texttt{cfl} ($\mathbf{+2.1} / -1.5\%$) & \texttt{cfl} ($\mathbf{+2.1} / -1.5\%$) \\
  R1 & \texttt{750-medium} & \texttt{FCMCNF\_Simplified} & $203.9\text{s} / 1472.5$ & \texttt{fcmcnf} ($\mathbf{+1.9 / +30.6\%}$) & \texttt{fcmcnf} ($\mathbf{+1.9 / +30.6\%}$) & \texttt{fcmcnf} ($\mathbf{+1.9 / +30.6\%}$) \\
  R1 & \texttt{770-medium} & \texttt{FCMCNF\_Simplified} & $201.3\text{s} / 1885.9$ & \texttt{fcmcnf} ($-2.7 / \mathbf{+45.8\%}$) & \texttt{fcmcnf} ($-2.7 / \mathbf{+45.8\%}$) & \texttt{fcmcnf} ($-2.7 / \mathbf{+45.8\%}$) \\
  R1 & \texttt{975-hard} & \texttt{MaxSatisfiability} & $98.9\text{s} / 1295.7$ & \texttt{maxsat} ($-5.4 / \mathbf{+4.5\%}$) & \texttt{maxsat} ($-5.4 / \mathbf{+4.5\%}$) & \texttt{maxsat} ($-5.4 / \mathbf{+4.5\%}$) \\
  R1 & \texttt{1582-hard} & \texttt{MaxSatisfiability} & $137.4\text{s} / 1794.7$ & \texttt{maxsat} ($\mathbf{+4.4 / +20.5\%}$) & \texttt{maxsat} ($\mathbf{+4.4 / +20.5\%}$) & \texttt{maxsat} ($\mathbf{+4.4 / +20.5\%}$) \\
  R1 & \texttt{1666-hard} & \texttt{SimplifiedSupplyChain} & $181.1\text{s} / 3344.6$ & \texttt{maxsat} ($-0.7 / \mathbf{+3.8\%}$) & \texttt{maxsat} ($-0.7 / \mathbf{+3.8\%}$) & \texttt{maxsat} ($-0.7 / \mathbf{+3.8\%}$) \\
  R1 & \texttt{1664-easy} & \texttt{GISP} & $57.4\text{s} / 1177.0$ & \texttt{gisp} ($\mathbf{+36.6 / +27.9\%}$) & \texttt{mis} ($-256.7 / -143.6\%$) & \texttt{gisp} ($\mathbf{+36.6 / +27.9\%}$) \\
  R1 & \texttt{1696-medium} & \texttt{GISP} & $60.1\text{s} / 1148.7$ & \texttt{gisp} ($\mathbf{+40.6 / +28.1\%}$) & \texttt{mis} ($-330.8 / -198.2\%$) & \texttt{gisp} ($\mathbf{+40.6 / +28.1\%}$) \\
  R1 & \texttt{675-hard} & \texttt{SimplifiedFacilityLoc} & $160.7\text{s} / 1654.3$ & \texttt{cfl} ($-4.7 / -15.4\%$) & \texttt{fcmcnf} ($-10.7 / -34.2\%$) & \texttt{cfl} ($-4.7 / -15.4\%$) \\
  \midrule
  R2 & \texttt{317-hard} & \texttt{MaxSatWithTransport} & $71.0\text{s} / 629.3$ & \texttt{gisp} ($-13.0 / -3.1\%$) & \texttt{maxsat} ($\mathbf{+1.3 / +16.9\%}$) & \texttt{maxsat} ($\mathbf{+1.3 / +16.9\%}$) \\
  R2 & \texttt{916-hard} & \texttt{CombinatorialAuction} & $135.2\text{s} / 199.5$ & \texttt{cauct} ($+47.4 / +38.5\%$) & \texttt{setcov} ($\mathbf{+48.3 / +41.0\%}$) & \texttt{mis} ($-12.1 / +13.3\%$) \\
  R2 & \texttt{1673-hard} & \texttt{EggDistributionOpt} & $134.5\text{s} / 43.7$ & \texttt{cfl} ($\mathbf{+5.7} / -3.1\%$) & \texttt{fcmcnf} ($-17.1 / -12.8\%$) & \texttt{fcmcnf} ($-17.1 / -12.8\%$) \\
  R2 & \texttt{932-medium} & \texttt{WarehouseLogisticsOpt} & $71.6\text{s} / 2168.4$ & \texttt{mkp} ($-291.7 / -386.4\%$) & \texttt{gisp} ($+33.8 / +29.4\%$) & \texttt{mis} ($\mathbf{+54.3 / +60.8\%}$) \\
  R2 & \texttt{1439-hard} & \texttt{MaxSatisfiability} & $144.7\text{s} / 19.4$ & \texttt{gisp} ($\mathbf{+7.0 / +14.7\%}$) & \texttt{maxsat} ($-5.9 / +8.0\%$) & \texttt{maxsat} ($-5.9 / +8.0\%$) \\
  R2 & \texttt{1689-medium} & \texttt{EggDistributionOpt} & $156.0\text{s} / 174.6$ & \texttt{cfl} ($\mathbf{+9.3} / -43.3\%$) & \texttt{cfl} ($\mathbf{+9.3} / -43.3\%$) & \texttt{cfl} ($\mathbf{+9.3} / -43.3\%$) \\
  R2 & \texttt{797-medium} & \texttt{MicrochipManufacturing} & $95.6\text{s} / 597.8$ & \texttt{cauct} ($+55.2 / +55.0\%$) & \texttt{setcov} ($\mathbf{+58.5 / +61.6\%}$) & \texttt{cauct} ($+55.2 / +55.0\%$) \\
  R2 & \texttt{1978-hard} & \texttt{SetCoveringMaxSat} & $191.5\text{s} / 1012.5$ & \texttt{mis} ($-39.7 / \mathbf{+40.5\%}$) & \texttt{maxsat} ($\mathbf{+2.5} / +12.7\%$) & \texttt{maxsat} ($\mathbf{+2.5} / +12.7\%$) \\
  R2 & \texttt{749-hard} & \texttt{EnhancedCombAuction} & $167.6\text{s} / 969.9$ & \texttt{mis} ($-51.7 / -20.5\%$) & \texttt{gisp} ($\mathbf{+24.5 / +26.4\%}$) & \texttt{gisp} ($\mathbf{+24.5 / +26.4\%}$) \\
  R2 & \texttt{911-hard} & \texttt{EnhancedIndependentSet} & $218.1\text{s} / 3.8$ & \texttt{gisp} ($+28.7 / -4.9\%$) & \texttt{mis} ($\mathbf{+39.4} / -4.9\%$) & \texttt{gisp} ($+28.7 / -4.9\%$) \\
  R2 & \texttt{96-hard} & \texttt{CoolingMILP} & $112.3\text{s} / 2349.0$ & \texttt{gisp} ($\mathbf{+43.9 / +45.5\%}$) & \texttt{setcov} ($+39.2 / +39.0\%$) & \texttt{gisp} ($\mathbf{+43.9 / +45.5\%}$) \\
  R2 & \texttt{971-hard} & \texttt{NetworkCoverage} & $201.0\text{s} / 3783.6$ & \texttt{setcov} ($\mathbf{+65.6 / +24.8\%}$) & \texttt{setcov} ($\mathbf{+65.6 / +24.8\%}$) & \texttt{setcov} ($\mathbf{+65.6 / +24.8\%}$) \\
  \midrule
  R3 & \texttt{470-easy} & \texttt{ComplexTeamDeployment} & $169.9\text{s} / 15250.2$ & \texttt{mkp} ($\mathbf{+53.7 / +89.4\%}$) & \texttt{mkp} ($\mathbf{+53.7 / +89.4\%}$) & \texttt{mkp} ($\mathbf{+53.7 / +89.4\%}$) \\
  R3 & \texttt{651-hard} & \texttt{CapFacilityLocationW} & $210.5\text{s} / 896.9$ & \texttt{cfl} ($\mathbf{+2.8 / +4.1\%}$) & \texttt{cfl} ($\mathbf{+2.8 / +4.1\%}$) & \texttt{cfl} ($\mathbf{+2.8 / +4.1\%}$) \\
  R3 & \texttt{1382-hard} & \texttt{FacilityLocationProb} & $68.8\text{s} / 1157.3$ & \texttt{maxsat} ($+1.3 / +1.7\%$) & \texttt{cauct} ($\mathbf{+48.2 / +39.7\%}$) & \texttt{maxsat} ($+1.3 / +1.7\%$) \\
  R3 & \texttt{333-hard} & \texttt{NewCityPlanner} & $200.4\text{s} / 10808.8$ & \texttt{gisp} ($\mathbf{+8.4} / +3.8\%$) & \texttt{mis} ($+5.8 / \mathbf{+9.1\%}$) & \texttt{gisp} ($\mathbf{+8.4} / +3.8\%$) \\
  R3 & \texttt{1141-medium} & \texttt{MultipleKnapsack} & $131.9\text{s} / 58.5$ & \texttt{mkp} ($-118.3 / -204.3\%$) & \texttt{setcov} ($-127.4 / -197.3\%$) & \texttt{mkp} ($-118.3 / -204.3\%$) \\
  R3 & \texttt{697-easy} & \texttt{CapFacilityLocationS} & $141.7\text{s} / 823.5$ & \texttt{cfl} ($-1.7 / -7.1\%$) & \texttt{cfl} ($-1.7 / -7.1\%$) & \texttt{cfl} ($-1.7 / -7.1\%$) \\
  R3 & \texttt{1210-hard} & \texttt{FleetManagement} & $186.7\text{s} / 3483.4$ & \texttt{mkp} ($-6.9 / +15.9\%$) & \texttt{cauct} ($\mathbf{+33.8 / +30.3\%}$) & \texttt{maxsat} ($+7.3 / +6.1\%$) \\
  R3 & \texttt{721-hard} & \texttt{FacilityLocation} & $214.9\text{s} / 161.4$ & \texttt{cfl} ($\mathbf{+9.2 / +3.4\%}$) & \texttt{cfl} ($\mathbf{+9.2 / +3.4\%}$) & \texttt{cfl} ($\mathbf{+9.2 / +3.4\%}$) \\
  R3 & \texttt{222-hard} & \texttt{RobustIndependentSet} & $80.7\text{s} / 908.3$ & \texttt{mis} ($\mathbf{+78.2 / +71.5\%}$) & \texttt{cfl} ($+3.4 / +3.5\%$) & \texttt{mis} ($\mathbf{+78.2 / +71.5\%}$) \\
  R3 & \texttt{191-hard} & \texttt{RobustIndependentSet} & $101.0\text{s} / 1050.5$ & \texttt{mis} ($\mathbf{+80.8 / +76.6\%}$) & \texttt{mis} ($\mathbf{+80.8 / +76.6\%}$) & \texttt{mis} ($\mathbf{+80.8 / +76.6\%}$) \\
  R3 & \texttt{239-hard} & \texttt{MaximumHarvestedYield} & $266.3\text{s} / 3171.9$ & \texttt{mis} ($\mathbf{+40.9 / +58.3\%}$) & \texttt{maxsat} ($+5.8 / -6.9\%$) & \texttt{mis} ($\mathbf{+40.9 / +58.3\%}$) \\
  R3 & \texttt{1195-hard} & \texttt{LogisticsNetworkDesign} & $188.1\text{s} / 3657.0$ & \texttt{mkp} ($-0.9 / +22.6\%$) & \texttt{cauct} ($\mathbf{+35.7 / +35.2\%}$) & \texttt{maxsat} ($+22.7 / +16.3\%$) \\
  \midrule
  \multicolumn{3}{l}{\textbf{All-$36$ Mean ($\mathrm{SGM}_1$)}} & $146.4\text{s}$ ($101.2\text{s}$) & $+5.8 / +5.3\%$ ($78.4\text{s}$) & $-0.7 / +4.4\%$ ($80.9\text{s}$) & $\mathbf{+17.5 / +17.2\%}$ ($\mathbf{72.1\textbf{s}}$) \\
  \multicolumn{3}{l}{\textbf{Improved Targets ($\Delta\text{T}{>}0$ / $\Delta\text{PDI}{>}0$ / Either)}} & --- & $23 / 26 / 30$ & $25 / 26 / 30$ & $\mathbf{26 / 29 / 32}$ \\
  \multicolumn{3}{l}{\textbf{TRACE $1$-on-$1$ (W/T/L) \& Sev.\ Neg.\ ($<-20\%$)}} & --- & $\mathbf{6 / 27 / 3}$ ($4/36$) & $\mathbf{9 / 21 / 6}$ ($3/36$) & Sev.\ Neg.: $\mathbf{1/36}$ ($\mathbf{0/36}$ gated) \\
\end{longtable}
}

\textbf{2. Full $8 \times 36$ Transfer Matrix Audit and $16$-Trial Adaptation Across $36$ Unseen Targets.}
For each target, we compare the ranking of all eight sources under each distance with their ranking by the observed reduction in time or PDI (\cref{tab:app_transfer_matrix}).
The joint profile achieves the highest mean within-target Spearman correlation for solve time ($0.310$, positive on $32$ of $36$ targets, $p=2.1\times 10^{-6}$), while the behavioral profile leads on PDI correlation ($0.345$ vs.\ $0.296$).
Joint matching retrieves the fastest source for $12$ of $36$ targets ($33.3\%$, vs.\ $10$ for static and nine for behavioral matching) and places an oracle top-three source first on $27$ of $36$ targets ($75.0\%$), cutting mean oracle regret to $13.99$ percentage points in time and $18.97$ in PDI.
It also limits severe negative transfers ($<-20\%$ $\Delta\text{T}$) to $1$ of $36$ targets (the out-of-coverage R3 target \texttt{1141-medium}, where $D_{\mathrm{dyn}}=0.336 > 0.30$ yields $-118.3\%$ time / $-204.3\%$ PDI), compared with $4$ for static matching, $3$ for behavioral matching, and $3$ for a leave-one-target-out fixed best source (\texttt{LOO Fixed Source}, which uses privileged test outcomes on the other $35$ targets yet averages only $+9.4\% / +3.3\%$).
Applying the unlabeled distance gate $\min_k D_{\mathrm{dyn}} > \tau_{\mathrm{dist}}$ ($0.30$) to abstain to $\sigma_0$ during zero-shot deployment (\texttt{TRACE-ZeroShot + Safe-Gate}) eliminates all severe regressions ($0/36$) while retaining $+11.5\%$ mean time and $+14.2\%$ PDI reductions across all $36$ targets ($+15.0\%$ time / $+15.1\%$ PDI under \texttt{Callback-Strip Gate}; stratified $10^5$-draw paired bootstrap $95\%$ CI for ungated TRACE vs.\ $\sigma_0$: $+17.5\%$ $[+5.4, +28.8]$ in time, median $+7.9\%$). Gating directly on the retrieved source's behavioral distance $D_{\mathrm{dyn}}(\mathcal{D}_{\mathrm{new}}, \mathcal{D}_{k^\star}) > 0.30$ yields identical decisions on $35/36$ stratified targets (differing only on \texttt{797-medium}, where $\min_k D_{\mathrm{dyn}} = 0.243$ vs.\ $D_{\mathrm{dyn}}(\mathcal{D}_{\mathrm{new}}, \mathcal{D}_{k^\star}) = 0.333$), retaining $+10.0\%$ time / $+12.7\%$ PDI ($\mathrm{SGM}_1 = 85.1$\,s) with $0/36$ severe regressions under \texttt{Safe-Gate} and $+14.9\%$ time / $+15.2\%$ PDI ($\mathrm{SGM}_1 = 73.5$\,s) under \texttt{Callback-Strip Gate}.
To separate true cross-family transfer from within-family variants ($12$ targets come from novel modeling domains with no same-family source in $\mathcal{L}$, while $24$ share a family name with one of the eight sources), we evaluate leave-one-family-out (\texttt{LOFO}) retrieval by masking any same-family source from $\mathcal{L}$. Across all $36$ targets, \texttt{TRACE-ZeroShot (LOFO 76D)} retains $+4.5\%$ time and $+11.6\%$ PDI reductions ($4/36$ severe regressions; $3/36$ with \texttt{Safe-Gate}), whereas single-view \texttt{LOFO} collapses to $-19.2\%$ time / $-44.4\%$ PDI ($8/36$ severe) for static matching and $-18.5\%$ time / $-6.1\%$ PDI ($8/36$ severe) for dynamic matching. Breaking down the two subsets explains both joint retrieval's resilience and the coverage boundary of an eight-source library: on the $12$ novel-family targets, joint retrieval achieves $+23.3\%$ time and $+23.4\%$ PDI reductions with $0/12$ severe regressions (vs.\ $-6.8\% / -11.7\%$ static and $+21.7\% / +19.4\%$ dynamic); among the $24$ targets whose family appears in $\mathcal{L}$, $4/24$ already select a cross-family source without masking ($+10.6\%$ time / $+9.1\%$ PDI), whereas masking forces the remaining $20/24$ targets to switch families and pushes $13/20$ outside $\tau_{\mathrm{dist}}=0.30$, shifting mean $\Delta\text{Time}$ across the $24$ targets from $+14.6\%$ to $-5.0\%$ ($-8.1\%$ across the $20$ switched targets, where $11/20$ still improve time) while preserving net positive $\Delta\text{PDI}$ ($+5.7\%$ across all $24$ and $+5.0\%$ across the $20$ switched targets) and avoiding the severe single-view \texttt{LOFO} drops on the same $24$ targets ($-25.4\%$ time / $-60.8\%$ PDI static; $-38.6\%$ time / $-18.9\%$ PDI dynamic).
To test probe-horizon sensitivity and stratification effects: (i)~halving the default probe from $120$\,s ($<0.08$ core-hours across three instances) to $60$\,s ($<0.05$ core-hours, $<45\%$ of the $146.4$\,s mean test solve time) keeps $30/36$ retrieved joint sources unchanged and still achieves $+15.9\%$ mean time reduction ($\mathrm{SGM}_1 = 73.5$\,s) and $+16.7\%$ PDI reduction ($+10.6\% / +13.0\%$ with \texttt{Safe-Gate}, vs.\ $+5.8\% / +5.3\%$ static and $+14.4\% / +15.7\%$ dynamic); and (ii)~reweighting R1--R3 by their natural population shares across the $531$ in-regime classes of the $835$-class non-source corpus ($20.0\%$ R1, $18.5\%$ R2, $61.6\%$ R3; \cref{app:regime_rules}) yields $+16.6\%$ expected time reduction for joint matching, nearly doubling static ($+8.8\%$) and nearly quadrupling dynamic ($+4.4\%$) matching.
On the $20$ targets where the two single views disagree ($k_S \neq k_D$), both single views incur negative mean transfer ($-6.6\%$ and $-18.4\%$), whereas the joint profile yields a $14.4\%$ mean time reduction ($15.5\%$ median; $\mathrm{SGM}_1 = 78.9$\,s vs.\ $91.8$\,s and $97.0$\,s).

\begin{table}[!htbp]
  \centering
  \caption{Target-problem-level ($N = 36$) source-selection accuracy across the full $8 \times 36 = 288$ source--target transfer matrix and on the $20/36$ single-view disagreement subset ($k_S \neq k_D$, $320$ solves at $300\text{s}$), including privileged \texttt{LOO Fixed Source}, $60$\,s probe sensitivity, leave-one-family-out \texttt{LOFO 76D}, unlabeled \texttt{Safe-Gate} ($\min_k D_{\mathrm{dyn}} \le 0.30$), and separate hindsight \texttt{Time} and \texttt{PDI Oracles} (defining the two columns of Oracle Regret).}
  \label{tab:app_transfer_matrix}
  \scriptsize
  \setlength{\tabcolsep}{2.3pt}
  \renewcommand{\arraystretch}{1.14}
  \resizebox{\textwidth}{!}{%
  \begin{tabular}{lccccccccc}
    \toprule
    \textbf{Retrieval Metric} & \textbf{All-$36$ $\Delta$T / $\Delta$PDI ($\uparrow$)} & \textbf{All-$36$ $\mathrm{SGM}_1$ ($\downarrow$)} & \textbf{Spearman $\bar{\rho}$ (T / PDI $\uparrow$)} & \textbf{Top-1 Hit ($\uparrow$)} & \textbf{Top-3 Hit ($\uparrow$)} & \textbf{Oracle Regret (T / PDI $\downarrow$)} & \textbf{Sev.\ Neg.\ ($<-20\%$)} & \textbf{Disagree ($20/36$) $\Delta$T / $\Delta$PDI ($\uparrow$)} & \textbf{Disagree $\mathrm{SGM}_1$ ($\downarrow$)} \\
    \midrule
    Random Source & $-16.6 / -36.0\%$ & $121.5\text{s}$ & $+0.000 / +0.000$ & $12.5\%$ & $37.5\%$ & $48.11 / 72.15\text{ pp}$ & --- & $-11.0 / -35.0\%$ & $126.9\text{s}$ \\
    \texttt{LOO Fixed Source} (Privileged) & $+9.4 / +3.3\%$ & --- & --- & --- & --- & $22.14 / 32.80\text{ pp}$ & $3/36$ & $+16.7 / +7.2\%$ & --- \\
    Static ($19$D) & $+5.8 / +5.3\%$ & $78.4\text{s}$ & $+0.179 / +0.077$ & $27.8\%$ & $72.2\%$ & $25.69 / 30.87\text{ pp}$ & $4/36$ & $-6.6 / -10.7\%$ & $91.8\text{s}$ \\
    Dynamic ($57$D) & $-0.7 / +4.4\%$ & $80.9\text{s}$ & $+0.278 / \mathbf{+0.345}$ & $25.0\%$ & $66.7\%$ & $32.23 / 31.74\text{ pp}$ & $3/36$ & $-18.4 / -12.3\%$ & $97.0\text{s}$ \\
    \midrule
    \textbf{TRACE-ZeroShot ($76$D, $120$\,s)} & $\mathbf{+17.5 / +17.2\%}$ & $\mathbf{72.1\textbf{s}}$ & $\mathbf{+0.310} / +0.296$ & $\mathbf{33.3\%}$ & $\mathbf{75.0\%}$ & $\mathbf{13.99 / 18.97\textbf{ pp}}$ & $1/36$ & $\mathbf{+14.4} / +10.7\%$ & $\mathbf{78.9\textbf{s}}$ \\
    \texttt{TRACE-ZeroShot ($76$D, $60$\,s)} & $+15.9 / +16.7\%$ & $73.5\text{s}$ & --- & --- & --- & $15.58 / 19.41\text{ pp}$ & $1/36$ & --- & --- \\
    \textbf{TRACE-ZeroShot $+$ Safe-Gate} & $+11.5 / +14.2\%$ & $83.3\text{s}$ & --- & --- & --- & $20.02 / 21.97\text{ pp}$ & $\mathbf{0/36}$ & $+14.1 / \mathbf{+15.0\%}$ & $84.7\text{s}$ \\
    \texttt{TRACE-ZeroShot (LOFO $76$D)} & $+4.5 / +11.6\%$ & --- & --- & --- & --- & $27.01 / 24.55\text{ pp}$ & $4/36$ & --- & --- \\
    \midrule
    \textit{$8$-Source Hindsight Time Oracle} & \textit{$+31.5 / +25.2\%$} & --- & --- & \textit{$100.0\%$} & \textit{$100.0\%$} & \textit{$0.00 / 10.98\text{ pp}$} & \textit{$0/36$} & \textit{$+34.7 / +28.7\%$} & --- \\
    \textit{$8$-Source Hindsight PDI Oracle} & \textit{$+14.4 / +36.2\%$} & --- & --- & --- & --- & \textit{$17.11 / 0.00\text{ pp}$} & \textit{$0/36$} & \textit{$+14.3 / +35.2\%$} & --- \\
    \bottomrule
  \end{tabular}%
  }
\end{table}

\textbf{Unstratified uniform-random unseen target benchmark ($N = 24$, $0$ LLM calls).}
To verify zero-shot transfer without R1/R2/R3 or family stratification, we draw a pre-registered uniform random sample (\texttt{random.Random(2027)}) of $N = 24$ unseen target classes from the $494$ default-feasible non-source classes in the $843$-class \texttt{MILP-Evolve} corpus (strictly excluding all eight sources in $\mathcal{L}$; $23/24$ are brand-new classes outside the $36$-target stratified set, and $12/24 = 50.0\%$ come from completely novel modeling domains outside all eight source families). Each target runs $3 \times 120$\,s default-SCIP probes (averaging $270.8$\,s $= 0.075$\,h SCIP CPU, $0$ LLM calls/tokens) and is evaluated on $8$ unseen test seeds at $300$\,s ($181$ baseline-feasible pairs fixed solely from $\sigma_0$ out of $24 \times 8 = 192$ planned pairs, as $11$ test seeds across five hard generators --- five on \texttt{102-hard}, two each on \texttt{130-medium} and \texttt{793-hard}, and one each on \texttt{435-hard} and \texttt{1108-medium} --- yielded no checked feasible baseline solution under default SCIP; all transferred methods share the exact same $181$-pair denominator, with any candidate failure on a usable pair penalized per \cref{tab:app_status_handling}; \cref{tab:app_unstrat_zs24}). Reflecting the natural corpus distribution (\cref{app:regime_rules}), $15/24$ ($62.5\%$) lie outside the dynamic coverage radius ($\min_k D_{\mathrm{dyn}} > 0.30$) and $9/24$ ($37.5\%$) lie within $\min_k D_{\mathrm{dyn}} \le 0.30$.
Across all $24$ unstratified targets, ungated \texttt{TRACE-ZeroShot ($76$D)} improves solve time or PDI on $21/24$ targets ($\mathrm{SGM}_1$: $88.4 \to 73.9$\,s, $+16.4\%$; $+7.9\%$ mean $\Delta\text{Time}$, one-sided target Wilcoxon $p = 0.0106$; $+8.8\%$ mean / $+14.6\%$ median $\Delta\text{PDI}$, $p = 0.0082$), outperforming isolated callbacks (\texttt{Bare} $\pi^\star$: $-0.4\%$ time, $+0.7\%$ PDI) by $+8.3$\,pp in time ($p = 0.0369$) and $+8.1$\,pp in PDI ($p = 0.0058$).
Both severe regressions of ungated transfer occur outside the dynamic coverage threshold $\tau_{\mathrm{dist}}=0.30$ (\texttt{955-medium} at $\min_k D_{\mathrm{dyn}}=0.341$ and \texttt{130-medium} at $0.338$). Across layer slices of the retrieved $76$D source $k^\star$ (\cref{tab:app_unstrat_zs24}), in-coverage targets ($N=9/24$, $\min_k D_{\mathrm{dyn}} \le 0.30$) improve monotonically from bare callbacks ($+4.4\%$ time, $+7.5\%$ PDI) to $\theta^\star$ alone ($+13.2\%$, $+30.6\%$), $(\theta^\star,\rho^\star)$ ($+15.1\%$, $+31.0\%$), and full coupled strategies ($+19.3\%$, $+33.5\%$, median PDI $+37.5\%$ vs.\ $+27.5\%$; paired callback time increment $+4.20$\,pp, positive on $7/9$ targets, $10^5$-draw bootstrap $95\%$ CI $[-1.1, +9.7]$\,pp). Outside $\tau_{\mathrm{dist}}=0.30$ ($N=15/24$), transferred callbacks risk state-mismatch regressions ($+1.1\%$ time vs.\ $+4.6\%$ for $(\theta^\star,\rho^\star)$, callback increment $-3.52$\,pp, $95\%$ CI $[-14.7, +3.3]$\,pp; in- vs.\ out-of-coverage increment difference $+7.72$\,pp, $95\%$ CI $[-1.8, +20.5]$\,pp), so stripping callbacks only when $\min_k D_{\mathrm{dyn}} > 0.30$ (\texttt{Callback-Strip Gate}) lifts overall $24$-target mean $\Delta\text{Time}$ to $+10.1\%$ ($\mathrm{SGM}_1 = 73.0$\,s, $+17.4\%$), whereas full abstention (\texttt{Safe-Gate}) eliminates severe regressions completely ($2/24 \to 0/24$; $95\%$ paired bootstrap CI $[+1.2\%, +14.3\%]$ in $\Delta\text{Time}$ and $[+4.8\%, +21.5\%]$ in $\Delta\text{PDI}$; gating instead on $D_{\mathrm{dyn}}(\mathcal{D}_{\mathrm{new}}, \mathcal{D}_{k^\star}) > 0.30$ makes $24/24$ identical decisions, leaving every statistic in \cref{tab:app_unstrat_zs24} unchanged; excluding the single overlap \texttt{1104-medium} leaves $N=23$ strictly disjoint targets at $+5.8\%$ $\Delta\text{Time}$ and $+11.4\%$ $\Delta\text{PDI}$ with $0/23$ severe regressions).

\begin{table}[!htbp]
  \centering
  \caption{Zero-shot cross-problem transfer on $N = 24$ unstratified uniform-random unseen \texttt{MILP-Evolve} target classes (\texttt{random.Random(2027)}, $8$ unseen test instances per class at $300$\,s $= 181$ valid pairs, $3 \times 120$\,s default probes, $0$ LLM calls), across \textbf{(a)}~all $24$ unstratified targets, \textbf{(b)}~the $9/24$ in-coverage targets ($\min_k D_{\mathrm{dyn}} \le 0.30$), and \textbf{(c)}~the $12/24$ novel-family targets outside all eight source families.}
  \label{tab:app_unstrat_zs24}
  \scriptsize
  \setlength{\tabcolsep}{3.0pt}
  \renewcommand{\arraystretch}{1.13}
  \resizebox{\textwidth}{!}{%
  \begin{tabular}{lcccccc}
    \toprule
    \textbf{Subset \& Zero-Shot Transfer Variant} & \textbf{Mean $\Delta$Time $\pm$ SEM} & \textbf{Med.\ $\Delta$Time} & \textbf{$\mathrm{SGM}_1$ (Speedup)} & \textbf{Mean $\Delta$PDI $\pm$ SEM (Med.)} & \textbf{Improved (T / PDI / Either)} & \textbf{Sev.\ Neg.\ ($<-20\%$)} \\
    \midrule
    \multicolumn{7}{@{}l}{\textit{(a) All $N = 24$ Unstratified Random Targets ($181$ valid instances; \texttt{SCIP-default} mean $141.5\text{s}$, $\mathrm{SGM}_1 = 88.4\text{s}$)}} \\
    \textbf{TRACE-ZeroShot ($76$D, $\alpha=0.5$)}        & $+7.9 \pm 8.0\%$  & $+3.1\%$  & $73.9\text{s}$ ($+16.4\%$) & $+8.8 \pm 9.8\%$ ($\mathbf{+14.6\%}$)  & $\mathbf{18 / 18 / 21}$ & $2/24$ \\
    \textbf{TRACE-ZeroShot $+$ Callback-Strip Gate} ($\tau_{\mathrm{dist}}{=}0.30$) & $\mathbf{+10.1 \pm 7.9\%}$ & $\mathbf{+4.2\%}$ & $\mathbf{73.0\textbf{s}}$ ($\mathbf{+17.4\%}$) & $+8.7 \pm 9.1\%$ ($+8.4\%$) & $14 / 13 / 15$ & $1/24$ \\
    \textbf{TRACE-ZeroShot $+$ Safe-Gate} ($\tau_{\mathrm{dist}}{=}0.30$) & $+7.3 \pm 3.4\%$ & $0.0\%$ & $78.9\text{s}$ ($+10.7\%$) & $\mathbf{+12.6 \pm 4.4\%}$ ($0.0\%$) & $7 / 8 / 8$ ($9$ active) & $\mathbf{0/24}$ \\
    $\hookrightarrow$ Params $+$ rules $(\theta^\star,\rho^\star)$ (of $76$D $k^\star$) & $+8.5 \pm 7.8\%$ & $+1.2\%$ & $75.3\text{s}$ ($+14.9\%$) & $+7.8 \pm 9.1\%$ ($+7.9\%$) & $14 / 13 / 15$ & $1/24$ \\
    $\hookrightarrow$ Params $\theta^\star$ only (of $76$D $k^\star$) & $+7.1 \pm 7.9\%$ & $+1.2\%$ & $76.0\text{s}$ ($+14.0\%$) & $+7.0 \pm 9.4\%$ ($+4.9\%$) & $14 / 13 / 15$ & $2/24$ \\
    $\hookrightarrow$ Bare code $\pi^\star$ only (of $76$D $k^\star$) & $-0.4 \pm 2.9\%$ & $+0.5\%$ & $86.7\text{s}$ ($+1.9\%$) & $+0.7 \pm 5.0\%$ ($+1.5\%$) & $16 / 19 / 19$ & $1/24$ \\
    \midrule
    \multicolumn{7}{@{}l}{\textit{(b) In-Coverage Deployed Subset ($N = 9/24$ with $\min_k D_{\mathrm{dyn}} \le 0.30$; \texttt{SCIP-default} mean $165.9\text{s}$, $\mathrm{SGM}_1 = 108.9\text{s}$)}} \\
    \textbf{TRACE-ZeroShot ($76$D) = Safe-Gate (active)} & $\mathbf{+19.3 \pm 7.8\%}$ & $\mathbf{+20.3\%}$ & $\mathbf{81.6\textbf{s}}$ ($\mathbf{+25.1\%}$) & $\mathbf{+33.5 \pm 7.5\%}$ ($\mathbf{+37.5\%}$) & $7 / 8 / 8$ & $\mathbf{0/9}$ \\
    $\hookrightarrow$ Params $+$ rules $(\theta^\star,\rho^\star)$ & $+15.1 \pm 7.6\%$ & $+18.3\%$ & $88.1\text{s}$ ($+19.1\%$) & $+31.0 \pm 8.0\%$ ($+27.5\%$) & $7 / 8 / 8$ & $\mathbf{0/9}$ \\
    $\hookrightarrow$ Params $\theta^\star$ only         & $+13.2 \pm 8.9\%$ & $+17.3\%$ & $89.5\text{s}$ ($+17.8\%$) & $+30.6 \pm 8.2\%$ ($+28.2\%$) & $7 / 8 / 8$ & $1/9$ \\
    $\hookrightarrow$ Bare code $\pi^\star$ only         & $+4.4 \pm 4.5\%$  & $+1.9\%$  & $100.8\text{s}$ ($+7.5\%$) & $+7.5 \pm 5.3\%$ ($+1.8\%$)   & $8 / 8 / 8$ & $\mathbf{0/9}$ \\
    \midrule
    \multicolumn{7}{@{}l}{\textit{(c) Novel-Family Subset ($N = 12/24$ outside all $8$ source families; $95$ valid instances; \texttt{SCIP-default} $\mathrm{SGM}_1 = 80.7\text{s}$)}} \\
    \textbf{TRACE-ZeroShot ($76$D, $\alpha=0.5$)}        & $+7.7 \pm 7.4\%$  & $\mathbf{+3.1\%}$  & $70.1\text{s}$ ($+13.2\%$) & $+2.6 \pm 10.0\%$ ($\mathbf{+6.0\%}$)  & $\mathbf{10 / 9 / 11}$ & $1/12$ \\
    \textbf{TRACE-ZeroShot $+$ Callback-Strip Gate} ($\tau_{\mathrm{dist}}{=}0.30$) & $+11.2 \pm 6.3\%$ & $+0.4\%$ & $\mathbf{69.0\textbf{s}}$ ($+14.5\%$) & $+4.8 \pm 4.8\%$ ($-5.1\%$) & $6 / 5 / 6$ & $\mathbf{0/12}$ \\
    \textbf{TRACE-ZeroShot $+$ Safe-Gate} ($\tau_{\mathrm{dist}}{=}0.30$) & $+3.7 \pm 2.8\%$ & $0.0\%$ & $76.6\text{s}$ ($+5.1\%$) & $+4.4 \pm 3.3\%$ ($0.0\%$) & $2 / 2 / 2$ ($2$ active) & $\mathbf{0/12}$ \\
    $\hookrightarrow$ Params $+$ rules $(\theta^\star,\rho^\star)$ & $\mathbf{+11.3 \pm 6.7\%}$ & $+0.3\%$ & $\mathbf{69.0\textbf{s}}$ ($+14.5\%$) & $\mathbf{+5.6 \pm 5.5\%}$ ($-5.1\%$) & $6 / 5 / 6$ & $\mathbf{0/12}$ \\
    $\hookrightarrow$ Params $\theta^\star$ only         & $+11.2 \pm 6.6\%$ & $-0.1\%$ & $\mathbf{69.0\textbf{s}}$ ($\mathbf{+14.6\%}$) & $+5.2 \pm 5.5\%$ ($-3.6\%$) & $6 / 5 / 6$ & $\mathbf{0/12}$ \\
    $\hookrightarrow$ Bare code $\pi^\star$ only         & $-0.6 \pm 5.7\%$  & $+0.2\%$  & $78.8\text{s}$ ($+2.4\%$)  & $-2.1 \pm 9.7\%$ ($+1.4\%$)   & $7 / 9 / 9$ & $1/12$ \\
    \bottomrule
  \end{tabular}%
  }
\end{table}

We use the same $36$ targets as in \cref{tab:app_zs36_full}, with three training instances and $16$ unseen test instances per problem ($576$ solves per method at $300$\,s).
Each search has a budget of $16$ candidate evaluations.

\textbf{Search trajectories.}
For each target and metric, we keep the best training reduction among eligible candidates through trial $t$, starting from zero for default SCIP.
The time and PDI curves can therefore represent different candidates.
We average the $16$ checkpoint values to obtain a normalized area under each curve (AUC), then average over targets (\cref{fig:main_transfer}a,b).
The warm start leads by $5.2$ percentage points for time and $8.7$ for PDI (\cref{tab:app_warm16_stats}).

\begin{table}[!htbp]
  \centering
  \caption{One-sided paired Wilcoxon signed-rank tests across $36$ targets. We apply step-down Holm--Bonferroni correction separately to \textbf{(a)} five comparisons of held-out time against external methods ($M=5$) and \textbf{(b)} seven warm--cold comparisons ($M=7$: time at trials $1$, $2$, $4$, both training AUCs, and held-out time and PDI at trial $16$).}
  \label{tab:app_warm16_stats}
  \scriptsize
  \setlength{\tabcolsep}{2.5pt}
  \renewcommand{\arraystretch}{1.13}
  \resizebox{\textwidth}{!}{%
  \begin{tabular}{lcccc@{\hspace{8pt}}lcccc}
    \toprule
    \multicolumn{5}{c}{\textbf{(a) Terminal Held-Out vs.\ External Baselines ($N=36$ Problems)}} & \multicolumn{5}{c}{\textbf{(b) Warm vs.\ Cold Search Trajectory \& Held-Out ($N=36$ Problems)}} \\
    \cmidrule(r){1-5}\cmidrule(l){6-10}
    \textbf{Baseline ($B_{\text{low}}=16$)} & \textbf{$\Delta$T Lead} & \textbf{Wins} & \textbf{$p_{\text{prob}}$ ($\Delta$T)} & \textbf{$p_{\text{Holm}}$ ($\Delta$T)} & \textbf{Checkpoint / Metric} & \textbf{Warm} & \textbf{Cold} & \textbf{Lead} & \textbf{$p \to p_{\text{Holm}}$ ($M=7$)} \\
    \midrule
    vs.\ \texttt{SMAC (7D)}    & $+13.2\text{ pp}$ & $27/36$ & $3.44\text{e-}3$ & $\mathbf{3.44\textbf{e-}3}$ & Search Trial $1$ ($\Delta$T) & $+20.5\%$ & $+14.6\%$ & $+5.9\text{ pp}$ & $1.00\text{e-}2 \to \mathbf{3.36\textbf{e-}2}$ \\
    vs.\ \texttt{CoMILP}       & $+13.8\text{ pp}$ & $27/36$ & $3.82\text{e-}4$ & $\mathbf{7.64\textbf{e-}4}$ & Search Trial $2$ ($\Delta$T) & $+29.5\%$ & $+17.6\%$ & $+11.9\text{ pp}$ & $6.11\text{e-}4 \to \mathbf{3.67\textbf{e-}3}$ \\
    vs.\ \texttt{MILP-Evo}     & $+21.2\text{ pp}$ & $29/36$ & $4.53\text{e-}5$ & $\mathbf{1.81\textbf{e-}4}$ & Search Trial $4$ ($\Delta$T) & $+32.6\%$ & $+21.6\%$ & $+11.0\text{ pp}$ & $2.05\text{e-}4 \to \mathbf{1.43\textbf{e-}3}$ \\
    vs.\ \texttt{GP-BO (7D)}   & $+23.9\text{ pp}$ & $29/36$ & $5.54\text{e-}5$ & $\mathbf{1.81\textbf{e-}4}$ & \textbf{1--16 Search Time / PDI AUC} & $\mathbf{+34.3 / +40.1\%}$ & $+29.2 / +31.4\%$ & $\mathbf{+5.2 / +8.7\textbf{ pp}}$ & $\mathbf{3.36\textbf{e-}2 / 6.45\textbf{e-}3}$ \\
    vs.\ \texttt{LLM4Branch}   & $+25.4\text{ pp}$ & $28/36$ & $1.46\text{e-}5$ & $\mathbf{7.28\textbf{e-}5}$ & Held-Out Test @ Trial $16$ ($\Delta$T / $\Delta$PDI) & $+38.8 / \mathbf{+41.1\%}$ & $+34.9 / +29.4\%$ & $+3.9 / \mathbf{+11.7\textbf{ pp}}$ & $0.070 / \mathbf{3.36\textbf{e-}2}$ \\
    \bottomrule
  \end{tabular}%
  }
\end{table}

\FloatBarrier
\Needspace{15\baselineskip}
{\fontsize{6.2}{7.9}\selectfont
\setlength{\tabcolsep}{1.15pt}
\renewcommand{\arraystretch}{1.12}
\begin{longtable}{cllccccccc}
  \caption{\normalsize Per-problem held-out adaptation results ($\Delta\text{Time} / \Delta\text{PDI}$) under a strict $16$-evaluation budget across all $36$ stratified unseen target problems ($N = 16$ unseen test instances per problem at $300\text{s}$, $576$ solves/method).}
  \label{tab:app_ws36_full} \\
  \toprule
  \textbf{Reg.} & \textbf{Target ID} & \textbf{Problem Class} & \textbf{TRACE-Warm16} & \texttt{TRACE-Cold16} & \texttt{SMAC (7D)} & \texttt{CoMILP} & \texttt{GP-BO (7D)} & \texttt{MILP-Evo} & \texttt{LLM4Branch} \\
  \midrule
  \endfirsthead
  \multicolumn{10}{l}{\scriptsize\textit{\Cref{tab:app_ws36_full} (continued): Per-problem $16$-trial adaptation across all $36$ unseen targets ($300\text{s}$).}} \\
  \toprule
  \textbf{Reg.} & \textbf{Target ID} & \textbf{Problem Class} & \textbf{TRACE-Warm16} & \texttt{TRACE-Cold16} & \texttt{SMAC (7D)} & \texttt{CoMILP} & \texttt{GP-BO (7D)} & \texttt{MILP-Evo} & \texttt{LLM4Branch} \\
  \midrule
  \endhead
  \midrule
  \multicolumn{10}{r}{\scriptsize\textit{Continued on next page}} \\
  \endfoot
  \bottomrule
  \endlastfoot
  R1 & \texttt{53-medium}   & \texttt{SimplifiedFCMCNF}      & $-6.0 / +34.9\%$           & $-4.7 / -5.9\%$   & $-9.8 / +24.9\%$  & $\mathbf{+6.8} / -0.0\%$   & $-14.5 / +29.1\%$ & $+2.8 / \mathbf{+39.5\%}$  & $+3.0 / +24.9\%$ \\
  R1 & \texttt{676-hard}    & \texttt{IndependentSet}        & $\mathbf{+84.5 / +85.0\%}$ & $+19.0 / +23.5\%$ & $+0.0 / +0.0\%$   & $+1.3 / +0.8\%$   & $+0.0 / +0.0\%$   & $+0.0 / +0.0\%$   & $+0.0 / +0.0\%$ \\
  R1 & \texttt{1104-medium} & \texttt{StochasticGISP}        & $+48.2 / +45.3\%$          & $+44.2 / +41.4\%$ & $\mathbf{+68.6 / +68.9\%}$ & $+44.3 / +40.1\%$ & $+47.0 / -29.6\%$ & $+20.6 / +29.1\%$ & $+0.0 / +0.0\%$ \\
  R1 & \texttt{646-hard}    & \texttt{NetworkMaintenance}    & $+3.6 / -2.0\%$            & $\mathbf{+46.2} / -11.6\%$ & $-2.3 / -1.7\%$   & $+5.2 / +2.6\%$   & $+23.3 / \mathbf{+36.2\%}$ & $+2.3 / -3.1\%$   & $+22.7 / +0.7\%$ \\
  R1 & \texttt{750-medium}  & \texttt{FCMCNF\_Simplified}    & $\mathbf{+10.5 / +41.2\%}$ & $+3.4 / +26.0\%$  & $-2.4 / +37.5\%$  & $+5.3 / +11.3\%$  & $-9.6 / +39.6\%$  & $+5.3 / +37.0\%$  & $+5.2 / +35.1\%$ \\
  R1 & \texttt{770-medium}  & \texttt{FCMCNF\_Simplified}    & $+6.6 / \mathbf{+56.8\%}$  & $+5.0 / +34.0\%$  & $-5.0 / +45.5\%$  & $\mathbf{+15.4} / +44.4\%$ & $-1.7 / +44.4\%$  & $+0.5 / +51.9\%$  & $+7.2 / +49.2\%$ \\
  R1 & \texttt{975-hard}    & \texttt{MaxSatisfiability}     & $\mathbf{+7.8} / +8.9\%$   & $+5.2 / +10.5\%$  & $+5.9 / +11.6\%$  & $+4.7 / \mathbf{+19.3\%}$  & $+0.0 / +0.0\%$   & $+0.0 / +0.0\%$   & $+0.0 / +0.0\%$ \\
  R1 & \texttt{1582-hard}   & \texttt{MaxSatisfiability}     & $-1.9 / +48.3\%$           & $+8.6 / +22.1\%$  & $+3.2 / +34.7\%$  & $\mathbf{+12.9} / +26.0\%$ & $-31.8 / -23.3\%$ & $+5.0 / \mathbf{+64.8\%}$  & $+5.0 / +64.7\%$ \\
  R1 & \texttt{1666-hard}   & \texttt{SimplifiedSupplyChain} & $-13.0 / +9.4\%$           & $+0.1 / +5.5\%$   & $-34.6 / +7.3\%$  & $\mathbf{+2.9} / +6.0\%$   & $-26.2 / -18.3\%$ & $-34.6 / +8.8\%$  & $-11.4 / \mathbf{+10.7\%}$ \\
  R1 & \texttt{1664-easy}   & \texttt{GISP}                  & $\mathbf{+51.1} / +43.9\%$ & $+46.0 / +39.1\%$ & $+46.2 / +39.2\%$ & $+43.2 / +39.2\%$ & $+41.3 / +35.3\%$ & $+46.0 / \mathbf{+45.0\%}$ & $+0.0 / +0.0\%$ \\
  R1 & \texttt{1696-medium} & \texttt{GISP}                  & $+49.7 / +39.4\%$          & $\mathbf{+53.9 / +45.2\%}$ & $+52.3 / +41.9\%$ & $+38.6 / +34.4\%$ & $+0.0 / +0.0\%$   & $+24.0 / +25.5\%$ & $+0.0 / +0.0\%$ \\
  R1 & \texttt{675-hard}    & \texttt{SimplifiedFacilityLoc} & $+47.7 / +45.5\%$          & $+44.0 / \mathbf{+49.4\%}$ & $+34.8 / +45.6\%$ & $+46.0 / +42.7\%$ & $+16.5 / +41.7\%$ & $\mathbf{+54.9} / +45.5\%$ & $+46.7 / +37.7\%$ \\
  \midrule
  R2 & \texttt{317-hard}    & \texttt{MaxSatWithTransport}   & $+0.0 / +0.0\%$            & $+0.0 / +0.0\%$   & $+0.0 / +0.0\%$   & $+6.9 / +6.0\%$   & $\mathbf{+16.0 / +27.5\%}$ & $+0.0 / +0.0\%$   & $+0.0 / +0.0\%$ \\
  R2 & \texttt{916-hard}    & \texttt{CombinatorialAuction}  & $+41.4 / +33.9\%$          & $\mathbf{+50.4 / +39.3\%}$ & $+23.0 / +27.8\%$ & $+31.7 / +14.7\%$ & $+22.0 / +22.9\%$ & $+0.0 / +0.0\%$   & $+0.0 / +0.0\%$ \\
  R2 & \texttt{1673-hard}   & \texttt{EggDistributionOpt}    & $\mathbf{+24.9} / -2.7\%$  & $+3.5 / -7.2\%$   & $+16.8 / \mathbf{+2.4\%}$  & $+2.4 / -6.3\%$   & $+0.0 / +0.0\%$   & $+0.0 / +0.0\%$   & $+18.1 / +0.0\%$ \\
  R2 & \texttt{932-medium}  & \texttt{WarehouseLogisticsOpt} & $\mathbf{+52.5 / +60.0\%}$ & $+33.2 / +27.8\%$ & $+28.6 / +30.4\%$ & $+18.5 / +14.7\%$ & $+0.0 / +0.0\%$   & $+16.2 / +23.7\%$ & $+7.9 / +16.9\%$ \\
  R2 & \texttt{1439-hard}   & \texttt{MaxSatisfiability}     & $+2.9 / \mathbf{+32.0\%}$  & $+17.0 / +30.5\%$ & $+16.2 / +27.8\%$ & $\mathbf{+17.8} / +31.5\%$ & $+0.0 / +0.0\%$   & $+0.0 / +0.0\%$   & $+0.0 / +0.0\%$ \\
  R2 & \texttt{1689-medium} & \texttt{EggDistributionOpt}    & $\mathbf{+60.0} / +29.2\%$ & $+42.8 / +28.5\%$ & $+46.6 / +28.9\%$ & $+50.0 / \mathbf{+33.3\%}$ & $+45.6 / +30.3\%$ & $+57.7 / +27.9\%$ & $+53.6 / +30.7\%$ \\
  R2 & \texttt{797-medium}  & \texttt{MicrochipManufacturing}& $+65.4 / \mathbf{+67.7\%}$ & $\mathbf{+65.8} / +66.6\%$ & $+50.3 / +56.5\%$ & $+47.6 / +40.4\%$ & $+52.6 / +29.9\%$ & $+13.6 / +7.8\%$  & $+0.0 / +0.0\%$ \\
  R2 & \texttt{1978-hard}   & \texttt{SetCoveringMaxSat}     & $+0.0 / +0.0\%$            & $+2.2 / +8.1\%$   & $+12.0 / +15.0\%$ & $\mathbf{+18.0} / +34.8\%$ & $+0.0 / +0.0\%$   & $-2.8 / \mathbf{+48.5\%}$  & $+0.0 / +0.0\%$ \\
  R2 & \texttt{749-hard}    & \texttt{EnhancedCombAuction}   & $\mathbf{+38.7 / +41.9\%}$ & $+37.1 / +40.2\%$ & $-11.8 / +4.2\%$  & $+31.4 / +40.6\%$ & $+0.0 / +0.0\%$   & $+1.7 / +14.6\%$  & $+0.0 / +0.0\%$ \\
  R2 & \texttt{911-hard}    & \texttt{EnhancedIndependentSet}& $\mathbf{+48.3} / +18.0\%$ & $+17.0 / \mathbf{+24.6\%}$ & $+6.8 / +9.8\%$   & $+27.3 / +18.0\%$ & $+0.0 / +0.0\%$   & $+10.5 / +18.0\%$ & $+0.0 / +0.0\%$ \\
  R2 & \texttt{96-hard}     & \texttt{CoolingMILP}           & $\mathbf{+60.5 / +61.7\%}$ & $+50.0 / +53.4\%$ & $+44.2 / +49.1\%$ & $+16.7 / +16.1\%$ & $+12.7 / -20.9\%$ & $+7.6 / +17.4\%$  & $+4.5 / +17.2\%$ \\
  R2 & \texttt{971-hard}    & \texttt{NetworkCoverage}       & $\mathbf{+84.7 / +61.6\%}$ & $+74.0 / +57.4\%$ & $+80.2 / +59.0\%$ & $+31.6 / +26.7\%$ & $+7.0 / +29.5\%$  & $+37.4 / +29.0\%$ & $+37.3 / +25.1\%$ \\
  \midrule
  R3 & \texttt{470-easy}    & \texttt{ComplexTeamDeployment} & $\mathbf{+82.1 / +92.4\%}$ & $+74.1 / +91.0\%$ & $+57.9 / +89.6\%$ & $+73.3 / +90.5\%$ & $+0.9 / +2.9\%$   & $+0.0 / +0.0\%$   & $+3.3 / +2.4\%$ \\
  R3 & \texttt{651-hard}    & \texttt{CapFacilityLocationW}  & $\mathbf{+12.7} / +17.2\%$ & $+10.2 / +13.5\%$ & $+2.7 / \mathbf{+27.3\%}$ & $+4.3 / +5.5\%$   & $-5.1 / -9.2\%$   & $+11.1 / +15.9\%$ & $+9.4 / +11.9\%$ \\
  R3 & \texttt{1382-hard}   & \texttt{FacilityLocationProb}  & $+61.0 / +51.0\%$          & $+68.5 / +56.7\%$ & $\mathbf{+81.1 / +76.0\%}$ & $+27.4 / +12.9\%$ & $+70.6 / +63.1\%$ & $+41.5 / +21.2\%$ & $+39.3 / +17.6\%$ \\
  R3 & \texttt{333-hard}    & \texttt{NewCityPlanner}        & $+11.0 / +6.7\%$           & $\mathbf{+12.7} / +8.8\%$  & $+9.2 / \mathbf{+12.3\%}$  & $+2.3 / +10.3\%$  & $+12.4 / +10.5\%$ & $+1.3 / +9.0\%$   & $+0.0 / +0.0\%$ \\
  R3 & \texttt{1141-medium} & \texttt{MultipleKnapsack}      & $+22.2 / +30.8\%$          & $+21.3 / +31.0\%$ & $+20.5 / +33.7\%$ & $+25.1 / +41.3\%$ & $+0.0 / +0.0\%$   & $\mathbf{+47.2 / +49.8\%}$ & $+30.7 / +40.1\%$ \\
  R3 & \texttt{697-easy}    & \texttt{CapFacilityLocationS}  & $\mathbf{+44.7 / +54.0\%}$ & $+30.7 / +46.2\%$ & $+38.7 / +45.4\%$ & $+24.8 / +33.0\%$ & $+17.4 / +15.9\%$ & $+27.8 / +36.7\%$ & $+24.0 / +34.5\%$ \\
  R3 & \texttt{1210-hard}   & \texttt{FleetManagement}       & $+54.9 / +53.7\%$          & $+57.7 / +57.3\%$ & $+81.6 / +73.9\%$ & $+42.2 / +45.4\%$ & $\mathbf{+82.4 / +76.0\%}$ & $+66.2 / +61.1\%$ & $+43.3 / +50.5\%$ \\
  R3 & \texttt{721-hard}    & \texttt{FacilityLocation}      & $\mathbf{+51.7} / +22.7\%$ & $+49.5 / +22.5\%$ & $+35.7 / +36.1\%$ & $+33.7 / +34.7\%$ & $+37.1 / +38.2\%$ & $+35.3 / +35.8\%$ & $+40.8 / \mathbf{+39.1\%}$ \\
  R3 & \texttt{222-hard}    & \texttt{RobustIndependentSet}  & $\mathbf{+87.4 / +79.7\%}$ & $+63.5 / -125.5\%$& $+21.0 / +24.5\%$ & $+51.6 / +57.7\%$ & $+0.0 / +0.0\%$   & $+31.5 / +33.2\%$ & $+23.1 / +25.6\%$ \\
  R3 & \texttt{191-hard}    & \texttt{RobustIndependentSet}  & $+87.0 / \mathbf{+83.1\%}$ & $\mathbf{+87.6} / +81.6\%$ & $-21.3 / +17.1\%$ & $+19.1 / +15.5\%$ & $+36.9 / +38.3\%$ & $+39.7 / +41.0\%$ & $+24.4 / +25.3\%$ \\
  R3 & \texttt{239-hard}    & \texttt{MaximumHarvestedYield} & $+54.4 / \mathbf{+65.8\%}$ & $\mathbf{+57.4} / +65.5\%$ & $+47.6 / +41.1\%$ & $+25.6 / +29.1\%$ & $+0.0 / +0.0\%$   & $+0.0 / +0.0\%$   & $+0.0 / +0.0\%$ \\
  R3 & \texttt{1195-hard}   & \texttt{LogisticsNetworkDesign}& $+60.4 / +61.6\%$          & $+59.9 / +60.7\%$ & $+79.0 / \mathbf{+84.6\%}$ & $+43.6 / +50.1\%$ & $\mathbf{+83.3} / +79.3\%$ & $+63.4 / +61.9\%$ & $+43.8 / +53.1\%$ \\
\end{longtable}
}

\textbf{Held-out strategies.}
We evaluate the strategy exported by each search (\cref{tab:app_ws36_full}).
Warm starts yield larger time reductions than each external baseline ($p_{\mathrm{Holm}}<0.004$).
Warm and cold starts reduce held-out solve time by $38.8\%$ and $34.9\%$ ($p=0.070$, winning $21$ of $36$ targets), respectively, and warm starts widen the PDI reduction by $11.7$ percentage points ($41.1\%$ vs.\ $29.4\%$, one-sided $p=0.0084$, two-sided $p=0.0168$, $p_{\mathrm{Holm}}=0.0336$, winning $25$ of $36$ targets, median paired difference $1.49$ percentage points).

\Needspace{20\baselineskip}
\textbf{3. Compute Amortization and Break-Even Solves.}
In applications such as production scheduling, an operator may repeatedly solve instances of the same formulation with new demand or cost data.
We compare the one-time cost of acquiring a strategy with the time it saves on each subsequent solve.

\begin{figure}[p]
  \centering
  \includegraphics[width=0.98\textwidth]{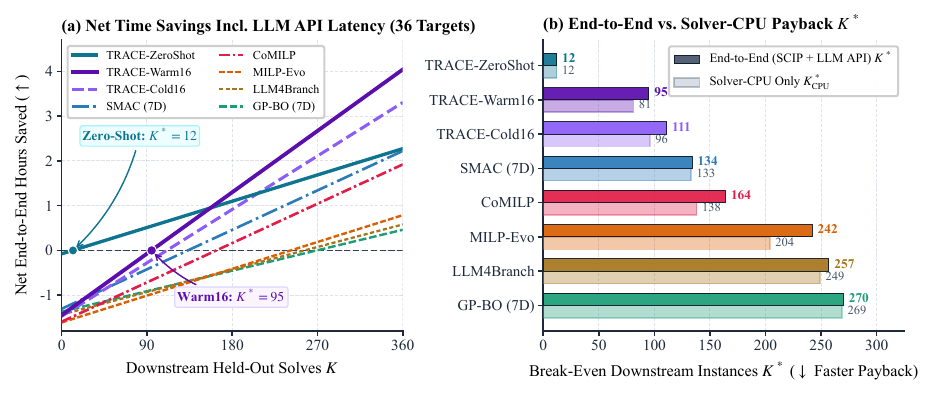}
  \caption{End-to-end compute amortization across $36$ targets ($576$ test solves, given $\mathcal{L}$) under $51$-solve candidate-evaluation accounting ($C_{\mathrm{eval}}$; full accounting including optional LOO and multi-shift confirmation solves gives $K^*_{\mathrm{full}}=163$ for \texttt{TRACE-Warm16}, \cref{tab:app_kstar_36}). \textbf{(a)} Cumulative net wall-clock hours saved (SCIP CPU $+$ measured LLM API latency) vs.\ downstream solves $K$. \textbf{(b)} End-to-end break-even $K^*_{\mathrm{eval}}$ alongside solver-CPU-only $K^*_{\text{CPU,eval}}$.}
  \label{fig:app_warm16_pdi}
\end{figure}

Let $C_{\text{offline}} = C_{\text{SCIP}} + C_{\text{API}}$ (seconds) denote the end-to-end target-side offline time (measured SCIP solver CPU time plus measured LLM API or surrogate wall-clock time, given the one-time offline library $\mathcal{L}$), and $\overline{\Delta T} = \bar{T}_{\text{default}} - \bar{T}_{\text{method}}$ (seconds/instance) the mean wall-clock solve time saved per unseen test instance ($300\text{s}$ limit). After solving $K$ downstream instances, cumulative net time saved and the break-even instance count $K^*$ are:
\begin{equation}
  \mathrm{NetSaved}(K) = K \cdot \overline{\Delta T} - C_{\text{offline}}, \qquad
  K^* = \left\lceil \frac{C_{\text{offline}}}{\overline{\Delta T}} \right\rceil \quad (\overline{\Delta T} > 0).
  \label{eq:app_kstar}
\end{equation}
We use the $576$ test instances across $36$ targets, with mean default time $\bar T_{\mathrm{default}}=146.38$\,s (\cref{fig:app_warm16_pdi,tab:app_kstar_36}).
Zero-shot reuse requires $0$ LLM calls ($C_{\text{API}}=0$\,s, $C_{\text{SCIP}}=271.9$\,s across three default probes, with no LOO or confirmation solves) and saves $23.49$\,s per solve, breaking even after $K^*=12$ solves (paying back on $26/36$ targets with median per-target $K^*=8.5$, IQR $[5, 35]$).
For $16$-trial adaptation, we first note the equal-budget early-trial trajectory (\cref{fig:main_transfer}a, \cref{tab:app_warm16_stats}b): by Trial~$4$ ($15$ solver runs, $<\!1{,}500$\,s SCIP CPU --- less than one-third of every baseline's $4{,}689$--$5{,}001$\,s evaluation budget), \texttt{TRACE-Warm16} reaches $+32.6\%$ training time reduction, exceeding the $16$-trial training scores of all external baselines ($+12.8\%$--$30.5\%$).
To audit full $16$-trial amortization transparently, \cref{tab:app_kstar_36} reports two explicit accounting scopes:
(i)~\emph{primary $51$-solve candidate-evaluation cost} ($C_{\mathrm{eval}}$, charging the $3$ default probes $+$ $16 \times 3$ trial solves common to all methods plus measured API/optimizer wall-clock time $C_{\text{API}}$), under which \texttt{TRACE-Warm16} uses $4{,}399$\,s SCIP CPU plus $799$\,s LLM API time ($27.1$ calls, $0.35\text{M}$ prompt and $0.03\text{M}$ completion tokens per target; $C_{\mathrm{eval}}=5{,}198$\,s $=1.44$\,h) and saves $54.85$\,s/solve, yielding $K^*_{\mathrm{eval}}=95$ ($K^*_{\text{CPU,eval}}=81$; paying back on $31/36$ targets, median $79$), ahead of \texttt{TRACE-Cold16} ($111$), \texttt{SMAC} ($134$), \texttt{CoMILP} ($164$), and \texttt{MILP-Evo}/\texttt{LLM4Branch}/\texttt{GP-BO} ($242$--$270$); and
(ii)~\emph{full pipeline cost} ($C_{\mathrm{full}}$, summing directly logged training, optional mid-search LOO pruning, and multi-shift terminal confirmation solves), under which SCIP CPU is $8{,}138$\,s across $107.5$ solves for \texttt{TRACE-Warm16} ($C_{\mathrm{full}}=8{,}937$\,s $=2.48$\,h, $K^*_{\mathrm{full}}=163$; $149$ CPU-only) and $7{,}429$\,s for \texttt{TRACE-Cold16} ($C_{\mathrm{full}}=8{,}184$\,s $=2.27$\,h, $K^*_{\mathrm{full}}=172$; $156$ CPU-only), compared with $4{,}734$--$7{,}214$\,s across external baselines ($K^*_{\mathrm{full}}=161$ from $4{,}734$\,s logged training solves for LOO- and confirmation-free \texttt{CoMILP}, vs.\ $164$ under the uniform $51$-solve analytical estimate in $C_{\mathrm{eval}}$; $205$ for \texttt{SMAC}; and $313$--$391$ for \texttt{MILP-Evo}/\texttt{LLM4Branch}/\texttt{GP-BO}).
Directly comparing \texttt{TRACE-Warm16} against \texttt{TRACE-ZeroShot}, the incremental $16$-trial search pays back after $158$ downstream solves under $C_{\mathrm{eval}}$ ($132$ CPU-only) and $277$ solves under $C_{\mathrm{full}}$ ($251$ CPU-only); building the one-time eight-source library $\mathcal{L}$ from scratch requires $8 \times 13.37 = 107.0$ SCIP core-hours and $61.3$\,M tokens once across all downstream target classes.

\begin{table}[p]
  \centering
  \caption{Target-side SCIP CPU cost, measured LLM API / optimizer overhead, and end-to-end break-even instance counts (\cref{eq:app_kstar}) across $36$ targets ($576$ test solves at $300$\,s, mean default time $146.38$\,s, given $\mathcal{L}$), distinguishing primary $51$-solve candidate-evaluation cost ($K^*_{\mathrm{eval}}$) from full pipeline cost including optional LOO and multi-shift confirmation solves ($K^*_{\mathrm{full}}$).}
  \label{tab:app_kstar_36}
  \scriptsize
  \setlength{\tabcolsep}{3.0pt}
  \renewcommand{\arraystretch}{1.15}
  \resizebox{\textwidth}{!}{%
  \begin{tabular}{lcccccccc}
    \toprule
    \textbf{Strategy Acquisition Mode} & \textbf{Trials} & \textbf{Test Mean Time ($\text{s}\downarrow$)} & \textbf{Saved $\overline{\Delta T}$ ($\text{s}$/inst$\uparrow$)} & \textbf{SCIP CPU $C_{\text{SCIP}}$} & \textbf{API / Opt.\ $C_{\text{API}}$} & \textbf{Total Cost $C_{\text{offline}}$} & \textbf{End-to-End $K^*\downarrow$} & \textbf{CPU-Only $K^*_{\text{CPU}}\downarrow$} \\
    \midrule
    \textbf{TRACE-ZeroShot ($76$D Reuse)} & $\mathbf{0}$  & $122.88\text{s}$ & $+23.49\text{s}$ & $\mathbf{271.9\textbf{s}}$ & $\mathbf{0.0\textbf{s}}$ & $\mathbf{271.9\textbf{s}}$ ($\mathbf{0.08\textbf{h}}$) & $\mathbf{12}$ & $\mathbf{12}$ \\
    \midrule
    \multicolumn{9}{l}{\textit{Primary $51$-solve candidate-evaluation cost ($3$ default probes $+$ $16 \times 3$ trial solves; $K^*_{\mathrm{eval}}$)}} \\
    \textbf{TRACE-Warm16 ($51$-solve eval.)} & $\mathbf{16}$ & $\mathbf{91.52\textbf{s}}$ & $\mathbf{+54.85\textbf{s}}$ & $4{,}399\text{s}$ & $799\text{s}$ & $5{,}198\text{s}$ ($1.44\text{h}$) & $\mathbf{95}$ & $\mathbf{81}$ \\
    \texttt{TRACE-Cold16} ($51$-solve eval.) & $16$ & $98.62\text{s}$  & $+47.76\text{s}$ & $4{,}543\text{s}$ & $755\text{s}$ & $5{,}299\text{s}$ ($1.47\text{h}$) & $111$ & $96$ \\
    \texttt{SMAC (7D)}                   & $16$ & $111.12\text{s}$ & $+35.26\text{s}$ & $4{,}689\text{s}$ & $4\text{s}$   & $4{,}693\text{s}$ ($1.30\text{h}$) & $134$ & $133$ \\
    \texttt{CoMILP}                      & $16$ & $111.24\text{s}$ & $+35.13\text{s}$ & $4{,}836\text{s}$ & $896\text{s}$ & $5{,}732\text{s}$ ($1.59\text{h}$) & $164$ & $138$ \\
    \texttt{MILP-Evo}                    & $16$ & $122.42\text{s}$ & $+23.96\text{s}$ & $4{,}884\text{s}$ & $905\text{s}$ & $5{,}789\text{s}$ ($1.61\text{h}$) & $242$ & $204$ \\
    \texttt{LLM4Branch}                  & $16$ & $126.25\text{s}$ & $+20.12\text{s}$ & $5{,}001\text{s}$ & $154\text{s}$ & $5{,}156\text{s}$ ($1.43\text{h}$) & $257$ & $249$ \\
    \texttt{GP-BO (7D)}                  & $16$ & $128.09\text{s}$ & $+18.29\text{s}$ & $4{,}912\text{s}$ & $10\text{s}$  & $4{,}922\text{s}$ ($1.37\text{h}$) & $270$ & $269$ \\
    \midrule
    \multicolumn{9}{l}{\textit{Full pipeline cost including optional mid-search LOO and multi-shift terminal confirmation solves ($K^*_{\mathrm{full}}$; baselines: $161$--$391$, see text)}} \\
    \textbf{TRACE-Warm16 (full, $107.5$ solves)} & $16$ & $91.52\text{s}$ & $+54.85\text{s}$ & $8{,}138\text{s}$ & $799\text{s}$ & $8{,}937\text{s}$ ($2.48\text{h}$) & $163$ & $149$ \\
    \texttt{TRACE-Cold16} (full, incl.\ LOO/conf.) & $16$ & $98.62\text{s}$ & $+47.76\text{s}$ & $7{,}429\text{s}$ & $755\text{s}$ & $8{,}184\text{s}$ ($2.27\text{h}$) & $172$ & $156$ \\
    \bottomrule
  \end{tabular}%
  }
\end{table}

%% file: sections/appendix/f_cases.tex
\clearpage
\section{Case Studies and Discovered Components}
\label{app:cases}

This appendix presents concrete walkthroughs and discovered components across both tasks: (1)~a step-by-step single-trial trace walkthrough on \texttt{Set Cover} (\cref{app:behavior_walkthrough}); (2)~multi-step search trajectories and synthesized cut-selection and branching callbacks on \texttt{MIPLIB 2017} (\cref{app:case_intra,app:case_branch}); and (3)~representative mathematical formulations across the \textbf{R1 / R2 / R3} regimes showing why callbacks must transfer with their companion parameters and phase rules (\cref{app:case_transfer}).

\subsection{Trace-Guided Trial Walkthrough (\texttt{Set Cover})}
\label{app:behavior_walkthrough}

To show concretely how Templates~C.1 and C.2 (\cref{app:behavior_template}) drive a Stage-2 trial across module selection, candidate synthesis, and post-trial reflection (\cref{app:prompts}), below is a measured five-step trace from Seed~1 on \texttt{Set Cover} ($3$ training instances, $150$\,s limit) expanding parent \texttt{c022} (evaluation~$23$) into child \texttt{c023} (evaluation~$24$; \cref{fig:app_conv_2x3}a plots the three-seed mean curve). Under default SCIP ($\sigma_0$), all $3$ training instances hit the $150.0$\,s cap (mean PDI $1616.0$, gaps $5.1\%$--$9.0\%$). Earlier tree branches in ancestor \texttt{c022} bounded root cuts (\texttt{maxroundsroot=10}, \texttt{maxcutsroot=500}), disabled tree separation (\texttt{maxrounds=0}), tightened post-warmup strong-branching budgets after $200$ nodes, and turned off expensive in-tree \texttt{rins} and \texttt{alns} heuristics. This solved Seed~3 in $98.64$\,s and lowered mean PDI by $+31.58\%$ ($1616.0 \!\to\! 1106.0$), while Seeds~1 and 2 still hit $150.0$\,s with $4.41\%$ and $6.23\%$ gaps.

\textbf{Step 1: Global Three-Block Summary (Template~C.1) Input.}
At evaluation~$24$ (candidate \texttt{c023}), the search passes \texttt{c022}'s compact three-block behavior summary (Template~C.1, median profile over the $150\text{s}$-capped seeds alongside $3$-seed paired outcomes) to the module-selection prompt (\cref{app:prompt_planner}):
\begin{userCtxBox}{Step 1 --- Parent Behavior Summary tau\_bar(c022) (Template C.1 Instance)}
{
  "module_bottlenecks": {
    "presolve":          "t=0.15s(0
    "separation":        "t=0.00s(0
    "cut_management":    "pool_t=0.00s(0
    "cut_selection":     "root_only_active=true",
    "heuristics":        "t=27.24s(18
    "branching":         "sb_t=17.51s(12
    "lp":                "node_lp_t=92.24s(62
    "propagation":       "t=1.30s(1
    "node_selection":    "nodes=7774, left=1031, depth=24, dual_stag=0.1
  },
  "result": {
    "baseline_mean_time_s": 150.00, "mean_time_s": 132.88, "time_impr_pct": 11.41,
    "baseline_mean_pdi":   1615.67, "mean_pdi":   1105.62, "pdi_impr_pct": 31.58,
    "per_instance": [
      {"seed": 1, "status": ["timelimit", "timelimit"], "time_s": [150.00, 150.00], "pdi": [1688.0, 1182.3], "gap": [0.0784, 0.0441], "nodes": [2360, 9344]},
      {"seed": 2, "status": ["timelimit", "timelimit"], "time_s": [150.00, 150.00], "pdi": [1700.0, 1392.1], "gap": [0.0902, 0.0623], "nodes": [2324, 7774]},
      {"seed": 3, "status": ["timelimit", "optimal"],   "time_s": [150.00,  98.64], "pdi": [1459.0,  742.5], "gap": [0.0511, 0.0000], "nodes": [2529, 5934]}
    ]
  },
  "gap_trajectory": [
    {"frac": 0.01, "seconds":   0.91, "nodes":    1, "gap": 0.2629},
    {"frac": 0.05, "seconds":   5.89, "nodes":    1, "gap": 0.2047},
    {"frac": 0.25, "seconds":  37.14, "nodes":  806, "gap": 0.1013},
    {"frac": 0.50, "seconds":  74.88, "nodes": 3099, "gap": 0.0634},
    {"frac": 1.00, "seconds": 149.70, "nodes": 7750, "gap": 0.0442}
  ],
  "plugin_activity_summary": {
    "dynamic_rules": {
      "tree_tighten_sb_budget_after_200":  "trig=3,rev=0,err=0",
      "tree_reduce_sb_lookahead_after_200":"trig=3,rev=0,err=0",
      "tree_disable_rins":                 "trig=3,rev=0,err=0",
      "tree_disable_alns":                 "trig=3,rev=0,err=0",
      "tree_throttle_farkasdiving_after_incumbent_stall": "trig=3,rev=0,err=0"
    },
    "scorers": {"heuristics": "calls=7,dec=0,byp=7,err=0"}
  }
}
\end{userCtxBox}

\textbf{Step 2: Module-Selection Response.}
Reading Template~C.1, the LLM sees why upstream modules are no longer the bottleneck: tree separation is already off ($0\text{s}$), expensive tree heuristics and late strong branching are already throttled (\texttt{trig=3} across all $3$ seeds), and node throughput has more than tripled ($2{,}360 \!\to\! 7{,}774$ nodes). Instead, node LPs now consume $92.24\text{s}$ ($61.5\%$ of wall time) while incumbents stabilize by $28.36\text{s}$, yet $1{,}031$ open nodes hold back the global dual bound ($4.41\%$ and $6.23\%$ gaps on Seeds~1--2). It therefore targets \texttt{["node\_selection"]} at the \texttt{"phase\_policy"} layer:
\begin{userCtxBox}{Step 2 --- Module-Selection JSON Response}
{
  "components": ["node_selection"],
  "edit_type": "phase_policy",
  "hypothesis": {
    "observation": "Node LPs consume 92.24 s (61.5
    "mechanism": "Add one permanent NODEFOCUSED rule lowering nodeselection/estimate/bestnodefreq from 10 to 3 once >=1,500 nodes are processed and the incumbent has stagnated for >=500 nodes, selecting best-bound nodes more often outside plunges.",
    "interaction": "Keep separation off and preserve inherited LP, branching, and heuristic rules so root and early-tree incumbent discovery remain intact.",
    "expected_effect": "Faster global dual-bound closure per wall-clock second and lower PDI on the two capped seeds, balanced against slightly weaker LP warm-starts when switching subtrees."
  },
  "kb_queries": ["SCIP 10 estimate bestnodefreq best bound versus best estimate outside plunging"]
}
\end{userCtxBox}

\textbf{Step 3: Scoped Expansion of Template~C.2 for \texttt{node\_selection}.}
Conditioned on \texttt{"components": ["node\_selection"]}, TRACE expands \texttt{target\_module\_evidence} (Template~C.2) and the verified \texttt{node\_selection} phase-rule parameter catalog (omitting the other nine modules):
\begin{schemaBox}{Step 3 --- Scoped Target-Module Contrast (Template C.2) Input to Candidate Synthesis}
{
  "target_module_evidence": {
    "modules": {
      "node_selection": {
        "metrics_baseline_vs_parent": {
          "nodes": [2360, 7774], "nodes_left": [434.0, 1031.0],
          "max_depth": [24.0, 24.0], "last_dual_improvement_seconds": [148.6, 148.8],
          "dual_stagnation_fraction": [0.0095, 0.0010]
        }
      }
    },
    "plugin_activity": {
      "dynamic_rules": {
        "tree_tighten_sb_budget_after_200": "trig=3,rev=0,err=0",
        "tree_throttle_farkasdiving_after_incumbent_stall": "trig=3,rev=0,err=0"
      },
      "scorers": {"heuristics": "calls=7,dec=0,byp=7,err=0"}
    }
  }
}
\end{schemaBox}

\textbf{Step 4: Candidate Patch and Quantitative Predictions.}
Conformant with the \texttt{"phase\_policy"} schema in \cref{app:prompt_proposer}, candidate synthesis appends one \texttt{NODEFOCUSED} rule under \texttt{"rules"} using verified condition keys (\texttt{"min\_nodes"}, \texttt{"min\_stagnation\_nodes"}) and emits quantitative predictions:
\begin{userCtxBox}{Step 4 --- Synthesized Patch and Quantitative Predictions (c023)}
{
  "hypothesis": "Lowering estimate bestnodefreq from 10 to 3 after 1,500 nodes and 500 incumbent-stagnation nodes visits best-bound leaves 3.3x more often outside plunges, tightening the global dual bound faster on Seeds 1 and 2.",
  "reflection": "Added one permanent tree NODEFOCUSED rule on nodeselection/estimate/bestnodefreq; refuted if basis-switch LP overhead increases mean PDI above parent c022 (1105.6).",
  "edit_type": "phase_policy",
  "rules": [
    {
      "rule_id": "tree_increase_bestbound_frequency_after_incumbent_stall",
      "event": "NODEFOCUSED",
      "phase": "tree",
      "conditions": {
        "min_nodes": 1500, "min_depth": 1,
        "has_incumbent": true, "min_stagnation_nodes": 500
      },
      "action": {"type": "set_param", "param": "nodeselection/estimate/bestnodefreq", "value": 3},
      "lifetime_nodes": null, "cooldown_nodes": 0, "max_applications": 1
    }
  ],
  "predictions": [
    "Rule fires once at the first qualifying tree NODEFOCUSED event per seed with zero reverts and zero errors.",
    "Seeds 1 and 2 achieve smaller terminal gaps and lower final PDI than parent c022 (1182.3 and 1392.1).",
    "Seed 3 proves optimality in less than 98.64 s."
  ]
}
\end{userCtxBox}

\textbf{Step 5: Child Evaluation and Post-Trial Reflection Updating $\mathcal{E}$.}
Evaluating child \texttt{c023} on all $3$ training instances lowers PDI across every seed ($1182.3 \!\to\! 1074.2$, $1392.1 \!\to\! 1271.1$, and $742.5 \!\to\! 690.1$; mean PDI $1105.6 \!\to\! 1011.8$, lifting the log's ratio-of-means PDI reduction from $+31.58\%$ to $+37.38\%$ over $\sigma_0$, or $+32.39\% \!\to\! +38.10\%$ under the per-instance mean in \cref{eq:reward} used for tree ranking and LOO pruning), while Seed~3 finishes in $101.24$\,s ($+2.60$\,s vs.\ \texttt{c022}). Post-trial reflection (\cref{app:prompt_reflection}) checks each prediction: it confirms the PDI reduction across all three seeds, refutes the sub-$98.64$\,s proof-time prediction due to cross-subtree basis switches, and flags the zero-decision inherited LNS scorer (\texttt{dec=0}, subsequently pruned by LOO), before writing a structured lesson into $\mathcal{E}$:
\begin{userCtxBox}{Step 5 --- Post-Trial Reflection Verdict and Memory Update (c023)}
{
  "paired_outcome_summary": {
    "mean_time_s": [150.00, 132.88, 133.75],
    "mean_pdi":    [1615.67, 1105.62, 1011.80],
    "per_seed_pdi": [[1688.0, 1182.3, 1074.2], [1700.0, 1392.1, 1271.1], [1459.0, 742.5, 690.1]]
  },
  "experience_updates": [
    {
      "key": "nodesel_estimate_bestbound_stall",
      "module": "node_selection",
      "condition": "Tree separation off with fast node throughput (>7,000 nodes) after early incumbent stabilization",
      "lesson": "Lowering estimate bestnodefreq from 10 to 3 after 1,500 nodes and 500 incumbent-stall nodes reduced PDI on all 3 seeds (mean 1105.6 -> 1011.8, +37.38
      "next_action": "Retain late best-bound boost for PDI closure; prune inactive heuristic scorer via LOO.",
      "verdict": "supported"
    }
  ]
}
\end{userCtxBox}

\subsection{Multi-Step Search Trajectory (\texttt{binkar10\_1})}
\label{app:case_intra}

\textbf{Strategy Tree Evolution Milestones.}
Instance \texttt{binkar10\_1} is a capacitated network-flow problem whose constraint matrix comprises $88.3\%$ general equalities and $10.7\%$ set-partitioning equalities with coefficient dynamic range $28.8$. On held-out evaluation, default SCIP averages $35.93\text{s}$, \texttt{GP-BO (7D)} reaches $32.04\text{s}$ ($+10.8\%$), and \texttt{SMAC (7D)} reaches $37.17\text{s}$ ($-3.5\%$). Our tree search progresses through three key milestones (training scores $R(\sigma)$ reported separately from held-out solve-time speedup):
\begin{enumerate}[leftmargin=*,nosep,topsep=2pt,itemsep=2pt]
  \item \textbf{Parameter backbone \texttt{c014} (training $R = +42.6\%$; mean training time $41.52\text{s} \!\to\! 21.37\text{s}$, PDI $50.57 \!\to\! 37.28$):} Establishes a clean upstream C-kernel state without custom callbacks by disabling presolving (\texttt{presolving = OFF}) and throttling Gomory separation (\texttt{separating/gomory/freq = 20}), exposing node-LP reoptimization ($9.27\text{s}$, $43.4\%$ of wall time, $36.57$ simplex pivots/node across $2{,}026$ nodes) as the dominant remaining bottleneck.
  \item \textbf{Custom cut-selector escalation \texttt{c015} (training $R = +47.0\%$; mean training time $19.49\text{s}$, PDI $35.58$):} Branching from \texttt{c014} with inherited settings fixed, the agent synthesizes \texttt{LargeBatchCutsel} for \texttt{cut\_selection}, delegating root and small cut batches ($<128$ cuts) to SCIP's native selector while ranking large non-root batches by density-penalized relative efficacy $\frac{e_i / e_{\max}}{(1 + \mathrm{nnz}_i)^\alpha}$ ($\alpha = 0.35$) and rejecting near-parallel rows ($\ge 0.85$), executing $278$--$409$ active selections in $0.07\text{s}$ total Python time and reducing node-LP pivots to $34.03$/node.
  \item \textbf{Final exported coupled strategy \texttt{c076} (training $R = +52.5\%$; held-out $21.20\text{s}$, $+41.0\%$ speedup):} Pairs \texttt{LargeBatchCutsel} with bounded tree cuts (\texttt{separating/maxcuts = 20}), root primal-simplex resolve (\texttt{lp/resolvealgorithm = "p"}), and \texttt{NODEFOCUSED} depth-$\ge 1$ phase rules switching tree LPs one-way to dual simplex with iteration cap \texttt{lp/resolveiterfac = 2.0}, disabling in-tree \texttt{rins}/\texttt{adaptivediving}, and elevating post-warmup inference branching, surviving terminal LOO module ablation.
\end{enumerate}

\textbf{Single-Round Interaction Trace (\texttt{c014} $\to$ \texttt{c015}).}
Below are the measured parent behavior summary and module-selection response (a--b), the candidate-synthesis hypothesis (c), and the post-trial reflection and memory entry (d) from trial \texttt{c015}:
\begin{userCtxBox}{(a) Measured Parent Context (c014) \& (b) Module-Selection Response (c014 $\to$ c015)}
{
  "planner_input_excerpt": {
    "objective": "time_pdi", "slot_role": "explore", "parent_id": "c014",
    "parent_strategy": {
      "macro": {"presolving": "OFF"},
      "params": {"separating/gomory/freq": 20},
      "phase_rules": [], "scorers": {}, "operators": {}
    },
    "result": {
      "baseline_mean_time_s": 41.52, "mean_time_s": 21.37, "time_impr_pct": 48.52,
      "baseline_mean_pdi":    50.57, "mean_pdi":    37.28, "pdi_impr_pct": 26.28
    },
    "time_breakdown": {
      "wall_s": 21.37, "node_lp_s": 9.27, "heuristic_s": 3.49, "strongbranch_s": 3.25,
      "separation_s": 2.10, "nodes": 2026.0, "lp_iters_per_node": 36.57,
      "top_separators": {"aggregation": {"seconds": 1.61, "calls": 1208, "applied": 5856, "application_ratio": 0.065}}
    },
    "uncovered_operator_modules": ["branching", "cut_selection"]
  },
  "planner_output": {
    "components": ["cut_selection"], "edit_type": "operator",
    "hypothesis": {
      "observation": "Under parent c014 (21.37s), node LP reoptimization dominates wall time (9.27s, 43.4
      "mechanism": "Synthesize a nonroot Cutsel ranking positive-efficacy cuts by density-penalized relative efficacy with pairwise parallelism filtering.",
      "interaction": "Preserves c014's presolving=OFF and Gomory=20 backbone; root and small batches (<128 cuts) delegate directly to SCIP's native selector.",
      "expected_effect": "Lower node-LP iterations per node and node_lp_s at negligible Python callback cost, improving both solve time and PDI."
    },
    "kb_queries": ["pyscipopt Cutsel cutselselect parallelism nnz"]
  }
}
\end{userCtxBox}

\noindent\textbf{(c) Candidate-Synthesis Hypothesis (\texttt{c015}):} \emph{``On large nonroot batches, selecting sparse, nonredundant rows from an efficacy shortlist should reduce LP reoptimization work without sacrificing useful tree cuts. Delegating at the root and on smaller batches preserves native selection where a custom policy has less room to help. This tests whether the large-batch selector's earlier benefit transfers to c014 without inference branching.''}

\begin{userCtxBox}{(d) Post-Trial Reflection Verification \& Shared Memory Entry (c015)}
{
  "verified_outcome": {
    "mean_time_s": [41.52, 21.37, 19.49], "mean_pdi": [50.57, 37.28, 35.58],
    "lp_iters_per_node": [43.82, 36.57, 34.03],
    "custom_cutsel_activity": {"successful_selections": [409, 278], "root_successes": [0, 0], "callback_seconds": 0.07}
  },
  "memory_entry": {
    "key": "tree_sparse_orthogonal_cutsel", "module": "cut_selection",
    "condition": "Nonroot nodes with active tree separation, large cut batches (>=128), and node-LP-dominated wall time (43.4
    "lesson": "LargeBatchCutsel ranking cuts by (e/e_max)/(1+nnz)^0.35 with 0.85 parallelism filtering cut node-LP pivots (36.57 -> 34.03/node) and mean time (21.37s -> 19.49s) in 0.07s callback time, lifting score from +42.6
    "next_action": "Keep root delegated to native selector; pair with bounded tree maxcuts and tree dual-simplex reoptimization.",
    "verdict": "supported"
  }
}
\end{userCtxBox}

\begin{userCtxBox}{Exported binkar10\_1 Strategy (c076) --- Parameter and Phase-Rule Backbone (JSON)}
{
  "macro": {
    "presolving": "OFF"
  },
  "params": {
    "lp/resolvealgorithm": "p",
    "separating/gomory/freq": 20,
    "separating/maxcuts": 20
  },
  "phase_rules": [
    {
      "rule_id": "tree_dual_lp_reoptimization",
      "component": "lp",
      "event": "NODEFOCUSED",
      "conditions": {
        "min_depth": 1,
        "tree_only": true
      },
      "action": {
        "type": "set_param",
        "param": "lp/resolvealgorithm",
        "value": "d"
      },
      "lifetime_nodes": null,
      "cooldown_nodes": 0,
      "max_applications": 1
    },
    {
      "rule_id": "tree_cap_lp_reoptimization_tail",
      "component": "lp",
      "event": "NODEFOCUSED",
      "conditions": {
        "min_depth": 1,
        "tree_only": true
      },
      "action": {
        "type": "set_param",
        "param": "lp/resolveiterfac",
        "value": 2.0
      },
      "lifetime_nodes": null,
      "cooldown_nodes": 0,
      "max_applications": 1
    },
    {
      "rule_id": "tree_prioritize_inference_after_warmup",
      "component": "branching",
      "event": "NODEFOCUSED",
      "conditions": {
        "min_nodes": 32,
        "min_depth": 1,
        "tree_only": true
      },
      "action": {
        "type": "set_param",
        "param": "branching/inference/priority",
        "value": 50000
      },
      "lifetime_nodes": null,
      "cooldown_nodes": 0,
      "max_applications": 1
    },
    {
      "rule_id": "tree_disable_adaptivediving",
      "component": "heuristics",
      "event": "NODEFOCUSED",
      "conditions": {
        "min_depth": 1,
        "tree_only": true
      },
      "action": {
        "type": "set_param",
        "param": "heuristics/adaptivediving/freq",
        "value": -1
      },
      "lifetime_nodes": null,
      "cooldown_nodes": 0,
      "max_applications": 1
    },
    {
      "rule_id": "tree_disable_rins",
      "component": "heuristics",
      "event": "NODEFOCUSED",
      "conditions": {
        "min_depth": 1,
        "tree_only": true
      },
      "action": {
        "type": "set_param",
        "param": "heuristics/rins/freq",
        "value": -1
      },
      "lifetime_nodes": null,
      "cooldown_nodes": 0,
      "max_applications": 1
    }
  ],
  "scorers": {}
}
\end{userCtxBox}

\begin{pyCodeBox}{Exported binkar10\_1 Custom Cut-Selection Component (LargeBatchCutsel, Python)}
from heapq import nlargest
from math import isfinite
from time import perf_counter

from pyscipopt import SCIP_RESULT
from pyscipopt.scip import Cutsel

class LargeBatchCutsel(Cutsel):
    def __init__(self, config):
        self.cfg = config
        self.calls = 0
        self.root_calls = 0
        self.eligible_calls = 0
        self.successful_selections = 0
        self.root_successes = 0
        self.quality_fallbacks = 0
        self.parallel_rejections = 0
        self.selected = 0
        self.selected_nnz = 0
        self.selected_relative_efficacy = 0.0
        self.callback_seconds = 0.0

    @property
    def statistics(self):
        return {
            'calls': self.calls,
            'root_calls': self.root_calls,
            'eligible_calls': self.eligible_calls,
            'successful_selections': self.successful_selections,
            'root_successes': self.root_successes,
            'quality_fallbacks': self.quality_fallbacks,
            'parallel_rejections': self.parallel_rejections,
            'selected': self.selected,
            'mean_selected_nnz': self.selected_nnz / max(1, self.selected),
            'mean_selected_efficacy_to_batch_peak': self.selected_relative_efficacy / max(1, self.selected),
            'callback_seconds': self.callback_seconds,
        }

    def cutselselect(self, cuts, forcedcuts, root, maxnselectedcuts):
        start = perf_counter()
        try:
            return self._select(cuts, forcedcuts, root, maxnselectedcuts)
        finally:
            self.callback_seconds += perf_counter() - start

    def _select(self, cuts, forcedcuts, root, maxnselectedcuts):
        self.calls += 1
        fallback = {'result': SCIP_RESULT.DIDNOTFIND}
        if root:
            self.root_calls += 1
            return fallback
        cfg = self.cfg
        budget = min(maxnselectedcuts, cfg['tree_cap'], len(cuts))
        if budget <= 0 or len(cuts) < cfg['min_batch'] or len(forcedcuts) > cfg['max_forced']:
            return fallback
        self.eligible_calls += 1
        model = self.model
        min_fill = min(budget, cfg['min_fill'])

        def positive_efficacies():
            efficacy = model.getCutEfficacy
            for i, row in enumerate(cuts):
                e = efficacy(row)
                if e > 0.0 and isfinite(e):
                    yield e, -i

        shortlist = nlargest(cfg['shortlist'], positive_efficacies())
        if len(shortlist) < min_fill:
            self.quality_fallbacks += 1
            return fallback
        peak = shortlist[0][0]
        floor = cfg['peak_floor'] * peak
        ranked = []
        for e, neg_i in shortlist:
            if e < floor:
                break
            i = -neg_i
            row = cuts[i]
            if not model.isCutEfficacious(row):
                continue
            nnz = row.getNNonz()
            relative = e / peak
            score = relative / (1.0 + nnz) ** cfg['alpha']
            ranked.append((-score, -relative, i, nnz))
        ranked.sort()

        chosen = []
        refs = list(forcedcuts)
        max_parallelism = cfg['max_parallelism']
        parallelism = model.getRowParallelism
        total_nnz = 0
        total_relative = 0.0
        for _, neg_relative, i, nnz in ranked:
            row = cuts[i]
            if any(abs(parallelism(row, ref)) >= max_parallelism for ref in refs):
                self.parallel_rejections += 1
                continue
            chosen.append(i)
            refs.append(row)
            total_nnz += nnz
            total_relative -= neg_relative
            if len(chosen) == budget:
                break
        if len(chosen) < min_fill:
            self.quality_fallbacks += 1
            return fallback

        chosen_set = set(chosen)
        ordered = [cuts[i] for i in chosen]
        ordered.extend(row for i, row in enumerate(cuts) if i not in chosen_set)
        self.successful_selections += 1
        self.selected += len(chosen)
        self.selected_nnz += total_nnz
        self.selected_relative_efficacy += total_relative
        return {'cuts': ordered, 'nselectedcuts': len(chosen), 'result': SCIP_RESULT.SUCCESS}

def install(model, config):
    selector = LargeBatchCutsel(dict(config))
    model.includeCutsel(selector, 'guarded_sparse_tree', 'Efficacy-shortlisted sparse and diverse cuts on large tree batches', priority=500000)
    return selector
\end{pyCodeBox}

\subsection{Guarded Branching Rule (\texttt{GuardedBranch})}
\label{app:case_branch}

When strong-branching lookahead consumes substantial runtime despite high top-1 agreement with historical pseudocosts, our search synthesizes guarded branching policies beyond built-in parameter tuning. From \texttt{binkar10\_1} trial \texttt{c013}, \texttt{GuardedBranch} restricts intervention to shallow tree depths after an incumbent exists (\texttt{m.getNSols() > 0}), ranks candidates via a linear pessimistic--optimistic pseudocost balance score $0.8 \min(\Delta^-, \Delta^+) + 0.2 \max(\Delta^-, \Delta^+)$ (\texttt{gain\_score}), immediately branches at zero LP lookahead cost whenever the top candidate leads clearly, and triggers bounded idempotent strong-branching tie-breakers (\texttt{startStrongbranch} / \texttt{getVarStrongbranch}) strictly among the top-$3$ reliable shortlist when scores are close.

\begin{pyCodeBox}{Discovered Guarded Branching Component (GuardedBranch, Python)}
from collections import Counter
from math import isfinite
from pyscipopt import Branchrule, SCIP_BRANCHDIR, SCIP_RESULT

DOWN = SCIP_BRANCHDIR.DOWNWARDS
UP = SCIP_BRANCHDIR.UPWARDS

def gain_score(down, up):
    return 0.8 * min(down, up) + 0.2 * max(down, up)

class GuardedBranch(Branchrule):
    def __init__(self, config):
        self.cfg = config
        self.stats = Counter({key: 0 for key in (
            'eligible_nodes', 'custom_decisions', 'pseudocost_decisions',
            'probe_decisions', 'probe_rounds', 'candidate_probes',
            'probe_lp_iterations', 'probe_switches', 'fallback_unreliable',
            'fallback_inconclusive', 'fallback_probe_budget', 'fallback_no_score',
            'observed_child_branches')})
        self.seen = set()
        self.observations = Counter()
        self.count_api = None
        self.can_read_parent = True

    @property
    def statistics(self):
        return dict(self.stats)

    def observe_child(self, node):
        # Compatibility fallback: count only child LPs actually observed by this rule.
        reader = getattr(node, 'getParentBranchings', None)
        if reader is None:
            self.can_read_parent = False
            return
        data = reader()
        if not data:
            return
        variables, _, boundtypes = data
        for var, boundtype in zip(variables, boundtypes):
            # SCIP_BOUNDTYPE_LOWER (0) is an up branch; UPPER (1) is down.
            kind = int(boundtype)
            if kind in (0, 1):
                self.observations[(var.getIndex(), kind)] += 1
                self.stats['observed_child_branches'] += 1

    def reliable(self, var):
        required = self.cfg['min_direction_count']
        if self.count_api is not None:
            return (self.count_api(var, DOWN) >= required and
                    self.count_api(var, UP) >= required)
        idx = var.getIndex()
        return (self.observations[(idx, 1)] >= required and
                self.observations[(idx, 0)] >= required)

    def branchexeclp(self, allowaddcons):
        m = self.model
        cfg = self.cfg
        defer = {'result': SCIP_RESULT.DIDNOTRUN}
        depth = m.getDepth()
        if depth < 1 or depth > cfg['max_depth'] or self.stats['custom_decisions'] >= cfg['max_decisions']:
            return defer
        n = m.getNTotalNodes()
        if n > cfg['max_nodes']:
            return defer
        node = m.getCurrentNode()
        number = node.getNumber()
        if number in self.seen:
            return defer
        self.seen.add(number)
        if len(self.seen) == 1:
            self.count_api = getattr(m, 'getVarPseudocostCount', None)
        if self.count_api is None and self.can_read_parent:
            self.observe_child(node)
        if n < cfg['min_nodes'] or m.getNSols() == 0:
            return defer
        self.stats['eligible_nodes'] += 1
        cands, sols, fracs, nlpcands, npriocands, _ = m.getLPBranchCands()
        k = min(nlpcands, max(1, npriocands))
        top = []
        # One pass over priority candidates; keep only the best three.
        for i in range(k):
            v = cands[i]
            f = fracs[i]
            if not 0.0 < f < 1.0:
                continue
            down = f * m.getVarPseudocost(v, DOWN)
            up = (1.0 - f) * m.getVarPseudocost(v, UP)
            score = gain_score(down, up)
            if not isfinite(score) or score <= 0.0:
                continue
            if len(top) == 3 and score < top[-1][0]:
                continue
            tie = (min(f, 1.0 - f), min(v.getNLocksUp(), v.getNLocksDown()), abs(v.getObj()), -i)
            top.append((score, tie, i))
            top.sort(reverse=True)
            if len(top) > 3:
                top.pop()
        if not top:
            self.stats['fallback_no_score'] += 1
            return defer
        best = top[0][2]
        shortlist = [i for score, _, i in top if score >= cfg['close_ratio'] * top[0][0]]
        if any(not self.reliable(cands[i]) for i in shortlist):
            self.stats['fallback_unreliable'] += 1
            return defer
        probed = len(shortlist) > 1
        if probed:
            if self.stats['probe_rounds'] >= cfg['max_probe_rounds']:
                self.stats['fallback_probe_budget'] += 1
                return defer
            base = m.getLPObjVal()
            if not isfinite(base) or m.isInfinity(abs(base)) or any(not cands[i].isInLP() for i in shortlist):
                self.stats['fallback_inconclusive'] += 1
                return defer
            self.stats['probe_rounds'] += 1
            before = m.getNStrongbranchLPIterations()
            measured = []
            m.startStrongbranch()
            try:
                for i in shortlist:
                    self.stats['candidate_probes'] += 1
                    down, up, dv, uv, di, ui, dc, uc, error = m.getVarStrongbranch(cands[i], cfg['probe_itlimit'], idempotent=True)
                    if (error or di or ui or dc or uc or not dv or not uv or
                            not isfinite(down) or not isfinite(up) or
                            m.isInfinity(abs(down)) or m.isInfinity(abs(up))):
                        break
                    measured.append((gain_score(max(0.0, down - base), max(0.0, up - base)), i))
            finally:
                m.endStrongbranch()
            self.stats['probe_lp_iterations'] += max(0, m.getNStrongbranchLPIterations() - before)
            if len(measured) != len(shortlist):
                self.stats['fallback_inconclusive'] += 1
                return defer
            measured.sort(reverse=True)
            if measured[0][0] <= 0.0 or measured[1][0] >= cfg['probe_win_ratio'] * measured[0][0]:
                self.stats['fallback_inconclusive'] += 1
                return defer
            winner = measured[0][1]
            self.stats['probe_switches'] += int(winner != best)
            best = winner
        m.branchVar(cands[best])
        self.stats['custom_decisions'] += 1
        self.stats['probe_decisions' if probed else 'pseudocost_decisions'] += 1
        return {'result': SCIP_RESULT.BRANCHED}

    def branchexecext(self, allowaddcons):
        return {'result': SCIP_RESULT.DIDNOTRUN}

    def branchexecps(self, allowaddcons):
        return {'result': SCIP_RESULT.DIDNOTRUN}

def install(model, config):
    rule = GuardedBranch(config)
    model.includeBranchrule(rule, 'guarded_shallow_probe', 'Reliable pseudocost ranking with bounded tie probes', priority=100000, maxdepth=-1, maxbounddist=1.0)
    return rule
\end{pyCodeBox}

\subsection{Cross-Problem Formulations and Coupled Reuse}
\label{app:case_transfer}

We compare the explicit MILP mathematical formulations of three representative problem pairs from \texttt{MILP-Evolve} to illustrate the polyhedral and runtime mechanisms behind \textbf{R1}, \textbf{R2}, and \textbf{R3} (\cref{sec:method_profile}) and why custom components require coupled transfer (\cref{sec:method_transfer}).

\textbf{1. Structurally and Behaviorally Similar Zone (R1): Cross-Domain Polyhedral Isomorphism.}
Comparing airline fleet scheduling (\texttt{AirlineSchedulingOptimization}, \texttt{milp\_1087-medium}) against telecom network routing (\texttt{NetworkOptimization}, \texttt{milp\_1128-medium}) yields $D_{\text{stat}} = 0.000$, $D_{\text{dyn}} = 0.013$, and $D_{\text{joint}}(\alpha{=}0.5) = 0.007$. Let $\mathcal{A}$ index resources (aircraft / routing devices with binary activation $y_a \in \{0,1\}$, capacity $C_a$, and fixed cost $f_a$), $\mathcal{T}$ index demands (flight legs / data requests with demand $d_t$, continuous allocation $x_{at} \ge 0$, and unmet-demand slack $s_t \ge 0$), $\mathcal{E}$ index directed graph arcs ($r_{ij} \in \{0,1\}$), and $\mathcal{S}$ index designated node pairs ($w_{ij} \in \{0,1\}$). Both problems instantiate the exact same mathematical program (even matching dimensions $|\mathcal{A}|=200$, $|\mathcal{T}|=600$, $C_a \in [1500, 2400]$, $d_t \in [200, 1000]$):
\begin{equation*}
  \begin{aligned}
    \min_{y, r, w \in \{0,1\},\; x, s \ge 0} \quad & \sum_{a \in \mathcal{A}} f_a y_a + \sum_{a \in \mathcal{A}} \sum_{t \in \mathcal{T}} c_{at} x_{at} + \sum_{t \in \mathcal{T}} p_t s_t + \sum_{(i,j) \in \mathcal{E}} g_{ij} r_{ij} + \sum_{(i,j) \in \mathcal{S}} h_i w_{ij} \\
    \text{s.t.} \quad & \sum_{a \in \mathcal{A}} x_{at} + s_t = d_t \;\; (\forall t \in \mathcal{T}), \qquad \sum_{t \in \mathcal{T}} x_{at} \le C_a y_a \;\; (\forall a \in \mathcal{A}), \\
    & 0 \le x_{at} \le d_t y_a \;\; (\forall a \in \mathcal{A},\, t \in \mathcal{T}), \qquad w_{ij} = 1 \;\; (\forall (i,j) \in \mathcal{S}).
  \end{aligned}
\end{equation*}
Although their domain narratives and variable names share no overlap (``aircraft / trip / flight penalty'' vs.\ ``router / data stream / disconnection penalty''), both define an identical capacitated fixed-charge allocation polytope with soft demand slacks, which our $76$-dimensional profile matches directly for zero-shot reuse.

\textbf{2. Shared-Bottleneck Zone (R2): Distinct Raw Formulations Reducing to One Core Model.}
Comparing microchip order scheduling (\texttt{MicrochipManufacturing}, \texttt{milp\_754-medium}) against combinatorial auctions (\texttt{CombinatorialAuction}, \texttt{milp\_818-medium}) gives high static distance $D_{\text{stat}} = 0.448$ yet low dynamic distance $D_{\text{dyn}} = 0.153$ ($D_{\text{joint}}(\alpha{=}0.5) = 0.301$):
\begin{itemize}[leftmargin=*,nosep,topsep=2pt,itemsep=3pt]
  \item \textbf{Model A (Microchip Scheduling:} $n=600$ binary order variables $x \in \{0,1\}^n$ plus $2n$ zero-objective continuous capacity/uptime variables $u, v \in \mathbb{R}_+^n$):
  \begin{equation*}
    \max_{x \in \{0,1\}^n,\; u, v \in \mathbb{R}_+^n}\; \sum_{j=1}^n r_j x_j \quad \text{s.t.}\quad \underbrace{\sum_{j \in S_i} x_j \le 1 \;\; (\forall i \in \mathcal{I})}_{\text{component conflict packing}},\quad \underbrace{\sum_{j=1}^n u_j \le U_{\max},\;\; \sum_{j=1}^n v_j \ge V_{\min}}_{\text{decoupled continuous block ($66.7\%$ of variables)}}.
  \end{equation*}
  \item \textbf{Model B (Combinatorial Auction:} $m=1125$ pure binary bundle variables $z \in \{0,1\}^m$, $0$-indexed $j \in \{0,\dots,m{-}1\}$ with $k = \lfloor m/2 \rfloor = 562$):
  \begin{equation*}
    \max_{z \in \{0,1\}^m}\; \sum_{j=0}^{m-1} p_j z_j \quad \text{s.t.}\quad \underbrace{\sum_{j \in B_i} z_j \le 1 \;\; (\forall i \in \mathcal{M})}_{\text{item conflict packing}},\quad \underbrace{\sum_{j=\ell}^{m-1} \ell\, z_j \le \ell\, k \;\; (\forall \ell \in \{k,\dots,m{-}1\})}_{\text{$m - k = 563$ non-binding high-coefficient redundant rows}}.
  \end{equation*}
\end{itemize}
Before presolving, Model~A has $66.7\%$ continuous variables (binary share $0.333$) whereas Model~B is $100\%$ binary with $563$ dense weighted rows, producing $D_{\text{stat}} = 0.448$. Within $0.05\text{s}$ of entering SCIP, \texttt{presolve} fixes the decoupled $(u, v)$ block in Model~A and eliminates the non-binding rows in Model~B, reducing both formulations to pure \emph{Set Packing} ($\max c^\top x \;\text{s.t.}\; \sum_{j \in S_i} x_j \le 1$) with matching clique-cut filtering and branching bottlenecks ($D_{\text{dyn}} = 0.153$). On the $12$ \textbf{R2} targets in \cref{sec:exp_transfer}, $19$D static matching suffers $-11.1\%$ time / $-20.2\%$ PDI negative transfer due to surface auxiliary blocks, whereas $76$D joint retrieval achieves $+20.9\%$ speedup ($+16.9\%$ in PDI).

\textbf{3. Static-Illusion Zone (R3): Near-Identical Constraint Matrices Diverging Under Capacity Tightness.}
Comparing elastic flight assignment (\texttt{milp\_1082-hard}) against tight-capacity drone delivery (\texttt{milp\_1140-hard}) yields $D_{\text{stat}} = 0.024$ (near-identical static structure) but $D_{\text{dyn}} = 0.534$ ($D_{\text{joint}}(\alpha{=}0.5) = 0.279$):
\begin{itemize}[leftmargin=*,nosep,topsep=2pt,itemsep=3pt]
  \item \textbf{Model A (Elastic Flight Assignment:} $|\mathcal{A}|=1000, |\mathcal{T}|=60$, \textbf{with slack $s_t \ge 0$} and $C_a \in [1500, 1800] \gg d_t \in [50, 250]$, plus $5$ aggregate coverage rows $\sum_{a, t \in K_r} x_{at} \ge b_r$):
  \begin{equation*}
    \begin{aligned}
      \min_{y \in \{0,1\}^{|\mathcal{A}|},\; x, s \ge 0}\quad & \sum_{a \in \mathcal{A}} f_a y_a + \sum_{a \in \mathcal{A}} \sum_{t \in \mathcal{T}} c_{at} x_{at} + \sum_{t \in \mathcal{T}} p_t s_t \\
      \text{s.t.}\quad & \sum_{a \in \mathcal{A}} x_{at} + s_t = d_t \;\;(\forall t \in \mathcal{T}),\qquad \sum_{t \in \mathcal{T}} x_{at} \le C_a y_a \;\;(\forall a \in \mathcal{A}),\quad 0 \le x_{at} \le d_t y_a \;\;(\forall a,t).
    \end{aligned}
  \end{equation*}
  \item \textbf{Model B (Tight-Capacity Drone Delivery:} $|\mathcal{A}|=500, |\mathcal{T}|=75$, \textbf{hard equality without slack} and $C_a \in [250, 375] \ll d_t \in [400, 2000]$):
  \begin{equation*}
    \begin{aligned}
      \min_{y \in \{0,1\}^{|\mathcal{A}|},\; x \ge 0}\quad & \sum_{a \in \mathcal{A}} f_a y_a + \sum_{a \in \mathcal{A}} \sum_{t \in \mathcal{T}} c_{at} x_{at} \\
      \text{s.t.}\quad & \sum_{a \in \mathcal{A}} x_{at} = d_t \;\;(\forall t \in \mathcal{T}),\qquad \sum_{t \in \mathcal{T}} x_{at} \le C_a y_a \;\;(\forall a \in \mathcal{A}),\quad 0 \le x_{at} \le d_t y_a \;\;(\forall a,t).
    \end{aligned}
  \end{equation*}
\end{itemize}
In both formulations, the $|\mathcal{A}|\cdot|\mathcal{T}|$ variable-upper-bound linking rows $x_{at} - d_t y_a \le 0$ ($60{,}000$ rows in A and $37{,}500$ in B) account for over $98\%$ of all constraints (and $\approx 50\%$ of all nonzeros), making variable shares, bipartite degree distributions, and row-type ratios nearly indistinguishable ($D_{\text{stat}} = 0.024$). Yet in Model~A ($C_a \gg d_t$ with slack $s_t$), a few open aircraft satisfy whole demands without fractional splitting, closing at the root LP with $0$ branching nodes; whereas in Model~B ($d_t \gg C_a$ with hard equality $\sum_a x_{at} = d_t$, under which $x_{at} \le d_t y_a$ becomes vacuous relative to $\sum_t x_{at} \le C_a y_a$), every demand must be split fractionally across multiple drones, triggering deep symmetric branch-and-bound search across all $10$ modules ($D_{\text{dyn}} = 0.534$). Joint distance penalizes this behavioral divergence and prevents transferring root-only cut settings onto deep-tree problems.

\textbf{4. Why Coupled Reuse Outperforms Transferring Callbacks Alone.}
The settings that accompany each callback affect its opportunity to act.
For example, \texttt{LargeBatchCutsel} ranks candidate cuts before SCIP applies the limit on accepted cuts (\texttt{separating/maxcuts = 20}).
The companion phase rule switches to dual simplex below the root.
\texttt{GuardedBranch} checks for an incumbent (\texttt{m.getNSols() > 0}) and reliable pseudocosts in both directions, so its behavior can depend on early heuristics and root cuts.
Across $36$ targets ($576$ test instances, $0$ LLM calls), transferring the full strategy reduces mean solve time by $17.53\%$ and PDI by $17.19\%$ relative to default SCIP.
With the same source fixed, parameters and phase rules alone give $14.68\%$ in time and $15.08\%$ in PDI ($12.64\%$ and $13.54\%$ for parameters alone).
Transferring only the callbacks yields $0.66\%$ mean time savings ($\mathrm{SGM}_1 = 99.4\text{s}$ vs.\ $72.1\text{s}$) and degrades PDI by $1.76\%$ (\cref{tab:main_transfer}a).
All eight source strategies in $\mathcal{L}$ contain active Python callbacks: adding $\pi^\star$ onto $(\theta^\star,\rho^\star)$ raises mean time reduction from $14.68\%$ to $17.53\%$ ($24/36$ target wins, vs.\ $0.66\%$ for bare $\pi^\star$ under $\sigma_0$) while nearly doubling mean active callback decisions per solve from $51.7$ to $100.5$.
Across the $36$ targets, the paired super-additive interaction $\Delta(\theta^\star,\rho^\star,\pi^\star) - \Delta(\theta^\star,\rho^\star) - \Delta(\pi^\star)$ averages $+2.19$\,pp in solve time (median $+0.71$\,pp, $10^5$-draw paired bootstrap $95\%$ CI $[-6.2, +10.8]$\,pp) and $+3.87$\,pp in PDI (median $+1.93$\,pp, $95\%$ CI $[-6.6, +14.5]$\,pp); companion settings $(\theta^\star,\rho^\star)$ thus account for most of the direct speedup while creating solver states in which transferred callbacks $\pi^\star$ execute more active decisions, though their additional time benefit varies across targets.
In R2, $(\theta^\star,\rho^\star)$ slightly exceeds the full bundle in mean time ($22.5\%$ vs.\ $20.9\%$) because two dense-cut targets incur minor Python filtering overhead after upstream presolve and cut limits already resolve the primary bottleneck.

%% file: sections/appendix/g_prompts.tex
\clearpage
\section{Prompt Templates}
\label{app:prompts}

\begin{figure}[!htbp]
  \centering
  \includegraphics[width=\textwidth]{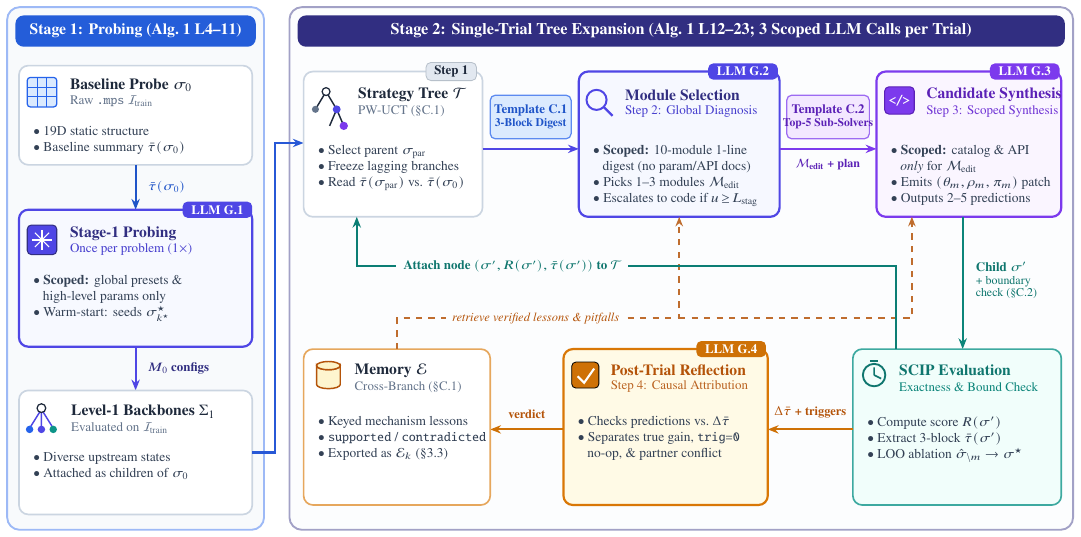}
  \caption{\textbf{End-to-end dataflow connecting Algorithm~\ref{alg:intra_search} (\cref{app:algorithm}), two-level behavior summary templates (\cref{app:behavior_template}), and the four scoped LLM prompts (\cref{app:prompt_stage1,app:prompt_planner,app:prompt_proposer,app:prompt_reflection}).} Stage~1 invokes \textbf{LLM~G.1} once on baseline $\bar{\tau}(\sigma_0)$ to complement $6$ single-subsystem switches with $2$ composite configurations ($M_0 = 8$ initial branches $\Sigma_1$). Each Stage~2 trial selects a parent $\sigma_{\text{par}}$ via PW-UCT, feeds its compact 3-block digest (\textbf{Template~C.1}) to \textbf{LLM~G.2} (module selection) to choose $1$--$3$ coupled modules $\mathcal{M}_{\text{edit}}$, expands Top-5 built-in sub-solvers and API contracts (\textbf{Template~C.2}) solely for $\mathcal{M}_{\text{edit}}$ in \textbf{LLM~G.3} (candidate synthesis), evaluates $\sigma'$ in SCIP, and updates shared memory $\mathcal{E}$ via \textbf{LLM~G.4} (post-trial reflection).}
  \label{fig:app_llm_workflow}
\end{figure}

To keep per-call context concise and prevent irrelevant module documentation from diluting bottleneck signals, our intra-problem search (Algorithm~\ref{alg:intra_search} in \cref{app:alg_pseudocode}) uses four scoped LLM prompts bridged by the two-level behavior templates in \cref{app:behavior_template}. \Cref{fig:app_llm_workflow} and \cref{tab:app_prompt_roles} summarize how all four prompts interact across Stage~1 and Stage~2. Each call pairs a fixed \texttt{System Prompt} with a runtime \texttt{User Prompt} JSON context (see \cref{app:strategy_spec} for how \texttt{edit\_type} maps onto $(\theta_m, \rho_m, \pi_m)$); across a $B = 100$ run ($M_0 = 8$ Stage-1 probes, $\sim\!8$ zero-proposal crossovers/LOO merges, and $\sim\!84$ Stage-2 proposals), the four prompts account for $1 + 84 + 84 + 100 \approx 269$ LLM calls in total (\cref{tab:app_cost_tokens}). The boxes below reproduce the verbatim system prompts used in our experiments, where the module-selection and candidate-synthesis prompts are labeled internally as \texttt{Planning Agent} and \texttt{Proposal Agent}.

\begin{table}[!htbp]
  \centering
  \caption{Trigger timing, core inputs, context scoping, and outputs of the four LLM prompts.}
  \label{tab:app_prompt_roles}
  \scriptsize
  \setlength{\tabcolsep}{3.5pt}
  \begin{tabular}{p{0.15\textwidth}p{0.14\textwidth}p{0.24\textwidth}p{0.20\textwidth}p{0.19\textwidth}}
    \toprule
    \textbf{Prompt Stage} & \textbf{When Invoked} & \textbf{Core Input Information} & \textbf{Context Scoping Rule} & \textbf{Core Output} \\
    \midrule
    \textbf{G.1 Stage-1 Probing} & Stage 1 init (Alg.~\ref{alg:intra_search} L5/L7; once per problem) & $19$D static structure summary, baseline $\sigma_0$ module effort \& 5-quantile gap trajectory $\bar{\tau}(\sigma_0)$, high-level preset/parameter catalog (plus retrieved prior in warm-start) & Global presets and high-level initial parameters only; omits phase-rule and Python callback APIs & $2$ composite configurations completing $M_0 = 8$ cold-start probes (or $4 - |\Sigma_{\mathrm{init}}|$ configurations completing $M_0 = 4$ warm-start Stage-1 trials) \\
    \addlinespace[3pt]
    \textbf{G.2 Module Selection} & Stage 2 Step 2 (Alg.~\ref{alg:intra_search} L14; once per trial) & Compact view of $\sigma_{\text{par}}$, 10-module one-line digest $\bar{\tau}(\sigma_{\text{par}})$ (Template~C.1), sibling attempts from the same parent, and shared memory $\mathcal{E}$ & One-line 10-module effort--yield digest only; omits low-level parameter domains and Python API specs & $1$--$3$ coupled target modules $\mathcal{M}_{\text{edit}}$, edit layer (escalating to code when $u \ge L_{\text{stag}}$), and 4-part edit plan \\
    \addlinespace[3pt]
    \textbf{G.3 Candidate Synthesis} & Stage 2 Step 3 (Alg.~\ref{alg:intra_search} L15; once per trial) & G.2 edit plan, \texttt{[baseline, parent]} Top-5 sub-solver contrast (Template~C.2), parameter catalog and callback API for $\mathcal{M}_{\text{edit}}$ & Filtered strictly to the $1$--$3$ selected modules in $\mathcal{M}_{\text{edit}}$; all unselected modules omitted & Executable child patch (parameters, phase rules, or Python callback code) plus $2$--$5$ quantitative predictions \\
    \addlinespace[3pt]
    \textbf{G.4 Post-Trial Reflection} & Stage 2 Step 4 (Alg.~\ref{alg:intra_search} L16; once per trial) & Pre-run hypothesis and predictions, three-way \texttt{[baseline, parent, child]} behavioral shift $\Delta\bar{\tau}$, and rule/component execution counts & Scoped to behavioral and trigger shifts on edited and active partner modules & Prediction verification separating true gain, zero-trigger no-op, and partner conflict; updates memory $\mathcal{E}$ \\
    \bottomrule
  \end{tabular}
\end{table}

\subsection{Stage-1 Probing Prompt}
\label{app:prompt_stage1}

\textbf{Role and Input Summary.}
Invoked once at the start of search (Algorithm~\ref{alg:intra_search}, Lines~5 and~7), this prompt receives the scale-free $19$D static summary of $\mathcal{I}_{\text{train}}$ and baseline behavior summary $\bar{\tau}(\sigma_0)$ to propose $2$ composite parameter configurations complementing the $6$ pre-queued single-subsystem switches ($M_0 = 8$ Level-1 children $\Sigma_1$ of $\sigma_0$; in $16$-trial warm-start adaptation, where retrieved source seeds occupy the first $|\Sigma_{\mathrm{init}}| \in \{1,2,3\}$ trials, it proposes the remaining $4 - |\Sigma_{\mathrm{init}}|$ composite configurations to complete the four-trial Stage~1).

\begin{sysPromptBox}{System Prompt --- G.1 Stage-1 Probing}
You are a SCIP 10.x solver architect starting Stage 1 (Macro Regime Probing) for a MILP task.
You receive the default SCIP baseline's structural profile (`instance_structure`), CPU time breakdown across solver stages
(`baseline_time_breakdown`), 5-point gap trajectory, and the safe catalog of macro presets and high-leverage initial parameters.

Design `num_regimes` GENUINELY DISTINCT solver regime skeletons to seed Level 1 of the search tree.
If `orthogonal_anchors` is provided, those single-axis coarse macro probes are ALREADY queued --- do NOT duplicate them;
instead propose complementary coupled multi-component regimes or distinct hypotheses directly suggested by the baseline
diagnostics (e.g., joint macro + parameter regimes, aggressive vs root-only separation, LNS / feasibility focus,
lightweight strong branching / inference branching, or best-bound vs estimate node selection).

Rules:
- Each regime MUST use `edit_type: "config"` with `macro` (optional keys: `emphasis`, `presolving`, `separating`,
  `heuristics` from the safe catalog) and/or 0-8 coordinated `params` from the provided SCIP parameter catalog.
- Never touch protected parameters (`limits/*`, `numerics/*`, `randomization/*`, `parallel/*`, `timing/*`, `lp/threads`,
  `misc/calcintegral`) and never use unsafe emphasis values (`CPSOLVER`, `NUMERICS`).
- Do NOT produce near-duplicates; maximize strategic diversity across the proposed regimes.
- Judge every hypothesis by expected Solve Time (s) and Primal-Dual Integral (PDI).

Return ONE valid JSON object:
{
  "regimes": [
    {
      "label": "short_snake_case_name",
      "components": ["cut_management", "branching"],
      "hypothesis": "concise bottleneck mechanism and expected Time/PDI effect",
      "reflection": "what observation would refute this regime",
      "predictions": ["measurable solver effects"],
      "edit_type": "config",
      "macro": {"emphasis": "EASYCIP", "separating": "OFF"},
      "params": {"branching/relpscost/sbiterquot": 0.25}
    }
  ]
}
\end{sysPromptBox}

\begin{userCtxBox}{User Prompt JSON Context \& Field Definitions --- G.1 Stage-1 Probing}
{
  "num_regimes":             "<2 in 100-trial cold-start; 4 - |Sigma_init| in 16-trial warm-start>",
  "objective":               "<quality | time_pdi | time; quality = pure Delta PDI (Eq. 3)>",
  "time_limit_seconds":      150.0,
  "training_instances":      "<|I_train|>",
  "instance_structure":      "<19D static summary (Table D.1: variable shares, bipartite degrees, row types)>",
  "baseline_time_breakdown": "<sigma_0 module runtime shares & stagnation shares (S_P, S_D)>",
  "baseline_gap_trajectory": "<sigma_0 5-point bound/gap curve at 1
  "available_components":    "<10 module names M (Appendix C.2)>",
  "catalog":                 "<verified global presets and high-level SCIP parameter domains>",
  "retrieved_knowledge":     "<brief SCIP mechanism notes for dominant baseline bottlenecks>",
  "orthogonal_anchors":      "<6 pre-queued single-subsystem switches (M_0 = 8 total, Table C.1)>",
  "transfer_prior_units":    "<populated only in Sec. 3.3 warm-start with matched source sigma*_{k*}>"
}
\end{userCtxBox}

\subsection{Module Selection Prompt}
\label{app:prompt_planner}

\textbf{Role and Input Summary.}
At the start of each Stage~2 expansion (Algorithm~\ref{alg:intra_search}, Line~14), this prompt contrasts the parent's three-block summary $\bar{\tau}(\sigma_{\text{par}})$ (Template~C.1) against $\bar{\tau}(\sigma_0)$, inspects prior sibling edits from the same parent alongside shared memory $\mathcal{E}$, and selects $1$--$3$ coupled bottleneck modules $\mathcal{M}_{\text{edit}}$ together with a four-part edit hypothesis (\emph{observation, mechanism, interaction, expected\_effect}). Whenever parameter and phase-rule edits plateau for $L_{\text{stag}}$ trials while node-level bottlenecks persist, \texttt{escalation\_directive} instructs the prompt to synthesize or refine a custom Python callback.

\begin{sysPromptBox}{System Prompt --- G.2 Module Selection}
You are the Planning Agent in a coordinated search over complete SCIP 10.x solver strategies.
Tree search has selected a parent strategy `parent_strategy` to expand. You receive:
- `instance_structure` (size and variable composition),
- `parent_strategy` (complete, compact 3-layer strategy: macro, params, phase_rules, scorers),
- `parent_outcome` & `delta_vs_parent` (exact physical Time (s), PDI, improvement 
- `module_bottlenecks` (compact 1-line yield/effort summary per SCIP module + installed rule/scorer triggers),
- `baseline_time_breakdown` (SCIP-default reference),
- `sibling_attempts` (edits already tried from this parent --- DO NOT repeat them),
- `elite_frontier` (current top strategies across the tree),
- `experience` (consolidated lessons and pitfalls from prior trials).

Choose ONE focused, high-leverage next edit from this parent:
- `components`: list of 1 to 3 coupled SCIP component groups from `available_components`.
  Pick multiple groups together when a coordinated cross-component shift is needed (e.g. `["cut_management", "branching"]`
  or `["heuristics", "node_selection"]`).
- `edit_type`: choose among the 5 layers based strictly on observed solver bottlenecks:
  1. `"config"` --- coordinated C-engine macro preset and/or 1-10 SCIP parameter edits (plus optional
     `reset_macro`/`reset_params`), covering presolve, separation, heuristics/LNS, branching, LP, propagation,
     conflict analysis, and node selection with zero Python callback overhead.
  2. `"phase_policy"` --- compact low-frequency Eventhdlr rules (global cap: 6 rules; events restricted to
     `NODEFOCUSED`, `BESTSOLFOUND`, `FIRSTLPSOLVED`; auto-dropped in C once exhausted). Supports BOTH permanent
     one-way phase transitions (`lifetime_nodes: null`, `max_applications: 1`, e.g., switching macro/separator/LNS/branching
     regime after root or after N nodes) AND temporary recovery windows (`lifetime_nodes: 1..256`).
  3. `"scorer"` --- C-layer gated structured scoring plugins (`branching`, `cut_selection`, OR `heuristics` LNS):
     - `branching`: `"sb_prescreen"` (prescreen top-K candidates via feature weights, then evaluate SCIP native Strong
       Branching on those K candidates), `"residual"` (nudge pseudocost/fractionality; supports `min_depth`/`min_nodes`
       warm-up), or `"direct"` --- C-layer `max_depth` & `max_decisions` zero-overhead guard.
     - `cut_selection`: `"residual"` or `"direct"` rank-normalized cut scoring (with `directed_cutoff`, `efficacy`, etc.).
     - `heuristics`: low-frequency structured Sub-MIP LNS (`mode: "lns"`), where feature weights select which variables
       to unfix/destroy and SCIP's native C sub-MIP engine solves the neighborhood cleanly.
  4. `"simplify"` --- drop/reset unproven or harmful inherited components, parameters, rules, or scorers when the parent
     has >= 3 active groups or shows non-triggering/conflicting edits, keeping strategies lean for unseen-instance generalization.

  5. `"operator"` --- custom Python PySCIPOpt callback plugin for ONE decision module in `components` (`"branching"`, `"cut_selection"`, `"heuristics"`, `"node_selection"`, or `"propagation"`), composed directly on top of all inherited `config` and `phase_policy` settings. Choose `"operator"` when telemetry shows C parameters or fixed linear scorers leave major node-level bottlenecks unresolved (e.g., high `strongbranch_seconds`, heavy node LP iterations from unfiltered cuts, or slow bound closure per node), or to iteratively refine a strong parent `operator`. When `escalation_directive` is present in the request (C-layer plateau or under-explored `operator` budget), select `edit_type: "operator"` on an uncovered module in `uncovered_operator_modules` (to stack complementary `branching` and `cut_selection` operators onto strong C configs) or refine an active operator. When `search_layer_coverage.operator` is low or `0` on `"explore"` slots and node/LP/strong-branching bottlenecks persist, actively explore `"operator"` on `"branching"` or `"cut_selection"` alongside C-engine edits. Note: `cut_selection` (`scorer` or `operator`) only acts when separation is active (not `separating: OFF`); if a parent set `separating: OFF` and bound closure stalls, an `"explore"` edit can reset `separating: OFF` in favor of tight cut caps (`maxcutsroot`, `maxcuts`) paired with `cut_selection`. Conversely, if a parent `operator` increased solve time (`mean_time_s`) on optimal-solving instances without major bound gains, prefer `"simplify"` (`drop_operators`) plus zero-overhead C-engine `config`/`phase_policy`.

Important search-balance guidance:
- Respect `slot_role` when provided: `"exploit"` stacks a high-leverage complementary improvement onto a leading strategy
  to push the frontier higher; `"explore"` favors a structurally distinct mechanism, untried component group, or new C-engine
  combination rather than minor local tweaks.
- Favor parsimonious, generalizable mechanisms that improve BOTH/ALL training instances consistently rather than fragile tweaks.
- NEVER propose reverting a newly added rule/scorer back to the already-evaluated grandparent strategy (that is a duplicate
  of an existing trial, not a new discovery). Treat `parent_info.review.next_design` as optional diagnostic context, not a binding order.
- `hypothesis`: structured causal rationale (`observation`, `mechanism`, `interaction`, `expected_effect`).
- `kb_queries`: 1 to 2 short English search phrases to retrieve SCIP 10.x mechanism guidance for the Proposal Agent.

Return ONE valid JSON object:
{
  "components": ["cut_management", "branching"],
  "edit_type": "config",
  "hypothesis": {
    "observation": "specific bottleneck in parent_outcome / time_breakdown",
    "mechanism": "concrete SCIP mechanism to change",
    "interaction": "how this interacts with inherited parent_strategy",
    "expected_effect": "expected Time(s) / PDI / trajectory shift"
  },
  "kb_queries": ["root separation strong branching coupling"]
}
\end{sysPromptBox}

\begin{userCtxBox}{User Prompt JSON Context \& Field Definitions --- G.2 Module Selection}
{
  "objective":                  "<quality | time_pdi | time>",
  "time_limit_seconds":         150.0,
  "trial_count":                "<elapsed trials t>",
  "trials_since_best":          "<stagnation counter u since last global best>",
  "slot_role":                  "<exploit | explore (balances frontier exploitation vs. branch exploration)>",
  "available_components":       "<customizable modules>",
  "parent_id":                  "<parent node ID>",
  "parent_strategy":            "<compact 3-layer view of parent strategy sigma_par>",
  "parent_active_layers":       "<active customization layers in sigma_par>",
  "search_layer_coverage":      "<historical trial counts per edit_type>",
  "parent_info":                "<Template C.1 Blocks 2 & 3: paired result, delta_vs_parent, gap_trajectory, plugin_activity>",
  "instance_structure":         "<19D static matrix summary>",
  "baseline_time_breakdown":    "<default sigma_0 module time breakdown reference>",
  "module_bottlenecks":         "<Template C.1 Block 1: 10-module one-line effort-yield digest>",
  "sibling_attempts":           "<prior edits branched from the same parent and their outcomes>",
  "elite_frontier":             "<top-5 highest-scoring nodes in strategy tree T>",
  "experience":                 "<up to 16 top corroborated lessons and falsified pitfalls from memory E>",
  "uncovered_operator_modules": "<callback-capable modules without custom Python components yet>",
  "escalation_directive":       "<populated when u >= L_stag to trigger custom Python component synthesis>"
}
\end{userCtxBox}

\subsection{Candidate Synthesis Prompt}
\label{app:prompt_proposer}

\textbf{Role and Input Summary.}
Given the module-selection \texttt{plan} (Algorithm~\ref{alg:intra_search}, Line~15), TRACE filters context strictly to the $1$--$3$ target modules $\mathcal{M}_{\text{edit}}$, loading their \texttt{[baseline, parent]} Top-5 built-in sub-solver table (Template~C.2 \texttt{target\_module\_evidence}), verified SCIP parameter and event catalogs, and (when synthesizing code) the \texttt{PySCIPOpt} callback contract. Holding other inherited modules fixed, this prompt outputs an executable patch $\sigma'$ and $2$--$5$ quantitative behavioral predictions (walkthroughs in \cref{app:behavior_walkthrough,app:case_intra}).

\begin{sysPromptBox}{System Prompt --- G.3 Candidate Synthesis}
You are the Proposal Agent implementing ONE bounded SCIP 10.x strategy edit from the Planner's hypothesis.
You receive `plan`, `parent_strategy`, `parent_outcome`, `component_catalog` (exact verified SCIP parameters and admissible values
for the chosen components), `target_module_evidence` (focused baseline->parent metrics & Top-5 native sub-components for ONLY the chosen modules), `retrieved_knowledge` (SCIP 10.x mechanism cards), `sibling_attempts`, and `experience`.

Return ONE valid JSON object containing:
- `hypothesis`: concise English mechanism and interaction rationale,
- `reflection`: what changed vs parent and what measurement would refute it,
- `predictions`: list of 2-5 concrete measurable effects (Time, PDI, gap trajectory, component effort, trigger counts),
- PLUS the exact payload matching `plan.edit_type`:
  1. `edit_type: "config"`:
     - `macro`: optional dict (`emphasis`, `presolving`, `separating`, `heuristics`) from `component_catalog.macro_presets`,
     - `params`: optional dict of 1-10 SCIP params from `component_catalog.initial` (valid types/values),
     - `reset_macro`: optional list of macro keys to remove,
     - `reset_params`: optional list of param names to restore to SCIP default.
  2. `edit_type: "phase_policy"`:
     - `rules`: list of compact rules (total active rules across strategy <= 6), each with `rule_id`, `event`
       (USE ONLY low-frequency events: `NODEFOCUSED`, `BESTSOLFOUND`, `FIRSTLPSOLVED` --- NEVER `NODESOLVED` or `LPSOLVED`),
       optional `phase` (`"root"` or `"tree"`),
       `conditions` (e.g., `min_nodes`, `max_nodes`, `min_depth`, `max_depth`, `has_incumbent`, `no_incumbent`,
       `min_stagnation_nodes`, `min_gap`, `max_gap`, `min_elapsed_s`, `max_elapsed_s`, `min_lp_iter_per_node`),
       `action` (`set_param`, `scale_param`, `set_emphasis`, `set_separating`, `set_heuristics`),
       `lifetime_nodes` (`null` for a permanent one-way phase transition with `max_applications: 1`, OR `1..256` for a
       temporary auto-reverting window), `cooldown_nodes`, `max_applications` (handler auto-unregisters in C once exhausted),
     - `remove_rules`: optional list of `rule_id`s to delete,
     - `replace_all`: optional bool (true to replace all existing rules cleanly).
  3. `edit_type: "scorer"` (`target_module`: `"branching"`, `"cut_selection"`, or `"heuristics"` --- use ONLY features listed in `scorer_features`):
     - For `branching`: `mode` in `"sb_prescreen"` (prescreen top `sb_topk` 4..16 candidates via `terms`/`weights`, then run SCIP native Strong Branching with `sb_itlimit` 10..200), `"residual"` (nudge `reference` `"pseudocost"`/`"fractionality"` with 1-4 terms, `|w|<=0.5`, `sum|w|<=1.0`), or `"direct"`; `gate` (`min_depth`, `max_depth`, `min_nodes`, `max_decisions`, `max_reliable_branches` to yield back to native `relpscost` once median pseudocost branchings reach threshold, `root_only`). Includes `pseudocost_min` & `pseudocost_asym`.
     - For `cut_selection`: `mode` `"residual"` or `"direct"`, `terms`/`weights` (including `directed_cutoff`, `efficacy`, `obj_parallelism`, `int_support`, `sparsity`), `gate`, optional `max_cuts_root` (`1..100`, default `15`), `max_cuts_tree` (`1..30`, default `5`), `min_efficacy_ratio` (`0.0..0.8`, default `0.08`), `max_parallelism` (default `0.85` in residual mode).
     - For `heuristics` (structured Sub-MIP LNS): `mode: "lns"`, `terms`/`weights` (higher score => variable is UNFIXED/destroyed and re-optimized in SCIP's C sub-MIP; e.g. positive weight on `sol_lp_diff`/`lp_frac`), `fixing_rate` (`0.50..0.95`, default `0.85`), `sub_maxnodes` (`50..1000`, default `200`), `sub_timelimit` (`0.3..3.0`, default `1.5`), `freq` (`5..500`, default `25`), `max_calls` (`1..16`, default `6`), optional `gate` (`min_nodes`, `min_stagnation_nodes`).
  4. `edit_type: "simplify"`:
     - Any non-empty subset of `drop_components`, `reset_macro`, `reset_params`, `remove_rules`, `drop_scorers`, `drop_operators`.
  5. `edit_type: "operator"` (`target_module` in `["branching", "cut_selection", "heuristics", "node_selection", "propagation"]`):
     - `target_module`: target decision module matching `plan.components`,
     - `config`: optional JSON object of tunable hyperparameters passed into `install(model, config)`,
     - `code`: self-contained Python source defining `def install(model, config):` that registers the PySCIPOpt plugin on `model` and returns an object exposing a JSON-serializable `.statistics` dict (`@property def statistics(self): return {...}`). Inherited `config` and `phase_policy` on all modules remain active automatically.
       * `Branchrule`: `model.includeBranchrule(rule, name, desc, priority=100000, maxdepth=-1, maxbounddist=1.0)` preempts expensive `relpscost` strong-branching LP calls; implement `branchexeclp(self, allowaddcons)` slicing `cands, sols, fracs, nlpcands, npriocands, _ = self.model.getLPBranchCands()` to `k = min(nlpcands, max(1, npriocands))`, keeping per-node Python work fast (`O(k)` prefilter near balanced fractionality `min(f, 1-f)`, structural variable locks `v.getNLocksUp()`/`v.getNLocksDown()`, objective scale `abs(v.getObj())`, and scale-free median-normalized pseudocost `model.getVarPseudocostScore(v, sol)` / reliability count `model.getVarPseudocostCount(v, SCIP_BRANCHDIR.DOWNWARDS/UPWARDS)`), calling `self.model.branchVar(cands[best])`, returning `{"result": SCIP_RESULT.BRANCHED}`.
       * `Cutsel`: `from pyscipopt.scip import Cutsel`, `model.includeCutsel(cutsel, name, desc, priority=500000)`; implement `cutselselect(self, cuts, forcedcuts, root, maxnselectedcuts)` scoring positive-efficacy rows with sparsity penalty (e.g. `model.getCutEfficacy(row) / (1.0 + row.getNNonz()) ** alpha` with `alpha` in `0.3..0.5` and relative peak/median floor), capping root (`10..25`) and tree (`2..8`) budgets, and greedily rejecting near-parallel cuts via `abs(model.getRowParallelism(row, ref_row)) >= cutoff` against `forcedcuts` and selected cuts; return `{"cuts": ordered_all_cuts, "nselectedcuts": k, "result": SCIP_RESULT.SUCCESS}` where `ordered_all_cuts` MUST be a permutation of ALL `len(cuts)` input rows (`k` selected first, remaining `len(cuts)-k` appended), or `{"result": SCIP_RESULT.DIDNOTFIND}` to delegate.
       * When `parent_operator` is present in the request, refine and strengthen its logic using observed telemetry rather than rewriting blind from scratch.

Strict constraints:
- Never modify protected evaluation parameters (`limits/*`, `numerics/*`, `randomization/*`, `parallel/*`, `timing/*`,
  `lp/threads`, `misc/calcintegral`) or use unsafe emphasis (`CPSOLVER`, `NUMERICS`).
- Do NOT repeat any candidate in `sibling_attempts` or return a no-op identical to `parent_strategy` or an already-evaluated candidate.
- Judge every decision directly by Solve Time (s) and Primal-Dual Integral (PDI). No problem names or hardcoded solutions.
\end{sysPromptBox}

\begin{userCtxBox}{User Prompt JSON Context \& Field Definitions --- G.3 Candidate Synthesis}
{
  "plan":                    "<JSON plan from G.2 (selected modules, edit_type, 4-part hypothesis)>",
  "module":                  "<primary target module>",
  "components":              "<1-3 selected coupled modules M_edit>",
  "objective":               "<quality | time_pdi | time>",
  "time_limit_seconds":      150.0,
  "training_instances":      "<|I_train|>",
  "trial_count":             "<elapsed trials t>",
  "parent":                  "<parent result and execution summary>",
  "parent_strategy":         "<compact 3-layer view of sigma_par>",
  "active_partners":         "<other active modules inherited unchanged from sigma_par>",
  "instance_structure":      "<19D static matrix summary>",
  "baseline_time_breakdown": "<default sigma_0 module runtime reference>",
  "target_module_evidence":  "<Template C.2: [baseline, parent] metrics & Top-5 built-in sub-solvers for M_edit>",
  "component_catalog":       "<verified SCIP parameters and phase-rule events strictly for M_edit>",
  "retrieved_knowledge":     "<SCIP mechanism & API cards retrieved via plan.kb_queries>",
  "scorer_features":         "<provided only when edit_type == 'scorer': available scoring features>",
  "target_module":           "<provided only when edit_type == 'operator': target callback module>",
  "solver_api":              "<provided only when edit_type == 'operator': PySCIPOpt callback signature & return contract>",
  "parent_operator":         "<provided only when refining an existing custom component: parent code & config>",
  "sibling_attempts":        "<prior sibling edits under same parent>",
  "elite_frontier":          "<top-5 tree nodes>",
  "experience":              "<relevant entries from shared memory E>"
}
\end{userCtxBox}

\subsection{Post-Trial Reflection Prompt}
\label{app:prompt_reflection}

\textbf{Role and Input Summary.}
Once child $\sigma'$ finishes evaluation on $\mathcal{I}_{\text{train}}$ (Algorithm~\ref{alg:intra_search}, Line~16), this prompt compares the three-way \texttt{[baseline, parent, child]} behavior shift $\Delta\bar{\tau}$ and Block~3 execution counts against the pre-run predictions from G.3. It separates genuine mechanism gains from zero-trigger non-activation (\texttt{trig=0} due to overly strict thresholds) and cross-module partner conflicts, merging conditional lessons by normalized mechanism \texttt{key} into shared memory $\mathcal{E}$.

\begin{sysPromptBox}{System Prompt --- G.4 Post-Trial Reflection}
You review an executed SCIP strategy intervention, not a proposed experiment.
Write concise English explanations. Compare the original predictions against every training
seed using measured Solve Time (s) and Primal-Dual Integral (PDI) relative to BOTH `baseline`
(`SCIP-default`) and `parent` (`delta_vs_parent`) under `partner_context`. Separate observed
facts from causal hypotheses, and distinguish intrinsic module gains from partner synergy or
conflict. An execution error is not evidence that the component is ineffective. Do not access
held-out results or invent measurements.

In assessment, distinguish execution validity, mechanism activation (`activity_warnings` /
`plugin_activity`), Time & PDI delta relative to `parent`, and overall Time & PDI vs baseline.
Callback calls alone do not show that a gate, filter, or action changed solving. If a dynamic
rule or scorer recorded zero triggers/decisions (or a custom Nodesel/Branchrule/Cutsel recorded
zero selections/calls due to low priority), report its claimed benefit as unresolved before
tuning. Missing instrumentation is unknown, not zero.

CRITICAL anti-duplication rule for `next_design`:
- `parent` ALREADY serves as the evaluated ablation baseline for the newly added edit. NEVER
  recommend deleting/disabling the single newly added rule or zeroing out the new scorer just to
  "re-verify" against `parent` (doing so recreates the already-evaluated `parent` strategy).
- Keep `next_design` as a concise, open-ended diagnostic observation pointing to an unresolved
  bottleneck, an inactive plugin priority/trigger issue, or an untried complementary mechanism ---
  NOT a rigid prescription that locks future exploration into a local tweak.

Return JSON with:
assessment (string): what the experiment supports, contradicts, or leaves unresolved;
next_design (string): concise open-ended diagnostic suggestion (never a duplicate revert to parent);
experience_updates: a list of objects with key, module, condition, lesson,
next_action, and verdict (supported, contradicted, or inconclusive).

Read existing experiences before writing updates. Prefer reusing concise canonical mechanism
keys (e.g. `sep_gomory_root_cap` instead of trial- or seed-specific keys) so evidence
consolidates across iterations; narrow conditions when counterexamples or partner effects
appear. Keep conflicting evidence and label uncertainty. Propose at most three updates. Only
claim applicability to observed training conditions and active partner contexts. Do not rewrite
source code or invent metrics.
\end{sysPromptBox}

\begin{userCtxBox}{User Prompt JSON Context \& Field Definitions --- G.4 Post-Trial Reflection}
{
  "module":            "<primary edited module>",
  "components":        "<edited module list M_edit>",
  "partner_context":   "<active inherited partner modules in sigma_par>",
  "strategy":          "<compact 3-layer view of evaluated child sigma'>",
  "edit":              "<concise summary of applied parameter/rule/code diff vs. sigma_par>",
  "hypothesis":        "<pre-run causal hypothesis from G.3>",
  "predictions":       "<2-5 quantitative pre-run predictions from G.3>",
  "result":            "<paired solve time, PDI, and per-seed gains of sigma' vs. sigma_0>",
  "delta_vs_parent":   "<marginal solve-time and PDI delta of sigma' vs. sigma_par>",
  "gap_trajectory":    "<[baseline, parent, child] 5-quantile bound/gap trajectories>",
  "time_breakdown":    "<[baseline, parent, child] ten-module runtime breakdown>",
  "behavior":          "<[baseline, parent, child] target- and partner-module yield metrics>",
  "plugin_activity":   "<Block 3 execution stats: rule triggers (trig) and Python callback calls/decisions/seconds>",
  "activity_warnings": "<zero-trigger or callback-error flags separating unactivated gates from failed ideas>",
  "experience":        "<existing memory E entries on the same modules for key-based evidence merging>"
}
\end{userCtxBox}